\ifdefined\pdfcompresslevel\pdfcompresslevel=4\relax\fi
\documentclass[aps,pra,10pt,twocolumn,nofootinbib,longbibliography,notitlepage]{revtex4-2}
\usepackage[T1]{fontenc}
\usepackage{array}[=2016-10-06]
\usepackage{amsmath,amssymb,graphicx,booktabs,tikz}
\usepackage{microtype,xurl}
\usepackage[hidelinks]{hyperref}
\usepackage{etoolbox}
\makeatletter
\patchcmd{\@bibdataout@aps}{author="08"}{author="48"}{}{}
\IfFileExists{./references.bib}{}{\IfFileExists{./main.bbl}{\let\@bibdataout@init\relax}{}}
\AtBeginEnvironment{thebibliography}{\interlinepenalty=\@M\relax}
\makeatother
\hypersetup{pdftitle={Local processing separates communication from data access in modular surface codes},
pdfauthor={Vicenzo Scavino Alfaro},pdfsubject={Quantum error correction and classical communication},
pdfkeywords={quantum error correction, modular decoding, communication complexity, classical processing, decision time}}
\usetikzlibrary{arrows.meta,patterns}
\newcommand{\ev}[1]{\csname ev@#1\endcsname}
\expandafter\def\csname ev@accessTable\endcsname{\begin{tabular}{lrrrrrrr}\toprule
Decoder & $L$ & $W$ & Bits & Reads & Errors & Risk and interval (\%) & Time ($\mu$s)\\
\midrule
\multicolumn{8}{l}{$n=31$, $T=3$}\\
Equal width & 3 & 3 & 9 & 128 & 14,864 & 3.716 [3.581, 3.854] & 1.05 / 1.74\\
Wider local strip & 3 & 4 & 9 & 188 & 5,509 & 1.377 [1.295, 1.463] & 1.49 / 1.68\\
Wider local strip ($W_0$) & 3 & 5 & 9 & 248 & 3,513 & 0.878 [0.813, 0.947] & 1.87 / 2.24\\
Wider local strip ($W_+$) & 3 & 8 & 9 & 428 & 3,116 & 0.779 [0.717, 0.844] & 2.85 / 4.62\\
Full local matching & 3 & 31 & 9 & 1,808 & 3,112 & 0.778 [0.716, 0.843] & 15.43 / 23.65\\
Equal width & 5 & 5 & 17 & 256 & 1,427 & 0.357 [0.315, 0.402] & 2.01 / 3.33\\
\midrule
\multicolumn{8}{l}{$n=31$, $T=31$}\\
Equal width & 6 & 6 & 161 & 2,560 & 1,054 & 2.108 [1.828, 2.415] & 30.89 / 34.32\\
Equal width & 7 & 7 & 193 & 3,072 & 382 & 0.764 [0.600, 0.956] & 38.74 / 40.89\\
Wider local strip & 6 & 8 & 161 & 3,520 & 359 & 0.718 [0.559, 0.905] & 43.18 / 48.62\\
Wider local strip ($W_+$) & 6 & 11 & 161 & 4,960 & 340 & 0.680 [0.526, 0.862] & 64.63 / 71.44\\
Full local matching & 6 & 31 & 161 & 14,560 & 339 & 0.678 [0.524, 0.860] & 224.15 / 262.97\\
\bottomrule\end{tabular}}
\expandafter\def\csname ev@allNineRisk\endcsname{0.78}
\expandafter\def\csname ev@allNineTime\endcsname{15}
\expandafter\def\csname ev@atomTableX\endcsname{\begin{tabular}{lrrrrrrr}\toprule
Packet & Bits & $R_{100}$ & $R_{90}$ & Bits & $R_{100}$ & $R_{90}$ & $\Lambda_{90}$\\ \midrule
Global bare & 16 & 11.97 & 8.72 & 48 & 10.11 & 6.63 & 1.34 [1.23, 1.47]\\
Global flagged & 35 & 10.58 & 7.06 & 106 & 7.67 & 4.31 & 1.67 [1.49, 1.86]\\
Global BP+OSD flagged & 35 & 10.67 & 8.23 & 106 & 8.13 & 5.94 & 1.41 [1.29, 1.57]\\
Full strip, bare & 13 & 14.47 & 11.19 & 24 & 13.14 & 9.57 & 1.19 [1.10, 1.29]\\
Full strip, flagged & 27 & 12.79 & 9.50 & 48 & 10.91 & 7.44 & 1.30 [1.19, 1.44]\\
Half bare & 9 & 20.13 & 17.48 & 11 & 20.77 & 18.19 & 0.95 [0.90, 1.01]\\
Half B flags & 9 & 19.58 & 15.98 & 11 & 19.86 & 17.24 & 0.91 [0.85, 0.98]\\
Zero bare & 0 & 17.44 & 14.53 & 0 & 23.41 & 20.46 & 0.67 [0.62, 0.72]\\
Vote bare & 1 & 20.21 & 17.88 & 1 & 23.73 & 20.84 & 0.83 [0.77, 0.90]\\
Zero B flags & 0 & 16.34 & 12.72 & 0 & 22.04 & 18.92 & 0.63 [0.58, 0.69]\\
Vote B flags & 1 & 19.36 & 16.54 & 1 & 22.31 & 19.31 & 0.83 [0.77, 0.90]\\
\bottomrule\end{tabular}}
\expandafter\def\csname ev@atomTableZ\endcsname{\begin{tabular}{lrrrrrrr}\toprule
Packet & Bits & $R_{100}$ & $R_{90}$ & Bits & $R_{100}$ & $R_{90}$ & $\Lambda_{90}$\\ \midrule
Global bare & 16 & 12.48 & 9.91 & 48 & 10.83 & 7.41 & 1.37 [1.24, 1.53]\\
Global flagged & 35 & 10.57 & 7.72 & 106 & 8.26 & 4.89 & 1.61 [1.44, 1.79]\\
Global BP+OSD flagged & 35 & 10.40 & 8.17 & 106 & 8.48 & 6.72 & 1.23 [1.14, 1.34]\\
Full strip, bare & 14 & 15.28 & 12.59 & 24 & 14.55 & 11.50 & 1.11 [0.98, 1.25]\\
Full strip, flagged & 28 & 13.53 & 10.81 & 48 & 12.63 & 9.37 & 1.17 [1.05, 1.33]\\
Half bare & 6 & 20.71 & 18.21 & 14 & 22.21 & 19.25 & 0.94 [0.87, 1.03]\\
Half B flags & 6 & 20.20 & 17.22 & 14 & 20.76 & 18.34 & 0.93 [0.85, 1.02]\\
Zero bare & 0 & 17.97 & 15.78 & 0 & 22.92 & 20.28 & 0.74 [0.69, 0.80]\\
Vote bare & 1 & 21.59 & 19.54 & 1 & 25.33 & 22.03 & 0.86 [0.79, 0.94]\\
Zero B flags & 0 & 16.95 & 13.96 & 0 & 21.24 & 18.76 & 0.71 [0.64, 0.80]\\
Vote B flags & 1 & 20.63 & 17.89 & 1 & 24.03 & 20.82 & 0.83 [0.76, 0.92]\\
\bottomrule\end{tabular}}
\expandafter\def\csname ev@atomXLambda\endcsname{1.30}
\expandafter\def\csname ev@atomXLambdaCI\endcsname{1.19, 1.44}
\expandafter\def\csname ev@atomXLoss\endcsname{96.3}
\expandafter\def\csname ev@atomZLambda\endcsname{1.17}
\expandafter\def\csname ev@atomZLambdaCI\endcsname{1.05, 1.33}
\expandafter\def\csname ev@atomZLoss\endcsname{96.5}
\expandafter\def\csname ev@atoms\endcsname{35,083}
\expandafter\def\csname ev@catalog\endcsname{3,356}
\expandafter\def\csname ev@certBits\endcsname{121}
\expandafter\def\csname ev@certDepRisk\endcsname{0.00760}
\expandafter\def\csname ev@certRaw\endcsname{776}
\expandafter\def\csname ev@certShots\endcsname{3,200,000}
\expandafter\def\csname ev@certTable\endcsname{\begin{tabular}{rrrrrrrrr}\toprule
 $n=T$ & Shots/link & \multicolumn{3}{c}{Depolarizing} & \multicolumn{3}{c}{$XI$} & Bits/raw\\
 & & Full strip & Unit & DEM & Full strip & Unit & DEM & \\ \midrule
3 & 200,000 & 2,339 & 824 & 586 & 2,972 & 1,530 & 1,117 & 9/20\\
5 & 200,000 & 657 & 130 & 77 & 1,023 & 374 & 171 & 25/83\\
7 & 200,000 & 212 & 23 & 8 & 359 & 77 & 28 & 49/214\\
9 & 500,000 & 145 & 6 & 0 & 282 & 34 & 8 & 81/437\\
11 & 500,000 & 38 & 0 & 0 & 82 & 6 & 1 & 121/776\\
\bottomrule\end{tabular}}
\expandafter\def\csname ev@certXiRisk\endcsname{0.01640}
\expandafter\def\csname ev@chains\endcsname{1,099,776}
\expandafter\def\csname ev@circBits\endcsname{176}
\expandafter\def\csname ev@circF\endcsname{3.002}
\expandafter\def\csname ev@circFs\endcsname{0.838}
\expandafter\def\csname ev@circG\endcsname{0.430}
\expandafter\def\csname ev@circGs\endcsname{0.004}
\expandafter\def\csname ev@circRaw\endcsname{660}
\expandafter\def\csname ev@combJointFinite\endcsname{3.3727}
\expandafter\def\csname ev@compErFull\endcsname{31.7}
\expandafter\def\csname ev@compErQ\endcsname{124.8}
\expandafter\def\csname ev@confWill\endcsname{4.502}
\expandafter\def\csname ev@crossHi\endcsname{10.39}
\expandafter\def\csname ev@crossLo\endcsname{9.97}
\expandafter\def\csname ev@durationTable\endcsname{\begin{tabular}{rrrrrrrrrrrr}\toprule
\multicolumn{2}{c}{Circuit}&\multicolumn{2}{c}{First study}&\multicolumn{2}{c}{Widths}&\multicolumn{4}{c}{Second study}&\multicolumn{2}{c}{Bits at $1\%$}\\
\cmidrule(lr){1-2}\cmidrule(lr){3-4}\cmidrule(lr){5-6}\cmidrule(lr){7-10}\cmidrule(l){11-12}
$n$ & $T$ & $W=L$ & $W=n$ & $W_0$ & $W_+$ & $W=L$ & $W_0$ & $W_+$ & $W=n$ & $W=L$ & $W_+$\\
\midrule
5 & 1 & 332 & 97 & 3 & 5 & 311 & 311 & 106 & 106 & 5 & 5\\
5 & 2 & 589 & 237 & 3 & 5 & 599 & 599 & 253 & 253 & 10 & 7\\
5 & 3 & 855 & 389 & 3 & 5 & 919 & 919 & 363 & 363 & 13 & \textbf{9}\\
5 & 5 & 1,492 & 631 & 3 & 5 & 1,516 & 1,516 & 640 & 640 & 25 & 19\\
\addlinespace[2pt]
7 & 1 & 360 & 111 & 3 & 6 & 347 & 347 & 108 & 107 & 5 & 5\\
7 & 2 & 631 & 249 & 3 & 6 & 644 & 644 & 238 & 238 & 10 & \textbf{7}\\
7 & 3 & 986 & 370 & 3 & 6 & 1,002 & 1,002 & 372 & 372 & 13 & \textbf{9}\\
7 & 7 & 2,244 & 943 & 3 & 6 & 2,265 & 2,265 & 946 & 945 & 33 & 33\\
\addlinespace[2pt]
9 & 1 & 381 & 98 & 3 & 6 & 350 & 350 & 97 & 97 & 5 & 5\\
9 & 3 & 1,073 & 395 & 3 & 6 & 1,086 & 1,086 & 422 & 418 & 13 & 13\\
9 & 9 & 3,028 & 1,201 & 3 & 6 & 2,999 & 2,999 & 1,179 & 1,175 & 51 & 41\\
\addlinespace[2pt]
11 & 1 & 403 & 103 & 4 & 7 & 414 & 141 & 111 & 111 & 7 & 5\\
11 & 3 & 1,146 & 385 & 4 & 7 & 1,159 & 495 & 383 & 383 & 13 & \textbf{9}\\
11 & 11 & 3,887 & 1,491 & 4 & 7 & 3,815 & 1,733 & 1,425 & 1,425 & 61 & 49\\
\addlinespace[2pt]
15 & 1 & 447 & 105 & 4 & 7 & 450 & 144 & 97 & 97 & 7 & 5\\
15 & 3 & 1,275 & 416 & 4 & 7 & 1,333 & 533 & 421 & 421 & 13 & 13\\
15 & 15 & 5,918 & 2,119 & 4 & 7 & 5,839 & 2,727 & 2,065 & 2,062 & 97 & \textbf{65}\\
\addlinespace[2pt]
21 & 1 & 529 & 116 & 4 & 7 & 540 & 185 & 104 & 104 & 7 & 5\\
21 & 3 & 1,492 & 410 & 4 & 7 & 1,462 & 583 & 381 & 380 & 17 & \textbf{9}\\
21 & 4 & 2,036 & 551 & 4 & 7 & 1,982 & 818 & 537 & 534 & 21 & \textbf{16}\\
21 & 21 & 8,701 & 2,784 & 4 & 7 & 8,578 & 3,947 & 2,766 & 2,753 & 133 & \textbf{111}\\
\addlinespace[2pt]
31 & 1 & 656 & 104 & 5 & 8 & 629 & 97 & 91 & 91 & 7 & \textbf{5}\\
31 & 3 & 1,899 & 433 & 5 & 8 & 14,864 & 3,513 & 3,116 & 3,112 & 17 & \textbf{9}\\
31 & 4 & 2,364 & 493 & 5 & 8 & 2,494 & 569 & 509 & 508 & 21 & \textbf{16}\\
31 & 31 & 13,706 & 4,005 & 5 & 8 & 13,571 & 4,432 & 3,958 & 3,948 & 193 & \textbf{161}\\
\bottomrule\end{tabular}}
\expandafter\def\csname ev@equalLongRisk\endcsname{2.1}
\expandafter\def\csname ev@equalNineRisk\endcsname{3.7}
\expandafter\def\csname ev@erFull\endcsname{197}
\expandafter\def\csname ev@erGlobal\endcsname{6,240}
\expandafter\def\csname ev@erQuarter\endcsname{50}
\expandafter\def\csname ev@eraseHi\endcsname{50.07}
\expandafter\def\csname ev@eraseLo\endcsname{49.92}
\expandafter\def\csname ev@eraseTail\endcsname{2.428}
\expandafter\def\csname ev@exteriors\endcsname{12,012}
\expandafter\def\csname ev@fullBits\endcsname{203}
\expandafter\def\csname ev@fullfail\endcsname{0}
\expandafter\def\csname ev@fwdExp\endcsname{3.0235}
\expandafter\def\csname ev@fwdRisk\endcsname{2.42\times10^{-263}}
\expandafter\def\csname ev@gainShare\endcsname{99.4}
\expandafter\def\csname ev@halfBits\endcsname{24}
\expandafter\def\csname ev@halfGain\endcsname{13.6}
\expandafter\def\csname ev@iComp\endcsname{13.10}
\expandafter\def\csname ev@ibm\endcsname{164,864}
\expandafter\def\csname ev@ifS\endcsname{3.015}
\expandafter\def\csname ev@ifSBrief\endcsname{3.0}
\expandafter\def\csname ev@igS\endcsname{1.348}
\expandafter\def\csname ev@indexBits\endcsname{7}
\expandafter\def\csname ev@ivS\endcsname{2.175}
\expandafter\def\csname ev@ivSBrief\endcsname{2.2}
\expandafter\def\csname ev@izS\endcsname{2.912}
\expandafter\def\csname ev@izSBrief\endcsname{2.9}
\expandafter\def\csname ev@kAfter\endcsname{17.99}
\expandafter\def\csname ev@kAfterBrief\endcsname{18}
\expandafter\def\csname ev@kBefore\endcsname{32.25}
\expandafter\def\csname ev@kBeforeBrief\endcsname{32}
\expandafter\def\csname ev@kun\endcsname{335,257}
\expandafter\def\csname ev@kunDiff\endcsname{$-5, 0, +1, 0, -1$}
\expandafter\def\csname ev@lateAAdded\endcsname{535}
\expandafter\def\csname ev@lateABits\endcsname{583}
\expandafter\def\csname ev@lateAFixed\endcsname{2,951}
\expandafter\def\csname ev@lateARisk\endcsname{0.91}
\expandafter\def\csname ev@lateBAdded\endcsname{715}
\expandafter\def\csname ev@lateBBits\endcsname{904}
\expandafter\def\csname ev@lateBFixed\endcsname{3,903}
\expandafter\def\csname ev@lateBRisk\endcsname{1.17}
\expandafter\def\csname ev@lateBlocks\endcsname{400,000}
\expandafter\def\csname ev@lateTable\endcsname{\begin{tabular}{rrrrrrr}\toprule
$T$ & $L$ & $W$ & Bits & Reads per module & Errors & Risk and interval (\%)\\
\midrule
96 & 6 & 11 & 486 & 15,035 & 4,234 & 2.117 [2.016, 2.221]\\
96 & 7 & 12 & \textbf{583} & 16,587 & 1,818 & 0.909 [0.843, 0.978]\\
96 & 8 & 13 & 680 & 18,139 & 919 & 0.460 [0.406, 0.518]\\
\addlinespace[2pt]
128 & 6 & 11 & 646 & 19,995 & 5,532 & 2.766 [2.651, 2.884]\\
128 & 7 & 12 & 775 & 22,059 & 2,344 & 1.172 [1.097, 1.250]\\
128 & 8 & 13 & \textbf{904} & 24,123 & 1,191 & 0.596 [0.534, 0.662]\\
\bottomrule\end{tabular}}
\expandafter\def\csname ev@newStim\endcsname{400,000}
\expandafter\def\csname ev@ordinary\endcsname{65,536}
\expandafter\def\csname ev@patterns\endcsname{1,252}
\expandafter\def\csname ev@penaltyBits\endcsname{4}
\expandafter\def\csname ev@physical\endcsname{885,204}
\expandafter\def\csname ev@planComp\endcsname{24.5}
\expandafter\def\csname ev@planarN\endcsname{150,000}
\expandafter\def\csname ev@prefixQ\endcsname{1,808}
\expandafter\def\csname ev@ratios\endcsname{288,000}
\expandafter\def\csname ev@repFront\endcsname{3.715}
\expandafter\def\csname ev@repFull\endcsname{0.772}
\expandafter\def\csname ev@replicatesNew\endcsname{2,000}
\expandafter\def\csname ev@revExp\endcsname{3.3383}
\expandafter\def\csname ev@revNear\endcsname{3.3702}
\expandafter\def\csname ev@revRate\endcsname{0.823}
\expandafter\def\csname ev@revRisk\endcsname{1.09\times10^{-290}}
\expandafter\def\csname ev@reverseBits\endcsname{112}
\expandafter\def\csname ev@sFiveBits\endcsname{188}
\expandafter\def\csname ev@sFiveCIS\endcsname{0.0139, 0.0561}
\expandafter\def\csname ev@sFiveComp\endcsname{3.51}
\expandafter\def\csname ev@sFiveGainS\endcsname{0.0344}
\expandafter\def\csname ev@sFiveGlobalS\endcsname{0.010}
\expandafter\def\csname ev@sFiveHardS\endcsname{0.872}
\expandafter\def\csname ev@sFiveRaw\endcsname{660}
\expandafter\def\csname ev@sFiveSoftS\endcsname{0.838}
\expandafter\def\csname ev@secondone\endcsname{16.58}
\expandafter\def\csname ev@secondthree\endcsname{14.24}
\expandafter\def\csname ev@shotsA\endcsname{6,216,000}
\expandafter\def\csname ev@shotsB\endcsname{4,150,000}
\expandafter\def\csname ev@shotsD\endcsname{9,000,000}
\expandafter\def\csname ev@softFiveXTable\endcsname{\begin{tabular}{lrrr}\toprule
Packet & Bits & $R_{100}$ (\%) & $R_{90}$ (\%)\\ \midrule
Global & 120 & 5.08 [4.88, 5.28] & 2.13 [1.99, 2.28]\\
Contacts & 70 & 9.91 [9.66, 10.18] & 6.58 [6.36, 6.81]\\
1-bit score & 71 & 9.91 [9.66, 10.18] & 6.40 [6.18, 6.61]\\
2-bit score & 72 & 9.91 [9.66, 10.18] & 6.29 [6.06, 6.50]\\
4-bit score & 74 & 9.91 [9.66, 10.18] & 7.55 [7.30, 7.85]\\
One alternative & 81 & 7.99 [7.75, 8.24] & 4.62 [4.44, 4.81]\\
Full alternative & 143 & 7.99 [7.75, 8.23] & 4.61 [4.43, 4.80]\\
\bottomrule\end{tabular}}
\expandafter\def\csname ev@softFiveZTable\endcsname{\begin{tabular}{lrrr}\toprule
Packet & Bits & $R_{100}$ (\%) & $R_{90}$ (\%)\\ \midrule
Global & 120 & 4.17 [3.99, 4.37] & 1.49 [1.35, 1.65]\\
Contacts & 70 & 8.68 [8.43, 8.96] & 5.74 [5.52, 5.99]\\
1-bit score & 71 & 8.68 [8.43, 8.96] & 5.68 [5.47, 5.91]\\
2-bit score & 72 & 8.68 [8.43, 8.96] & 5.95 [5.74, 6.18]\\
4-bit score & 74 & 8.68 [8.43, 8.96] & 5.78 [5.52, 6.05]\\
One alternative & 81 & 8.02 [7.75, 8.30] & 4.99 [4.74, 5.24]\\
Full alternative & 143 & 8.02 [7.76, 8.30] & 4.99 [4.75, 5.24]\\
\bottomrule\end{tabular}}
\expandafter\def\csname ev@softSevenTable\endcsname{\begin{tabular}{lrrr}\toprule
Packet & Bits & $R_{100}$ (\%) & $R_{90}$ (\%)\\ \midrule
Global & 240 & 2.67 [2.52, 2.82] & 0.56 [0.48, 0.64]\\
Contacts & 100 & 7.76 [7.54, 7.99] & 4.55 [4.36, 4.73]\\
1-bit score & 101 & 7.76 [7.54, 7.99] & 4.50 [4.34, 4.69]\\
2-bit score & 102 & 7.76 [7.54, 7.99] & 4.73 [4.55, 4.91]\\
4-bit score & 104 & 7.76 [7.54, 7.99] & 5.19 [5.01, 5.39]\\
One alternative & 111 & 6.29 [6.06, 6.53] & 3.17 [2.97, 3.38]\\
Full alternative & 203 & 6.28 [6.05, 6.52] & 3.16 [2.97, 3.37]\\
\bottomrule\end{tabular}}
\expandafter\def\csname ev@softStimHighTable\endcsname{\begin{tabular}{lrrr}\toprule
Packet & Bits & $R_{100}$ (\%) & $R_{90}$ (\%)\\ \midrule
Global & 660 & 0.46 [0.44, 0.49] & 0.01 [0.01, 0.01]\\
Contacts & 176 & 2.99 [2.92, 3.06] & 0.87 [0.83, 0.92]\\
1-bit score & 177 & 2.99 [2.92, 3.06] & 0.93 [0.89, 0.98]\\
2-bit score & 178 & 2.99 [2.92, 3.06] & 1.63 [1.57, 1.69]\\
4-bit score & 180 & 2.99 [2.92, 3.06] & 1.68 [1.62, 1.75]\\
One alternative & 188 & 2.97 [2.90, 3.05] & 0.84 [0.80, 0.89]\\
Full alternative & 355 & 2.97 [2.90, 3.05] & 0.84 [0.80, 0.88]\\
\bottomrule\end{tabular}}
\expandafter\def\csname ev@softStimLowTable\endcsname{\begin{tabular}{lrrr}\toprule
Packet & Bits & $R_{100}$ (\%) & $R_{90}$ (\%)\\ \midrule
Global & 660 & 0.02 [0.01, 0.03] & 0.00 [0.00, 0.00]\\
Contacts & 176 & 0.47 [0.44, 0.51] & 0.02 [0.01, 0.02]\\
1-bit score & 177 & 0.47 [0.44, 0.51] & 0.11 [0.09, 0.12]\\
2-bit score & 178 & 0.47 [0.44, 0.51] & 0.09 [0.07, 0.10]\\
4-bit score & 180 & 0.47 [0.44, 0.51] & 0.17 [0.15, 0.19]\\
One alternative & 188 & 0.47 [0.44, 0.51] & 0.02 [0.01, 0.02]\\
Full alternative & 355 & 0.47 [0.44, 0.51] & 0.02 [0.01, 0.02]\\
\bottomrule\end{tabular}}
\expandafter\def\csname ev@sweepBlocks\endcsname{500,000}
\expandafter\def\csname ev@tableCircuit\endcsname{\begin{evidencetable}\caption{Circuit at $d=T=11$, homogeneous $p=0.005$. Counts use 50,000 and 45,000 retained blocks. The final column is median serial time at 90\% coverage in microseconds.}\label{tab:cirt}
\begin{ruledtabular}\begin{tabular}{lrrrr}\toprule
Decoder & Bits & Errors (all) & Errors (90\%) & Median\\ \midrule
Global & 660 & 215 & 2 & 1,391.7\\
Full strip & 176 & 1,501 & 377 & 712.5\\
Owner & 176 & 1,484 & 384 & 668.3\\
Half strip & 89 & 6,172 & 3,977 & 314.4\\
Vote & 1 & 15,398 & 13,090 & 311.3\\
B alone & 0 & 20,920 & 18,530 & 197.0\\
\bottomrule\end{tabular}\end{ruledtabular}\end{evidencetable}}
\expandafter\def\csname ev@tableHardware\endcsname{\begin{evidencetable}\caption{Selected hardware cells at 90\% retention. Willow is the $d=7$, $T=10$, $Z$ memory. Kunlun is the six-logical $Z$ word. IBM pools chains. Intervals are paired-block resampling percentiles, conditional on the observed campaigns.}\label{tab:hwdetail}
\begin{ruledtabular}\begin{tabular}{llrrrr}\toprule
Platform & Packet (bits or rule) & Errors & Retained & Risk (\%) & 95\% interval (\%)\\ \midrule
Willow & 240 & 252 & 45,000 & 0.560 & 0.484--0.640\\
Willow & 100 & 2,048 & 45,000 & 4.551 & 4.362--4.733\\
Kunlun & 8 & 22,463 & 69,658 & 32.248 & 31.929--32.585\\
Kunlun & 10 & 12,534 & 69,658 & 17.994 & 17.684--18.311\\
IBM & zero & 28,825 & 989,810 & 2.912 & 2.882--2.943\\
IBM & vote & 21,532 & 989,810 & 2.175 & 2.152--2.199\\
IBM & flag & 29,839 & 989,810 & 3.015 & 2.985--3.043\\
IBM & global & 13,340 & 989,810 & 1.348 & 1.328--1.368\\
\bottomrule\end{tabular}\end{ruledtabular}\end{evidencetable}}
\expandafter\def\csname ev@tablePlan\endcsname{\begin{evidencetable}\caption{Planar square at distance 49 and five-percent noise. Error counts use 150,000 and 135,000 retained blocks. The final column is median serial time at 90\% coverage in microseconds.}\label{tab:plan}
\begin{ruledtabular}\begin{tabular}{lrrrr}\toprule
Decoder & Bits & Errors (all) & Errors (90\%) & Median\\ \midrule
Global & 1,200 & 0 & 0 & 4,061.2\\
Quarter strip & 12 & 3,862 & 1,644 & 237.8\\
Half strip & 24 & 211 & 14 & 495.2\\
Full strip & 49 & 0 & 0 & 1,505.6\\
\bottomrule\end{tabular}\end{ruledtabular}\end{evidencetable}}
\expandafter\def\csname ev@totalSim\endcsname{27,116,000}
\expandafter\def\csname ev@upperW\endcsname{0.00256}
\expandafter\def\csname ev@wBits\endcsname{100}
\expandafter\def\csname ev@wFiveXBits\endcsname{81}
\expandafter\def\csname ev@wFiveXComp\endcsname{1.48}
\expandafter\def\csname ev@wFiveXHardS\endcsname{6.576}
\expandafter\def\csname ev@wFiveXRaw\endcsname{120}
\expandafter\def\csname ev@wFiveXSoftS\endcsname{4.618}
\expandafter\def\csname ev@wFiveZHardS\endcsname{5.742}
\expandafter\def\csname ev@wFiveZSoftS\endcsname{4.991}
\expandafter\def\csname ev@wSevenBits\endcsname{111}
\expandafter\def\csname ev@wSevenCIS\endcsname{1.244, 1.522}
\expandafter\def\csname ev@wSevenExtra\endcsname{11}
\expandafter\def\csname ev@wSevenGainF\endcsname{1.478}
\expandafter\def\csname ev@wSevenGainS\endcsname{1.382}
\expandafter\def\csname ev@wSevenGlobalF\endcsname{2.672}
\expandafter\def\csname ev@wSevenGlobalS\endcsname{0.560}
\expandafter\def\csname ev@wSevenHardF\endcsname{7.764}
\expandafter\def\csname ev@wSevenHardS\endcsname{4.551}
\expandafter\def\csname ev@wSevenRaw\endcsname{240}
\expandafter\def\csname ev@wSevenSoftF\endcsname{6.286}
\expandafter\def\csname ev@wSevenSoftS\endcsname{3.169}
\expandafter\def\csname ev@wideLongRisk\endcsname{0.68}
\expandafter\def\csname ev@wideNineRisk\endcsname{0.88}
\expandafter\def\csname ev@wideNineTime\endcsname{1.9}
\expandafter\def\csname ev@wideSeventeenRisk\endcsname{0.36}
\expandafter\def\csname ev@widthQ\endcsname{248}
\expandafter\def\csname ev@willow\endcsname{350,000}
\expandafter\def\csname ev@wrongbare\endcsname{22.88}
\expandafter\def\csname ev@wrongflagged\endcsname{17.91}

\newcommand{\DK}{D_{\rm KL}}
\newcommand{\E}{\mathbb E}
\newcommand{\sgn}{\operatorname{sgn}}
\newcommand{\given}{\mid}
\newcommand{\Prob}{\mathbb P}
\newcommand{\tilP}{\mathbb Q}
\newcommand{\sC}{C_\rho}
\newcommand{\sB}{B_\rho}
\newcommand{\coef}{\mathcal C}
\newcommand{\md}[1]{[#1]_{M}}

\newcommand{\op}{\mathbin{\oplus}}
\newcommand{\capA}{\widehat A}
\newcommand{\risk}{\mathcal B}
\newcommand{\xor}{\mathbin{\oplus}}
\newcommand{\thm}[2]{\par\smallskip\noindent\hypertarget{theorem-#1}{\textbf{Theorem #1 (#2).}} }
\newcommand{\figdata}[3]{\begin{figure*}[!tp]\centering\includegraphics[width=.91\textwidth,height=.69\textheight,keepaspectratio]{figures/#1}\caption{#3}\label{#2}\end{figure*}}
\newif\ifupdatedarchive
\updatedarchivetrue
\newcommand{\archiveDOI}{\href{https://doi.org/10.5281/zenodo.25823252}{10.5281/zenodo.25823252}}
\newcommand{\archiveCode}{\href{https://github.com/vicenzoscavino1999/modular-qec-communication/tree/v1.4.0}{GitHub repository (\nolinkurl{tree/v1.4.0})}}

\makeatletter
\newenvironment{schematic}{\par\medskip\noindent\begin{minipage}{\columnwidth}\def\@captype{figure}\centering}{\end{minipage}\par\medskip}
\makeatother
\newenvironment{evidencetable}{\begin{table*}[!tp]\centering\small\setlength{\tabcolsep}{4pt}}{\end{table*}}

\makeatletter
\newenvironment{wideexplanation}{\par\medskip\noindent\begin{minipage}{\linewidth}\def\@captype{figure}\centering}{\end{minipage}\par\medskip}
\makeatother

\pdftrailerid{}
\begin{document}
\title{Local processing separates communication from data access in modular surface codes}
\author{Vicenzo Scavino Alfaro}
\affiliation{Independent Researcher, Lima, Peru}

\begin{abstract}
How much information must two modules exchange to detect a logical flip in a shared quantum memory? We study an unrotated surface code of distance $n$ with $0.10\%$ local noise and $1\%$ depolarization on both types of Bell link. Over $n$ rounds, exponentially small error requires each module to inspect order $n^3$ values. Restricting the sender to parities of raw measurements costs order $n^3$ bits, even with feedback and postselection at fixed positive coverage. Local decoding reduces total traffic to order $n^2$ bits, of which only order $n$ need wait for readout. At fixed duration and target error, one bounded message suffices although each module must inspect order $n\ln n$ values. The separation in total traffic extends to qubit recovery with ideal local operations at the receiver. At distance 31 over 31 rounds, a 193-bit protocol guarantees a correction error below $0.725\%$ at full coverage. Changing its last bit gives entanglement infidelity below $0.833\%$ for qubit recovery.
\end{abstract}
\maketitle
\raggedbottom

\section{Introduction}

A string of errors can cross the boundary between two modules of a quantum memory, leaving one visible endpoint in each. Neither module can tell from its endpoint alone whether the stored bit flipped. How much must A tell B to resolve that ambiguity?

\begin{figure*}[!tp]
\centering
\definecolor{readblue}{HTML}{0072B2}
\definecolor{sendorange}{HTML}{C04F00}
\definecolor{deepteal}{HTML}{00755E}
\definecolor{ink}{HTML}{22303A}
\definecolor{muted}{HTML}{5A6872}
\resizebox{.97\textwidth}{!}{%
\begin{tikzpicture}[x=1cm,y=1cm,font=\sffamily\footnotesize,text=ink,
   head/.style={anchor=west,font=\sffamily\bfseries\footnotesize,inner sep=0pt},
   letter/.style={anchor=west,font=\sffamily\bfseries\small,inner sep=0pt},
   dim/.style={{Stealth[length=3.4pt]}-{Stealth[length=3.4pt]},line width=.55pt},
   smallnote/.style={font=\sffamily\scriptsize,inner sep=1.3pt},
   axis/.style={-{Stealth[length=3.5pt]},ink,line width=.55pt}]
% A plane of the n=9 detector graph. Four interior columns on each
% side and two seam contributions are read by each module.
\node[letter] at (0,0) {a};
\node[head] at (.42,0) {One plane, $n=9$};
\begin{scope}[shift={(.08,-2.05)},x=.395cm,y=.295cm]
  \fill[muted!5] (0,-4.5) rectangle (9,4.5);
  \fill[readblue!11] (0,-4.5) rectangle (5,4.5);
  \draw[muted!50] (0,-4.5) rectangle (9,4.5);
  \draw[readblue,densely dashed] (5,-4.5)--(5,4.5);
  \draw[muted!50] (0,0)--(9,0);
  \draw[sendorange,line width=1pt] (0,0)--(3,0);
  \foreach \i in {1,...,8}{
    \foreach \j in {-4,-3,-2,-1,1,2,3,4}{
      \ifnum\i<5 \fill[readblue] (\i,\j) circle (1.6pt);
      \else \fill[muted!38] (\i,\j) circle (1.05pt);\fi
    }
    \ifnum\i<3 \fill[sendorange] (\i-.16,-.21) rectangle (\i+.16,.21);
    \else \fill[muted!50] (\i-.105,-.14) rectangle (\i+.105,.14);\fi
  }
  \draw[dim,readblue] (0,5.45)--node[smallnote,fill=white,text=readblue] {$W=5$}(5,5.45);
  \draw[dim,sendorange] (0,-5.43)--node[smallnote,fill=white,text=sendorange] {$L=3$}(3,-5.43);
  \node[anchor=west,font=\sffamily\bfseries\footnotesize] at (9.03,2.25) {A};
  \node[anchor=west,font=\sffamily\bfseries\footnotesize] at (9.03,-2.25) {B};
  \node[anchor=west,smallnote,text=sendorange] at (9.12,0) {Seam};
\end{scope}
\node[font=\sffamily\bfseries\footnotesize,text=readblue] at (2.19,-4.13) {72 queries over 4 planes};
% Contact columns 1 and 2, from the initial plane to final readout.
\begin{scope}[shift={(4.95,0)}]
  \node[letter] at (0,0) {b};
  \node[head] at (.43,0) {What A sends, $T=3$};
  \node[smallnote] at (.55,-.60) {Plane};
  \node[smallnote] at (1.89,-.60) {Contacts};
  \node[smallnote] at (3.84,-.60) {Frame};
  \foreach \t in {0,...,3}{
    \node[smallnote] at (.55,{-1.17-.59*\t}) {$\t$};
    \foreach \x in {1.57,2.21}{
     \fill[sendorange,rounded corners=.6pt] (\x-.21,{-1.36-.59*\t}) rectangle (\x+.21,{-.98-.59*\t});
    }
  }
  \node at (3.01,-2.055) {$+$};
  \fill[ink,rounded corners=.6pt] (3.63,-2.245) rectangle (4.05,-1.865);
  \node[smallnote,text=muted] at (2.21,-3.58) {8 contacts + 1 frame bit};
  \node[font=\sffamily\bfseries\footnotesize,text=sendorange] at (2.21,-4.13) {9 bits sent};
\end{scope}
\node[letter] at (9.72,0) {c};
\node[head] at (10.15,0) {Nine bits, three rounds};
\node[anchor=north west,inner sep=0pt] at (9.63,-.36) {\includegraphics[width=6.39cm]{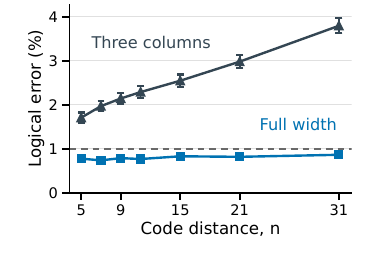}};
\node[letter] at (0,-5.11) {d};
\node[head] at (.42,-5.11) {How the minimum costs scale with distance};
\begin{scope}[shift={(.1,-5.43)}]
\fill[muted!9] (0,0) rectangle (16.02,-.69);
\foreach \y in {-.69,-1.39,-2.09,-2.79} \draw[muted!45] (0,\y)--(16.02,\y);
\node[head] at (.16,-.345) {Stage and error target};
\node[font=\sffamily\bfseries\footnotesize,text=readblue] at (7.44,-.345) {Queries per module};
\node[font=\sffamily\bfseries\footnotesize] at (10.93,-.345) {Bits, raw parities};
\node[font=\sffamily\bfseries\footnotesize,text=sendorange] at (14.33,-.345) {Bits, unrestricted};
\node[anchor=west,inner sep=0pt] at (.16,-1.04) {Whole block, fixed $T$ and target};
\node[anchor=west,inner sep=0pt] at (.16,-1.74) {Whole block, $T=n$, error $\le e^{-\kappa n}$};
\node[anchor=west,inner sep=0pt] at (.16,-2.44) {After readout, $T=n$, error $\le e^{-\kappa n}$};
\foreach \x/\col in {7.44/readblue,10.93/ink}{
\node[font=\small,text=\col] at (\x,-1.04) {$\Theta(n\ln n)$};
\node[font=\small,text=\col] at (\x,-1.74) {$\Theta(n^3)$};
\node[font=\small,text=\col] at (\x,-2.44) {$\Theta(n^2)$};}
\node[font=\small,text=sendorange] at (14.33,-1.04) {$\Theta(1)$};
\node[font=\small,text=sendorange] at (14.33,-1.74) {$\Theta(n^2)$};
\node[font=\small,text=sendorange] at (14.33,-2.44) {$\Theta(n)$};
\end{scope}
\end{tikzpicture}}
\caption{\textbf{A wider local view can lower error without lengthening the message.}
\textbf{a,b}, At distance nine each module inspects 16 interior detectors (blue) and two seam shares (orange) per plane. Three rounds and readout give 72 queries per module. A sends eight contacts and one frame bit.
\textbf{c}, Both curves use nine bits ($T=L=3$). Each module inspects three columns or the full width. Points show logical error on 50,000 paired simulations per distance, all retained. Bars give pointwise 95\% Wilson intervals. The dashed line marks $1\%$.
\textbf{d}, Minimum costs for the classical frame at $0.10\%$ local and $1\%$ depolarizing link noise, a fair hidden bit and fixed positive minimum coverage. Both directions count. For raw parities, A sums measurement bits modulo two. Earlier messages can guide the choice of subset. The restriction applies only during the stage counted. The last row allows unlimited earlier exchange. Targets satisfy $0<\varepsilon<1/2$ (top) or $0<\kappa<\ln 1.24$ (lower rows) (Appendices~\ref{sc:tradeoff}, \ref{sc:rawcost} and~\ref{sc:late}).}\label{fig:tikz_spacetime}

\end{figure*}

In a three-round simulation, increasing the code distance from five to 31 raised the number of values inspected per module from 40 to 1,808. A sent nine bits throughout. When each module used its full width, the error stayed between $0.74\%$ and $0.87\%$ across seven distances (Fig.~\ref{fig:tikz_spacetime}c).

Each module traces error paths in a wide strip. A reports where its correction meets a shorter stretch of the shared boundary, or \emph{seam}, along with one correction bit. A wider view can improve those nine bits. At fixed message length, distance alone cannot drive the error to zero.

What if the error must fall exponentially with distance $n$? Over $n$ rounds each module must inspect order $n^3$ values. Reporting raw parities costs order $n^3$ bits, even if B chooses which parity to request next. Local decoding confines traffic to the area swept out by the seam, of order $n^2$. At fixed duration and target error, the corresponding costs are order $n\ln n$ bits and a bounded message (Fig.~\ref{fig:tikz_spacetime}d).

The saving in total traffic persists when B \hyperref[sec:three]{retains a qubit}. For a classical decision, the location of the last calculation also matters. At $n$ bits per cycle, moving that calculation can reduce the delay from linear to logarithmic in $n$ without changing a single decision (Fig.~\ref{fig:bandwidth}).

\paragraph*{Decoder design and physical interfaces.}
Some decoders use only $O(n)$ syndrome bits per round on a patch of width $n$~\cite{efficient}. Local predecoding and clustering reduce downstream work~\cite{smith,ziad}. Sufficient buffers preserve fault distance in modular decoding~\cite{bombin}, and parallel matching and time windows distribute the work~\cite{fusion,window,skoric}. We ask how much traffic \emph{any} decoder needs across a given cut.

Lattice surgery joins patches~\cite{horsman} through checks that can span a quantum link~\cite{nickerson,ramette}. Experiments include optical network gates~\cite{mainexp}, surgery on repetition codes~\cite{besedin}, neutral-atom logical operations~\cite{bluvstein} and remote syndrome measurements on ions~\cite{ainley}. Photon loss also affects distributed surgery~\cite{burt}. The area here counts boundary sites across measurement rounds, a geometric quantity distinct from entanglement entropy.

\paragraph*{A hidden target.} Classical coding recovers observed sources~\cite{sw} or their functions~\cite{km,orlitsky,doshi,harangi}. Both hypotheses about the hidden flip allow correlated records, so a test against independence~\cite{ahlswede} does not apply directly. Partition bounds apply even with abstention~\cite{jain,laplante,kerenidis}.

Postselection lets a decoder reject uncertain records~\cite{english,lee,forcedgap}. Our lower bounds allow both rejection and requests for more information.

\paragraph*{Reading guide.}
Sections~\ref{sec:time}--\ref{sec:design} connect the scaling laws to finite messages and design choices (Table~\ref{tab:costs}). Section~\ref{sec:models} varies the physical assumptions. The \hyperref[guide:proofs]{guide} on page~\pageref{guide:proofs} links each question to its proof.

\section{What must the modules inspect, compute and send?}\label{sec:time}

Modules A and B share an unrotated square surface code of odd distance $n$, divided along the middle row. A check measures a parity sensitive to nearby errors. For each check spanning the seam, a Bell pair gives each module a random bit. Their sum modulo two ($\oplus$) gives the check value. After $T$ noisy rounds both modules measure their data qubits destructively.

The circuit in Theorem~\hyperlink{theorem-9}{9} (Appendix~\ref{app:clifford}) has independent faults, local rates up to $0.10\%$ and Pauli fault probabilities up to $1\%$ per Bell link. We specify when a result requires depolarizing links.

\paragraph{What must B decide?}
B must decide whether to flip the measured logical parity $m_{\rm log}$. The correct answer, or \emph{frame}, is $\Lambda=\ell\xor m_{\rm log}$ for stored bit $\ell$. One extra bit from A gives B the full parity and hence an estimate of $\ell$. If $\ell$ were public, that bit alone would determine the frame. We take $\ell$ to be fair, hidden and independent of the faults (Appendix~\ref{sc:row}).

\paragraph{What counts as a success?}
B may abstain. Coverage $c$ is the probability of answering and risk $R$ the probability of a wrong frame given an answer. We require $c\ge\alpha$ for fixed $\alpha>0$. The strip decoder always answers.

Budget $b$ counts all bits exchanged in the worst case, including replies and rejected runs. A query inspects one recorded interior detector value or one seam share, without a precomputed defect list. At $R\le\varepsilon$, $b^*$ and $Q^*$ minimize traffic and worst-case queries per module, respectively, each with the other resource unrestricted. Write $R^*_{\to}$ and $R^*_{\rm int}$ for optimal risk with one forward message and with interaction.

\subsection{Two widths for a single decision}
A defect is an unexpected change in a check value. The final comparison uses the data readout, so $T$ rounds give $T+1$ planes of detector values. Within a strip of width $W$ from the left rough boundary, each module pairs defects or connects them to a boundary where a path can end.

At the seam each module adds its detector share to the parity of the correction paths ending at that site. This single bit is a \emph{contact}.
\par
\vspace{3pt}
\noindent\begin{minipage}{\linewidth}
\textit{One site on the seam.} The shares differ, indicating a defect. A's correction reaches it, so B has nothing left to correct there.
\par\smallskip
\centering
\resizebox{.97\linewidth}{!}{%
\begin{tikzpicture}[x=1cm,y=1cm,font=\sffamily\small,>=Stealth]
\node at (1.15,2.05) {Share};
\node at (3.02,2.05) {Endpoint};
\node at (5.03,2.05) {Contact};
\node at (7.50,2.05) {Residual};
\foreach \who/\y/\sbit/\ebit/\col in {A/1.36/0/1/blue,B/.40/1/0/orange}{
\fill[\col!8] (-.2,\y-.365) rectangle (5.5,\y+.365);
\node at (.21,\y) {\bfseries \who};
\node at (1.15,\y) {$\sbit$};
\node at (2.02,\y) {$\oplus$};
\node at (3.02,\y) {$\ebit$};
\node at (4.05,\y) {$=$};
\node[draw=teal!65!black,fill=teal!15,minimum width=.61cm,inner sep=3pt] at (5.03,\y) {$1$};}
\draw[thick,teal!65!black,->] (5.5,1.36)--(5.84,1.36)--(6.17,1.06);
\draw[thick,teal!65!black,->] (5.5,.40)--(5.84,.40)--(6.17,.70);
\node at (6.40,.88) {$\oplus$};
\draw[thick,teal!65!black,->] (6.67,.88)--(7.06,.88);
\node[draw=purple!65!black,fill=purple!6,minimum width=.69cm,minimum height=.67cm] at (7.5,.88) {$0$};
\end{tikzpicture}}
\par\smallskip\raggedright
Flipping both shares flips both contacts and leaves the residual unchanged.
\end{minipage}
\par\smallskip
A sends the first $L-1$ contacts per plane and one bit for its contribution to the frame. B adds its own contacts and joins the remaining endpoints within width $L$ (Fig.~\ref{fig:tikz_spacetime}a,b). For $2\le L\le W\le n$ and $k=(n-1)/2$, the two counts are
\[
 \begin{aligned}
 b_L&=(L-1)(T+1)+1,\\
 Q_{L,W}&=[k(W-1)+L-1](T+1).
 \end{aligned}
\]
For $T=L=3$, four planes with two contacts each plus one frame bit give nine bits. Increasing $W$ changes what A can report within that budget.

We call $W=L$ \emph{equal width}, $W=L=n$ the \emph{full strip} and $W=n$ with $L<n$ \emph{full local matching}. Truncating the local calculation can leave endpoints in every row. Truncating only the report leaves them along the seam. This difference allows $L$ to grow more slowly than $W$.

\subsection{How much evidence must cross the seam?}
Let $\lambda_{\rm FT}=\ln[(T+1)/\varepsilon]$. At fixed positive data-memory noise, one forward message attains both optimal orders throughout the target range of Eq.~\eqref{eq:threecosts},
\[
 \begin{aligned}
 b^*&=\Theta(T\lambda_{\rm FT}),\\
 Q^*&=\Theta\!\big(nT\ln(nT/\varepsilon)\big).
 \end{aligned}
\]
For fixed $T$ and $0<\varepsilon<1/2$, the message stays bounded while each module inspects order $n\ln n$ values. If $T$ grows at fixed risk with $\ln(nT)=o(n)$, the message costs $\Theta(T\ln(T+1))$ bits and the minimum local width is $\Theta(\ln(nT))$.

When $n=\Theta(\lambda_{\rm FT})$, the costs reach the boundary area $nT$ and detector volume $n^2T$. For $\lambda_{\rm FT}=o(n)$ both fractions vanish. The lower bounds allow interaction, and the query bound holds even in expectation on each side (Appendices~\ref{sc:tradeoff} and~\ref{sc:access}).

\paragraph{Why does the cost per round grow logarithmically?}
An error string can reverse the frame while changing a single uninspected detector. Protecting against such strings in many rows drives the query cost. One hidden row per round already forces the communication cost.

Reveal all faults except independent flips along the central row. After removing known offsets, changes in the checks compare neighbouring flips. Two patterns remain possible in each round.
\par\smallskip
\noindent\begin{minipage}{\columnwidth}
\hypertarget{row-example}{}\centering
\resizebox{.98\linewidth}{!}{%
\begin{tikzpicture}[x=1cm,y=1cm,font=\sffamily\footnotesize]
\node[anchor=west] at (-.37,1.94) {Case};
\node at (2.22,1.94) {Five sites};
\node at (5.26,1.94) {Check changes};
\node at (7.46,1.94) {Left flip};
\foreach \y/\name/\first in {1.28/Original/0,.48/Inverted/1}{
  \node[anchor=west] at (-.37,\y) {\name};
  \foreach \i in {0,...,4}{
    \pgfmathtruncatemacro{\valuebit}{mod((\i==2)+\first,2)}
    \ifnum\valuebit=1\relax
      \node[circle,draw=purple!65!black,fill=purple!12,minimum size=4.45mm,inner sep=0pt] at ({1.21+.515*\i},\y) {$1$};
    \else
      \node[circle,draw=gray!65,minimum size=4.45mm,inner sep=0pt] at ({1.19+.515*\i},\y) {$0$};
    \fi
  }
  \draw[->,>=Stealth,gray!80!black] (3.60,\y)--(4.05,\y);
  \fill[teal!10,rounded corners=1pt] (4.18,\y-.28) rectangle (6.34,\y+.28);
  \node[text=teal!65!black] at (5.26,\y) {$0\quad 1\quad 1\quad 0$};
  \node[text=purple!65!black,font=\sffamily\bfseries\small] at (7.46,\y) {\first};
}
\end{tikzpicture}}
\par\smallskip\raggedright
Each check change is the XOR of adjacent flips. Inverting all five bits preserves these changes but reverses the left flip.
\end{minipage}\par\smallskip
The leftmost bit $z$ contributes $(-1)^z$ to the logical sign. The product over $T$ rounds determines the frame up to a known offset. A protocol that beats guessing by a fixed amount induces individual sign tests with bounded total conditional error. Their mean error must therefore be $O(1/T)$, costing order $\ln T$ bits per round on average. Appendix~\ref{sc:signs} gives a self-contained proof motivated by information bounds for XOR~\cite{sherstov}.
For $b/T\ge B\ln(T+1)$ with $B$ sufficiently large and $\ln(nT)=o(n)$, optimal error suppression obeys
\begin{equation}
 -\ln R_d^*=\Theta\!\left(\min\{b/T,n\}\right),
 \qquad d\in\{\to,{\rm int}\}.
\label{eq:suppression}\end{equation}
Increasing $b/T$ improves the exponent until it reaches order $n$. Distance then limits further gains because a \hyperlink{row-example}{row inversion} can reverse the frame while preserving both records.

Thus exponential suppression costs $\Theta(nT)$ bits. For growing $T$, $o(T\ln T)$ bits leave risk tending to one half. For bounded $T$, any diverging budget gives vanishing risk. At sufficiently long durations even a joint observer can lose the sign (Appendix~\ref{sc:signs}).

\subsection{When raw parities cost more}
Can A match this saving using only parities of raw measurements? Allow a known offset, with each parity and offset set by the preceding messages and independent coins. B may reply freely. For local noise $0.001\sigma$ and depolarization $0.01\sigma$ on both link types, each fixed $0<\sigma\le1$ gives
\[
 b_{\rm raw}^*=\Theta_\sigma\!\big(nT\ln(nT/\varepsilon)\big)
\]
throughout the range of Eq.~\eqref{eq:threecosts}. Every interior row in every round can hide a logical flip. Local matching resolves much of that uncertainty before A reports contacts (Appendix~\ref{sc:rawcost}).

For $T=n$ and $\varepsilon=e^{-\kappa n}$ with $0<\kappa<\ln 1.24$, this reduces total traffic from $\Theta(n^3)$ to $\Theta(n^2)$ bits.

\subsection{How much nonlinear work is necessary?}
Allow free parities, negations and copies. Count private data-dependent choices as part of the circuit. On run $\omega$, let $G_A$ count A's two-input AND gates and $b_i$ the bits sent by module $i$. Over interactive protocols $\Pi$ at the same noise and target,
\[
 b_{\rm raw}^*=\min_\Pi\,\sup_\omega
 \big[b_A(\omega)+b_B(\omega)+G_A(\omega)\big].
\]
A can replace its first AND gate by reporting one input (Fig.~\ref{fig:onegate}). The output then reduces to zero or to the other input. Iterating in circuit order leaves a parity protocol at a cost of one extra bit per AND. Conversely, a parity protocol needs no AND at A.

Even a centralized decoder with both records needs $\Omega_\sigma(nT\ln(nT/\varepsilon))$ AND evaluations in the worst case (Appendix~\ref{sc:rawcost}). For exponential suppression the bound grows in proportion to the detector volume.

\begin{schematic}
\resizebox{.98\linewidth}{!}{%
\begin{tikzpicture}[x=1cm,y=1cm,>=Stealth,font=\sffamily\small,
 box/.style={draw=teal!65!black,fill=teal!10,rounded corners=2pt,minimum height=.66cm,minimum width=2.1cm,inner sep=3pt},
 edge/.style={->,thick,draw=gray!70!black,text=black}]
\node[font=\sffamily\bfseries\small,anchor=west] at (0,2.8) {A's next gate};
\node[font=\sffamily\bfseries\small,anchor=west] at (4.32,2.8) {After A reports $x$};
\node[box,minimum width=1.65cm] (g) at (2.07,1.4) {$x\wedge y$};
\draw[edge] (.42,2.06) node[left] {$x$} -- (.84,2.06) |- ([yshift=4pt]g.west);
\draw[edge] (.42,.74) node[left] {$y$} -- (.84,.74) |- ([yshift=-4pt]g.west);
\draw[edge] (g.east) -- (3.60,1.40);
\draw[gray!65] (4,.16) -- (4,2.50);
\node[box,fill=orange!9,draw=orange!65!black] (a) at (7.18,2.02) {use $0$};
\node[box] (b) at (7.18,.78) {use $y$};
\draw[edge] (4.55,1.4) -- (4.85,1.4) |- node[pos=.70,above] {$x=0$} (a.west);
\draw[edge] (4.85,1.4) |- node[pos=.70,below] {$x=1$} (b.west);
\end{tikzpicture}}
\caption{\textbf{One reported input replaces an AND gate.} After earlier gates have been removed, both inputs are parities of the raw record with known offsets. Once $x$ is public, the output is again affine in the record. The same replacement works at the next gate.}\label{fig:onegate}
\end{schematic}

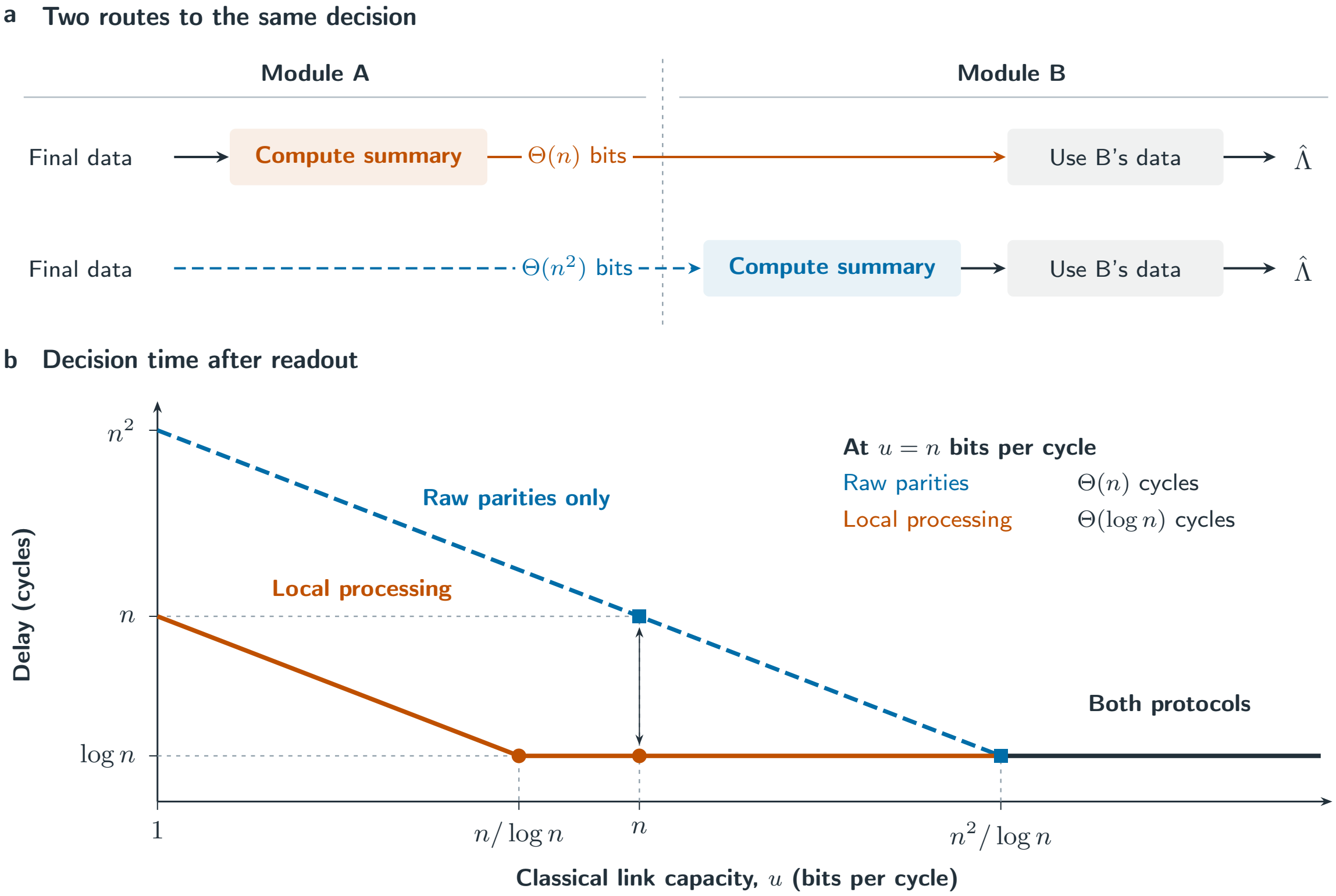
\begin{figure*}[!tp]
\centering
\resizebox{.87\textwidth}{!}{%
% Schematic of the scaling laws in Supplementary Section 6.18.
% Each lane is a separate implementation of the same decision.
\definecolor{delayink}{HTML}{22303A}
\definecolor{delayguide}{HTML}{92A1AC}
\definecolor{delaylocal}{HTML}{BF5000}
\definecolor{delayraw}{HTML}{006DA8}
\begin{tikzpicture}[x=1cm,y=1cm,font=\sffamily\footnotesize,text=delayink,
  panel/.style={font=\sffamily\bfseries\small,anchor=west,inner sep=0pt},
  head/.style={font=\sffamily\bfseries\footnotesize,inner sep=0pt},
  phase/.style={font=\sffamily\footnotesize,rounded corners=2pt,
                inner sep=0pt,minimum height=.68cm,minimum width=3.10cm},
  linkarrow/.style={-{Stealth[length=4.3pt,width=3.9pt]},line width=.8pt},
  guide/.style={delayguide,dash pattern=on 1.4pt off 1.8pt,line width=.48pt},
  tick/.style={font=\small,inner sep=1pt},
  plotlabel/.style={font=\sffamily\bfseries\footnotesize,inner sep=1pt},
  axis/.style={line width=.6pt,delayink,-{Stealth[length=4pt]}}]
\path[use as bounding box] (0,.22) rectangle (16.07,-10.70);
\node[panel] at (0,0) {a};
\node[panel] at (.46,0) {Two routes to the same decision};
\node[head] at (3.76,-.68) {Module A};
\node[head] at (12.14,-.68) {Module B};
\draw[delayguide!70,line width=.5pt] (.25,-.98)--(7.74,-.98) (8.14,-.98)--(15.95,-.98);
\draw[guide] (7.94,-.52)--(7.94,-3.72);
\foreach \yy/\col in {-1.70/delaylocal,-3.04/delayraw}{
 \node[anchor=west,inner sep=0pt] at (.30,\yy) {Final data};
 \node[phase,fill=delayink!7,minimum width=2.6cm] at (13.39,\yy) {Use B's data};
 \draw[linkarrow,delayink] (14.69,\yy)--(15.32,\yy);
 \node[inner sep=0pt,font=\small] at (15.65,\yy) {$\hat{\Lambda}$};
}
\node[phase,fill=delaylocal!10,text=delaylocal,font=\sffamily\bfseries\footnotesize] at (4.28,-1.70) {Compute summary};
\draw[linkarrow,delayink] (2.06,-1.70)--(2.72,-1.70);
\draw[linkarrow,delaylocal] (5.83,-1.70)--(12.07,-1.70);
\node[fill=white,inner sep=2pt,text=delaylocal] at (6.91,-1.70) {$\Theta(n)$ bits};
\draw[linkarrow,delayraw,dash pattern=on 4pt off 2.1pt] (2.06,-3.04)--(8.40,-3.04);
\node[fill=white,inner sep=2pt,text=delayraw] at (6.91,-3.04) {$\Theta(n^2)$ bits};
\node[phase,fill=delayraw!9,text=delayraw,font=\sffamily\bfseries\footnotesize] at (9.98,-3.04) {Compute summary};
\draw[linkarrow,delayink] (11.53,-3.04)--(12.07,-3.04);
\node[panel] at (0,-4.13) {b};
\node[panel] at (.46,-4.13) {Decision time after readout};
% Log axes. One horizontal unit denotes log n and one vertical unit
% also denotes log n, up to independent aspect ratios. The log log n
% offset is illustrative; no finite prefactors or distances are fitted.
\begin{scope}[shift={(0,-9.46)}]
\def\xfirst{6.21}
\def\xmid{7.66}
\def\xsecond{12.01}
\def\floorY{.55}
\def\linearY{2.23}
\def\quadY{4.47}
\draw[axis] (1.86,0)--(16.00,0);
\draw[axis] (1.86,0)--(1.86,4.82);
\node[rotate=90,head] at (.25,2.37) {Delay (cycles)};
\foreach \y/\lab in {\floorY/{\log n},\linearY/n,\quadY/{n^2}}{
  \draw[delayink] (1.76,\y)--(1.86,\y);
  \node[tick,anchor=east] at (1.64,\y) {$\lab$};}
\draw[guide] (1.86,\floorY)--(\xfirst,\floorY)--(\xfirst,0);
\draw[guide] (1.86,\linearY)--(\xmid,\linearY)--(\xmid,0);
\draw[guide] (\xsecond,0)--(\xsecond,\floorY);
\foreach \x/\lab in {1.86/1,\xfirst/{n/\log n},\xmid/n,\xsecond/{n^2/\log n}}{
  \draw[delayink] (\x,0)--(\x,-.10);
  \node[tick,anchor=north] at (\x,-.20) {$\lab$};}
\node[head] at (8.84,-.94) {Classical link capacity, $u$ (bits per cycle)};
\draw[delayraw,line width=1.42pt,dash pattern=on 5pt off 2.2pt]
  (1.86,\quadY)--(\xsecond,\floorY);
\draw[delaylocal,line width=1.52pt] (1.86,\linearY)--(\xfirst,\floorY)--(\xsecond,\floorY);
\draw[delayink,line width=1.52pt] (\xsecond,\floorY)--(15.86,\floorY);
\node[plotlabel,text=delayraw] at (6.18,3.64) {Raw parities only};
\node[plotlabel,text=delaylocal] at (4.32,2.55) {Local processing};
\node[plotlabel,align=center] at (14.04,1.16) {Both protocols};
\fill[delaylocal] (\xfirst,\floorY) circle (2.5pt);
\fill[delayraw] (\xsecond,\floorY) ++(-2.3pt,-2.3pt) rectangle ++(4.6pt,4.6pt);
\draw[delayink,thin,{Stealth[length=3.6pt]}-{Stealth[length=3.6pt]}] (\xmid,.68)--(\xmid,2.10);
\fill[delaylocal] (\xmid,\floorY) circle (2.5pt);
\fill[delayraw] (\xmid,\linearY) ++(-2.3pt,-2.3pt) rectangle ++(4.6pt,4.6pt);
\node[head,anchor=west] at (10.10,4.25) {At $u=n$ bits per cycle};
\node[text=delayraw,anchor=west,inner sep=0pt] at (10.10,3.82) {Raw parities};
\node[text=delaylocal,anchor=west,inner sep=0pt] at (10.10,3.38) {Local processing};
\node[anchor=west,inner sep=0pt] at (12.92,3.82) {$\Theta(n)$ cycles};
\node[anchor=west,inner sep=0pt] at (12.92,3.38) {$\Theta(\log n)$ cycles};
\end{scope}
\end{tikzpicture}}
\caption{\textbf{Local processing lowers the bandwidth needed for a decision in logarithmic time.}
\textbf{a}, In the upper path, A sends B a summary computed from its earlier state and final data. In the lower path, A shares that state in advance and sends the raw data at readout. B computes the same summary. Both paths give the same frame estimate $\hat{\Lambda}$ on every record.
\textbf{b}, Optimal worst-case delay after readout with earlier processing complete, for $T=n$ and error at most $e^{-\kappa n}$ with sufficiently small fixed $\kappa>0$. Each cycle allows one layer of two-input gates and transmission of $u$ bits. The schematic shows the larger of the gate depth $\log n$ and the transmission time, $n/u$ with local processing or $n^2/u$ if A can send only raw parities after readout. Both axes are logarithmic. The bends indicate asymptotic scales up to constant factors (Appendix~\ref{sc:clock}).}\label{fig:bandwidth}
\end{figure*}

At fixed $T$ and bounded communication, the \hyperref[sc:frequency]{frequency bound} in Appendix~\ref{sc:rawcost} forces $\Omega(n\ln n)$ AND evaluations in \emph{both} modules on at least $1-2\varepsilon-o(1)$ of accepted blocks, or $98\%-o(1)$ at $1\%$ risk.

\subsection{What must wait for destructive readout?}
Take $T=n$, $0.10\%$ local noise, $1\%$ depolarization on both link types and $R\le e^{-\kappa n}$ with $0<\kappa<\ln1.24$. One protocol sends $\Theta(n^2)$ bits in total with only $\Theta(n)$ after readout. Each module inspects $\Theta(n^3)$ values, including $\Theta(n^2)$ new ones at readout (Fig.~\ref{fig:tikz_spacetime}d).

Before readout A sends its seam shares, the syndrome in a region around the seam and the provisional correction on the region's boundary. After readout A reports the changes at this boundary, the final contacts and a frame bit. B recovers the full-strip decision under a fixed global tie rule, except on exponentially rare overflows.

Earlier messages cannot reveal faults that occur during readout. If A can send only raw parities in the final stage, that stage alone requires $\Theta(n^2)$ bits even with unlimited earlier communication (Appendix~\ref{sc:late}).
\par\smallskip\noindent\emph{Scale of the construction.} The proof uses cubes of side $10^{10}$ and $10^{15}$ lattice units. Sampling a compatible fault history can take exponential time. Even without overflow the construction would send 2,033 late bits at $n=T=31$, exceeding the full strip's entire 961-bit message. The finite windows in Sec.~\ref{sec:tests} use a different rule.

\subsection{How soon can the receiver decide?}\label{sec:delay}
At the same noise and $T=n$, a different decoder simultaneously minimizes communication, queries, gate count and delay up to constant factors. It works for $0<\kappa\le\kappa_*$ with a sufficiently small fixed $\kappa_*>0$. This unquantified exponent may be smaller than the one above.

Start the clock when the final measurements are available and all earlier processing is complete. In one cycle each module can apply one layer of two-input Boolean gates and the link can carry $u\ge1$ ready bits in total. The optimal worst-case delays in cycles obey
\begin{equation}
\begin{aligned}
 D^*_{\rm general}(n,u)&=\Theta(\log n+n/u),\\
 D^*_{\rm affine}(n,u)&=\Theta(\log n+n^2/u).
\end{aligned}
\label{eq:delay}
\end{equation}
The second line restricts A to raw parities after readout. The lower bounds allow feedback and fixed positive coverage. Both constructions always answer.

The link must carry the late bits. In parallel, each gate layer can at most double the number of measurements influencing an output. Deciding too early leaves a hidden flip undetected with appreciable probability.

The decoder corrects locally, refines selected regions in parallel and takes a majority vote over parity estimates. Each module inspects $\Theta(n^3)$ values and uses $\Theta(n^3)$ gates in total. After readout both counts are $\Theta(n^2)$. At the optimal communication budgets these gate counts are necessary even if only AND gates are charged (Appendix~\ref{sc:clock}, \hyperref[sc:four]{joint construction}).

At $u=n$, both routes in Fig.~\ref{fig:bandwidth}a use $\Theta(n^2)$ bits in total and agree on every record. A can compute and send the summary in $\Theta(\log n)$ cycles after readout. Sending the raw final plane for B to compute it takes $\Theta(n)$ cycles.

\section{What can a finite message achieve?}\label{sec:tests}
How much of the predicted saving survives at finite distance? We first vary the width of a direct report, then compare encodings at 193 bits. All circuit comparisons here retain every block.

\subsection{Choosing the width of a direct report}
With depolarizing links the full strip guarantees less than $0.842\%$ error for odd $n=T\ge29$. For arbitrary Pauli link faults the bound falls below $1\%$ for odd $n=T\ge157$. At distance 65 with depolarizing links, $W=L=33$ suffices for $8\le T\le65$. At 65 rounds this halves the queries per module from 139,392 to 69,696 and cuts the message from 4,225 to 2,113 bits (Appendix~\ref{sc:finite}).

In \ev{certShots} simulations from $n=T=3$ to 11, full-strip error fell at each step, from $1.1695\%$ to $\ev{certDepRisk}\%$ with depolarizing links and from $1.4860\%$ to $\ev{certXiRisk}\%$ with control-$X$ faults ($XI=X\otimes I$). At $n=11$ A sent \ev{certBits} bits in place of \ev{certRaw} raw bits (Fig.~\ref{fig:cert}a,b). On 500,000 depolarizing blocks the strip made 38 errors and both global decoders made none (Table~\ref{tab:cert}).
\figdata{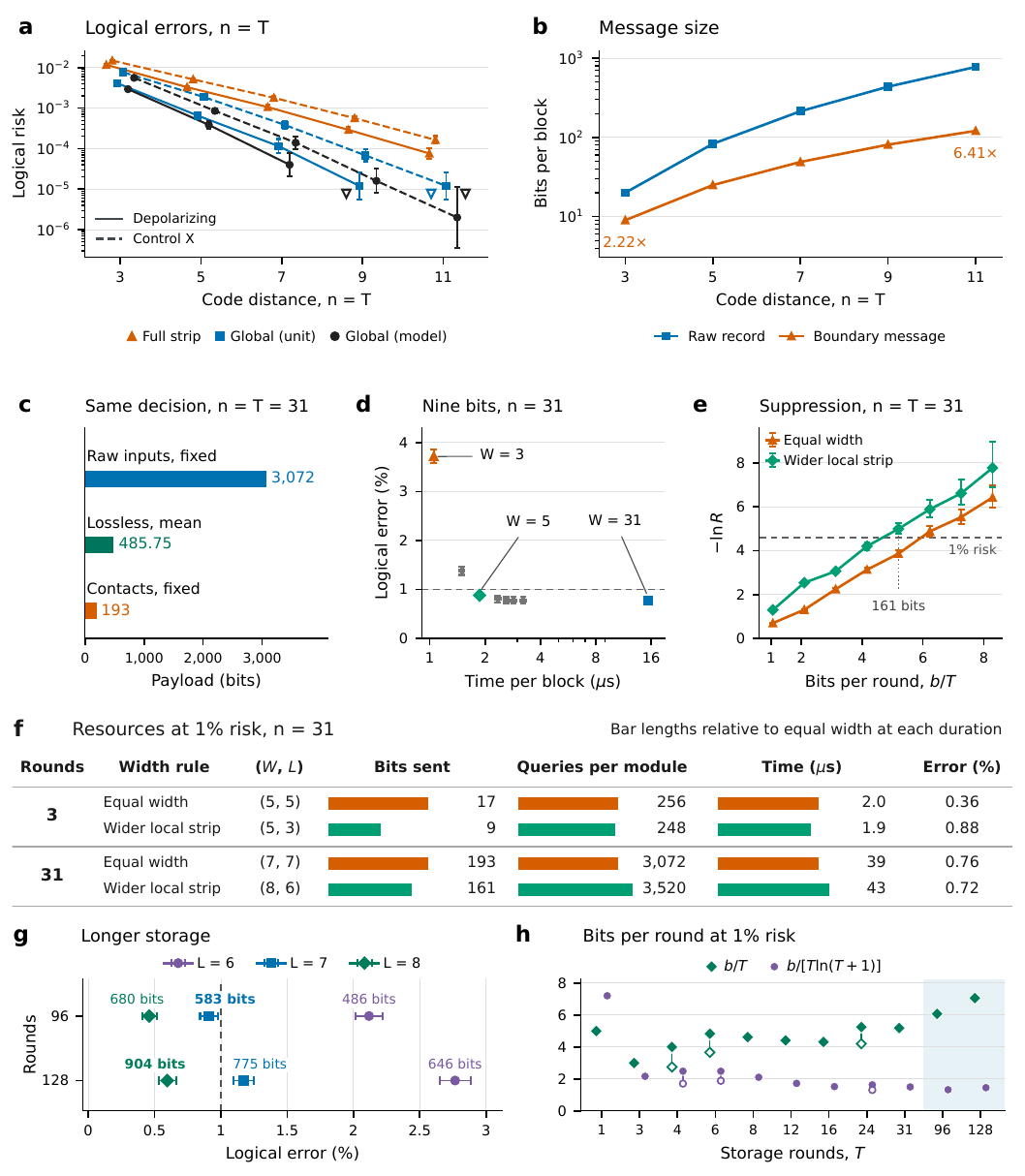}{fig:cert}{\textbf{A wider local strip can reduce the message length at a fixed error target.} We retained all blocks at $0.10\%$ local and $1\%$ Bell noise. \textbf{a}, Full strip ($W=L=n$) and global matching with unit or detector-model weights. Solid and dashed lines show depolarizing and control-$X$ faults. Open triangles show upper limits for zero failures under depolarization, offset horizontally for clarity. \textbf{b}, Message size compared with A's raw $Z$ record. Panels \textbf{b--h} use depolarizing links. \textbf{c}, At $n=T=31$, $W=L=7$, the two fixed lengths differ by a factor of 15.92. The middle bar is the mean for lossless arithmetic coding. \textbf{d}, At $T=L=3$, we vary $W$ at $n=31$ (400,000 fresh blocks). Grey points mark the other tested widths. \textbf{e}, At $n=T=31$, $W=L$ and $W=L+5$ share 50,000 blocks. The vertical line marks 161 bits. \textbf{f}, At each duration we minimize bits, then queries, for $W=L$ and $W>L$ separately. Times are medians of per-block batch averages, excluding detector formation and transport. \textbf{g}, At $n=31$ and $W=L+5$, bold labels mark the shortest packets meeting the $1\%$ target at 96 and 128 rounds (200,000 blocks each). \textbf{h}, For $W=L+5$, filled symbols mark the shortest qualifying packets and open symbols the shorter unresolved candidates. Durations are plotted at equal spacing. Shading marks the independent tests in \textbf{g}. Intervals are 95\% Wilson in \textbf{a} and simultaneous Clopper--Pearson in \textbf{d,e,g}.}

\paragraph*{Nine bits at three rounds.}

With $L=W=3$, error rose from $1.710\%$ at distance five to $3.798\%$ at distance 31. With $W=n$ it stayed below $0.9\%$ (Fig.~\ref{fig:tikz_spacetime}c). An independent repeat at distance 31 gave $\ev{repFront}\%$ and $\ev{repFull}\%$, respectively, on 400,000 blocks.

Most of the gain came from two extra columns. In a separate 400,000-block comparison at distance 31, increasing $W$ from three to five cut error from $\ev{equalNineRisk}\%$ to $\ev{wideNineRisk}\%$. All 31 columns gave $\ev{allNineRisk}\%$. Both wider choices had simultaneous upper limits below $1\%$ (Fig.~\ref{fig:cert}d).

Using five columns instead of 31 cut inputs per module from \ev{prefixQ} to \ev{widthQ} and median decoding time on one host from $\ev{allNineTime}$ to $\ev{wideNineTime}\,\mu{\rm s}$ per block. With five columns, 17 bits reduced error to $\ev{wideSeventeenRisk}\%$ (Table~\ref{tab:widthdetail}).

\subsection{Choosing a budget for longer storage}
At $n=T=31$, the path bound certifies less than $1\%$ error at $W=L=29$ (897 bits). The smallest qualifying equal-width report in simulation used $W=L=7$ (193 bits), with 382 errors in 50,000 blocks, or $0.764\%$ (simultaneous interval $[0.600,0.956]\%$, Table~\ref{tab:widthdetail}). The factor 4.65 compares a sufficient bound with an observed budget.

\paragraph*{Holding the decision fixed.} For $W=L=7$, A's matching inputs occupy 3,072 bits before lossless compression~\cite{icepack}. Of three lossless codes, arithmetic coding had the lowest mean, 485.75 bits on 375,424 confirmation blocks. The 193-bit report saved $60.27\%$ relative to this mean and preserved every decision under the same tie rule. The $15.92$-fold reduction in Fig.~\ref{fig:cert}c uses the uncompressed baseline (Appendix~\ref{sc:lossless}).

\paragraph*{Trading local access for bits.} At 161 bits, widening the strip from six to eleven columns cut error from $\ev{equalLongRisk}\%$ to $\ev{wideLongRisk}\%$, crossing the $1\%$ target. Error fell with every increase in bits per round for both decoders. For $W=L+5$ failures fell from 13,699 to 21 as the budget rose from 33 to 257 bits (Fig.~\ref{fig:cert}e). This range leaves the crossover in Eq.~\eqref{eq:suppression} unresolved.

Minimizing bits first and queries second saved both resources at $n=31$, $T=3$. At $T=31$, switching from $(W,L)=(7,7)$ to $(8,6)$ saved 32 bits but raised queries and time (Fig.~\ref{fig:cert}f). The rule $W_+$ in Sec.~\ref{sec:methods} saved bits in 12 of 25 conditions (Tables~\ref{tab:widthgrid} and~\ref{tab:widthdetail}).

\paragraph*{Predicting the next width.} At $n=31$ and $W=L+5$, rounding $4.25T$ bits up to the next packet and choosing $L=3+\lceil\log_4 T\rceil$ both predicted the first qualifying packet at six durations from 6 to 31 rounds (Fig.~\ref{fig:duration}c).

Only the logarithmic rule predicted $L=7$ (\ev{lateABits} bits) at 96 rounds. Both fell short at 128 rounds. Error at $L=7$ rose from $\ev{lateARisk}\%$ to $\ev{lateBRisk}\%$, requiring $L=8$ (\ev{lateBBits} bits) on this grid. From 16 to 128 rounds, $b/T$ rose from 4.31 to 7.06 while $b/[T\ln(T+1)]$ ranged from 1.33 to 1.63 (Fig.~\ref{fig:cert}g,h).

At this distance no fixed overhead plus a constant cost per round fits all resolved minima, even with packet rounding (Appendix~\ref{app:data}). The asymptotic $T\ln T$ law rests on the hidden signs and the strip construction (Appendices~\ref{sc:signs} and~\ref{sc:tradeoff}).

\clearpage
\onecolumngrid
\begingroup
\renewcommand{\figdata}[3]{\begin{wideexplanation}\includegraphics[width=.73\linewidth]{figures/#1}\caption{#3}\label{#2}\end{wideexplanation}}
\figdata{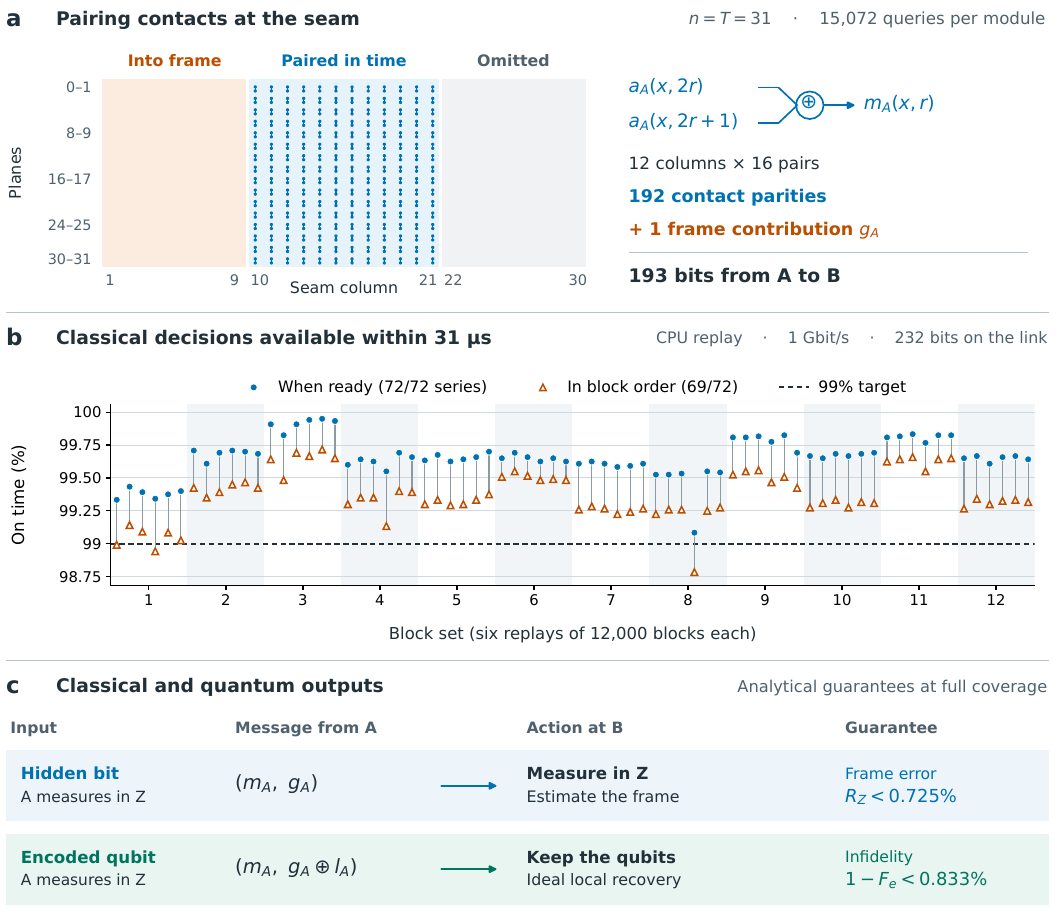}{fig:fixedpacket}{\textbf{A fixed message for two outputs of the same noisy memory.}
Local noise is $0.10\%$ and both link types have $1\%$ depolarization.
\textbf{a}, The 192 sums of paired contacts form $m_A$. The bit $g_A$ combines A's left correction parity and the contacts in columns 1--9.
\textbf{b}, Paired symbols give immediate and ordered release on one replay. The 12 sets contain 144,000 distinct blocks (Appendix~\ref{sc:fixedtest}).
\textbf{c}, $l_A$ is A's measured left parity and $F_e$ the entanglement fidelity. Only the classical decision was timed.}
\endgroup
\twocolumngrid

\subsection{What can 193 bits guarantee?}\label{sec:three}
Return to $n=T=31$, $0.10\%$ local noise and $1\%$ depolarization on both link types. A can certify the $1\%$ target with 193 bits by sending parities of \emph{contacts}. Local matching allows these parities to depend nonlinearly on the raw measurements.

\paragraph*{A fixed matrix.}
Each module matches all 31 columns and pairs adjacent contact times in columns 10--21. A sends $12\times16=192$ pair parities and one frame bit incorporating the contacts to the left. B adds its parities to cancel the masks and joins the remaining endpoints on a smaller grid (Fig.~\ref{fig:fixedpacket}a).

Pairing hides which plane contained a defect. A frame error still requires a path between opposite boundaries. Counting compatible paths gives a $0.7243022774\%$ upper bound with 15,072 queries per module (Appendix~\ref{sc:fixedpacket}).

On 72,000 confirmation blocks, both local tie rules missed the same two cases. Weighted global matching missed none. Two differences leave relative accuracy unresolved. With an emulated 1~Gbit/s link, the CPU replay delivered at least $99\%$ of decisions within $31\,\mu\mathrm{s}$ of readout in all 72 series with immediate release and in 69 with ordered release (Fig.~\ref{fig:fixedpacket}b, Appendix~\ref{sc:fixedtest}).

\paragraph*{Keeping a qubit.}
With perfect readout, measurement can reduce communication for recovery~\cite{limonitored}. Here A performs a noisy $Z$ readout on its half. B keeps its data qubits.
\par\smallskip
\noindent\begin{minipage}{\columnwidth}
\hypertarget{qubit-crossing}{}\centering
\resizebox{.97\linewidth}{!}{%
\begin{tikzpicture}[x=1cm,y=1cm,font=\sffamily\footnotesize]
\fill[blue!7] (.4,1.25) rectangle (3.5,2.34);
\fill[orange!9] (.4,.08) rectangle (3.5,1.25);
\draw[gray!65] (.4,.08) rectangle (3.5,2.34);
\draw[gray!80,densely dashed] (.4,1.25)--(3.5,1.25);
\draw[teal!65!black,line width=1.6pt] (.78,2.34)--(.78,.08);
\draw[purple!65!black,line width=1.6pt] (.4,.39)--(3.5,.39);
\filldraw[fill=white,draw=purple!65!black,line width=1pt] (.78,.39) circle (.085);
\node[text=teal!65!black] at (.04,1.90) {$Z_A$};
\node[text=teal!65!black] at (.04,.82) {$Z_B$};
\node[text=purple!65!black,anchor=west,inner sep=0pt] at (3.65,.39) {$X_B$};
\node at (2.14,1.83) {A measures};
\node at (2.14,.83) {B retains};
\node[anchor=west] at (4.28,1.94) {Logical operators};
\node[anchor=west,text=teal!65!black] at (4.28,1.30) {$\overline Z=Z_A Z_B$};
\node[anchor=west,text=purple!65!black] at (4.28,.63) {$\overline X=X_B$};
\end{tikzpicture}}
\end{minipage}\par\smallskip
The logical $X$ row lies entirely in B. Measuring A's share of the logical $Z$ column therefore leaves the phase accessible to B. Adding A's column parity to the frame bit leaves the other 192 bits intact. B recovers the phase from local $X$ checks. With ideal recovery and no extra waiting noise, $1-F_e<0.833\%$ (Fig.~\ref{fig:fixedpacket}c).

Measuring a maximally entangled reference in $Z$ gives a fair hidden bit. Recovery must preserve it, so one extra parity lets B infer the frame. This transfers the total communication bounds to qubit recovery (Appendix~\ref{sc:keepqubit}). The delay law concerns the classical frame.

\clearpage
\onecolumngrid
\begingroup
\renewcommand{\figdata}[3]{%
\begin{wideexplanation}
\includegraphics[width=.735\textwidth]{figures/#1}
\par\medskip
\begin{minipage}{.94\linewidth}
\centering\small
\textbf{What 193 bits buy at $n=T=31$}\par\smallskip
\begin{tabular*}{\linewidth}{@{\extracolsep{\fill}}lrrl@{}}
\toprule
Message & Queries per side & Frame error & Basis for comparison\\
\midrule
Fixed contact pairs & 15,072 & $<0.725\%$ & Individual bound, Fig.~\ref{fig:fixedpacket}a and Appendix~\ref{sc:fixedpacket}\\
Random projection & 15,104 & $<0.5859\%$ & Tighter mean bound over matrices, Appendix~\ref{sc:fractions}\\
\midrule
Direct strip, $W=L=7$ & 3,072 & $0.764\%$ & 50,000 simulations, Table~\ref{tab:widthdetail}\\
Window, $W=L=7$ & 3,072 & $0.82050\%$ & 400,000 simulations, Table~\ref{tab:pairedwindow}\\
Window, $W=9,\ L=7$ & 4,032 & $0.31475\%$ & Same 400,000 blocks\\
\bottomrule
\end{tabular*}
\end{minipage}
\par\medskip
\caption{#3}\label{#2}\end{wideexplanation}}
\figdata{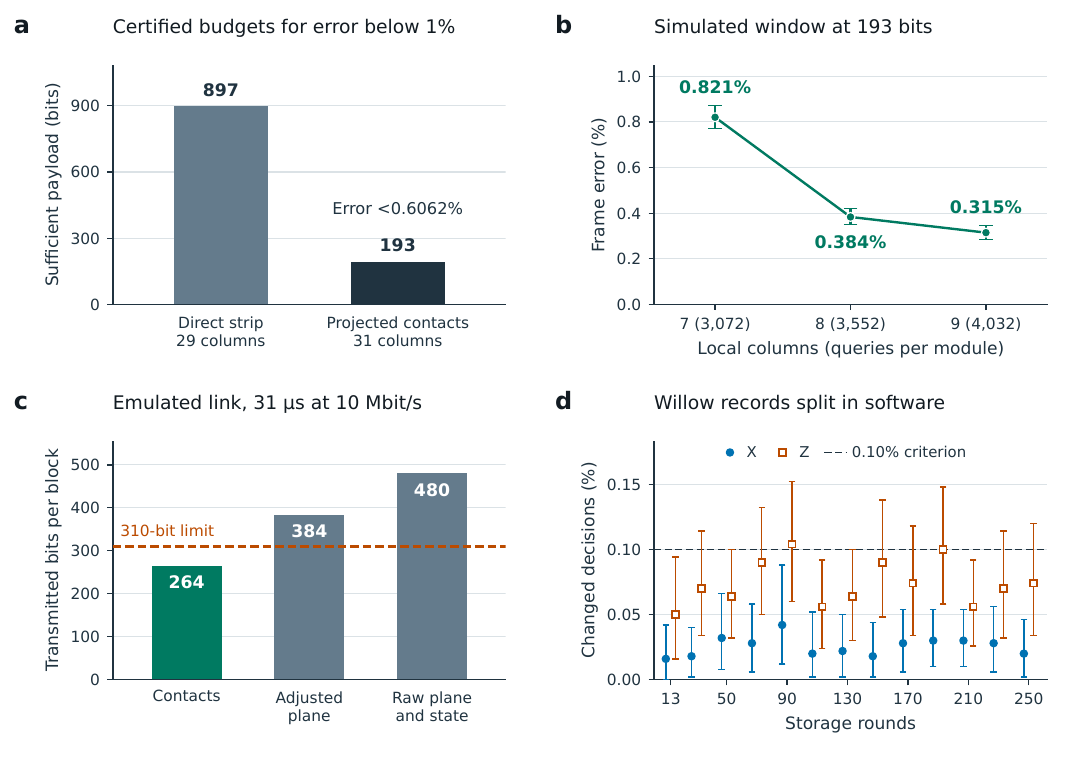}{fig:interface}{\textbf{Random projection and a separate window study.}
\textbf{a--c}, Unrotated memory, $n=T=31$, $0.10\%$ local noise, $1\%$ depolarization on both Bell link types and full coverage.
\textbf{a}, The projected bound averages over the seed. Both budgets suffice for frame error below $1\%$.
\textbf{b}, A separate 193-bit window leaves one plane open. Widening the local strip from seven to nine columns reduced error by $61.6\%$ on 400,000 paired blocks. Bars give simultaneous 99\% Clopper--Pearson intervals.
\textbf{c}, Sending contacts, the adjusted plane, or the raw plane and residual state yields identical decisions. Headers and padding bring the 193-bit contact report to 264 transmitted bits.
\textbf{d}, Four-plane window versus single-message decoding on distance-seven Willow records (50,000 shots per point). Paired block-bootstrap upper limits (nominal 99\% joint coverage) met the dashed $0.10\%$ criterion for all 13 $X$ and five $Z$ series. Eight $Z$ series were inconclusive.}
\endgroup

\twocolumngrid

\paragraph*{A random matrix.} A sends a \hyperref[sc:projection]{random projection} of 448 contacts from fourteen columns after full local matching, plus a frame bit. B's search can take exponential time.

For 192 rows, counting only competing patterns tightens the mean bound in Fig.~\ref{fig:interface}a from $0.6062\%$ to $0.5859\%$. Fewer than $3/2^{39}$ of matrices have risk at least $1\%$. With 155 rows, 156 bits give mean risk below $0.9952\%$ at the same local cost (Appendix~\ref{sc:fractions}).

\paragraph*{Fixing 186 bits early.} For $L=7$ A can fix 186 contacts from the 31 check rounds. The last plane inherits unmatched endpoints and the frame contribution, leaving six contacts and one bit for the frame (Table~\ref{tab:pairedwindow}).

On the 400,000 paired blocks in Fig.~\ref{fig:interface}b, widening $W$ from seven to nine corrected 2,170 errors and introduced 147. At $W=9$, 78 decisions differed from single-message matching at the same widths.

\subsection{When can the receiver use the bits?}
Only seven bits depended on readout. In the two-core replay the last check needed for the other 186 arrived at the same instant as the readout, so both packets waited. Headers and padding raised the total to 264 bits (Fig.~\ref{fig:interface}c).

At 10~Mbit/s only the contact packets fit the 310-bit budget (Fig.~\ref{fig:schedule}). Every decision missed the $31\,\mu{\rm s}$ deadline in continuous operation. At 1~Gbit/s both cores kept pace on average, yet only 41,974 of 72,000 decisions ($58.3\%$) arrived on time. Table~\ref{tab:linkbench} separates computation, queuing and transport.

\clearpage
\onecolumngrid
\begingroup
\makeatletter
\renewcommand{\figdata}[3]{\noindent\begin{minipage}{\linewidth}\centering\def\@captype{figure}\includegraphics[width=.762\linewidth]{figures/#1}\caption{#3}\label{#2}\end{minipage}\par\medskip}
\makeatother
\figdata{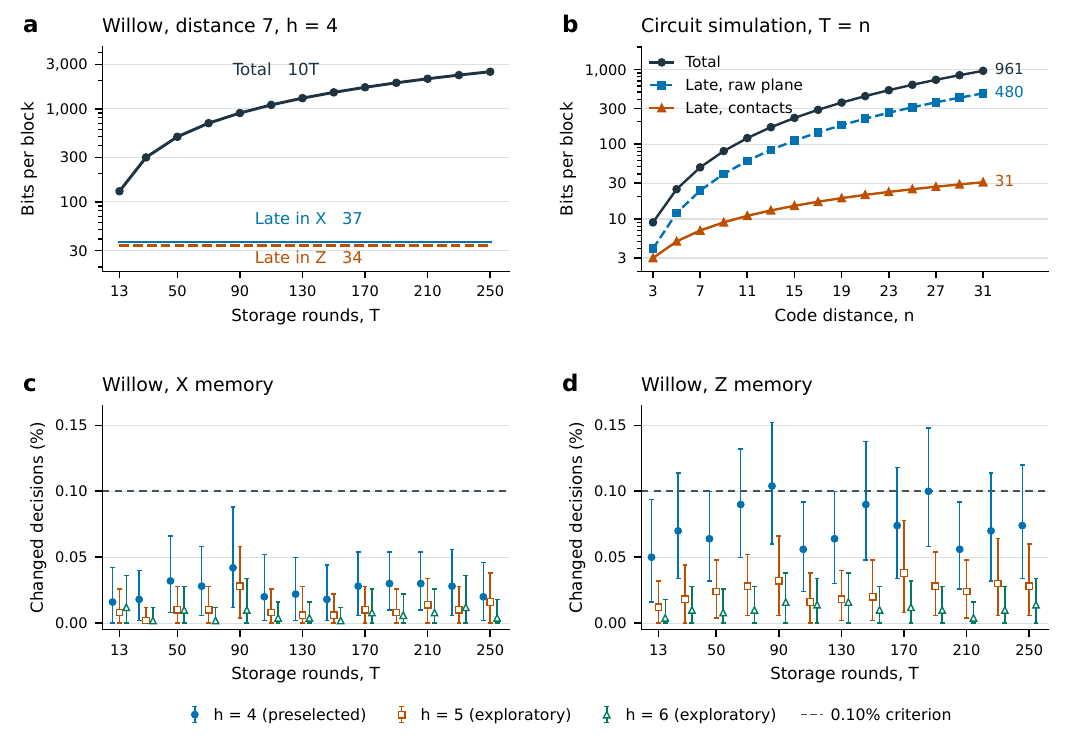}{fig:timing}{\textbf{How often does fixing early corrections change the decoded bit?} These windows omit the reconstruction step in Appendix~\ref{sc:late} and carry no exponential guarantee. \textbf{a}, Distance-seven Willow records split in software. A four-plane window fixes the late bit count by design. \textbf{b}, In circuit simulation the late message contains contacts and a frame bit or the raw final plane. The total refers to the contact protocol. Both upper panels use log scales. \textbf{c,d}, Disagreement with single-message decoding on 50,000 paired Willow shots per basis and duration. Dashed lines mark the criterion for the upper limit. Points are offset for clarity. Bars give paired block-bootstrap intervals with nominal 99\% joint coverage across 26 preselected or 52 exploratory comparisons (Appendix~\ref{app:data}).}
\endgroup
\twocolumngrid

\paragraph*{Who decodes the final plane?} At full width and $n=T=31$, deferring the last contacts took 31 of 961 bits. Sending the raw plane took 480 (Fig.~\ref{fig:timing}b). Fixing early contacts changed 10,575 messages but no decisions in 100,000 simulations. Across 15 distances, 116 of 1,500,000 decisions changed (Fig.~\ref{fig:readout}c).

\subsection{Which contacts matter on Willow?}\label{sec:willow}
We split a single distance-seven superconducting memory's records in software and applied synthetic Bell masks~\cite{willow,willowdata}. Two tests on the same shots, both at full coverage, separate shortening the report from committing to it earlier.

\paragraph*{Shorter messages.}
A can omit components that contribute equally to both logical costs and contacts superseded by cheaper edges with the same local syndrome. On the published graph this reduces $10T$ bits to $3T+4$ in $Z$ and $3T+5$ in $X$ (Appendix~\ref{sc:willowwindow}). At 250 rounds, 754 or 755 bits replace 2,500. All 1,300,000 decisions across 13 durations from 13 to 250 rounds agreed with the full strip.

\paragraph*{Committing early.}
With the original $10T$-bit report, simulations at ten rounds selected a window of $h=4$ planes before we examined longer records. This fixes the late count at 37 bits in $X$ and 34 in $Z$. The window omits the reconstruction required for the guarantee in Appendix~\ref{sc:late}. We measure disagreement with the single message (Figs.~\ref{fig:interface}d and~\ref{fig:timing}).

The window changed 647 decisions ($0.050\%$). The upper limit met the prespecified $0.10\%$ criterion at all 13 durations in $X$ and five in $Z$. Eight $Z$ results were inconclusive. One qualifying $Z$ result depended on the interval method (Appendix~\ref{sc:willowwindow}).

Exploratory windows of five and six planes changed 226 and 111 decisions and met the criterion in all 26 series. Each extra plane deferred ten more bits.

For $h=4$ the fitted increases from 13 to 250 rounds were $0.003$ percentage points in $X$ and $0.007$ in $Z$, with simultaneous 99\% upper limits of $0.021$ and $0.039$ points. All six trend intervals included zero.

\paragraph*{Agreement and accuracy.}
Agreement can persist even as accuracy falls. Across both bases, 33 of 100,000 decisions changed at 13 rounds and 47 at 250 rounds. The single-message error rose from $10.41\%$ to $49.61\%$. At ten rounds in $Z$, the full strip erred on $7.76\%$ of shots and global matching on $2.67\%$ (Table~\ref{tab:softwill}).

At distance seven, B could reproduce every six-plane decision with 12 late bits by receiving the raw final plane (Fig.~\ref{fig:readout}). This costs order $n^2$ bits, compared with order $n$ for a fixed number of contact planes.

\clearpage
\onecolumngrid
\begingroup
\makeatletter
\noindent\begin{minipage}{\linewidth}\centering\def\@captype{table}
\caption{Classical resources for a noisy surface-code memory. Budgets include both directions and rejected runs. The bounds use a fair hidden input and fixed positive minimum coverage. The last two rows hold together with the bit and query bounds after readout for sufficiently small fixed $\kappa>0$.}\label{tab:costs}
\small\setlength{\tabcolsep}{3pt}
\begin{tabular}{>{\raggedright\arraybackslash}p{.19\textwidth}>{\raggedright\arraybackslash}p{.22\textwidth}>{\raggedright\arraybackslash}p{.32\textwidth}>{\raggedright\arraybackslash}p{.17\textwidth}}
\toprule
Setting & Resource cost & Reliability criterion & Source or example\\ \midrule
Full strip & $(n-1)(T+1)+1$ bits & $R<1\%$ for odd $n=T\ge29$ at $0.10\%$ local and $1\%$ depolarizing Bell noise & Fig.~\ref{fig:cert}, Appendix~\ref{sc:finite}\\[2pt]

Fixed contact pairs & 193 bits, 15,072 queries per side & $R_Z<0.725\%$ at $n=T=31$, same depolarizing model & Fig.~\ref{fig:fixedpacket}a, Appendix~\ref{sc:fixedpacket}\\[2pt]
Random projection & 156 or 193 bits, 15,104 queries per side & Mean $R_Z<0.9952\%$ or $<0.5859\%$, respectively & Appendix~\ref{sc:fractions}\\[2pt]
General duration & $\Theta(T\lambda_{\rm FT})$ bits & Eq.~\eqref{eq:threecosts}, $\lambda_{\rm FT}=\ln[(T+1)/\varepsilon]$, positive data noise & Appendix~\ref{sc:tradeoff}\\[2pt]
Local access & $\Theta(nT\ln(nT/\varepsilon))$ per side & Same targets, unlimited communication & Appendix~\ref{sc:access}\\[2pt]
Large budgets & $b\ge BT\ln(T+1)$, $B$ large & $-\ln R^*=\Theta(\min\{b/T,n\})$ for $\ln(nT)=o(n)$ & Eq.~\eqref{eq:suppression}, Appendix~\ref{sc:signs}\\[2pt]
Raw parities & $\Theta_\sigma(nT\ln(nT/\varepsilon))$ bits & Same target range as Eq.~\eqref{eq:threecosts}, fixed proportional noise, adaptive requests & Appendix~\ref{sc:rawcost}\\[2pt]
Nonlinear work & $\Omega(n\ln n)$ AND gates per side & Fixed $T$, bounded bits and $1\%$ risk, on $\ge 98\%-o(1)$ of accepted blocks & Appendix~\ref{sc:rawcost}\\
\midrule
\multicolumn{4}{@{}l}{\textbf{Exponential suppression over $T=n$ rounds at the rates in the first row}}\\[2pt]

Whole block & $\Theta(n^2)$ bits, $\Theta(n^3)$ for raw parities & $\Theta(n^3)$ queries per side, $0<\kappa<\ln 1.24$ & Fig.~\ref{fig:tikz_spacetime}d, Appendix~\ref{sc:rawcost}\\[2pt]
After readout & $\Theta(n)$ of $\Theta(n^2)$ bits and $\Theta(n^2)$ new queries per side & $R\le e^{-\kappa n}$, $0<\kappa<\ln 1.24$ & Fig.~\ref{fig:tikz_spacetime}d, Appendix~\ref{sc:late}\\[2pt]
Two-input gates & $\Theta(n^3)$ per side in total, $\Theta(n^2)$ after readout & Optimal communication budgets & Appendix~\ref{sc:clock}\\[2pt]
Decision time & $\Theta(\log n+n/u)$ cycles & Earlier work complete, $u$ bits per cycle & Fig.~\ref{fig:bandwidth}, Appendix~\ref{sc:clock}\\
\bottomrule
\end{tabular}
\end{minipage}\par\medskip
\makeatother
\endgroup
\twocolumngrid

\section{Design implications and limits}\label{sec:design}

Suppose $M$ memories must all answer with total failure probability at most $\delta$. Assigning $\varepsilon=\delta/M$ to each suffices by the union bound, even for correlated failures. This sets $\lambda_{\rm FT}=\ln[(T+1)M/\delta]$. When $n$ is proportional to this scale and the target lies in the proven range, each module must inspect a finite fraction of its detector array. Local processing still saves a factor of order $n$ in communication over raw parities.

For $M=T=n$ and $\delta=1/n$, the per-memory target $n^{-2}$ costs order $n\ln n$ bits. Exponential suppression costs order $n^2$.

\paragraph*{What a short report can lose.} On a rotated distance-three patch, two isolated faults can give B identical observations but opposite logical outcomes. Which extra bits help depends on the source of uncertainty. In ten-round Willow $Z$ records at distance seven and $90\%$ coverage, one alternative correction closed $35\%$ of the gap to global matching. In neutral-atom records at distance five, the gain came from using loss flags locally (Appendix~\ref{sc:hardware}, Fig.~\ref{fig:hw}).

\begin{table*}[!t]\centering\small\setlength{\tabcolsep}{3pt}
\caption{Communication under different interface models. Replies and rejected runs count towards the budget. The last two rows assume ideal local operations.}\label{tab:map}
\begin{tabular}{>{\raggedright\arraybackslash}p{.19\textwidth}>{\raggedright\arraybackslash}p{.22\textwidth}>{\raggedright\arraybackslash}p{.32\textwidth}>{\raggedright\arraybackslash}p{.17\textwidth}}
\toprule
Setting & Resource cost & Reliability criterion & Source or example\\ \midrule
Bell planar, Theorem~\hyperlink{theorem-1}{1} & $L$ bits, $b=\Omega(n)$ & Positive exponent at sufficiently low fixed noise, fixed coverage & Exact tests, Fig.~\ref{fig:area}\\[1.4pt]
Alternating owner, Theorem~\hyperlink{theorem-2}{2} & $b=o(n)$, i.i.d. full-support Pauli noise on odd squares & Zero exponent at any fixed positive coverage & Prefix correlations\\[1.4pt]
Bell or alternating, Theorem~\hyperlink{theorem-3}{3} & $b(n)\to\infty$ necessary and sufficient & Vanishing risk at fixed positive coverage and elementary low noise & Strip votes\\[1.4pt]
Bell square, Theorem~\hyperlink{theorem-4}{4} & Largest $2^b$ odd modes & High noise excludes fixed advantage even with both records & Connectivity bound\\[1.4pt]
Bell square, Theorem~\hyperlink{theorem-8}{8} & One bit per boundary site & Joint leading low-noise coefficient at fixed interior coverage & Posterior samples\\[1.4pt]
Bell strip posterior & $O_p((\log n)^3)$ suffices & Vanishing risk under rectangular Bayes decay & Appendix~\ref{app:pf}\\[1.4pt]
Flagged losses, Theorem~\hyperlink{theorem-5}{5} & $\le 3L+2$ & Exact strip posterior, all coverages & Fig.~\ref{fig:erase}\\[1.4pt]
Comb, Theorem~\hyperlink{theorem-6}{6} & $H_2(q)$ vs.\ $H_2(p)$ & Joint exponent at $0<\alpha<1$, one way versus two rounds & Counts, Fig.~\ref{fig:comb}\\
Repeated checks, Theorem~\hyperlink{theorem-7}{7} & $(L-1)T+1$, converse $\Omega(nT)$ & Positive size exponent for one final parity with ideal closure & Appendix~\ref{app:st}\\[1.4pt]
Parallel Bell bands & $\Theta(kn)$ bits for $2k$ cuts & Exponential suppression in one ideal round at weak noise & Appendix~\ref{si:parallelbands}\\[1.4pt]
Both link types only & 1 bit vs.\ 2 raw parities & $R\le1\%$ at $1\%$ link depolarization, odd $n\ge5$, $(T,\alpha)=(2,1)$ or $(12,0.90)$ & Appendix~\ref{sc:rawcost}\\[1.4pt]
Noisy $X$ links only & Parities cost $\ge3.89$ times the optimum & Leading cost with feedback at $1\%$ link depolarization & Appendix~\ref{sc:affine}\\[1.4pt]
\bottomrule
\end{tabular}
\end{table*}

\paragraph*{Throughput and the final deadline.} Renormalization decoders combine estimates across length scales~\cite{duclosrg}. Parallel matching can achieve constant average time per round under suitable assumptions~\cite{fowlerparallel}. The final decision also depends on when the last check arrives.

Superconducting experiments distinguish decoding from control delays~\cite{caunelatency}. Figure~\ref{fig:cert} reports CPU time alone and Figs.~\ref{fig:fixedpacket}b and~\ref{fig:interface}c include delivery. Hardware estimates also depend on control traffic, decoder throughput~\cite{hardware,palesi} and decoherence during Bell-pair generation~\cite{jacinto,debone}.

If all 4,225 bits of the $n=T=65$ full strip must cross in $1\,\mu{\rm s}$ after readout, the link must carry $4.225\,{\rm Gbit\,s^{-1}}$. Spreading them across 65 one-microsecond rounds would require $65\,{\rm Mbit\,s^{-1}}$ on average.

Local access has its own budget. To supply all 69,696 inputs of the narrower strip in the same microsecond, a 250~MHz device would need at least 279 values in one cycle. The query bound counts inspections of an unprocessed record. Streaming or indexing can change when values arrive and what must be fetched (Appendix~\ref{sc:interface}).

Equation~\eqref{eq:delay} assumes the earlier state is ready. If one link carries the entire transcript over $H$ preparation cycles and $D$ cycles after readout, exponential suppression at $T=n$ requires $u(H+D)=\Omega(n^2)$. With $H=O(n)$, logarithmic delay therefore requires $u=\Omega(n)$. Whether a streaming schedule attains this bound remains open.

For the final stage alone, local processing cuts the capacity needed for logarithmic delay from order $n^2/\log n$ to order $n/\log n$ bits per cycle (Fig.~\ref{fig:bandwidth}b). Above these rates gate depth limits further gains. Moving a classical calculation across the boundary can thus change the delay while preserving every decision and every quantum operation.

\section{Which costs depend on the physical model?}\label{sec:models}
Sharing a check, locating a loss and choosing who speaks first each change the evidence available across the cut. Table~\ref{tab:map} compares the resulting budgets.

\subsection{One syndrome, two ways of sharing it}
An ideal round gives a joint observer the same syndrome whether the modules split each shared check into Bell shares or alternate ownership of whole checks. Even on the smallest nontrivial square, two boundary parities can meet a selective error target that every one-bit encoder misses (Appendix~\ref{app:finite}).

On an odd square of distance $n$, infer the parity of bit flips on the left boundary. Under a fixed single-site Pauli law, $p=P(X)+P(Y)$. Let $R^*(n,\alpha,b)$ be the optimal one-way risk at coverage at least $\alpha$ with $b$ bits. At rate $\rho$ bits per boundary site, define

\begin{equation}
 E(p,\rho;\alpha)=\liminf_{n\to\infty}-n^{-1}\log R^*(n,\alpha,\lfloor\rho n\rfloor).
 \label{eq:rate}
\end{equation}

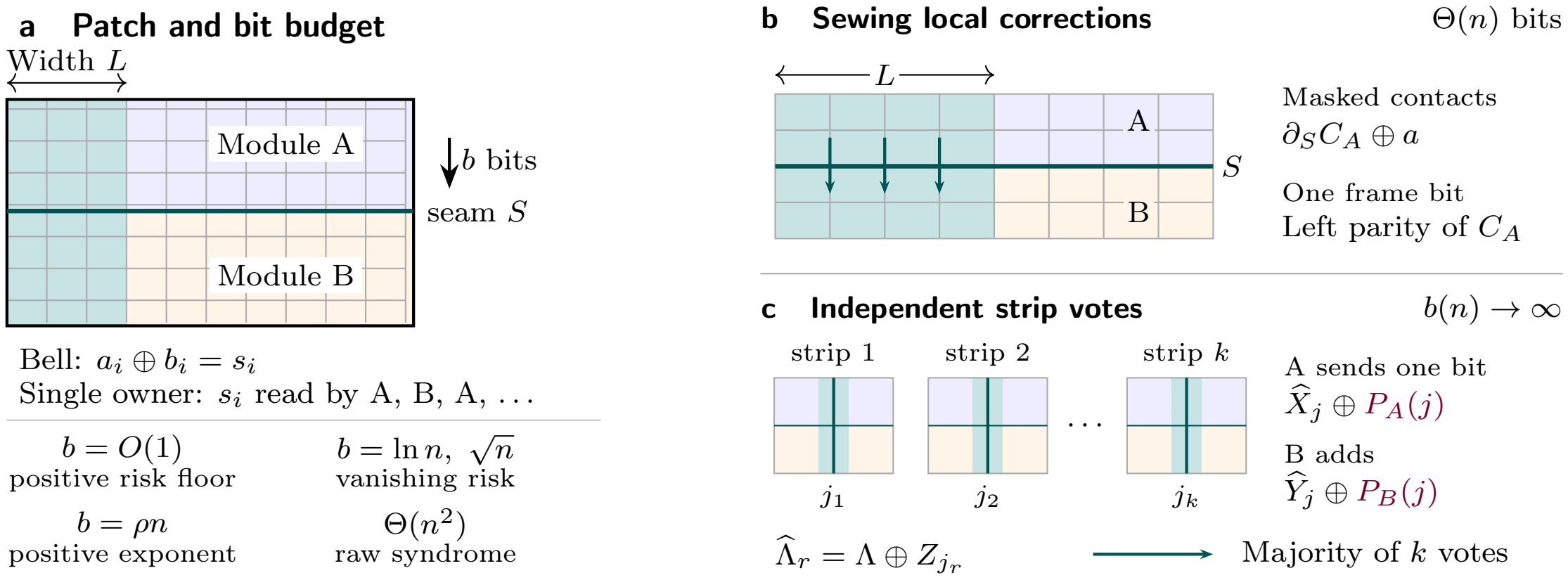
\begin{figure*}[t]\centering
\begin{minipage}{15.85cm}\centering
\begin{minipage}{.425\linewidth}\centering
\begin{tikzpicture}[x=.75cm,y=.60cm,font=\footnotesize]
\node[anchor=west,font=\sffamily\bfseries] at (0,4.78) {a\quad Patch and bit budget};
\fill[blue!7] (0,1.9) rectangle (5.1,3.65);
\fill[orange!9] (0,.1) rectangle (5.1,1.9);
\fill[teal!22] (0,.1) rectangle (1.5,3.65);
\draw[gray!65,step=.5] (0,.15) grid (5,3.65);
\draw[thick] (0,.1) rectangle (5.1,3.65);
\draw[very thick,teal!65!black] (0,1.9)--(5.1,1.9);
\node[fill=white,inner sep=2pt] at (3.5,2.96){Module A};
\node[fill=white,inner sep=2pt] at (3.5,.89){Module B};
\node[right] at (5.12,1.9){seam $S$};
\draw[<->] (0,3.91)--(1.5,3.91) node[midway,above]{Width $L$};
\draw[-{Stealth},thick] (5.55,3.05)--(5.55,2.25);
\node[right] at (5.55,2.72){$b$ bits};
\node[anchor=west] at (0,-.45){Bell: $a_i\oplus b_i=s_i$};
\node[anchor=west] at (0,-.99){Single owner: $s_i$ read by A, B, A, \ldots};
\draw[gray!45] (0,-1.38)--(7.45,-1.38);
\node at (1.45,-1.84){$b=O(1)$}; \node at (5.25,-1.84){$b=\ln n,\ \sqrt n$};
\node[font=\scriptsize] at (1.45,-2.32){positive risk floor}; \node[font=\scriptsize] at (5.25,-2.32){vanishing risk};
\node at (1.45,-3.02){$b=\rho n$}; \node at (5.25,-3.02){$\Theta(n^2)$};
\node[font=\scriptsize] at (1.45,-3.50){positive exponent}; \node[font=\scriptsize] at (5.25,-3.50){raw syndrome};

\end{tikzpicture}
\end{minipage}\hfill
\begin{minipage}{.55\linewidth}\centering
\begin{tikzpicture}[x=1cm,y=1cm,font=\footnotesize,
  heading/.style={anchor=west,inner sep=0pt,font=\footnotesize\sffamily\bfseries},
  note/.style={anchor=west,inner sep=0pt,font=\scriptsize},
  packet/.style={-{Stealth[length=3.5pt]},thick,teal!65!black}]
\node[heading] at (0,0) {b\quad Sewing local corrections};
\node[anchor=east,inner sep=0pt] at (7.55,0) {$\Theta(n)$ bits};
\fill[blue!7] (.14,-.69) rectangle (4.26,-1.37);
\fill[orange!9] (.14,-1.37) rectangle (4.26,-2.05);
\fill[teal!22] (.14,-.69) rectangle (2.20,-2.05);
\foreach \x in {.655,1.17,1.685,2.20,2.715,3.23,3.745}
  \draw[gray!65,thin] (\x,-.69) -- (\x,-2.05);
\foreach \y in {-1.03,-1.71}
  \draw[gray!65,thin] (.14,\y) -- (4.26,\y);
\draw[gray!65] (.14,-.69) rectangle (4.26,-2.05);
\draw[very thick,teal!65!black] (.14,-1.37) -- (4.26,-1.37);
\draw[<->] (.14,-.51) -- node[fill=white,inner sep=1pt] {$L$} (2.20,-.51);
\foreach \x in {.655,1.17,1.685}
  \draw[packet] (\x,-1.10) -- (\x,-1.63);
\node[fill=blue!7,inner sep=1pt] at (3.56,-.94) {A};
\node[fill=orange!9,inner sep=1pt] at (3.56,-1.80) {B};
\node[right,inner sep=2pt] at (4.26,-1.37) {$S$};
\node[note] at (4.90,-.71) {Masked contacts};
\node[anchor=west,inner sep=0pt] at (4.90,-1.08) {$\partial_S C_A\oplus a$};
\node[note] at (4.90,-1.61) {One frame bit};
\node[anchor=west,inner sep=0pt] at (4.90,-1.96) {Left parity of $C_A$};
\draw[gray!65,thin] (0,-2.38) -- (7.55,-2.38);
\node[heading] at (0,-2.72) {c\quad Independent strip votes};
\node[anchor=east,inner sep=0pt] at (7.55,-2.72) {$b(n)\to\infty$};
\foreach \x/\idx in {.13/1,1.58/2,3.45/k}{
  \begin{scope}[xshift=\x cm]
    \node[font=\scriptsize] at (.56,-3.14) {strip $\idx$};
    \fill[blue!7] (0,-3.36) rectangle (1.12,-3.81);
    \fill[orange!9] (0,-3.81) rectangle (1.12,-4.26);
    \fill[teal!22] (.42,-3.36) rectangle (.70,-4.26);
    \draw[gray!65,thin] (0,-3.36) rectangle (1.12,-4.26);
    \draw[teal!65!black] (0,-3.81) -- (1.12,-3.81);
    \draw[teal!65!black,thick] (.56,-3.36) -- (.56,-4.26);
    \node[font=\scriptsize] at (.56,-4.48) {$j_{\idx}$};
  \end{scope}
}
\node at (3.08,-3.81) {$\cdots$};
\node[note] at (4.92,-3.25) {A sends one bit};
\node[anchor=west,inner sep=0pt] at (4.92,-3.60)
  {$\widehat X_j\oplus{\color{purple!65!black}P_A(j)}$};
\node[note] at (4.92,-4.07) {B adds};
\node[anchor=west,inner sep=0pt] at (4.92,-4.42)
  {$\widehat Y_j\oplus{\color{purple!65!black}P_B(j)}$};
\node[anchor=west,inner sep=0pt] at (.13,-5.02)
  {$\widehat\Lambda_r=\Lambda\oplus Z_{j_r}$};
\draw[packet] (3.13,-5.02) -- (4.26,-5.02);
\node[anchor=west,inner sep=0pt] at (4.52,-5.02) {Majority of $k$ votes};
\end{tikzpicture}
\end{minipage}
\end{minipage}
\caption{\textbf{One logical sign, two reliability targets.} \textbf{a}, The shaded strip of width $L$ includes the logical representative. At low noise, the two sublinear budgets illustrate vanishing risk and a fixed positive rate $\rho$ gives exponential suppression. \textbf{b}, A sends the contact bits and frame sign needed to join local corrections. \textbf{c}, Prefix corrections align votes to the same sign. The prefixes cancel in the vote errors, leaving independent faults on disjoint strips.}\label{fig:model}
\end{figure*}

In Eq.~\eqref{eq:rate}, $\rho=0$ forbids communication. A sublinear budget can still diverge. We take $n\to\infty$ before $\rho\downarrow0$. For the small-noise power we instead fix $n$ and send the noise to zero. Exponents and relative entropy $\DK$ use natural logs, with $-\log 0=+\infty$. We measure $H_2$ in bits. Constants in $O_p$ may depend on $p$.

We use $d=\to$ for one message ($R^*_\to=R^*$, $E_\to=E$) and $d=\mathrm{int}$ for interaction of worst-case depth $b$. Theorems~1--4 and Corollary~\hyperlink{corollary-1}{1} cover both. One message suffices for the constructions (Appendices~\ref{app:area}--\ref{app:comb}). Appendix~\ref{app:interact} treats feedback.

\thm{1}{Bell area law}Suppose the data-site Pauli errors are independent draws from a common full-support law with bit-flip marginal $p$ sufficiently small for the strip bound in Appendix~\ref{app:area}. For any fixed $0<\alpha\le1$ and $0<\rho\le1$,
\begin{equation}
 \kappa_0(p)\rho\le E_{{\rm Bell},d}(p,\rho;\alpha)\le 2K\ln(2)\rho .
 \label{eq:area-rate}
\end{equation}
Thus a positive exponent costs order $n$ bits. For the upper bound on communication, a strip of width $L$ sends one frame bit and $L-1$ contacts (Fig.~\ref{fig:model}). Appendix~\ref{app:area} gives $\kappa_0(p)$ explicitly by counting crossings and incorrect closures in Eq.~\eqref{eq:bound}. For the converse, reveal every fault outside one row and bound the correlation of the two records~\cite{mossel}. The constant $K$ depends on the full single-site law.

\thm{2}{Alternating check owners}On odd squares with alternating ownership, suppose the site errors are independent draws from a fixed full-support Pauli law. Then $b=o(n)$ implies zero exponent at any fixed positive coverage. Consequently $E_{{\rm alt},d}(p,0^+;\alpha)=0$. At the low noise of Theorem~\hyperlink{theorem-1}{1} the same strip protocol gives a positive exponent. For the distinct limit of small noise at fixed size, let the common law vary with $t$ so that $P(I)\to1$, $P(X)=\Theta(t)$ and $P(X)+P(Y)=\Theta(t)$, where $X$ denotes a pure Pauli $X$. At full coverage and $n=4k+1$, take $t\to0$ at each fixed size. The joint risk has power $(n+1)/2$ in $t$. With $b=o(n)$ the power is at most $n/4+o(n)$ along this family.

\thm{3}{Vanishing risk under either readout}Assume ideal Bell checks or alternating ownership and independent draws from a common full-support Pauli law with bit-flip marginal $0<p<1/2$. Set $\theta=2\sqrt{p(1-p)}$. If $3\theta<1$ and the limiting strip-error bound $q_0=p+12\theta^2/(1-3\theta)^2$ is less than one half, then at each fixed $0<\alpha\le1$,
\begin{equation}
 R^*_d(n,\alpha,b(n))\longrightarrow0
 \quad\Longleftrightarrow\quad b(n)\longrightarrow\infty .
 \label{eq:diverging}
\end{equation}
This holds through $p=1/300$. The lower bounds~\eqref{eq:bell-floor} and~\eqref{eq:alt-floor} follow from the hidden row and the prefix correlations under alternating ownership~\cite{mos2013}. For sufficiency in Eq.~\eqref{eq:diverging}, prefix parities align disjoint strip votes to the same logical sign. Interior edges cancel in pairs, leaving independent vote errors. B takes a majority and always answers (Fig.~\ref{fig:model}c, Appendix~\ref{app:votes}). Under both strip and vote conditions, $ab\le-\ln R^*(n,\alpha,b)\le Ab$ uniformly for $1\le b\le n$ at sufficiently large odd sizes (Corollary~\hyperlink{corollary-1}{1}).

Figure~\ref{fig:area} compares strip decoding with global matching on \ev{shotsA} shared histories. At $n=49$, $p=5\%$, both had $\ev{fullfail}/\ev{planarN}$ errors at full width, with $\ev{planComp}$-fold compression and an upper Wilson limit of $\ev{upperW}\%$. The strip decoder ranks blocks by the gap between logical sectors, as in yoked codes and related confidence-based selection~\cite{yoked,english,lee,forcedgap}. With \ev{halfBits} bits, retaining $90\%$ of blocks reduced risk $\ev{halfGain}$-fold. The finite-size crossings for sides $17$ and $33$ ranged from $\ev{crossLo}\%$ to $\ev{crossHi}\%$.
\figdata{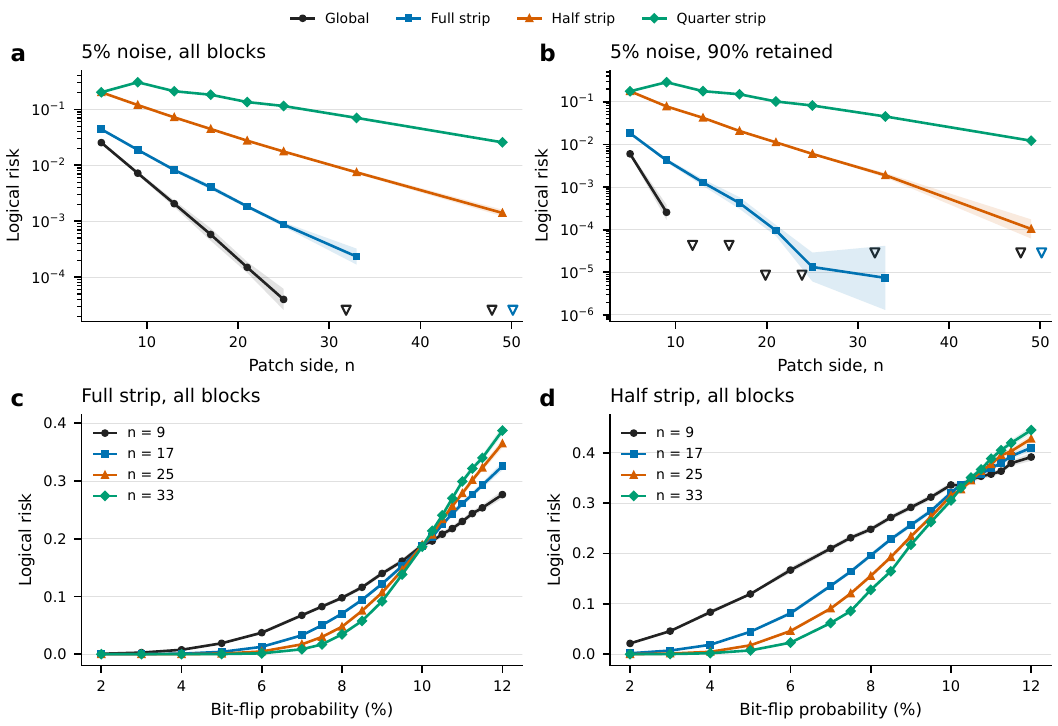}{fig:area}{\textbf{At distance 49 the full strip and global matching both had zero observed errors.} \textbf{a,b}, Shared blocks at $5\%$ bit-flip probability, with full and $90\%$ coverage. \textbf{c,d}, Crossings at finite size for full and half strips. Bands show pointwise 95\% Wilson intervals, descriptive after selection. Open triangles show upper limits for zero failures, shifted left for global matching and right for the full strip.}

\subsection{Recovering the joint exponent}
With Bell checks, which features of the two records reveal the logical sign? For independent bit and phase faults the informative parities involve odd numbers of boundary columns (Appendix~\ref{si:intmodes}). A single bit can exploit this signal even when reproducing the joint exponent takes many bits.
\thm{4}{Odd boundary modes}On the Bell square, assume independent draws from a common Pauli law with independent $X$ and $Z$ components. Write $p$ for the bit-flip marginal, $X,Y$ for the upper and lower column parity vectors, and $u,v$ for their interior syndromes. For the Walsh parity character $\chi_J$ on a set $J$ of columns, put $a_J=\mathbb E[\chi_J(X)\mid u]$ and $d_J=\mathbb E[\chi_J(Y)\mid v]$. Each odd set contributes a squared singular value $\lambda_J^2=(1-2p)^{2|J|}\mathbb E[a_J^2]\,\mathbb E[d_J^2]$. Let $S_b$ sum the largest $2^b$ of these values, or all of them if fewer are available. At coverage at least $\alpha$ the optimal risk satisfies
\begin{equation}
 R^*_d\ge [1-\sqrt{S_b}/\alpha]_+/2 .
 \label{eq:modes}
\end{equation}
Here the brackets with subscript $+$ denote the positive part. On odd squares, a joint decision of coverage $c$ and risk $R\le1/2$ implies a one-bit, always-accepted decision with signed advantage at least $(1-2p)[c(1-2R)/n]^2$. For $0.1449\le p\le1/2$ the optimal joint risk tends to $1/2$ at fixed positive coverage, by the checkerboard percolation bound in Section~\ref{app:connectivity}.

\paragraph*{Matching the low-noise coefficient.} With independent bit and phase faults and fixed $0<\alpha<1$, the joint exponent has leading coefficient one in units of $\ln(1/p)$, taking the size limit first. At full coverage the coefficient is one half. For selective decoding the critical rate is exactly one bit per boundary site (Theorem~\hyperlink{theorem-8}{8}).

Below that rate, pairing row configurations within each adaptive transcript forces a strictly smaller coefficient~\cite{kleitman}. At rate one, each module samples a correction from its local posterior and checks long paths for excess faults. A sends its contacts, frame and acceptance bit in $n$ bits. At $p=10^{-3}$ the joint selective exponent exceeds $6$ nats per boundary site, whereas half a bit per site gives less than $5.38$ one way and less than $5.39$ with feedback (Appendix~\ref{app:rateone}).

\figdata{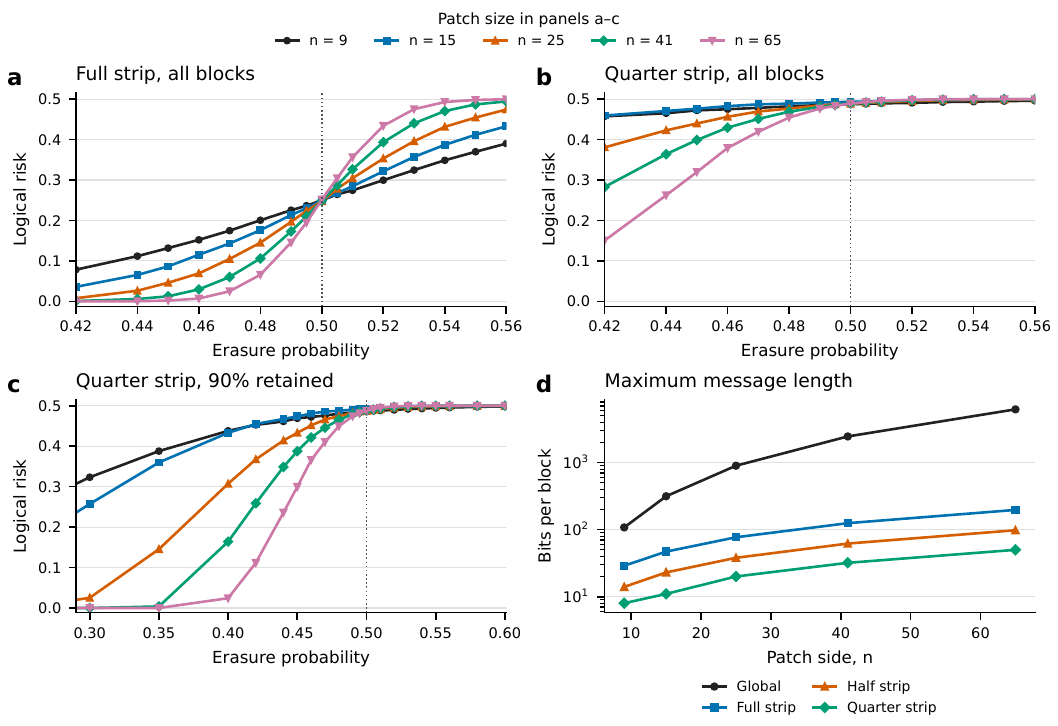}{fig:erase}{\textbf{A full strip recovers the joint erasure posterior with a linear message.} \textbf{a,b}, Risk at full coverage for the full strip and a strip one quarter as wide. \textbf{c}, The narrower strip at $90\%$ coverage. Vertical lines mark erasure probability $1/2$. Bands translate pointwise 95\% Wilson intervals for ambiguity into risk intervals. \textbf{d}, Maximum bits per block at erasure probability $0.30$. A strip of width $L$ uses at most $3L+2$ bits.}

\paragraph*{Open questions at fixed noise.} Does $E(p,1;\alpha)$ equal $E_{\rm joint}(p;\alpha)$ at fixed $p>0$ and $0<\alpha<1$? Even equal exponents allow a subexponential risk ratio. Keeping that ratio bounded with $O(n)$ bits is a stronger goal. Between approximately $2.86\%$ and $14.49\%$ unflagged noise, it also remains open whether two positive rates can lie in different vanishing-risk phases of the planar random-bond Ising model. Finite-size crossings alone cannot decide this.

\subsection{When loss reveals the location of uncertainty}
With erasure flags the logical bit is either determined or exactly fair. The distinction is whether erased edges connect the rough boundaries~\cite{stace}. A describes each component by its contacts with the cut. Planarity keeps distinct contact sets from crossing (Fig.~\ref{fig:tikz_models}a).

\thm{5}{Exact erasure strip}Each edge is independently erased with probability $t$. An erased edge is flagged and has independent fair bit and phase components. An unerased edge is noiseless. Flags are private to the edge owner and subsequent checks are ideal. At every $0<\alpha\le1$ a one-way message of at most $3L+2$ bits reproduces the joint strip posterior. If $q_{L,n}(t)$ is the probability that the erased edges cross between rough boundaries, the optimal risk for this strip is
\begin{equation}
 R_{\rm strip}(\alpha)=[q_{L,n}(t)+\alpha-1]_+/(2\alpha).
 \label{eq:erasure-risk}
\end{equation}
At every fixed positive bit rate the threshold for vanishing error and for positive exponential suppression is $1/2$. At $\alpha<1$, for each fixed $t<1/2$, the optimal selective risk is exactly zero at all sufficiently large sizes.

At any positive rate, $L$ can grow in proportion to $n$. Below threshold, crossing probability decays exponentially. B can reject every ambiguous record once this probability falls below $1-\alpha$, with no extra message.

Across \ev{shotsB} paired trials through $65\times65$, the full strip reproduced the global posterior on every shot (Fig.~\ref{fig:erase}). At $n=65$ the raw view used \ev{erGlobal} bits. Full and quarter widths used \ev{erFull} and \ev{erQuarter}, giving \ev{compErFull}- and \ev{compErQ}-fold compression. Even at $t=0.40$ selective risk on the narrowest strip was still $\ev{eraseTail}\%$.

For sides 41 and 65 the crossings spanned $\ev{eraseLo}$--$\ev{eraseHi}\%$ at both coverages. Wherever selective risk is positive, both risks are affine in the same crossing probability. At $t=1/2$ the self-dual square gives risk $1/4$ at full coverage and $2/9$ at $90\%$.

\figdata{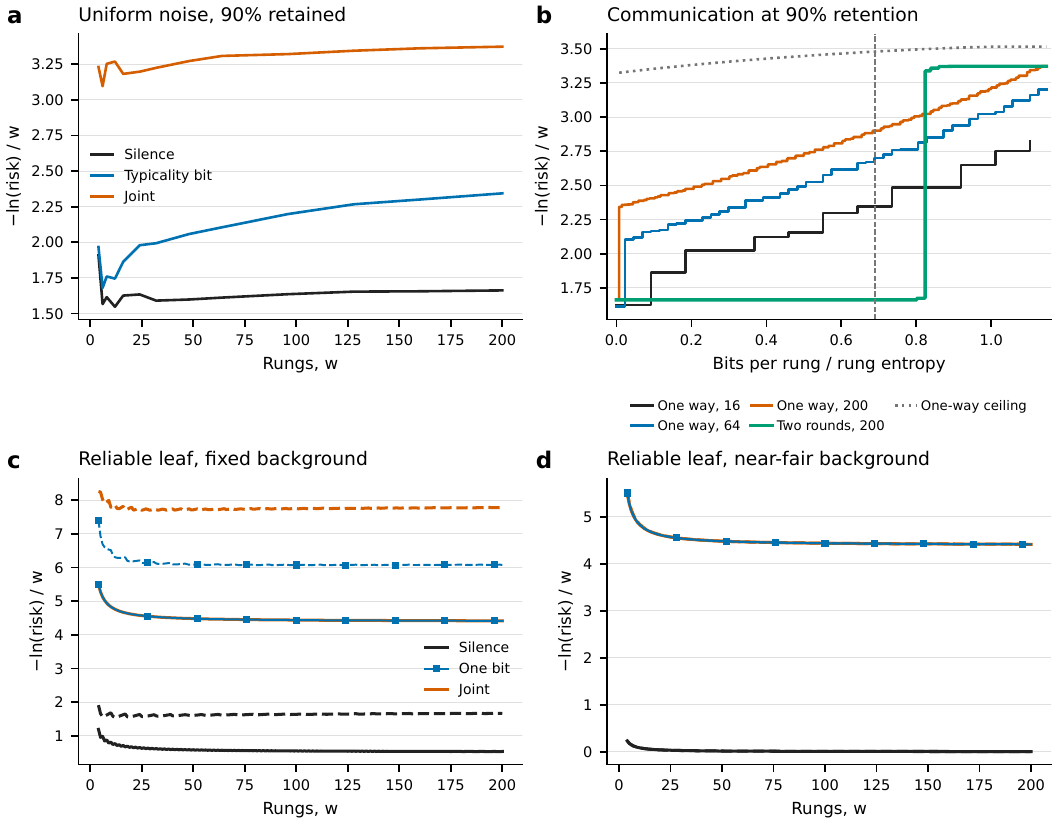}{fig:comb}{\textbf{On the repetition comb, the direction of communication matters.} \textbf{a,b}, With uniform flip probability $p=0.10$ and $90\%$ coverage, B can send an index and receive two bits from A. At 200 rungs this first outperforms the tested one-way schemes at \ev{reverseBits} total bits. Panel \textbf{b} divides bits per rung in both directions by the binary entropy $H_2(q)$ of a rung, where $q=2p(1-p)$. The vertical line marks $H_2(p)/H_2(q)$. The dotted curve bounds one-way performance in the size limit. \textbf{c,d}, The first leaf $A_1$ flips with probability $1/(1+9^{2w+2})$ for $w$ rungs. All other sites flip with probability $0.10$ in \textbf{c} and $w/(2w+1)$ in \textbf{d}. Solid lines show full coverage and dashed lines $90\%$. Squares mark the one-bit rule where it overlaps joint decoding. Risks use exact integer counts.}

\subsection{When the direction of communication matters}
On a repetition comb B already observes a noisy copy of the hidden bit at each paired path site. A can improve the exponent with a single indication of whether its rung record is typical. At positive rates, letting B speak first can save a finite fraction of the bits (Fig.~\ref{fig:tikz_models}b).

\thm{6}{Selective exponent on a comb}The repetition comb has quantum distance one. Number B's path sites from $0$ to $w$ and attach one A qubit to each site except the first. A owns the $ZZ$ checks on the rungs and B those on the path. With independent $X$ flips of fixed rate $0<p<1/2$, the target is the flip $z=x_{B_0}$ at the unpaired site. Write $U_i=x_{A_i}\xor x_{B_i}$ and $V_i=x_{B_i}\xor z$. B obtains $V$ by prefix sums. Given $z=0$ the rung pair law in lexicographic order is $P=((1-p)^2,p^2,p(1-p),p(1-p))$. Under $z=1$ it is $Q(u,v)=P(u,1-v)$.
The probability of odd rung parity is $q=2p(1-p)$. At fixed $0<\alpha<1$, the zero-bit exponent is $D=(1-2p)\log[(1-p)/p]$. One bit reporting whether A's empirical rung frequency is typical for $P_U$ attains the right-hand limit of the exponent at zero rate,
\[
 E_0=\min_{T_U=P_U,\,T_V=P_V}\DK(T\Vert Q)>D ,
\]
where $T$ ranges over joint rung laws with the stated marginals. This is optimal for sublinear budgets of at least one bit. For $\rho>0$, use Eq.~\eqref{eq:rate} with $w$ rungs in place of $n$ and abbreviate the comb exponent by $E(\rho)$. Then
\begin{equation}
 E(\rho)=\sup_{k\ge1}\frac1k\max_f\DK(P_{f(U^k),V^k}\Vert Q_{f(U^k),V^k}),
 \label{eq:reg}
\end{equation}
where $f$ has at most $2^{\lfloor k\rho\rfloor}$ outputs and the two laws inside the divergence are induced by the same encoder. The one-way exponent increases strictly up to rate $H_2(q)$ and equals $2D$ thereafter. At interior rates the forward curves in Fig.~\ref{fig:comb} give achievable one-way performance.

The sublinear ceiling also holds with feedback (Section~\ref{si:intspace}). With one message in each direction, a protocol attains $2D$ at a limiting rate of $H_2(p)<H_2(q)$ (Section~\ref{si:intcomb}).

At $w=200$, $p=0.10$ and $90\%$ coverage, sending the path index first reduces risk at \ev{reverseBits} bits from $\ev{fwdRisk}$ for the forward encoder to $\ev{revRisk}$ (Fig.~\ref{fig:comb}). The exponent rises from \ev{fwdExp} to \ev{revExp}. At 117 bits it reaches \ev{revNear}, close to the joint value \ev{combJointFinite}. At full coverage the order reverses at 112 bits. Appendix~\ref{si:intcomb} also gives a finite separation from every one-way protocol at $w=10^{12}$.

\subsection{Repeated rounds with ideal closure}
An ideal final check closes the syndrome history in this model. In the circuit of Sec.~\ref{sec:time}, noisy destructive readout supplies the last detector plane.
\thm{7}{Phenomenological space-time boundary protocol}Use the unrotated patch for $T$ data intervals, with independent data and check flips at rates $p$ and $q$ and fresh Bell shares at each measurement. The final syndrome is measured ideally with no intervening data faults. The final accumulated left parity is hidden. With $r=\max(p,q)\le2^{-72}$, the construction always accepts, sends $(L-1)T+1$ bits and satisfies
\begin{equation}
 R\le 3nT\,\eta^L/(1-\eta)+T H^L/(1-h),
 \label{eq:st-strip}
\end{equation}
where $\eta=10\sqrt r$, $h=72r^{1/8}$ and $H=2h$.
For a fixed strip fraction $0<\ell\le1$, take $L=\lfloor\ell n\rfloor$. If $\log(nT)=o(n)$, this gives exponential suppression with $\Theta(nT)$ traffic. Taking $L=\lceil A\log(nT)\rceil\le n$ for sufficiently large $A$ gives vanishing risk in $O(T\log(nT))$ bits.

Conversely, let the independent data flips have fixed rate $0<p<1/2$. Put $\gamma=1-2p$, $K=\max\{2,\lceil1/(2p)\rceil\}$ and $D_p=\gamma\ln[(1-p)/p]$. For one final parity, any one-way $b$-bit encoder acting jointly on all rounds, with shared randomness and coverage $c\ge\alpha>0$, obeys
\[
 c(1-2R)\ln\frac{1-R}{R}\le D_p+
 \frac{K-1+K\gamma^2}{1-\gamma^2}\,\frac{b\ln2}{T}.
\]
Thus $R\le e^{-\kappa n}$ at fixed $p,\alpha,\kappa>0$ requires $\Omega(nT)$ bits. Together with Eq.~\eqref{eq:st-strip}, the minimum budget for some positive exponent is $\Theta(nT)$ when $0<p\le r\le2^{-72}$ is fixed and $\ln(nT)=o(n)$. At $T=n$ the budget is quadratic and the raw syndrome volume is cubic. For independent cycles with separate irrevocable decisions, the prescribed spatial budgets add at common coverage and target exponent.

Reflecting one hidden row gives the one-way bound (Appendix~\ref{app:strow}). Equation~\eqref{eq:interactive5} gives the same order with feedback.

For $2k$ separated Bell interfaces in one ideal round even one parity costs $\Theta(kn)$ bits at weak noise (Appendix~\ref{si:parallelbands}). In a network of $m$ modules with at most $C$ contact incidences per round, $O(TC+m)$ originating bits specify the closure problem. Forwarding costs depend on the network (Corollary~\hyperlink{corollary-2}{2}).

\subsection{Which faults set the leading cost?}
For $\lambda=\ln(T/\varepsilon)=o(n)$ and $T\to\infty$, consider $b^*/(T\lambda)$ at $0.10\%$ local noise and $1\%$ on both links. The asymptotic lower and upper bounds are $0.0003301972$ and $0.917929$ for depolarizing links, and $0.0008737198$ and $2.450450$ for worst-case Pauli links. The lower bounds allow interaction. Polynomial-time compression of contact differences achieves the upper bounds with one message (Appendix~\ref{sc:fixed}). The exact coefficient and critical storage duration remain open (Appendix~\ref{sc:signs}).

\paragraph*{Ideal local operations.}
Removing local faults eliminates the hidden flips in interior rows. At $1\%$ depolarization on both link types, one unrestricted bit suffices where exactly two raw parities are needed for $1\%$ risk (Table~\ref{tab:map}, Appendix~\ref{sc:rawcost}). Whether the orders separate as duration grows remains open in this model.

Suppose only Bell links for split $X$ checks suffer independent target flips of probability $0<q<1/2$. Each flip has the measurement signature of a central-row data flip. For a fair hidden input, fixed minimum coverage $0<\alpha\le1$, $0<\varepsilon\le\varepsilon_0<1/2$ and $\lambda=\ln(T/\varepsilon)=o(n)$, the optimal interactive budget satisfies
\[
 \lim_{T\to\infty}\frac{b_{\rm int}^*}{T\lambda}
 =\coef(q)=\frac{4q^2(1-q)^2}{(1-2q)^2\ln 2}.
\]
A public projection protocol requests extra evidence on weak rows. With only a forward message, $4\coef(q)$ is an upper bound (Appendix~\ref{sc:sharp}). Depolarization at rate $l_X$ on these links gives the same interactive coefficient at $q=8l_X/15$. The modules can simulate the correlated phase record locally from a second noisy observation of the same sign (Appendix~\ref{sc:physical}).

At $l_X=1\%$, $\coef(2/375)=0.000165921181\ldots$. If A sends only parities of its raw record, even a receiver choosing each query adaptively needs at least $3.89$ times the optimal leading budget. For one-way messages the factor is at least $1.94$ at fixed positive coverage and $4.80$ at full coverage. A strict advantage persists with sufficiently weak additional noise for interactive protocols and, at full coverage, for one-way protocols (Appendices~\ref{sc:continuity} and~\ref{sc:affine}).

This weak additional noise limit differs from the proportional scaling in Section~\ref{sec:time}, which takes the size limit at each fixed positive $\sigma$ (Appendix~\ref{sc:scaling}).

\subsection{Other codes and cuts}
A planar seam is unnecessary for the lower bound on nonlinear work. For one cut and observable in a positive-rate hypergraph product code family, $d=\Theta(\sqrt{N})$ on $N$ qubits. With ideal operations and sufficiently weak independent final readout errors, a constant message suffices at fixed target risk. At bounded communication each module needs $\Omega(d\ln d)$ AND evaluations. Restricting A to adaptive parities costs $\Omega(d\ln d)$ bits from A (Appendix~\ref{sc:hgp}).

\paragraph*{A rotated surface code.}
With independently masked detector shares, an odd rotated patch has the same two orders of total communication for the classical $Z$ frame. Appendix~\ref{sc:rotatedcaps} gives five sufficient noise ranges, including uniform $0.020\%$ or $0.016\%$ locally with $0.080\%$ on crossing CNOTs. These rates concern physical gates across a virtual cut. The higher-noise simulations use a different decoder.

Appendix~\ref{app:contract} studies earlier deadlines in lattice surgery, cut orientation, and the information carried by the opposite check basis in bicycle circuits and correlated noise.

\section{Methods}\label{sec:methods}
\paragraph{Records and protocols.}
At the deadline, A and B hold records $Y_A$ and $Y_B$. A one-way encoder uses $Y_A$ and independent randomness to select among at most $2^b$ messages. B uses its record, the message and available randomness to estimate the frame or abstain. The joint benchmark sees both records at the same deadline.

With feedback, preceding bits determine who speaks next. Each bit can depend on the speaker's record, earlier bits and independent coins. Fixing all coins partitions the input pairs into rectangles, one per transcript~\cite{yao}. Within a rectangle B's decision may still depend on $Y_B$. The Bell pairs measure shared checks. The rectangle argument applies to the subsequent classical exchange and need not extend to quantum messages or adaptive measurements of additional shared entanglement (Appendix~\ref{si:rect}).

\paragraph{Selection at fixed coverage.}

Let $e$ be the probability of accepting and erring. To minimize $R=e/c$, choose the more probable sign and rank records by the smaller of the two posterior probabilities. Accept the lowest values first, randomizing at the final tie~\cite{franc}. Independent thinning can reduce $c$ to $\alpha$ at the same risk.

Only B needs the answer, a choice of terminal relevant to network functional compression~\cite{network}. Related formulations bound distributed computation~\cite{xu} and hypothesis testing~\cite{pensia,kazemi}, encode side information at a helper~\cite{ak} or trade rate for distortion in reconstructing observed or latent sources~\cite{gastpar,tangyang}.

\paragraph{Communication, work and delay.}
Raw parities may combine both bases and all available times. We split the transcript between the last ancilla round and destructive readout, charging signalling and overflow to their respective stages. To resolve matching ties, every reconstruction subproblem preserves A's global edge order (Appendix~\ref{sc:late}).

The nonlinear lower bounds charge only two-input AND gates, including those needed for private control. The parallel construction counts all two-input gates, including XORs and control (Appendix~\ref{sc:clock}). In Sec.~\ref{sec:delay}, bits sent in one cycle arrive in the next. Copies, storage and fixed wiring are free. Circuits may depend on distance and link capacity.

\paragraph{Patch geometry and corrections.}
The unrotated Calderbank--Shor--Steane (CSS) patch of width $L$ and height $m$ has $m$ rows of $L-1$ check vertices, $L$ horizontal edges per row and vertical edges between adjacent rows. Each horizontal endpoint on a rough boundary has its own terminal. The $Lm+(L-1)(m-1)$ data qubits occupy edges. Relative paths between rough boundaries have minimum length $L$ and their duals have minimum length $m$. On the odd square $L=m=n$, both distances equal $n$ and each check has weight at most four.

For ideal $Z$ checks the syndrome is the interior boundary of the bit-flip edges. The target parity lies on the leftmost horizontal edges. Each half-strip matches its interior defects with the rough terminals and seam contacts free (Appendix~\ref{app:area}). Each split check uses a fresh uniform mask. B combines the frame contributions modulo two. A width fraction $L/n$ specifies geometry. The rate counts transmitted bits per boundary site and depends on the encoding.

Other interfaces distribute checks across connected patches or networked low-density parity-check codes~\cite{strikis,berthusen,higgott,shaw}, including bivariate bicycle memories~\cite{bravyi,yoder,chandra}. Hierarchical surface codes assign a patch to each module~\cite{li}. Intermodule operations can also use transversal gates or logical Bell pairs~\cite{stack,sunami}.

\paragraph{Single-round calculations.}
For small alphabets we enumerate all inequivalent partitions of A's words into message cells. Exact joint masses of label and receiver record give each cell's contribution to coverage and accepted error. Supporting lines in these two coordinates bound randomized encoders and decisions (Appendix~\ref{app:finite}).

On the comb, integer dynamic programming groups words by joint counts of rung and path parities and gives exact posterior risks. B indexes its word or complement by weight and combinatorial rank, reserving two reply bits. If the index fits, A ranks the joint posterior. Otherwise B ranks its own. Both use the same threshold and rational thinning at the final tie. These finite encoders test a correlated alternative~\cite{watanabe}. Equation~\eqref{eq:reg} optimizes over all block lengths.

For planar Pauli noise, global matching sees the whole syndrome. Within each condition we compare all budgets on the same labelled blocks. For flagged erasures a C++17 routine tracks connectivity. On small patches we varied the Bell masks and compared direct enumeration with B's posterior from the transmitted bits, local flags and syndrome. At larger sizes we apply Eq.~\eqref{eq:erasure-risk} to the observed crossing frequency and both endpoints of its Wilson interval. The upper risk limit is zero if the upper crossing limit lies within the rejection allowance.

In Appendix~\ref{app:pf}, Fourier characters organize the parity bounds~\cite{dewolf}. Planar spin correlations~\cite{ising} give a polylogarithmic packet under rectangular Bayes decay. The appendix derives the elementary range directly. Only its two extended ranges use Tomar's preprint~\cite{tomar}. Information percolation and subcritical bond decay yield the high-noise exclusion~\cite{info1,info2,bonds,sharp}. Statistical-mechanical mappings also apply to correlated Pauli noise~\cite{chubb}.

\paragraph{Circuit simulation.}
The check schedule determines how a fault propagates~\cite{mcewen}. In rotated Stim memories~\cite{stim}, we sampled correlated detector outcomes from preparation, gate and readout faults. PyMatching used graphlike marginal weights~\cite{matching}. Across the cut we multiplied two-qubit depolarization by $1$, $2$ or $5$ (Table~\ref{tab:cirt}). Grouping isolated faults by message and receiver record reveals ambiguities whenever a group contains opposite logical labels.

In the unrotated circuit, each round begins with one independent idle fault location per data qubit. We extract $X$ faces before $Z$ stars with a fresh Bell pair per split check. Successive parity differences include the final noisy data word. Propagating Pauli faults on 40 local templates gives the same labelled $Z$ graph as the undecomposed Stim detector error model. Among parallel unit-weight edges to free terminals the strip keeps the lexicographically first geometric representative (Appendix~\ref{app:clifford}). On \ev{certShots} common blocks we compared unit-weight strip and global matching with global matching using exact detector-model weights (Table~\ref{tab:cert}).

\paragraph{Widths and duration.}
Queries can depend on earlier answers and messages. The count $Q_{L,W}$ excludes detector generation. The spatial lower bound allows every raw measurement inside the strip.

Four independently seeded studies used $0.10\%$ local noise, $1\%$ depolarization on both link types and full coverage. We compared $W=L$ with $W=n$ over 25 conditions, varied $W$ at fixed $L$, sampled intermediate durations and tested predictions at 96 and 128 rounds on \ev{lateBlocks} further blocks (Appendix~\ref{app:data}).

The two prespecified width rules use $g=1.001$ and $h_0=2.2022$. The narrower rule takes $W_0=\max\{L,\lceil\ln(ng^L)/\ln h_0\rceil\}$. The comparison over 25 conditions uses $W_+=\min\{n,L+\lceil\ln n/\ln h_0\rceil\}$. Both attain the same asymptotic orders. A minimum is resolved when the upper risk limit qualifies and every smaller packet in the tested family is excluded.

For the one-plane window we paired widths on 400,000 blocks and replayed a subset for delivery (Appendices~\ref{sc:pairedwindow} and~\ref{sc:linkbench}). On 200,000 independent blocks, a second strip exposed to disjoint faults bounded the window error without using the stored bit. Aligning the two parities and reporting the reference cost 642 extra bits per block (Appendix~\ref{sc:checkwindow}, Fig.~\ref{fig:calibration}).

\paragraph{Experimental records.}
We fixed the Willow decoder of Sec.~\ref{sec:willow} in simulation and used the published prior without retuning. For Kunlun we applied the original leakage filter, reconstructed syndrome differences and logical words, and compared check matrices and belief-propagation counts with the published reconstruction. A word fails if any component is wrong. On IBM, several chains can share a shot, each with its own logical outcome. Bell masks in all virtual partitions are independent of physical outcomes.

\paragraph{Alternative contacts.}
A recomputes its contacts in the opposite frame and reports the index of a single change. Two reserved values signal zero or multiple changes. With multiple changes B retains its original decision. Otherwise it compares compatible sector costs after adding the quantized penalty, keeping the original decision on ties. The full alternative sends the entire second vector. At equal coverage the fraction of the gap closed is $(R_{\rm contacts}-R_{\rm alt})/(R_{\rm contacts}-R_{\rm Global})$.

The confidence-only control keeps the decision and caps the ranking score by A's margin. We used the existing Willow acquisitions and \ev{newStim} independent Stim blocks at two noise rates (Tables~\ref{tab:softwill} and~\ref{tab:softstim}). At equal cost we compared an alternative contact and a four-bit penalty with an 11- or 12-bit margin. Logistic regression combined the margins from A and B. We evaluated on the last $60\%$ in file order and refitted in each bootstrap replicate (Fig.~\ref{fig:hw}c,d, Appendix~\ref{sc:equalbits}).

\paragraph{Neutral-atom loss.} The records~\cite{bluvstein,bluvsteindata} report zero, one or loss. We first map loss to zero. The flagged decoder allows either value at the lost measurement using the published circuit noise parameters. Loss time and subsequent propagation are unobserved. We cut along $x$ for the $X$ memory and $y$ for $Z$, relative to the logical representative. Global matching minimizes over completions in both sectors. A hypergraph control keeps Pauli hyperedges and uses belief propagation followed by ordered-statistics decoding with an output syndrome check.

At distance five the 24-bit packet contains masked contacts and a frame bit. We compared the same shots with and without local flags at each module. A third decoder appends 24 interface flags to the locally informed packet, leaving its original bits unchanged.

The flagged half-strip, vote and zero-bit controls use only B's loss information. Cutting $d=5,Z$ along $x$ instead gave full-coverage errors of $\ev{wrongbare}\%$ without flags and $\ev{wrongflagged}\%$ with flags (Table~\ref{tab:atoms}).

For four rounds the equivalent per-round error $\epsilon_d=[1-(1-2R_d)^{1/4}]/2$ reproduces the block error under four independent rounds with the same flip probability. We report $\Lambda=\epsilon_3/\epsilon_5$. The records do not identify the failure time. We pool distance-three quadrants by basis, resample within files and combine independent replicates across distances. Within a distance all methods share the resampled rows, including the shortened last block. We use \ev{replicatesNew} replicates for pointwise percentile intervals.

\paragraph{Uncertainty and timing.} Simulated risks use pointwise Wilson intervals. Width and duration comparisons also use simultaneous Clopper--Pearson intervals and paired exact tests (Appendix~\ref{app:data}). Intervals on quota-ranked subsets are descriptive.

Hardware intervals use a paired block bootstrap conditional on the acquisitions. Methods share resampled blocks but rerank shots separately with label-independent tie priorities. Equal coverage can therefore select different shots. Willow blocks follow file order because timestamps are unavailable. IBM resampling uses circular blocks within preparations, keeping chains from each shot together (Appendix~\ref{app:data}).

Outside the emulated links (Fig.~\ref{fig:fixedpacket}b and Table~\ref{tab:linkbench}), timings start with records available and exclude transport, sample generation and offline quota sorting.

\section*{Data and code availability}
The experimental records are public for Willow~\cite{willow,willowdata}, Kunlun~\cite{kunlun}, IBM~\cite{stein,ibmdata} and the neutral-atom surface-code memories~\cite{bluvstein,bluvsteindata}. The last dataset is licensed under CC BY 4.0. 

\ifupdatedarchive The code and derived data are available on Zenodo~\cite{paper3archive} (version~1.4.0, \mbox{\archiveDOI}) and in the \mbox{\archiveCode}.\else The software is available at \mbox{\archiveDOI} and in the \mbox{\archiveCode}.\fi\ Appendix~\ref{app:data} gives \hyperref[guide:software]{commands and output files} for all 15 numerical plots in \texttt{Supplementary\_Software\_1.zip}. The schematics are in the \LaTeX{} source.

\section*{Acknowledgements}
To my parents, Luigi Stefano Scavino Montero and Isabel Betzabe Alfaro Ninahuanca, thank you for taking care of me and for always letting me dream. You believed in this project and gave me the financial support I needed to see it through. I see how hard you work every day, and I hope you can recognize in these pages a little of your own effort and of everything you have taught me.

To my sister, Luciana Franceska Scavino Alfaro, my companion through it all, thank you for understanding me as no one else does. I admire you deeply. It feels right to thank you here, in a paper about communication. With you, a few words are often enough to make me feel understood. I know how much that means to me and to so many others.

I am grateful to the people and institutions that make scientific publications and data openly available. I thank the Google team for sharing the Willow surface-code memory records at distances three, five, and seven~\cite{willow,willowdata}, Ke Wang and colleagues for sharing their measurements of the $[[18,4,4]]$ and $[[18,6,3]]$ codes on Kunlun~\cite{kunlun}, and Samuel Stein for releasing the repetition-code records from \texttt{ibm\_fez}~\cite{ibmdata}. I also thank Dolev Bluvstein, Alexandra A. Geim and colleagues for sharing the neutral-atom surface-code records under CC BY 4.0~\cite{bluvsteindata}. These records enabled paired comparisons.

\section*{Funding}
This research was supported by private family funding. No institutional or commercial funding was received.
\section*{Author contributions}
The author designed the study, proved the mathematical results, developed the software, analysed the data and wrote the manuscript.
\section*{Competing interests}
The author declares no competing interests.
\section*{Use of artificial intelligence}
I used OpenAI Codex to assist with literature review, manuscript preparation, mathematical derivations and verification (Appendix~\ref{app:clifford}), and computational work involving simulations, data analysis and figure preparation. I verified the sources, derivations and results and take full responsibility for this work.

\clearpage
\onecolumngrid
\phantomsection\label{guide:proofs}
\section*{A guide to the derivations}
For the noisy circuit, start with Theorem~\hyperlink{theorem-9}{9} in Appendix~\ref{app:clifford}. Follow the rows below to trace the argument from a classical correction bit to \hyperlink{qubit-crossing}{recovery of a qubit}.

\medskip
\noindent\textbf{From an error path to a decision}
\par\medskip
\noindent\begin{tabular*}{\linewidth}{@{\extracolsep{\fill}}>{\raggedright\arraybackslash}p{.365\linewidth}>{\raggedright\arraybackslash}p{.515\linewidth}r@{}}
\toprule
Question & Main step & Page\\ \midrule
How do the corrections join? & Project unmatched endpoints onto the seam and close the remaining paths. & \pageref{app:area}\\\addlinespace[4pt]
How do circuit faults create paths? & Propagate a fault through the check schedule to its detectors. & \pageref{sc:geom}\\\addlinespace[4pt]
Why can $W$ exceed $L$? & Separate paths starting on the seam from those starting in any row. & \pageref{sc:count}\\\addlinespace[4pt]
What do 193 bits guarantee? & Bound the mean over random projections, then analyse a fixed matrix separately. & \pageref{sc:fractions}, \pageref{sc:fixedpacket}\\\addlinespace[4pt]
What limits even interactive decoding? & Reduce one final decision to the product of hidden signs, one per round. & \pageref{sc:signs}\\\addlinespace[4pt]
Why inspect so many values? & Each row can hide a flip behind one unqueried detector. & \pageref{sc:access}\\\addlinespace[4pt]
Why process locally? & Bound the ambiguity left by raw parities. Replace each AND gate by one extra bit. & \pageref{sc:rawcost}, \pageref{sc:work}\\\addlinespace[4pt]
What must wait for readout? & Identify changes to earlier corrections that can reach the final plane. & \pageref{sc:late}\\\addlinespace[4pt]
When does link speed set the delay? & Compare the cost of moving late bits with the depth of the parallel decoder. & \pageref{sc:clock}\\\addlinespace[4pt]
Can B retain a qubit? & Recover the phase locally. Reduce the lower bound to a hidden-bit test. & \pageref{sc:keepqubit}\\\addlinespace[4pt]
What changes on a rotated patch? & Map detectors to a matching graph and count fault signatures. & \pageref{sc:rotated}\\\addlinespace[4pt]
How do finite protocols compare? & Check lossless compression, accuracy and delivery on matched records. & \pageref{sc:bench31}\\\addlinespace[4pt]
Which bits can Willow omit? & Remove contacts that cannot affect the relative costs of the two logical choices. & \pageref{sc:willowwindow}\\
\bottomrule
\end{tabular*}

\bigskip
\noindent\textbf{Quantities to keep separate}\par\medskip
\noindent\begin{tabular*}{\linewidth}{@{\extracolsep{\fill}}>{\raggedright\arraybackslash}p{.19\linewidth}>{\raggedright\arraybackslash}p{.76\linewidth}@{}}
\toprule
$n,\ T$ & Code distance and number of noisy check rounds. The final data measurement supplies an additional detector plane.\\\addlinespace[4pt]
$W,\ L$ & Width inspected locally and width used to close the correction. A direct report sends $L-1$ contacts per plane.\\\addlinespace[4pt]
$Q,\ b$ & Recorded values queried per module and classical bits sent across the cut, counting both directions.\\\addlinespace[4pt]
$R,\ c,\ \varepsilon$ & Error among accepted blocks, fraction accepted and target error. A change of decision compares two decoders even if the correct answer is unknown.\\\addlinespace[4pt]
$u,\ D$ & Bits per cycle and cycles from readout to decision, with earlier work complete in the parallel model.\\
\bottomrule
\end{tabular*}

\bigskip
\noindent\textbf{Changing the physical assumptions.}
For ideal checks, Appendices~\ref{app:area} and~\ref{app:pf} give the spatial bounds. Appendix~\ref{app:comb} treats erasures and communication direction. Appendices~\ref{app:contract} and~\ref{app:st} vary deadlines, geometry and the number of modules. Appendix~\ref{app:interact} isolates the effect of feedback. Appendix~\ref{app:data} compares protocols on simulated and recorded data. The \hyperref[guide:software]{reproduction guide} starts on page~\pageref{guide:software}.
\clearpage
\twocolumngrid

\appendix
\section{Area law and alternating ownership}\label{app:area}
\subsection{Sewing minimum-weight chains}
The strip packet of Theorem~\hyperlink{theorem-1}{1} specifies where the two local corrections must meet. Let $S$ be the middle horizontal row and $a$ the vector of seam shares held by A. Each half $i$ chooses a smallest Hamming-weight chain $C_i$ with its interior boundary, leaving the rough edges and all contacts free. Contraction of the free terminals and pairing of odd vertices by shortest paths computes such a chain. Conversely, the odd vertices of any feasible chain can be paired along its own edges, so the shortest-path pairing costs no more than the chain. Ties are public. A transmits the left parity of $C_A$ and $a\xor\partial_SC_A$, its masked contact incidences on $S$. B adds its Bell shares and $\partial_SC_B$, obtaining the boundary needed on $S$. The two chains on $S$ with this boundary are complements. B picks the lighter one and adds the three left parities. For alternating ownership replace each absent share by zero. The XOR still gives the true check. The construction is syndrome-feasible on every input.

Project every horizontal edge down its column onto $S$ and every vertical edge to zero, adding modulo two. The map $\pi$ preserves left parity. Telescoping shows that $\pi(X\xor C_A\xor C_B)$ has precisely the residual boundary B must close. A weight below $L/2$ therefore suffices to decide correctly. In particular a physical pattern of weight below $L/4$ always succeeds, since the true half-patterns compete in the two local minimizations. At fixed noise, counting projected paths gives a bound exponential in width with an explicit height prefactor, following the path-counting argument for topological memory~\cite{dennis}.

Write $\theta=2\sqrt{p(1-p)}$ and $\eta=3\theta$. Choose $a>0$ with $v=\eta e^a<1$ and put $g=\theta v/(1-v)$. If the seam flip rate is $p_s$ ($p_s=p$ in Theorem~\hyperlink{theorem-1}{1}), set $H=(1+g)^2(1-p_s+p_s e^a)e^{-a/2}$. The strip failure probability satisfies
\begin{equation}
 R_{\rm F}\le 2n\eta^L/(1-\eta)+H^L\qquad(v<1,\ H<1).
 \label{eq:bound}
\end{equation}
Decompose each half residual into edge-disjoint simple paths between free terminals and cycles, by pairing even incidences and removing loops. Flipping a path in the candidate correction preserves its interior syndrome. Minimality therefore requires at least half the path edges to be true errors. For a specified path of length $j$ the Chernoff bound is $\theta^j$, multiplicative for edge-disjoint witnesses. Same-side rough-to-rough paths and cycles project to zero. A crossing between rough sides has length at least $L$ and at most $2n\,3^{j-1}$ choices over the halves, since the first edge is forced. This gives the first term.

Assign each remaining contributing path to one of its interface endpoints. Each contact has degree one in its half. Its first edge is vertical, so its projection has weight at most $j-1$ and $j\ge2$. For one root the sum of weighted witness probabilities is at most $\sum_{j\ge2}3^{j-1}\theta^j e^{a(j-1)}=g$. If projected weight reaches $L/2$, the total displacement before cancellation plus the number of seam faults reaches $L/2$. We apply the exponential Markov bound to this sum.
For each disjoint collection of witness paths, independence bounds its contribution by a product of individual witness probabilities. Summing over all root choices enlarges this bound, with a factor $1+g$ for each of the $2(L-1)$ possible roots. Each of the $L$ independent seam edges contributes $1-p_s+p_s e^a$. Multiplying by the Markov factor $e^{-aL/2}$ gives at most $H^L$, the second term of Eq.~\eqref{eq:bound}. For $p_s=p=1/1000$ choose $a=\log2$, giving $\eta<0.192$ and $H<0.77$. Taking $\kappa_0(p)=\min(-\log\eta,-\log H)$ for an admissible $a$ and setting $L=\lfloor\rho n\rfloor$ proves achievability.

\subsection{A lower bound from one hidden row}\label{app:bellrow}
Reveal the off-row faults and all phase components. Full support supplies $\epsilon>0$ such that each conditional row flip probability lies between $\epsilon$ and $1-\epsilon$. Write $X_i$ for the row flips from left to right and $z=X_0$ for the leftmost flip. The target equals $z$ up to the revealed exterior parity. After exterior subtraction the XOR of the two shares at check $i$ is $X_{i-1}\xor X_i$. Each module takes prefix XORs of its shares. A obtains independent uniform bits $U_i$, while B obtains $V_i=U_i\xor z\xor X_i$ by cancellation of the intermediate flips. Given the pivot and revealed data, the pairs are independent with uniform marginals and absolute correlation at most $r=1-2\epsilon$.

For a single pair, nonnegative $f,g$ of mean one satisfy $\mathbb E f^K g^K\ge1$, with $K=\max(2,\lceil1/(2\epsilon)\rceil)$. Write the two values of $f$ as $1\pm x$. Denote the half-sum and half-difference of their $K$th powers by $A_0,A_1$. Define $B_0,B_1$ for $g$. The binomial formula and Bernoulli's inequality yield
\[
 A_0^2-r A_1^2=(1-r)A_0^2+r(1-x^2)^K\ge1
\]
since $A_0\ge1+K(K-1)x^2/2$ and $K(1-r)\ge1$. The same holds for $B$. Squaring gives $A_0B_0-r|A_1B_1|\ge1$ by the reverse two-coordinate Cauchy inequality. By homogeneity, apply the one-site bound to sections and iterate on their marginal means. Under either pivot $z$, for nonnegative $f,g$ on the row and uniform marginal $\mu$ this gives
\[
 \mathbb E_z[f(U)g(V)]\ge
 \left(\int f^{1/K}\,d\mu\int g^{1/K}\,d\mu\right)^K .
\]
This is the reverse Bonami--Beckner inequality on the product row (see Mossel \emph{et al.}~\cite{mossel}). Taking indicators yields $P_z(C\times D)\ge[\mu(C)\mu(D)]^K$.

If $e\le\alpha/2$, there is a fixing of the coins and exterior with correct mass at least $\alpha/4$ and error at most $8e/\alpha$ since the first event has probability at least $\alpha/4$, and Markov bounds the complement of the second by $\alpha/8$. One orientation contributes correct mass at least $\alpha/8$. It includes a message rectangle of conditional mass at least $(\alpha/8)2^{-b}$. Both marginal measures exceed that number. Under the opposite pivot the rectangle still produces the same decision and its mass is bounded below by the rectangle inequality. The opposite prior is at least $\epsilon$. Undoing the fixing gives
\begin{equation}
 R\ge e\ge\epsilon(\alpha/8)^{2K+1}2^{-2Kb}.
 \label{eq:bell-floor}
\end{equation}
The same floor holds when $e>\alpha/2$. At $b=\lfloor\rho n\rfloor$, taking logarithms gives the exponent bound $E\le2K\ln(2)\rho$ in Theorem~\hyperlink{theorem-1}{1}.

\subsection{Independent strip votes at a diverging budget}\label{app:votes}
Equation~\eqref{eq:bell-floor} gives a positive risk floor on any bounded subsequence of budgets. For a diverging budget, A uses each bit for a vote on a separate strip. The construction below makes their errors independent even though each vote uses a prefix from the same physical left edge.

Set $\eta=3\theta$ and choose $0<c_0<|\log\eta|/2$. Use $k=\min\{b(n),\lfloor c_0 n/\log n\rfloor\}$ strips of width $\Delta=\lfloor n/k\rfloor$ for sufficiently large $n$. Then $k\to\infty$ and $n\eta^{\Delta/2}\to0$. Use successive disjoint blocks of horizontal data columns, keeping vertical edges only at checks strictly between the two sides of each strip. The leftover columns are unused for local matching. In each half-strip find a minimum-Hamming-weight chain for its interior checks with side terminals and seam contacts free. Fix all ties locally. At a central column $j$, the two estimated horizontal parities are $\hat X_j,\hat Y_j$. Let $P_A(j)$ be the XOR before $j$ of A's column sums of interior checks and its Bell shares. Define $P_B(j)$ likewise (both prefixes run from the physical left edge). A sends $\hat X_j\xor P_A(j)$ and B adds $\hat Y_j\xor P_B(j)$. Summing the full checks before $j$ cancels every internal edge twice. Thus $\Lambda\xor P_A(j)\xor P_B(j)=X_j\xor Y_j\xor S_j$, with $S_j$ the seam-edge error. The vote error is exactly
\[
 Z_j=(\hat X_j\xor X_j)\xor(\hat Y_j\xor Y_j)\xor S_j .
\]
The prefix terms and Bell masks cancel in $Z_j$. Each vote error therefore depends only on faults in its own strip, and site independence makes the $k$ vote errors independent.

In a half-strip residual, cycles and paths returning to the same rough side cross the central column cut evenly. A side-to-side crossing has length at least $\Delta$ and probability at most $n\eta^\Delta/(1-\eta)$ by the minimum-weight path argument above. Every other path contributing odd parity has a seam endpoint. Number the contacts on either side of the central edge by $d=0,1,\ldots$ from its nearest endpoint. A path from such a contact crossing that column needs its forced vertical first step and at least $d+1$ horizontal steps. There are at most two roots at each $d$. Their total witness probability is bounded by
\[
 2\sum_{d\ge0}\sum_{\ell\ge d+2}3^{\ell-1}\theta^\ell
 =\frac{6\theta^2}{(1-\eta)^2}.
\]
A union bound over the two halves and the seam edge gives $\Pr(Z_j=1)\le q_0+2n\eta^\Delta/(1-\eta)$ with $q_0$ as in Theorem~\hyperlink{theorem-3}{3}. For any $q_0<q_*<1/2$ all strips obey this bound with right side at most $q_*$ for large $n$. Hoeffding's inequality bounds majority error, including ties, by $\exp[-2k(1/2-q_*)^2]$. At $p=1/300$, $4p(1-p)<(3/25)^2$ gives $q_0<2041/4800<1/2$. Monotonicity on this low-noise interval covers all smaller positive $p$.

\subsection{Alternating ownership and the hidden row}\label{app:altrow}
Let $n=2M+1$ and reveal all off-row faults and all phase components. Up to a known offset, the target is the first row bit $z=x_0$. Under a fixed i.i.d.\ full-support Pauli law the row bits remain independent, with flip probabilities in $[\epsilon,1-\epsilon]$. We may take $\epsilon=\min_{i,j\in\{0,1\}}\Pr(X=i\mid Z=j)>0$ for the bit and phase components $(X,Z)$.

For $1\le j\le M$, A sees $x_{2j-2}\xor x_{2j-1}$ and B sees $x_{2j-1}\xor x_{2j}$. Taking prefix parities on each side is invertible. With $W_j=x_1\xor\cdots\xor x_j$, the new records are
\[
  (W_1,W_3,\ldots,W_{2M-1})\xor z\mathbf1
  \quad\text{and}\quad (W_2,W_4,\ldots,W_{2M}).
\]
Changing the pivot $z$ complements the odd record. Its marginal can depend on $z$ because the path starts at $W_0=0$. Replacing this start by a fair bit restores reversal symmetry at a cost independent of the row length.

\paragraph*{Fixed noise and growing size.} Section~\ref{app:altfloor} uses this symmetry to prove that for $B=2^{b+1}$ and some $K=K(\epsilon)\ge1$, both protocol classes satisfy
\begin{equation}
 R_d^*(n,\alpha,b)\ge
 \min\left\{\tfrac12,\ 2\epsilon^2 B
     \left(\frac{\alpha}{4(1-\epsilon)B}\right)^{2K}\right\}.
 \label{eq:alt-floor}
\end{equation}
Thus $-\ln R_d^*\le(2K-1)b\ln 2+O_{\alpha,\epsilon}(1)$. This gives zero exponent for $b=o(n)$ and $E_{{\rm alt},d}(p,\rho;\alpha)\le(2K-1)\rho\ln 2$, proving the right limit in Theorem~\hyperlink{theorem-2}{2}. On any bounded subsequence of budgets, risk stays bounded away from zero as required by Theorem~\hyperlink{theorem-3}{3}. For achievability, each owner masks its check with a fresh fair public bit and the other module uses that bit as its share. This reproduces the Bell records for both the strip and vote protocols.

\paragraph*{Small noise at fixed size.} The constant in Eq.~\eqref{eq:alt-floor} depends on the noise law. Section~\ref{si:intspace} proves the separate power law in Theorem~\hyperlink{theorem-2}{2} by comparing individual error patterns at full coverage.

\subsection{A uniform floor for alternating ownership}\label{app:altfloor}
\subsubsection*{The path inequality}

Let $\sigma_1,\ldots,\sigma_N\in\{-1,1\}$ form a chain with a fair initial spin and kernels $P_j(y\mid x)=(1+r_jxy)/2$, $|r_j|\le r<1$. Simultaneous sign reversal preserves the law. Denote the odd and even records by $U,V$. A pair $(X,Y)$ satisfies $\mathrm{RH}(s)$, $0<s\le1$, if all nonnegative $f,g$ obey
\[
  \mathbb E[f(X)g(Y)]\ \ge\
  (\mathbb E f(X)^s)^{1/s}(\mathbb E g(Y)^s)^{1/s}.
\]
A smaller exponent weakens the bound by monotonicity of power means.

Define
\[
\begin{gathered}
 d(r)=\left(\frac{1-r}{1+r}\right)^{12},\quad
 h(r)=1-\sqrt{1-d(r)},\\
 S(r)=\prod_{j=0}^{\infty}h\bigl(r^{3^j}\bigr)^2 .
\end{gathered}
\]
We prove that $S(r)>0$ and $(U,V)$ satisfies $\mathrm{RH}(S(r))$ uniformly in $N$. Taking indicators, two events of marginal mass at least $\delta$ then have joint probability at least $\delta^{2/S(r)}$.

\paragraph*{Local mixing on a finite block.}

Suppose a finite pair has input law $\mu$, output law $\nu$, and conditional kernel $P(y\mid x)\ge d\,\nu(y)$ everywhere on their supports, $0<d<1$. Set $J(y\mid x)=[P(y\mid x)-d\nu(y)]/(1-d)$. This is a stochastic kernel with $\mu J=\nu$. Let $T_t=(1-d)I+d\,\mathbb E_\mu$, i.e. $t=-\ln(1-d)$ for the simple refresh generator $I-\mathbb E_\mu$. Then $P=T_tJ$. Mossel, Oleszkiewicz and Sen~\cite{mos2013}, Corollaries 1.9 and 6.4, give $\mathbb E_\mu[f T_t k]\ge\|f\|_s\|k\|_s$ for $t\ge-2\ln(1-s)$ on a finite space. At $s=1-\sqrt{1-d}$ this is equality in the \emph{time condition}. Apply it with $k=Jg$. Concavity of $z^s$ gives $(Jg)^s\ge J(g^s)$ pointwise, hence $\|Jg\|_{s,\mu}\ge\|g\|_{s,\nu}$. This proves the asserted two-function inequality. The input and output alphabets can differ. If $d=1$ the pair is independent and $s=1$ works. Zero-valued functions are included by continuity.

Consider a path interval with any fixed or free ends and at most six transitions touching its free sites. With respect to independent fair free spins, its unnormalized weight (up to a constant) is a product of factors $1+r_jxy$. Its largest-to-smallest ratio is at most $D=((1+r)/(1-r))^6$. Divide the free sites into two disjoint groups $X,Y$, optionally discarding others. Averaging the positive weights over discarded spins preserves this ratio. The conditional density of $Y$ given $X$, relative to its fair product reference, lies between $D^{-1}$ and $D$ because the normalizing average lies between the same minimum and maximum weights. The unconditional density of $Y$ obeys the same bounds. Thus $P(Y=y\mid X=x)\ge D^{-2}P(Y=y)$, giving exactly $d(r)$ above. This includes empty groups.

Given the separating spins, disjoint intervals are independent. To extend $\mathrm{RH}(s)$ to their product, condition on all but the last pair, apply the inequality to the sections of $f,g$ and use induction on their conditional $s$-means. Independence identifies the final $s$-moments with the original marginal moments.

\paragraph*{Integrating out a set of separating spins.}

Let $H$ be a function of $X$. Suppose $(X,Y)\mid H$ satisfies $\mathrm{RH}(s)$ for every supported $H$ and the marginal pair $(H,Y)$ satisfies $\mathrm{RH}(t)$. Then $(X,Y)$ satisfies $\mathrm{RH}(st)$. Indeed, let $a(H)=\mathbb E[f^s\mid H]$ and $d_H=\mathbb E[g^s\mid H]$. The conditional inequality and convexity of $z^{1/s}$ yield
\[
\begin{aligned}
 \mathbb E[fg]&\ge\mathbb E[(a d_H)^{1/s}]
 \ge(\mathbb E[a d_H])^{1/s}\\
 &=(\mathbb E[a(H)g(Y)^s])^{1/s}.
\end{aligned}
\]
Apply $\mathrm{RH}(t)$ to the last expectation. Since $t\le1$, $a(H)^t\ge\mathbb E[f^{st}\mid H]$ by conditional Jensen. The resulting lower bound is $\|f\|_{st}\|g\|_{st}$. The lemma also applies upon exchanging the roles of $X$ and $Y$. It averages over the original separators, without charging a probability for a prescribed boundary configuration.

\paragraph*{Thinning the chain.}

Keep sites $1,4,7,\ldots$ up to $N$. Their original parities alternate. Write $H$ for sites $1,7,13,\ldots$ (odd) and $J$ for sites $4,10,16,\ldots$ (even).

\noindent (1) Given $H$, the full pair $(U,V)$ splits into independent intervals after the fixed odd sites have been substituted into the functions. Consecutive separators are six steps apart and a trailing interval has at most five steps. Hence the conditional pair satisfies $\mathrm{RH}(h(r))$.
\noindent (2) Given $J$, the pair $(H,V)$ is also a product across intervals once the fixed even sites have been substituted. Odd sites outside $H$ are marginalized inside their respective intervals. The leading interval before position 4 has three steps, each internal interval has six, and a trailing interval has at most five. If $J$ is empty the whole path has at most three sites. The same conditional inequality holds.
\noindent (3) The marginal pair $(H,J)$ is the alternating pair on a path of $\lceil N/3\rceil$ sites with fair first spin. Summing over a middle spin multiplies adjacent transition parameters, so each new edge parameter is a product of three old ones, of magnitude at most $r^3$. No boundary condition is imposed on this shorter path. If it has $\mathrm{RH}(t)$, apply the preceding lemma first to $(V,H)$ with separator $J$, then to $(U,V)$ with separator $H$. The exponent for the full pair is at least $h(r)^2t$.

The recursion stops at a singleton, for which the even record is empty and $\mathrm{RH}(1)$ is exact. A finite path thus has the product up to its stopping depth. This product is at least $S(r)$. To verify strict positivity, $1-d(x)\le24x$ follows from $1-(1-u)^{12}\le12u$ with $u=2x/(1+x)$. Thus $1-h(r^{3^j})\le\sqrt{24}\,r^{3^j/2}$. The series of these defects converges for $r<1$, every factor is positive, and $-\ln y\le2(1-y)$ for $y\ge1/2$. Explicitly, once $u=r^{3^j/2}$ satisfies $\sqrt{24}u\le1/2$, the remaining contribution to $-\ln S(r)$ is at most $4\sqrt{24}\,u/(1-u^2)$, since $3^k\ge1+2k$. For $r=0$ all factors are one. This proves the uniform path inequality.

\subsubsection*{From the path inequality to accepted logical errors}

Return to the prefix records of Section~\ref{app:altrow}. Condition on the revealed faults, phase word and protocol coins, collectively $G$. The pivot $z$ is independent of the remaining flips and both prior masses are at least $\epsilon$. Write $U,V$ for the odd and even prefixes before adding $z$, and $P_z$ for the law of the observed pair given the pivot. Under the reference law $\pi$ with a fair start, the spin variables $(-1)^{W_j}$ have edge parameters of magnitude at most $r=1-2\epsilon$.

Pinning $W_0=0$ changes only the first factor. Relative to $\pi$ the density on sites $1,\ldots,2M$ is $2P(W_1=w_1\mid W_0=0)$, between $\ell=2\epsilon$ and $u=2(1-\epsilon)$. Write $C_z=C\xor z\mathbf1$ for the translated odd set. If $P_z(C\times D)=s$, then $\pi_U(C_z)$ and $\pi_V(D)$ are both at least $s/u$. Reversal symmetry gives $\pi_U(C_{1-z})=\pi_U(C_z)$. Apply the path inequality to $C_{1-z}\times D$ and restore the pinned start using the lower density bound. With $K=1/S(1-2\epsilon)$ this yields
\[
 P_{1-z}(C\times D)\ \ge\ \ell\, (s/u)^{2K}.
\]
If B owns the first check, exchanging the records gives the same bound. For $M=0$ the records are empty and risk is at least $\epsilon$.

For either protocol class, fixing $G$ leaves at most $B=2^{b+1}$ accepted decision rectangles (Section~\ref{si:rect}). In a rectangle deciding $z$, the correct mass $t$ is at most $P_z(C\times D)$, so the wrong mass is at least $\epsilon\ell(t/u)^{2K}$. Sum over the rectangles, padding with zeros to $B$ terms. Convexity of the power, first over rectangles and then over $G$, gives
\[
 e\ge\epsilon\ell B\left(\frac{c-e}{uB}\right)^{2K}.
\]
Only the unconditional coverage $c$ enters. If $R\le1/2$, then $c-e\ge\alpha/2$ and $R=e/c\ge e$. Substituting $\ell$ and $u$ proves Eq.~\eqref{eq:alt-floor}, which holds trivially for $R>1/2$. Any original protocol can ignore the revealed variables, so the same bound applies before disclosure.

\paragraph*{Dependence on the Pauli law.}

The bit-flip marginal alone need not control the revealed experiment. Fix $X\sim{\rm Ber}(p)$ and let $Z=X\oplus E$ with independent $E\sim{\rm Ber}(\xi)$, $0<\xi<1/2$. All four Paulis have positive probability. Once the phase is revealed, $Z_0$ alone predicts $x_0$ with error $\xi$ at full coverage. Taking $\xi\downarrow0$ rules out a positive floor uniform in the joint law at fixed $p$ in the revealed experiment. Uniformity for the original square remains open.

At the endpoints of the independent row model, $p=0$ makes the pivot deterministic and $p=1/2$ makes its two record laws identical, giving risk $1/2$ at every positive coverage in the latter case. For the square, sufficiency uses the separate strip-vote conditions of Theorem~\hyperlink{theorem-3}{3}.

\subsection{Uniform dependence on the bit budget}
\noindent\hypertarget{corollary-1}{\textbf{Corollary 1 (one round, all budgets).}}
On odd squares with ideal Bell checks or alternating ownership, fix $0<\alpha\le1$ and a homogeneous i.i.d.\ full-support Pauli law with bit marginal $p>0$. Assume both the strip conditions $v<1$, $H<1$ in Eq.~\eqref{eq:bound} and the vote conditions $\eta<1$, $q_0<1/2$ of Theorem~\hyperlink{theorem-3}{3}. There exist $a,A>0$ and $n_0$, depending only on the law and coverage, such that for every odd $n\ge n_0$ and integer $1\le b\le n$,
\[
                 a b\le-\ln R^*_d(n,\alpha,b)\le A b,\qquad d\in\{\to,{\rm int}\}.
\]
Two constructions cover this entire range. For $1\le b\le\sqrt n$, use $b$ disjoint strips of width $\lfloor n/b\rfloor\ge\lfloor\sqrt n\rfloor$. For any fixed $q_0<q_*<1/2$, the vote-error estimate in Section~\ref{app:votes} is at most $q_*$ uniformly in $b$ for all sufficiently large $n$. Independent majority votes have risk at most $\exp[-2b(1/2-q_*)^2]$ even with ties counted as errors. For $\sqrt n<b\le n$, send the single-strip packet with $L=b$. With $\lambda=\min\{-\ln\eta,-\ln H\}>0$, Eq.~\eqref{eq:bound} gives $R\le[2n/(1-\eta)+1]e^{-\lambda b}\le e^{-\lambda b/2}$ uniformly for large $n$, since $\ln n=o(\sqrt n)$. Both protocols accept every block. Take $a=\min\{2(1/2-q_*)^2,\lambda/2\}$.

For necessity, Eqs.~\eqref{eq:bell-floor} and~\eqref{eq:alt-floor} each give $-\ln R_d^*\le A_1b+A_0$ with nonnegative constants independent of $n,b$. Since $b\ge1$, taking $A$ to be the larger of the two sums $A_1+A_0$ covers both readouts.

At $p=10^{-3}$, choosing the exponential tilt in Eq.~\eqref{eq:bound} equal to $\ln2$ gives $\eta\simeq0.18964$, $H\simeq0.76355$ and $q_0\simeq0.07402$. The certificate through $p=1/300$ applies to the vote condition of Theorem~\hyperlink{theorem-3}{3} alone.

\subsection{The critical rate for the leading selective exponent}\label{app:rateone}
\thm{8}{Critical rate for the joint low-noise coefficient}On odd unrotated $n\times n$ squares with ideal Bell-shared central checks, let the site errors be i.i.d.\ with independent bit and phase components and bit-flip probability $0<p<1/2$. We use the forward exponent in Eq.~\eqref{eq:rate} at fixed coverage $0<\alpha\le1$. We first let $n$ grow along odd sizes at fixed $p$, then ask what fraction of the joint exponent survives as $p\downarrow0$. Section~\ref{si:intrate} treats adaptive conversations.

Let $D_p=(1-2p)\ln[(1-p)/p]$, $\theta=2\sqrt{p(1-p)}$, $J=-\ln\theta$, and $\delta=H_2^{-1}(1-\rho)$ on $[0,1/2]$. For $0<\rho<1$,
\[
 E(p,\rho;\alpha)\le(1-2\delta)D_p,\qquad
 E(p,\rho;1)\le(1-2\delta)J.                                      \tag{R1}
\]
Both converses allow arbitrary randomized nonlinear encoding. For $0<\alpha<1$, at rate exactly one,
\[
 \lim_{p\downarrow0}\frac{E(p,1;\alpha)}{\ln(1/p)}
 =\lim_{p\downarrow0}\frac{E_{\rm joint}(p;\alpha)}{\ln(1/p)}=1.    \tag{R2}
\]
Every fixed smaller rate loses a positive fraction of this coefficient. At full coverage the joint coefficient is $1/2$, and the second bound in (R1) excludes its preservation at every fixed rate below one. Equality of the two selective exponents at a fixed positive noise level is a separate question.

\subsubsection*{A rate converse from many separated input words}

Apply the hidden-row reduction of Section~\ref{app:bellrow}. Independence of bit and phase faults now gives a common crossover $p$ on all $N=n-1$ sites. A sees a uniform word $U$, and B sees $V=U\oplus z{\bf1}\oplus X$ with independent $z\sim{\rm Ber}(p)$ and $X\sim{\rm Ber}(p)^N$, both independent of $U$. Conditional on $U=a$, the two binary symmetric channels (BSCs) are centred at $a$ and its bitwise complement $\bar a$. The exterior faults, phase record and protocol coins form an independent seed $G$. Any original decision is feasible in this more informative experiment. At fixed $G$, a given output selects a receiver region $D_m$ for each sender cell $C_m$.

If $R>1/4$ the desired exponential lower bound on risk is immediate. Otherwise the average correct mass is at least $3\alpha/4$. A set of seeds of probability at least $\alpha/4$ has correct mass at least $\alpha/2$. Markov's inequality bounds the probability of seed error above $8e/\alpha$ by $\alpha/8$ (zero error holds almost surely if $e=0$). Fix a seed meeting both requirements and an orientation contributing at least $\alpha/4$ correct mass. Complement the receiver word and decision region if the orientation is one. The opposite prior is at least $p$.

The geometric input is a diameter bound on the binary cube. A family of diameter below $2\delta'N$ has at most $2^{NH_2(\delta')+o(N)}$ elements for fixed $0<\delta'<1/2$ (Kleitman's diameter theorem~\cite{kleitman}). An elementary proof suffices here and in Section~\ref{si:intrate}. On a layer of weight $j$, put $k=\lfloor\delta'N\rfloor$. For each surviving support $A$ the polynomial $\prod_{i=1}^k(j-\sum_{l\in A}x_l-i)$ is nonzero at its own indicator and zero at every other survivor on the layer because their half-distance is an integer between $1$ and $k$. On the binary cube these polynomials are multilinear after reducing powers, so there are at most $\sum_{i=0}^k\binom Ni$ independent evaluations. Summing over the $N+1$ layers gives the claimed exponent.

For each sender word $a$ put $q(a)=\Pr_{\mathrm{BSC}(a,p)}(V\in D_{m(a)})$. Its uniform average is at least $\alpha/4$. At least $(\alpha/8)2^N$ words have $q(a)\ge\alpha/8$. Partition them by message. Fix $\delta'<\delta$ positive. In each cell repeatedly remove disjoint pairs at distance at least $\lfloor2\delta'N\rfloor$ until there are none. Over all cells, the remainders have total size at most $2^b\,2^{NH_2(\delta')+o(N)}=o(2^N)$. There are therefore at least a fixed positive multiple of $2^N$ disjoint pairs at large $N$.

For a pair $a,a'$ compare the laws with centres $a$ and $\bar a'$. They differ on $H=N-d(a,a')\le (1-2\delta')N+1$ coordinates. The log likelihood ratio of the first law to the second has mean $HD_p$ under the first law and variance at most $N\ln^2[(1-p)/p]$. Chebyshev's inequality, uniformly over all pairs, leaves at least $\alpha/16$ of the first mass in $D_m$ with log likelihood ratio at most $HD_p+N^{2/3}$. Thus the other law assigns $D_m$ probability at least $(\alpha/16)e^{-HD_p-N^{2/3}}$. An error results at input $a'$ in the opposite orientation. These inputs are distinct, so summing their uniform masses cancels $2^{-N}$. Undoing the seed fixing costs only a constant. Letting $\delta'\uparrow\delta$ gives the first bound of (R1), in fact an upper bound on the limsup exponent. Taking $H=N$, with the sender word fully available and testing the two orientations at the \emph{same} input, gives $E_{\rm joint}\le D_p$ by the same positive-mass argument.

\textbf{Full coverage.} For almost every seed every supported transcript must receive a binary decision. Pair all sender words by the same cellwise procedure. On the paired inputs $a,a'$ with opposite signs, the sum of the two orientation-weighted error probabilities is at least $p$ times the overlap of the BSC laws with centres $a,\bar a'$. The other coordinates integrate out. On the central Hamming layer of the $H$ differing bits the overlap is at least $\sqrt{p/(1-p)}\,\theta^H/(H+1)$, since $\binom H{\lfloor H/2\rfloor}\ge2^H/(H+1)$; this also bounds the case $H=0$. Sum over disjoint pairs and average the seeds. This proves the second bound of (R1). The joint full-coverage upper bound $J$ follows by the same central-layer argument with the complete row information.

\subsubsection*{Posterior samples, a local acceptance bit, and a global logical path}

\paragraph{Geometry and packet.}

On a left strip of width $w$ and height $n$, give each horizontal rough endpoint its own degree-one terminal. The middle row $S$ has $w$ horizontal data edges and $w-1$ check vertices. The upper and lower half graphs each have one vertical edge incident to each seam contact; seam horizontal edges are held out of both halves. The strip retains the left logical parity, and interior retained checks contain only strip edges. At full width $w=n$ this is the square; discarding the last column makes $w=n-1$ with the same observable. A and B sample $X'_i$ independently given their respective interior bit syndromes $s_i$, using independent coins and the true product prior. The sample constraints leave rough terminals and seam contacts free. Both components of the physical Pauli are permitted; independent phase noise can be ignored.

For each half $\Pr(X'_i=x)=\sum_s\Pr(s)\Pr(X_i=x\mid s)=\Pr(X_i=x)$. The pairs $(X_i,X'_i)$ in the two halves and the physical seam errors $X_S$ are mutually independent because each pair uses only its own faults and private coins. Within a pair the two draws are independent conditional on the syndrome. For a fixed edge set $\Gamma$ let $q_s(v)=\Pr(X_\Gamma=v\mid s)$. Then
\[
\begin{aligned}
 \Pr(\Gamma\subset X_i\oplus X'_i)
 &=\sum_v\mathbb E[q_s(v)q_s(\bar v)]\\
 &\le\sum_v\sqrt{\Pr(X_\Gamma=v)\Pr(X_\Gamma=\bar v)}\\
 &=(2\sqrt{p(1-p)})^{|\Gamma|}.
\end{aligned}
\]
The inequality is Cauchy--Schwarz and $q_s(v)^2\le q_s(v)$. It applies to the entire union of disjoint paths without assuming independent residual edges.

Each half rejects if a simple rough-to-rough path of length $j\ge w$ has more than $uj$ sampled errors, or a collection of edge-disjoint simple paths rooted on the seam has more than $u$ times its length plus $\delta_1w$ sampled errors. The bounds below allow arbitrary free ends for this local acceptance test, including a one-edge prefix; they therefore cover the narrower test restricted to terminal paths. A sends its sample's left parity, its $w-1$ contact incidences XOR its Bell shares, and its acceptance bit, in a fixed $w+1$ bit packet. B adds its sample incidences and shares. The two seam completions of that boundary are complements; B chooses the lighter $\widehat S$, breaking ties by a public rule. It accepts if both halves passed and $|\widehat S|\le\delta_2 w$. Its prediction is the sum modulo two of the two sampled left parities and the left seam bit. The assembled estimate has the true syndrome on the strip. For $w=n$ the budget is exactly $n+1$; for $w=n-1$ it is exactly $n=\lfloor1\cdot n\rfloor$. In both cases $w/n\to1$.

\paragraph{Coverage with explicit parameters.}

Write $I(x)=d(x\Vert p)$ for binary relative entropy, $h$ for binary entropy in nats and $A(t)=\ln(1-p+p e^t)$ and choose $0<p<u<1-p$ with $I(u)>\ln3$. Write $\lambda_u=\ln[u(1-p)/(p(1-u))]$. The sampled rough-path rejection probability is $O(n)\sum_{j\ge w}e^{-j(I(u)-\ln3)}$ per half. For the rooted test take $0<a_1<\lambda_u$ and set
\[
 B_1=\sum_{j\ge1}3^{j-1}\mathbb E[(e^{a_1(Y_j-uj)}-1)_+], \qquad
 Y_j\sim{\rm Bin}(j,p).
\]
One can use $a_1\delta_1>\ln(1+B_1)$. To see this, exponentiate the maximum total sampled excess over all edge-disjoint collections, including the empty one. For a maximizing collection, expand the product of $1+(e^{a_1(Y-uj)}-1)_+$, which bounds its exponential. Every term corresponds to an edge-disjoint subcollection and is nonnegative. Sum over all possible such terms and then take expectations. The factors on a fixed disjoint collection are independent for the posterior sample since its unconditional law is product. A root has one first edge and at most three choices thereafter; at most one nonempty path can use a root in a disjoint collection. Dropping disjointness \emph{after} bounding expectations gives at most $(1+B_1)^{w-1}$. Markov's inequality proves exponential rejection decay. For a finite cutoff $m$, the omitted $B_1$ tail is at most
\[
 \frac{a_1[3 e^{-I(u)}]^{m+1}}
 {3e(\lambda_u-a_1)(1-3e^{-I(u)})}.
\]
Indeed for $x>0$, $e^{a_1 x}-1\le a_1 x e^{a_1 x}\le a_1 e^{\lambda_u x}/[e(\lambda_u-a_1)]$.

For the seam test let $R_i=X_i\oplus X'_i$. These chains are even at interior vertices. Pair incidences at those vertices, trace trails and erase loops into simple cycles. What remains consists of edge-disjoint simple paths between distinct free terminals, with no choice of decomposition affecting the parity argument. Project horizontal edges onto their column on the seam and erase vertical edges, all modulo two. A cycle or same-side rough-to-rough path projects to zero. An opposite-side rough crossing within a half has probability at most $O(n)\sum_{j\ge w}(3\theta)^j$. Every other path is rooted at a seam endpoint, choosing its leftmost seam endpoint when it has two. There is a unique root assignment per chosen path, and no root can be reused. Its first edge is vertical and its length is at least two. A contact-to-contact path has two vertical end edges, hence length at least three, projection weight at most $j-2$, and at most $3^{j-2}$ possibilities per root and length. For a contact-to-rough path rooted in column $i$, $j\ge1+\min(i,w-i)$ and projection weight is at most $j-1$. These minimum lengths concern residual terminal paths, rather than arbitrary prefixes tested locally.

Summing the boundary over a fixed column of check vertices cancels each vertical edge twice. The remaining terms are the two adjacent projected horizontal bits, while all interior checks of each half-residual vanish. Thus the effective seam chain $X_S\oplus\pi(R_A)\oplus\pi(R_B)$ has the boundary B must close. Therefore its weight bounds $|\widehat S|$ from above. Discard the crossing event just bounded. Apply exponential Markov at $a_2>0$ to the sum of seam faults and projected lengths of all contact paths. In the expansion for a disjoint subcollection, the probability of containing every physical residual edge is at most $\theta^{\sum j}$ by the subset inequality, including across halves. Thus the contact-to-contact contribution per root, in excess of the empty choice, is bounded by
\[
\begin{aligned}
 B_2&=\sum_{j\ge3}3^{j-2}\theta^j(e^{a_2(j-2)}-1)\\
 &=\frac{\theta^2 y(e^{a_2}-1)}{(1-y)(1-y e^{a_2})},\qquad y=3\theta .
\end{aligned}
\]
Require $y e^{a_2}<1$. The extra contact-to-rough sum for root $i$ is bounded by a constant times $(ye^{a_2})^{\min(i,w-i)}$. Its sum over all $i$ is $O(1)$, uniformly in $w$. Consequently the product of the root bounds over both halves is at most $e^{O(1)}(1+B_2)^{2(w-1)}$, by $\ln(1+B_2+v)\le\ln(1+B_2)+v$. The independent seam contributes $e^{wA(a_2)}$. The sufficient condition
\[
       a_2\delta_2>A(a_2)+2\ln(1+B_2)                              \tag{R3}
\]
therefore gives exponentially small seam rejection. Under these strict conditions the total coverage is $1-O(e^{-c n})$ for some $c>0$, absorbing polynomial prefactors. Every fixed interior coverage is attained for all sufficiently large sizes.

\paragraph{Accepted errors and exponent.}

A wrong accepted estimate has a syndrome-free residual of odd left parity. Its path decomposition contains a simple opposite-rough-side path $\gamma$ of length $j\ge w$. Split it at its visits to the seam. If it lies in one half the rough-path test applies directly. Otherwise its half segments are edge-disjoint simple rooted terminal paths (a simple path cannot pass through a degree-one rough terminal). Put $k=|\gamma\cap S|$. The sample occupies at most $u(j-k)+2\delta_1 w$ half edges on $\gamma$ and $\widehat S$ occupies at most $\min(k,\delta_2 w)$ seam edges there. Since $\min(k,\delta_2 w)-uk\le(1-u)\delta_2 w$, the \textbf{true} chain must occupy at least
\[
           (1-u)j-\Delta w,\qquad \Delta=2\delta_1+(1-u)\delta_2.  \tag{R4}
\]
This occupancy bound also covers a path contained in one half. It involves only the true faults, whose probabilities can be bounded before conditioning on acceptance.

\paragraph{The low-noise limit.}

For a simple analytic choice let $L=\ln(1/p)$, $u=\delta_1=\delta_2=L^{-1/2}$, $a_2=1$ and $a_1=L/2$. For sufficiently large $L$, $I(u)\ge uL-h(u)>\ln3$ and $a_1<\lambda_u$. With $k=\exp[A(a_1)-a_1u]\to0$, the elementary bound $B_1\le\sum_{j\ge1}3^{j-1}k^j=k/(1-3k)$ meets the strict local condition. Equation (R3) holds because its right side is $O(p)+O(p^{3/2})$. Put $v=1-u-\Delta\to1$. Equation (R4) gives true occupancy at least $vj$ on every error witness. The elementary path count already gives $E(p,1;\alpha)\ge I(v)-\ln3$. Since $I(v)\ge vL-h(v)$, the liminf of the normalized exponent is at least one. Joint access dominates every protocol and $E_{\rm joint}\le D_p\le L$. This proves (R2), with exactly $n$ transmitted bits.

\subsubsection*{Finite-noise bounds and numerical witnesses}

\paragraph{A finite-noise bound from horizontal displacement.} For a specified path, a Chernoff tilt $t>0$ in (R4) gives probability at most $e^{t\Delta w}z^j$, with $z=\exp[A(t)-(1-u)t]$. Counting horizontal displacement sharpens the sum over paths. For unrestricted nonbacktracking square-lattice walks from one site, let $P_j$ be the sum of $e^{\lambda x}$ at length $j$, where $x$ is signed horizontal displacement. With $D=2+2\cosh\lambda$, $P_0=1$, $P_1=D$, $P_2=D^2-4$ and $P_j=DP_{j-1}-3P_{j-2}$ for $j\ge3$. Appending a step to a nonbacktracking path counts the immediate reversals as bad. For each shorter nonempty path there are three ways to add a step and its inverse, with net weight one; at the origin there are four. Thus the generating function is $(1-z^2)/(1-Dz+3z^2)$. For $0<z<1/3$ its series converges for $0\le\lambda<\Phi(-\ln z)$, where
\[
       \Phi(x)=\operatorname{arcosh}[(e^x+3e^{-x})/2-1],\qquad x>\ln3 .
\]
Indeed $z$ then lies below the smaller positive root of the denominator, as is seen first at $\lambda=0$ and by continuity. Orient logical paths from left to right. Every such path has displacement $w$ and there are $n$ choices of starting rough terminal. Bounding them by unrestricted walks therefore gives an accepted-error probability at most $O(n)e^{-(\lambda-t\Delta)w}$. Coverage tends to one. Taking $\lambda\uparrow\Phi(-\ln z)$ proves
\[
\begin{gathered}
 E(p,1;\alpha)\ge \Phi((1-u)t-A(t))-t\Delta,\\
 (1-u)t-A(t)>\ln3 .
\end{gathered}\tag{R5}
\]

\textbf{Explicit separations.} For a joint posterior draw, the unconditional error pattern is i.i.d. Accept when every simple logical path of length $j$ has at most $uj$ sampled faults. The number of candidates is $O(n3^j)$ at length $j\ge n$. If $p<u<1-p$ and $I(u)>\ln3$, coverage tends to one exponentially. Accepted error forces a logical path with at least $(1-u)j$ true faults, so $E_{\rm joint}\ge I(1-u)-\ln3$ whenever this is positive. Choosing $u=\delta$ gives a sufficient threshold
\[
 0<p<p_0(\rho)=\exp[-(\ln3+h(\delta))/\delta].
\]
Indeed $p_0<\delta$, $I(u)\ge u\ln(1/p)-h(u)$, and $I(1-u)-\ln3>(1-2\delta)\ln(1/p)\ge(1-2\delta)D_p$. For $\rho=1/4,1/2,3/4$, respectively, $p_0$ is approximately $5.2861\,10^{-4},1.9754\,10^{-6},5.6388\,10^{-14}$. These are sufficient thresholds. Whenever there is a strict gap between the achievable joint and converse exponents here, the constrained-to-joint risk ratio diverges exponentially, even allowing a different optimal protocol at each size.

At full coverage ordinary joint minimum-weight decoding gives $E_{\rm joint}\ge J-\ln3$ by counting logical paths with at least half their edges faulty. Thus $2\delta J>\ln3$, equivalently $p<(1-\sqrt{1-3^{-1/\delta}})/2$, suffices for a gap at \textbf{every} $\rho<1$. In particular this includes the range $\rho<1-H_2(1/4)\simeq0.18872$.

The displacement count in (R5) improves the joint lower bound to $\Phi(I(1-u))$ by taking the optimal binomial tilt, with no loss term. One can take $u\downarrow u_0$, $I(u_0)=\ln3$, from strictly feasible values whenever $I(1-u_0)>\ln3$.

The table gives exponents in nats per unit of seam length. At full coverage $J$ bounds the joint exponent from above. At fixed interior coverage the displacement count and (R5) give lower bounds for joint decoding and either rate-one packet, respectively. Equation (R1) gives the one-way upper bound at half a bit per site. We round upper bounds up and lower bounds down.

\begin{center}\footnotesize\setlength{\tabcolsep}{3pt}\begin{tabular}{lrrrr}\toprule
$p$ & Joint, all & Joint, selected & One bit/site & Half bit/site\\
 & Upper & Lower & Lower & Upper\\ \midrule
$10^{-3}$ & 2.7613 & 4.6935 & 4.1847 & 5.3762\\
$10^{-4}$ & 3.9121 & 7.2033 & 6.7745 & 7.1821\\
$10^{-5}$ & 5.0634 & 9.6460 & 9.3091 & 8.9793\\
$10^{-6}$ & 6.2147 & 12.0509 & 11.7430 & 10.7754\\
$10^{-9}$ & 9.6685 & 19.1459 & 18.9307 & 16.1630\\
$10^{-12}$ & 13.1224 & 26.1557 & 25.9951 & 21.5507\\
\bottomrule\end{tabular}\end{center}

The second table gives feasible parameters for (R5). We sum $B_1$ through length 120 and bound its tail analytically. For the listed $u,t$, minimizing each quota bound over the feasible choices among ten candidate tilts between $10^{-7}$ and $1$ gives $a_1=a_2=10^{-7}$ at every point. Rounding the quotas upwards preserves strict feasibility. In (R5) the spatial tilt approaches its convergence endpoint and the slack in the coverage conditions can be arbitrarily small. At $p=10^{-3}$, counting only path length gives a joint lower bound of 3.6129. At $p=10^{-4}$ the displacement bound separates the joint exponent from what half a bit per site can achieve.

\begin{center}\footnotesize\setlength{\tabcolsep}{3pt}\begin{tabular}{lrrrr}\toprule
$p$ & $u$ & $\delta_1$ & $\delta_2$ & Error tilt $t$\\ \midrule
$10^{-3}$ & .266666667 & .01658204 & .00330810 & 7.74706186\\
$10^{-4}$ & .190476190 & .00902455 & .00015442 & 10.54352767\\
$10^{-5}$ & .142857143 & .00560609 & .00001168 & 13.21588692\\
$10^{-6}$ & .111111111 & .00595324 & .00000115 & 15.77966129\\
$10^{-9}$ & .071428571 & .00118100 & .00000011 & 23.25313433\\
$10^{-12}$ & .050000000 & .00091335 & .00000011 & 30.53765113\\
\bottomrule\end{tabular}\end{center}

At all six tabulated noise levels the rate-one selective lower bound exceeds the joint full-coverage upper bound $J$. The same strict separation holds at $p=0.0056518$. With $u=.375$, $\delta_1=.02501925$, $\delta_2=.07245229$ and $t=5.34069535$, outward-rounded interval bounds give (R5) above $1.89760131$ and $J<1.89757734$.

\textbf{A fixed-noise separation at half a bit per site.} On the odd Bell square of Theorem~\hyperlink{theorem-8}{8}, take $p=10^{-3}$ and any fixed $0<\alpha<1$. With natural logarithms and the limit along odd $n$, the joint selective exponent exceeds $6$. At a worst-case budget of $\lfloor n/2\rfloor$ bits it is below $5.38$ for a forward message and below $5.39$ for an adaptive conversation. The joint bound sharpens the path-occupancy bound of $4.6935$ in the first table.

For a candidate bit-error chain $x$ and a simple path $\gamma$ joining opposite rough sides, define the margin $S_\gamma(x)=|\gamma|-2|\gamma\cap x|$. The joint decoder accepts if some chain with the observed syndrome has $S_\gamma(x)\ge vn$ on every such path, and returns its left-boundary parity. Two chains of opposite parity with the same syndrome differ on a simple crossing: their difference decomposes into cycles and terminal paths, with an odd number crossing the patch. On this crossing their margins have opposite signs, so every qualifying chain gives the same answer. Rejection requires a path with physical margin below $vn$. An accepted error requires a path with physical margin at most $-vn$.

For $a>1$, put $z(a)=(1-p)/a+pa$. Independence on each \emph{simple} path gives $\mathbb E[a^{-S_\gamma}]=z(a)^{|\gamma|}$. Only the ensuing count is enlarged to nonbacktracking walks. Every crossing has horizontal displacement $n$ and there are $n$ left terminals. With the generating function above evaluated at $h=e^\lambda$, the sum of $z^{|\gamma|}$ over crossings is at most $nh^{-n}F$, where $F=(1-z^2)/[1-(2+h+h^{-1})z+3z^2]$. Choose $v=869/1000$, $a=12$, $a_2=999/12$ and $h=26/3$. Both tilts give $z=381/4000<1/3$ and a positive denominator in the convergence region. Markov's inequality applied at the two tilts gives
\[
 \begin{aligned}
 \Pr(\text{reject})&\le nF(a^v/h)^n,\\
 \Pr(\text{accept and err})&\le nF(h a_2^v)^{-n}.
\end{aligned}
\]
Since $h^{1000}>a^{869}$, coverage tends to one. Dividing the second bound by the coverage gives $E_{\rm joint}\ge\ln h+v\ln a_2>6$, since $h^{1000}a_2^{869}>404^{1000}$ and $404>e^6$. For the converse, $\delta=H_2^{-1}(1/2)>0.11$ and $\ln 999<6.91$. Equation (R1) bounds the forward exponent by $(1-2\delta)(1-2p)\ln 999$. Equation~\eqref{eq:interactive6} bounds the interactive exponent by $(1-2\delta)\ln 999$. The companion software checks the numerical inequalities with rational arithmetic and enumerates all $8{,}192$ chains and $29$ simple crossings at $n=3$.

\begin{figure*}[!t]
\centering
\begin{tikzpicture}[x=1cm,y=1cm,font=\footnotesize,
 head/.style={anchor=west,font=\sffamily\bfseries\small,inner sep=0pt},
 note/.style={anchor=west,inner sep=0pt},
 measured/.style={thick,teal!65!black}, chosen/.style={thick,purple!65!black,dashed}]
\node[head] at (0,4.96) {a\quad A hard-packet collision};
\node[head] at (8.85,4.96) {b\quad An alternative contact on Willow};
\begin{scope}[shift={(.69,1.64)},x=.82cm,y=.67cm]
 \fill[blue!7] (0,0) rectangle (7,3);
 \fill[orange!9] (0,-.30) rectangle (7,0);
 \foreach \i in {0,...,7} {\draw[gray!65] (\i,0)--(\i,3);}
 \foreach \j in {0,...,3} {\draw[gray!65] (0,\j)--(7,\j);}
 \draw[very thick,teal!65!black] (0,0)--(7,0);
 \draw[ultra thick,teal!65!black] (0,3)--(5,3);
 \draw[very thick,purple!65!black,dashed] (5,3)--(7,3);
 \foreach \x in {1,2,3,4,6}{\fill[gray!65] (\x,3) circle (1.2pt);}
 \fill[purple!65!black] (5,3) circle (3.3pt);
 \node[anchor=south] at (2.00,3.23) {True chain: $h+2$};
 \node[anchor=south] at (6.10,3.23) {Correction: $h-1$};
 \node[font=\scriptsize,inner sep=0pt] at (5.50,2.57) {defect};
 \draw[<->,gray!65] (7.28,0)--(7.28,3);
 \node[anchor=west] at (7.30,1.52) {$h$};
 \node[anchor=north] at (3.50,-.33) {Seam};
\end{scope}
\node[note] at (.24,.74) {Same hard contacts and frame as the clean row.};
\node[note] at (.24,.22) {The true left parity is reversed.};
\node[note] at (8.95,4.12) {Preferred contacts and frame};
\filldraw[draw=gray!65,fill=blue!7] (8.95,3.23) rectangle (15.67,3.84);
\node at (12.31,3.535) {\ev{wBits} bits};
\node[note] at (8.95,2.62) {One alternative adds};
\filldraw[draw=gray!65,fill=teal!22] (8.95,1.72) rectangle (12.60,2.32);
\filldraw[draw=gray!65,fill=orange!9] (12.60,1.72) rectangle (15.67,2.32);
\node at (10.775,2.02) {Index: \ev{indexBits} bits};
\node at (14.135,2.02) {Penalty: \ev{penaltyBits} bits};
\node[note] at (8.95,1.10) {One changed contact is identified by its index.};
\node[note,text=teal!65!black] at (8.95,.32) {Distance seven, ten rounds: $\ev{wBits}+\ev{wSevenExtra}=\ev{wSevenBits}$ bits.};
\end{tikzpicture}
\caption{\textbf{Information discarded by hard contacts and carried by a sparse alternative.}
\textbf{a}, Example at $n=7$ ($h=3$) in the fixed-size construction for Theorem~8. The left and right sides are rough boundaries. The defect is two edges from the right side, three from the seam and five from the left side, so the shortest correction is unique. For the same Bell mask the receiver sees the clean packet in both cases. \textbf{b}, In the Willow $d=7$, $Z$, ten-round comparison, A also considers its opposite local frame. The index identifies a single changed contact or a reserved case, and four bits encode the cost penalty. B falls back to the hard decision when several contacts change.}
\label{fig:hard_sparse}
\end{figure*}
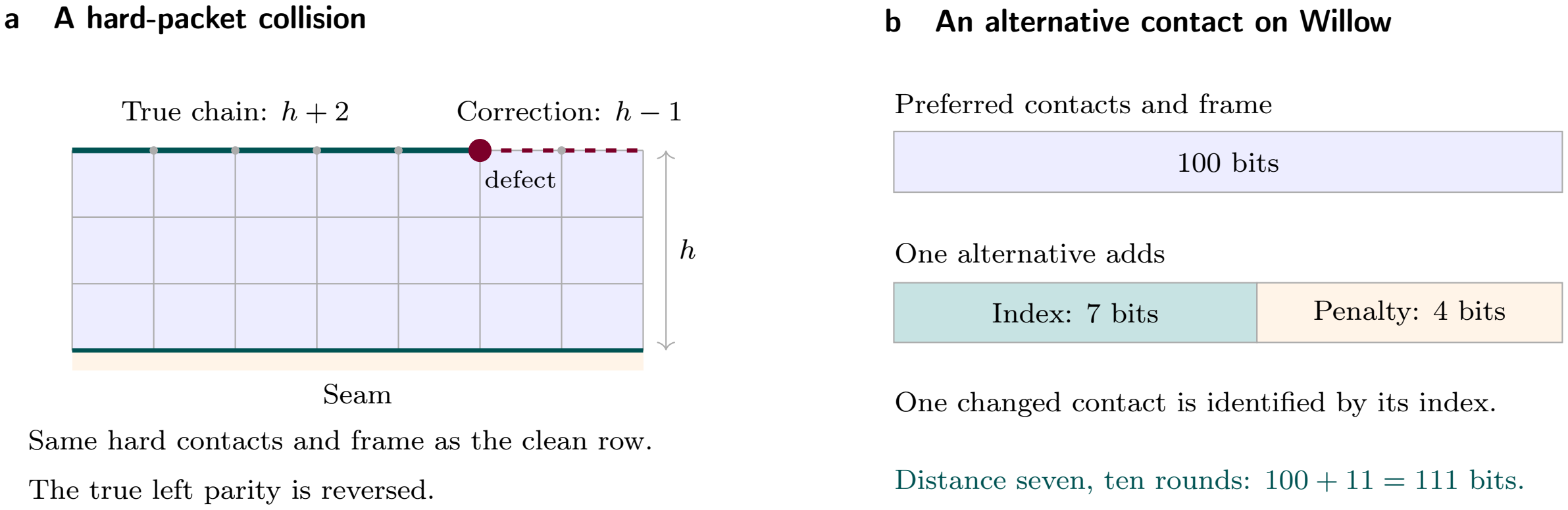

\textbf{Hard contacts and the two limits.} Write $n=2h+1\ge5$. In the outermost row of A, at depth $h$ from the seam, take the chain from the left rough edge to interior column $h+2$. It has weight $h+2$ and one interior defect. Distances from that defect to the right rough edge, the seam and the left rough edge are $h-1,h,h+2$. The unique minimum correction goes straight right. It has zero contact incidence and zero left parity, exactly the clean packet for every Bell mask (Fig.~\ref{fig:hard_sparse}a). B's observations are the clean ones while the true left parity has flipped. Independent phase records have the same law.

With $q_n=n^2+(n-1)^2$ bit-error sites, the exact pattern has probability $p^{h+2}(1-p)^{q_n-h-2}$. For fixed $n$, the clean bit pattern has probability tending to one as $p\downarrow0$. Any receiver accepting a fixed positive fraction must accept a fraction at least $\alpha-o(1)$ of the clean-view distribution. The two identical view laws therefore force accepted error at least $(\alpha-o(1))p^{h+2}(1-p)^{q_n-h-2}$ for small $p$, regardless of the receiver's rule. This bounds the \textbf{fixed-size small-noise power} of standard hard contacts by $(n+3)/2$. At fixed $p>0$, forcing the exterior clean costs $\exp[-\Theta(n^2)]$ and clean views may all be rejected. A size-exponent bound of $\tfrac12\ln(1/p)+O(1)$ at interior coverage would require indistinguishable exterior configurations that retain sufficient accepted mass.

Whether rate one recovers the joint selective exponent at fixed $p>0$ remains open. Even equal exponents can leave a subexponential risk ratio. A constant risk ratio is a stronger target whose communication cost is unknown. The rate-one protocol counts transmitted bits and requires exact posterior sampling and path tests within each module.

\section{Boundary masses, odd modes and percolation}\label{app:pf}
\subsection{Finite separations between message budgets}\label{app:finite}
A second bit can convey how strongly the local measurements support a decision. This can already be seen with two qubits. Measure $Z_AZ_B$ three times on static data. A receives the first two readings and B the third. Independent flip probabilities are $1/400$ and $1/12$ on the data and $1/8$ on each reading. The target is $x_B$. Summing the four data histories and the readout likelihoods gives, for all $16$ binary encoders and $81$ receiver rules per encoder,
\[
 e\ge (77/544)c-38640259/334233600 .
\]
At $c\ge9/10$ this excludes a one-percent target. With two bits A reports the number of ones in its two readings. For count zero B always outputs zero. For count one it outputs zero only if its reading is zero. For count two it outputs one only if its reading is one. It abstains in the remaining cases. Its coverage is $38419/40960$ and its risk $581/76838$.

On the three-by-three Bell patch let $W_l$ be the integer mass in each receiver cell for label $l$ (each of the four masks contributes $9^{13-|x|}$ per pattern at $p=1/10$). For a fixed encoder the lower supporting line for $e-sc$ is obtained by summing $\min(0,\min_l W_l-s\sum_lW_l)$ and dividing by total mass. Minimizing over encoders also bounds all random mixtures. At $s=658157/1528730$ the endpoints for encoder mask $21925$ interpolate to $\alpha=9/10$, giving an optimal one-bit selective risk of $1386295200659/8957402343750$. Sending the two columnwise XORs of upper checks and seam shares and sorting the resulting cells by posterior risk gives $1510530169/13619531250$. The one-bit optimum exceeds $1/8$, while the two-bit rule falls below it. Thus $b^*=2$ at this target, including for protocols with shared randomness. Keeping the same patch and coverage but increasing the flip probability to $p=21/200$, the same enumeration at slope $43/100$ gives a one-bit risk lower bound of $\ev{secondone}\%$ (rounded). The three-bit construction sends one vote per column as in Section~\ref{app:modes} and attains $\ev{secondthree}\%$ risk at the same coverage (rounded).

\subsection{Relative precision independent of strip height}\label{app:ratios}
For independent draws from a common Pauli law with independent bit and phase components, B can approximate the two logical sector masses from ratios of upper-half boundary weights. Contract the upper rough terminals separately to $\ell,r$. The $k=L+1$ contacts occur on one face in the order $\ell,s_1,\ldots,s_{L-1},r$. Let $F(t)$ be the upper mass with prescribed interior syndrome and contact word $t$. Choose a maximizing word $t_0$ and put $H(U)=F(t_0\xor U)/F(t_0)$ for even $U$. A tree of $2L-1$ edges in the adjacent row connects all contacts, so a subchain in this tree toggles any even $U$. Set $Q=\max\{(1-p)/p,\,p/(1-p)\}$. Toggling one edge changes its weight by a factor between $1/Q$ and $Q$. Pairing configurations along the subchain gives $Q^{-(2L-1)}\le H(U)\le1$.

Choose a base chain of contact word $t_0$. The difference from it has zero interior boundary and edge weights $p/(1-p)$ or their inverses according to the base. The sum $W(U)$ of products over these differences with boundary $U$ gives $H(U)=W(U)/W(\varnothing)$. For weights in $(0,1)$ the high-temperature expansion identifies this with a boundary spin correlation. The planar boundary Pfaffian identity~\cite{ising} gives $H(U)=\mathrm{Pf}(M_U)$ for the skew matrix formed from the pair ratios in boundary order. Clearing denominators yields a polynomial identity valid on an open set, hence also for the positive inverse weights of the base chain.

A sends the left bit of $t_0$, the $L-1$ seam bits of $t_0$ masked by its shares, and each $\lfloor 2^s M_{ij}\rfloor$ in $s+1$ bits, where
\[
 s=\left\lceil\log_2[k^2Q^{2L-1}/\delta]\right\rceil,\qquad 0<\delta\le1/4.
\]
In the Pfaffian expansion with perturbation of size $\varepsilon=2^{-s}$, group terms by the $2j$ vertices paired by perturbation entries. Each complementary minor of $M$ is at most one. The total absolute error is bounded by $\sum_{j\ge1}k^{2j}\varepsilon^j/(2^jj!)\le k^2\varepsilon\le\delta H(U)$. For each lower chain B knows its left parity and contact word. The transmitted reference fixes the relative left and seam contacts for each tested label. The remaining right contact enforces even parity. Summing the reconstructed weights against positive lower masses preserves relative error. The message length $L+\binom{k}{2}(s+1)$ is $O_p(L^3)$ at fixed precision.

Put $K_\delta=(1+\delta)/(1-\delta)$. Choosing the smaller estimated error mass costs at most $K_\delta$ in expected error at full coverage. At fixed selective coverage, joint records with the same compressed view have posterior label probabilities within a factor $K_\delta^2$ of each other. B draws a joint record conditional on its compressed view and applies the joint selection rule to that draw. This preserves coverage, with risk at most that factor times the joint risk. If the full-coverage joint risk on a rectangle satisfies $r(L,n)\le Cn e^{-cL}$ with $C,c>0$ independent of $L,n$, then $L=\lceil A\log n\rceil$ with $A>1/c$ makes that risk vanish. The bounded relative error transfers this conclusion to the compressed decoder. A rectangular minimum-weight failure requires a simple rough-to-rough path with at least half its edges faulty. Summing $n3^{j-1}\theta^j$ establishes the elementary range. On the low-noise branch the open endpoint is $(1-\sqrt{8/9})/2$.

At fixed width and noise, the same bit budget recovers \ev{ratios} boundary ratios at heights $6$--$40$.

Two extensions use version~5.0 of Tomar's preprint~\cite{tomar}. Theorem~2.1 gives a deterministic bound proportional to $n\lambda^{L-11}/(1-\lambda)$ with $\lambda\le0.998$ through $4.65\%$. The statistical certificate in Theorem~2.5, Eq.~(2.1), gives $10.3\%$ at confidence $1-10^{-9}$ conditional on window locality, translation compatibility and binomial sampling. The main communication and local-access bounds use neither extension.

\subsection{Odd Walsh modes and one physical vote}\label{app:modes}
Write $S$ for the seam error vector, $D$ for adjacent differences and $u_\Sigma,v_\Sigma$ for the column sums of interior checks. With $W=X\xor Y\xor S$, $W_0=\Lambda$ and $DW=u_\Sigma\xor v_\Sigma\xor a\xor b_{\rm Bell}$. Introduce a uniform $n$-bit anchor $U$ and independent fair bit $t$, and set $V=U\xor W\xor t\mathbf1$. Then $(u,DU\xor u_\Sigma)$ and $(v,DV\xor v_\Sigma)$ have the physical law, and $\Lambda=U_0\xor V_0\xor t$. Relative to independent uniform anchors and independent interior syndromes, Walsh inversion~\cite{dewolf} gives density
\[
 \sum_J(-1)^{t|J|}(1-2p)^{|J|}a_Jd_J\chi_J(U)\chi_J(V).
\]
Half the difference between sign hypotheses is an operator $\mathcal K$ with singular values $\lambda_J$ for odd $J$ by character orthogonality. For each fixed-seed message cell of probability $q_m$, multiply its indicator by $(-1)^{U_0}/\sqrt{q_m}$ to get orthonormal $g_m$. Let $h_m$ be the receiver's signed action, zero for abstention, times $(-1)^{V_0}$. Its norm is at most one. Then $c-2e=\sum_m\sqrt{q_m}\langle g_m,\mathcal K h_m\rangle\le(\sum_m\|\mathcal K^*g_m\|^2)^{1/2}\le\sqrt{S_b}$ by Cauchy and the variational principle for singular values. Average before dividing by coverage. The anchors cost no transmitted parity in this converse.

For the vote bound, reveal all faults outside A. Its column word is now known up to global complement. Conditional on $u$, denote its sign-word density relative to uniform by $P_u(w)$ and its odd part by $G_u(w)$. The genie bounds the contrast of any selective decision by $\mathbb E\|G_u\|_1$ (fill abstentions with fair guesses). Given an interior base chain, its possible differences are dual spin gradients. Indeed, with $m'$ upper rows there are $m'(2n-1)$ edges, $m'(n-1)$ independent check equations, and $m'n+1$ connected dual vertices. Gradients have the required dimension and satisfy the checks by telescoping. The upper terminal and the $n$ contact spins lie in cyclic order on the exterior face. For odd $J$ the boundary Pfaffian expanded along the terminal gives
\[
 a_J=\sum_{j\in J}(-1)^{|\{i\in J:i<j\}|}a_{\{j\}}a_{J\setminus j}.
\]
Base signs cancel consistently. Inverting this identity yields $G_u(w)=\sum_j a_{\{j\}}w_j H_j(w)$, where $H_j$ is the even-part density marginalized over $j$ and evaluated with signs before $j$ reversed. Each $H_j$ is nonnegative and integrates to one. Hence $c(1-2R)\le\sum_j M_j$, $M_j=\mathbb E|a_{\{j\}}|$. Choose the best column publicly. A sends the XOR of its MAP sign bit there and its prefix of $a\xor u_\Sigma$. B adds its corresponding prefix and lower MAP sign. Failure is the odd parity of two independent half-estimation errors and the seam flip. On reflected halves the sign expectation is $(1-2p)M_j^2$. The resulting one-bit vote has positive advantage at that patch size whenever the joint advantage is positive and $p<1/2$. Votes built from different columns of the full patch may share faults. The disjoint-strip construction in Theorem~\hyperlink{theorem-3}{3} gives independent errors, which is what allows a majority to suppress risk as the patch grows.

\subsection{A finite connectivity certificate}\label{app:connectivity}
Wire the upper and lower dual edges separately and take independent fair vertex spins. Their edge differences uniformly fill the primal syndrome kernel by the same rank and telescoping argument. The terminal spin difference is the hidden logical parity up to the observable offset. After independent binary noise the observed dual edge word is uniform within its syndrome fiber and gives the corresponding decision problem. We upper-bound its information about the terminal difference using information-percolation comparison~\cite{info1,info2}.

Put $u=(1-2p)^2$. A binary symmetric channel is dominated in mutual information by a reveal-or-erase channel with reveal probability $u$, for any auxiliary and input prior. Twice differentiating verifies concavity of $u h(x)-h(p+(1-2p)x)$, and Jensen gives the claim. Apply the replacement conditional on all remaining observations. On each black face choose two sides uniformly to replace first. When both are revealed, the two remaining sides are repeated readings of one bit up to known signs. Disagreement carries zero information. Agreement occurs with probability $(1+u)/2$ and has bias $2(1-2p)/(1+u)$. Conditional replacement gives an effective reveal probability $2u/(1+u)$. In the other cases replace individually. Relative to four iid reveal bonds at $u$, the induced partition moves mass $\Delta=u^4(1-u)/(1+u)$ from full connectivity to a uniform two-edge mask. Black faces have disjoint edges.

The comparison uses four diamond faces with cyclic vertices $(2x+1,2y),(2x+2,2y+1),(2x+1,2y+2),(2x,2y+1)$, $x,y\in\{0,1\}$. For each ordinary four-edge mask of weight $j$ assign mass $u^j(1-u)^{4-j}$. Merge all $j\ge3$ into the full mask, add $\Delta/6$ to each two-edge mask and subtract $\Delta$ from full. Form all fourfold products, join edges within each and sum weights by the induced partition $\gamma$ on the eight exterior vertices in cyclic order. Repeat with bond density $v=49999/100000$ and $\Delta=0$. For each restricted-growth word $\pi$ of length eight without alternating distinct blocks, and every unordered pair of its distinct blocks, sum the difference (ordinary minus modified law) over $\gamma$ joining the pair in $\pi\vee\gamma$. At $p=1449/10000$ the minimum over \ev{exteriors} marked exteriors is strictly above $0.00016$, by exact integer comparison. The contact distributions have \ev{patterns} possible interior partitions. Direct enumeration of all \ev{ordinary} ordinary edge sets also gives the ordinary partition weights.

The exterior of a block either already settles the crossing or induces one of these noncrossing marked partitions. Independence allows consecutive replacements in every bulk block. Complete the lateral tiling by a bounded unwired halo and give away the blocks touching the wired ends, thickening the ends by a bounded amount. A connection still has to span $n-O(1)$ ordinary bulk bonds. Subcritical square-lattice decay~\cite{bonds,sharp} bounds it by $Cn e^{-cn}$. An exact reveal graph carries $\ln2$ information if the terminals connect and zero otherwise by component-flip symmetry. Finally $c[\ln2-h(R)]\le I$ by data processing for the three-valued decision and $ \ln2-h(R)\ge2(1/2-R)^2$. Additional independent binary noise covers larger $p$. Together with the low-noise strip bound of Section~\ref{app:ratios}, this exclusion leaves open whether two positive rates can give different vanishing-risk phases at the same intermediate noise on the unflagged square.

\section{Flagged erasures and the selective comb exponent}\label{app:comb}
\subsection{A noncrossing boundary packet}
\begin{schematic}
\centering
\resizebox{.98\linewidth}{!}{%
\begin{tikzpicture}[x=1cm,y=1cm,font=\footnotesize,
  titleline/.style={anchor=west,inner sep=0pt,font=\footnotesize\sffamily\bfseries},
  sub/.style={font=\scriptsize,inner sep=1pt},
  link/.style={teal!65!black,thick},
  site/.style={circle,draw=gray!65,minimum size=4.7mm,inner sep=.5pt,font=\scriptsize}]
\node[titleline] at (0,0) {a\quad Flagged erasures};
\node[anchor=east,inner sep=0pt] at (7.55,0) {$\le 3L+2$ bits};
\path[fill=blue!7] (.12,-.36) rectangle (7.43,-1.64);
\draw[gray!65] (.12,-1.64) -- (7.43,-1.64);
\draw[link] (.55,-1.64) .. controls (.55,-.05) and (5.72,-.05) .. (5.72,-1.64);
\draw[link] (1.84,-1.64) .. controls (1.84,-.94) and (3.14,-.94) .. (3.14,-1.64)
  .. controls (3.14,-.94) and (4.43,-.94) .. (4.43,-1.64);
\foreach \x/\sym/\bits in {.55/\ell/01,1.84/s_1/01,3.14/s_2/11,4.43/s_3/10,5.72/s_{L-1}/10,7.01/r/00}{
  \fill[teal!65!black] (\x,-1.64) circle (1.7pt);
  \node at (\x,-1.90) {$\sym$};
  \node[sub] at (\x,-2.24) {\texttt{\bits}};
}
\node[sub,anchor=west] at (.11,-2.62) {Bit pair at each contact: incoming arc, outgoing arc.};
\draw[gray!65,thin] (0,-2.98) -- (7.55,-2.98);
\node[titleline] at (0,-3.32) {b\quad Repetition comb};
\node[anchor=east,inner sep=0pt] at (7.55,-3.32) {One bit: $D\to E_0$};
\fill[blue!7] (.12,-3.66) rectangle (7.43,-4.41);
\fill[orange!9] (.12,-4.41) rectangle (7.43,-5.19);
\draw[gray!65] (.70,-4.95) -- (3.50,-4.95);
\draw[gray!65,densely dotted] (3.50,-4.95) -- (5.35,-4.95);
\foreach \x/\idx in {2.10/1,3.50/2,5.35/w}{
  \draw[link] (\x,-3.97) -- (\x,-4.95);
  \node[sub,anchor=west] at (\x+.04,-4.49) {$U_{\idx}$};
  \node[site,fill=blue!7] at (\x,-3.97) {$A_{\idx}$};
  \node[site,fill=orange!9] at (\x,-4.95) {$B_{\idx}$};
}
\node[site,draw=purple!65!black,fill=purple!9] at (.70,-4.95) {$B_0$};
\node[sub,text=purple!65!black] at (.70,-4.48) {pivot $z$};
\draw[-{Stealth[length=3.5pt]},thick,teal!65!black] (6.70,-4.01) -- (6.70,-4.88);
\node[sub,anchor=east] at (6.63,-4.44) {1 bit};
\node[sub,anchor=west] at (.11,-5.56) {Prefix XOR of path $ZZ$ checks: $V_i=x_{B_i}\oplus z$.};
\end{tikzpicture}}
\caption{\textbf{Two boundary records.} \textbf{a}, For $L=5$, the nested arcs recover the erased-contact partition. The complete packet also carries masked incidences and a reference frame, so B can recover the strip posterior. \textbf{b}, B uses its path checks to test the pivot. A's single bit reports whether the rung $ZZ$ record $U$ is typical, raising the selective exponent from $D$ to $E_0$.}\label{fig:tikz_models}
\end{schematic}
Given the flags and syndrome, compatible chains have equal probability. Both labels occur precisely when a flagged component joins the rough sides. Toggling such a path pairs opposite labels. Conversely, a kernel chain with odd left parity has a component with odd incidence there and therefore also on the right by the handshaking identity. The joint strip decoder can therefore rank the records by just two posterior costs, zero and one half. Accepting resolved records first gives Eq.~\eqref{eq:erasure-risk}.

A chooses a flagged reference chain satisfying its interior checks. It sends the left reference parity and its $L-1$ contact incidences XOR the Bell shares. Contract each upper rough side separately. Two distinct contact blocks cannot alternate on the exterior face because their paths would intersect. Join successive contacts of each block in the boundary list cut at the left terminal. At each contact send two bits for an incoming and an outgoing arc. At a contact with an incoming arc, B pops its block from the stack. At a contact with no incoming arc, B starts a new block. It then pushes that block if there is an outgoing arc. Nested arcs and singletons are recovered uniquely. The packet uses $L+2(L+1)$ bits.

Permitted contact changes have even parity on each block, and every such change is realized by pairing odd vertices along a spanning tree. B combines that affine constraint with its lower flagged chains, shares and the reference. If only one label is feasible, B knows its value. If both are feasible, every joint strip record consistent with the message and B's observations has the same fair posterior. B thus recovers the joint strip posterior and can apply the same selection rule locally.

At a fixed positive bit rate $\rho$, the packet length $3L+2$ still permits a strip whose width is proportional to $n$. Choose $L=\min(n,\lfloor(\lfloor\rho n\rfloor-2)/3\rfloor)$ for large $n$. Below the bond threshold the crossing probability is at most $C(t)n\exp[-c(t)L]$ by starting-point union and subcritical connectivity~\cite{stace,bonds,sharp}. For $t>1/2$ the complementary dual path in the full square has exponentially small crossing probability, so even all flags and syndromes leave an asymptotically fair bit. Interchanging primal and dual rectangles gives $q_{L,n}(t)+q_{n,L}(1-t)=1$. For a square at $t=1/2$, duality gives crossing probability one half. The joint square decoder can then retain up to half the blocks with zero risk. At the two coverages in Fig.~\ref{fig:erase}, Eq.~\eqref{eq:erasure-risk} gives risk $1/4$ at full coverage and $2/9$ at $90\%$.

\subsection{The one-bit gain on the repetition comb}\label{app:combflag}
In the erasure strip, the flags tell B whether the posterior is ambiguous once it receives the boundary packet. The repetition comb has unflagged flips. B must infer the pivot from the distribution of its path parities $V$, and at fixed interior coverage a single bit from A can change the error exponent.

The fixed pivot priors $1-p,p$ contribute only constant factors to the error probability. Without a message the two Bernoulli $V$ marginals are reflected. Their directional divergences both equal $D$. Accepting the two typical windows achieves that exponent. Conversely, for any protocol with vanishing error, the total correct mass is at least $\alpha-o(1)$. At least one orientation therefore contributes a correct mass bounded away from zero even after restriction to its typical window, since the omitted mass is $o(1)$. Let $A_w$ be the event that the word lies in that window and the decoder chooses that orientation. Write $\mu_w,\nu_w$ for the laws of the word and independent decoder coins under this orientation and its opposite. On the window the log likelihood ratio is $w(D+o(1))$ uniformly, so
\[
 \nu_w(A_w)\ge\mu_w(A_w)\exp[-w(D+o(1))].
\]
Both priors are bounded away from zero, and $A_w$ is an error under $\nu_w$. Thus the zero-bit exponent is at most $D$.

With one bit, A reports whether the $U$ frequency is typical for $P_U$ (the same under $Q$). B accepts when the flag holds and its $V$ frequency is typical for one sign. Under the wrong sign the method of types assigns exponent $E_0$ to satisfying both constraints. The false-sign rate strictly exceeds $D$ because optimizing under the $V$ constraint alone changes the $U$ marginal. It is strictly below $\DK(P\Vert Q)=2D$ because the entropy projection onto fixed marginals preserves the odds cross-ratio of $Q$, whereas $P$ has its inverse.

\textbf{Comb at zero rate from the right.} Let $T$ minimize $\DK(T\Vert Q)$ with both marginals fixed. Full support gives an interior minimizer with $\log(T/Q)=a(u)+b(v)$. On both marginal type windows $T^w/Q^w=\exp[w E_0+o(w)]$. Fix coins and choose a correct rectangle after clipping to those windows. It has mass at least a constant times $2^{-b}$ under the correct sign. Both projections have at least that mass. Some finite $J$ gives $T^w(A\times B)\ge[P_U^w(A)P_V^w(B)]^J$. To see this normalize nonnegative single-coordinate functions $f,g$ to unit marginal means. Write $T\ge\delta P_UP_V$ so $|\mathrm{Cov}(f,g)|\le(1-\delta)\sigma_f\sigma_g$. At the constant functions the quadratic term of $\mathbb E_T f^Jg^J-1$ is positive definite for $J\delta>1$ and the linear term vanishes. Away from that neighborhood, compactness makes $\max f\max g$ uniformly greater than one, so increasing $J$ suffices there. Monotonicity of power means retains the local inequality. Tensorize over sections as in Appendix~\ref{app:area}. Change measure on the rectangle to get $E\le E_0+2J\rho\ln2$. For any sublinear budget of at least one bit the overhead term vanishes, so the flag is optimal. Taking positive rates down to zero gives the same limit $E_0$, strictly above the silent exponent $D$.

\subsection{Positive rates and saturation}\label{app:combrate}
For a fixed encoder $f$ concatenate independent $k$-blocks. Under both signs, typical compressed log likelihoods have equal and opposite means by reflection of $V$. Testing both typical neighborhoods has coverage tending to one and gives the normalized KL exponent. Time-sharing blocks gives concavity and monotonicity of the right-hand side of Eq.~\eqref{eq:reg}, denoted $F(\rho)$. It is bounded by $2D$ and continuous at positive rates. In the distributed test~\cite{ahlswede,watanabe}, our physical alternative $Q$ comes from reflecting $V$. The observations remain correlated within each rung.

Conversely fix coins preserving correct mass bounded away from zero and false mass within a constant of $e$, as in Appendix~\ref{app:area}. Reflect B's word if necessary to obtain a test with power at least $c_0>0$ under $P$ and false alarm $O(e)$ under $Q$. Let $G$ contain A words with conditional power at least $c_0/2$. It has constant marginal mass. Put $r=\lceil w^{2/3}\rceil$. A maps each word within distance $r$ of $G$ to a chosen nearby member and transmits its old message, using an extra escape symbol elsewhere. B enlarges each old acceptance region by radius $2r$. Bounded differences for distance to a constant-mass set give mean $O(\sqrt w)$ and concentration, also for the conditional product laws of $V$. Conditional laws for nearby A words can be coupled identically outside their differing coordinates. Thus the enlarged test has power tending to one. Every newly accepted pair is within $3r$ of an original acceptance. Positivity bounds both the number of neighbors and the largest change of $Q^w$ mass by $\exp[o(w)]$. Binary data processing lower-bounds the new compressed divergence by $(1-o(1))\log(1/e)-o(w)$. Its rate fits $\rho+\varepsilon$. Continuity establishes the reverse inequality in Eq.~\eqref{eq:reg}.

For $\rho>h=H_2(q)$ send an index for typical $U$ sequences and escape otherwise. Joint testing on retained sequences gives $2D$, and continuity includes equality at $h$. To prove strict loss below $h$, fix $\gamma<H_2^{-1}(h-\rho)$ on the increasing branch. Within each typical type and message, pair off A words greedily at mutual distance at least $\gamma w$. Unpaired words have diameter below $\gamma w$, so each message leaves at most $2^{wH_2(\gamma)+o(w)}$ unpaired. Types within $w^{-1/3}$ of $q$ have $2^{w(h+o(1))}$ equally likely words per type. The unpaired fraction vanishes. Exchange each pair, holding $V$ fixed. The map is injective and preserves message and type.

Set $s=p^2/[p^2+(1-p)^2]$, $\ell=\log[(1-s)/s]$. Given $U=0$ the true $V$ law has bias $1-2s$. Given $U=1$ it is fair. For two type-matched words $u,u'$ at distance $j$, exactly $j/2$ coordinates change in either direction. Substitution gives $\mathbb E_{P(\cdot|u)}\log[Q(u',V)/Q(u,V)]=Bj$ with $B=(1/2-s)\ell/2>0$. The true log likelihood ratio has mean $2Dw+o(w)$ uniformly on the types. Concentration of bounded independent summands gives, outside mass $o(1)$, $\log[P(u,V)/Q(u',V)]\le(2D-B\gamma+\varepsilon)w$ for each fixed $\varepsilon>0$. A correct set of constant mass therefore maps to false accepted mass at least a constant times $\exp[-(2D-B\gamma+\varepsilon)w]$. Thus $E<2D$ below $h$. A nondecreasing concave curve reaching $2D$ at $h$ and lying below it until then cannot have an earlier plateau.

For the finite comb curves, group words by their joint counts of $(U,V)$. Multinomial multiplicity times the product of integer site weights is summed separately for each label and observation. For a weight flag or truncated index, aggregate into the message cell before sorting by $\min(W_0,W_1)/(W_0+W_1)$. At the last posterior tie, rational thinning gives the exact coverage and selective risk. At $w=200$ this calculation gives the risk of the truncated index in Fig.~\ref{fig:comb}.

\section{Deadlines, orientation, bicycle circuits and correlated noise}\label{app:contract}
\emph{Pre-readout deadline floor.} Distributed surgery can use Bell measurements or schedule check extraction across a rotated interface~\cite{haug,thakur}. Surface-code teleportation protocols likewise specify how noisy links couple the two patches~\cite{shalby,marton}. In a surgery circuit a logical flip can remain hidden from both modules at the decision time. To bound its probability in the calibrated circuit, reveal the ideal trajectory, the last ancilla Paulis, and all other faults except the terminal flips. At each of the $w$ logical positions the conditional sign bias of the terminal flip has magnitude at most $h=(1-2p)(1-4p/(15-12p))$, where $p$ is the patch error rate. Conditional independence bounds the parity bias by $h^w$. Even with joint access, $R_{\rm joint}\ge(1-h^w)/2$ at every positive coverage. At patch/link noise $0.10\%/0.20\%$ this lower bound exceeds one percent for every odd $w\ge9$.

Consider the independent fault switches that reverse the logical label while leaving both records unchanged. Let $q_w$ be the probability that an odd number of these switches are active. This parity is independent of the observed record and the residual label. Conditioning on acceptance for any rule with independent coins gives $R=q_w+(1-2q_w)r$, where $r$ is the risk for the residual label.

\emph{Orientation at fixed minimum distance.} To compare strip depths at the same residual risk, take rectangular surgery patches $(w,L)=(5,7)$ and $(7,5)$. Both have minimum code distance five. With the prescribed two frame bits, $90\%$ coverage and a $0.10\%$ residual-risk target, the required depths on the half-unit grid were $1.5$ and $2.5$, respectively. Statistical bounds establish sufficiency at those depths. Bounds on the risk, including the contribution from invisible errors, exclude shallower strips. The seam width in each rectangle equals its oriented distance.

\emph{Cross-basis obstruction in bivariate bicycle codes.} In calibrated circuits for the bivariate bicycle codes of Bravyi \emph{et al.}~\cite{bravyi}, whether single-basis messages suffice depends on the logical word and target risk. A one-bit message suffices for the first two BB72 observables. For the five-observable BB72 word and the two-observable BB144 word, restricting A to $Z$ information excludes the target even when B sees both bases. For the first BB144 observable, a scalar comparison excludes $Z$ alone at a risk target of $0.90\%$, whereas the same view is sufficient at $1\%$. Within each comparison the cut and calibration are fixed.

\emph{Logical cost on the ideal square.} Correlated bit and phase errors can change the power of the logical risk when a second basis is available. Fix an odd side length $n\ge3$ and independent noise across sites, with probability $t$ for $Y$ and $t^2$ for each pure $X$ or $Z$. The cost of a pattern is its power of $t$. With $Z$ checks alone the observed syndrome depends only on the binary flip pattern. Its marginal flip rate is $t+t^2$, so the cost of this observed-basis pattern is its Hamming weight. A length-$n$ logical row split into two parts of sizes $(n-1)/2$ and $(n+1)/2$ gives patterns with the same syndrome and opposite labels. Minimum-weight decoding corrects every pattern of weight at most $(n-1)/2$. The optimal full-coverage power with $Z$ checks alone is therefore $(n+1)/2$.

Let $d$ be the minimum cost of a pattern with zero observed syndrome and odd logical parity. With $Z$ checks alone $d=n$. With both bases every horizontal data column has odd $X$ parity, since summing the $Z$ checks between adjacent columns equates their parities. This costs at least one unit per column. A column with no $Z$ component needs a pure $X$, at an extra cost of one. If every horizontal edge in the column has a $Z$ component, all $n$ sites are occupied. In each remaining column a change of the $Z$ component between consecutive rows requires a compensating vertical edge by the intervening $X$ check. Such an edge touches at most two columns. Thus every column contributes at least another half unit on average, giving $d\ge3n/2$. The site costs are subadditive under Pauli multiplication. If a minimum-cost decoder chooses the wrong label, the true error and its correction compose to an undetectable flip of cost at least $d$, so the true error costs at least $\lceil d/2\rceil$.

For the selective bound, keep $n$ fixed. Each pattern $E$ of cost $c(E)$ has probability bounded above and below by positive constants times $t^{c(E)}$ for small $t$. Accepting only zero syndrome and predicting zero has coverage tending to one and risk $O_n(t^d)$. Conversely, composing each error with a fixed logical pattern of cost $d$ pairs the two labels within every syndrome and increases the cost by at most $d$. The smaller posterior label probability in every syndrome is thus $\Omega_n(t^d)$, which also bounds the risk after selection. The optimal risk is $\Theta_n(t^d)$ for each fixed $0<\alpha<1$.

\section{Repeated measurements and networks of modules}\label{app:st}
\subsection{Space-time contacts and local projection}

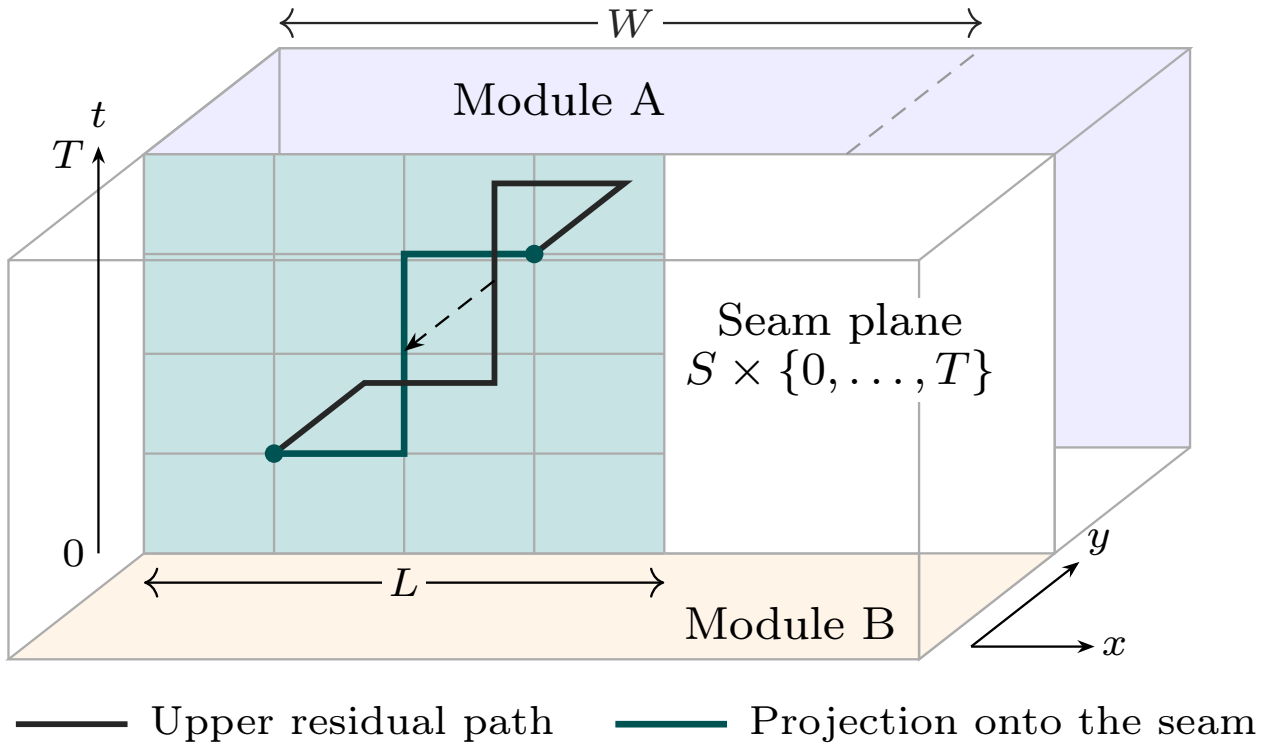
\begin{figure}[!tb]
\centering
\resizebox{.97\columnwidth}{!}{%
\begin{tikzpicture}[font=\footnotesize,
  x={(.99cm,0cm)},y={(.55cm,.43cm)},z={(0cm,.81cm)},
  edge/.style={draw=gray!65,thin},
  proj/.style={teal!65!black,line width=1.15pt},
  chain/.style={black!85,line width=1pt}]
% Depth is perpendicular to the vertical contact plane.
\filldraw[fill=blue!7,edge] (0,0,3) -- (0,1.5,3) -- (5.6,1.5,3) -- (5.6,0,3) -- cycle;
\filldraw[fill=blue!7,edge] (0,1.5,0) -- (0,1.5,3) -- (5.6,1.5,3) -- (5.6,1.5,0) -- cycle;
\filldraw[fill=orange!9,edge] (0,-1.5,0) -- (0,0,0) -- (5.6,0,0) -- (5.6,-1.5,0) -- cycle;
\filldraw[fill=orange!9,edge] (5.6,-1.5,0) -- (5.6,-1.5,3) -- (5.6,0,3) -- (5.6,0,0) -- cycle;
\filldraw[fill=white,edge] (0,0,0) -- (0,0,3) -- (5.6,0,3) -- (5.6,0,0) -- cycle;
\fill[teal!22] (0,0,0) -- (0,0,3) -- (3.2,0,3) -- (3.2,0,0) -- cycle;
\foreach \x in {0,.8,1.6,2.4,3.2} \draw[edge] (\x,0,0) -- (\x,0,3);
\foreach \t in {0,.75,1.5,2.25,3} \draw[edge] (0,0,\t) -- (3.2,0,\t);
\draw[edge] (0,-1.5,0) -- (0,-1.5,3) -- (5.6,-1.5,3);
\draw[edge] (0,-1.5,3) -- (0,0,3) -- (0,1.5,3);
\draw[densely dashed,gray!80] (4.32,0,3)--(4.32,1.5,3);
\draw[<->,black!85] (0,1.5,3.19)--node[fill=white,inner sep=1.3pt,font=\scriptsize] {$W$} (4.32,1.5,3.19);
\draw[edge] (5.6,-1.5,0) -- (5.6,-1.5,3) -- (5.6,0,3) -- (5.6,1.5,3);
\draw[edge] (5.6,0,0) -- (5.6,1.5,0);
\draw[proj] (.8,0,.75) -- (1.6,0,.75) -- (1.6,0,2.25) -- (2.4,0,2.25);
\draw[chain] (.8,0,.75) -- (.8,1,.75) -- (1.6,1,.75) -- (1.6,1,2.25) -- (2.4,1,2.25) -- (2.4,0,2.25);
\draw[-{Stealth[length=3.5pt]},densely dashed] (1.6,1,1.52) -- (1.6,0,1.52);
\foreach \x/\t in {.8/.75,2.4/2.25} \fill[teal!65!black] (\x,0,\t) circle (1.6pt);
\node at (2.12,.78,3) {Module A};
\node at (4.48,-.91,-.04) {Module B};
\node[align=center,fill=white,inner sep=1pt] at (4.28,0,1.53) {Seam plane\\[-1pt]$S\times\{0,\ldots,T\}$};
\draw[<->] (0,0,-.22) -- node[fill=orange!9,inner sep=1pt,font=\scriptsize] {$L$} (3.2,0,-.22);
\draw[-{Stealth[length=3pt]}] (-.28,0,0) -- (-.28,0,3.06) node[above,font=\scriptsize] {$t$};
\node[anchor=east,font=\scriptsize,inner sep=1pt] at (-.32,0,0) {$0$};
\node[anchor=east,font=\scriptsize,inner sep=1pt] at (-.32,0,3.0) {$T$};
\draw[-{Stealth[length=3pt]}] (5.82,-1.32,0) -- (6.58,-1.32,0) node[right,inner sep=1pt,font=\scriptsize] {$x$};
\draw[-{Stealth[length=3pt]}] (5.82,-1.32,0) -- (5.82,-.12,0) node[above right,inner sep=1pt,font=\scriptsize] {$y$};
\begin{scope}[x={(1cm,0cm)},y={(0cm,1cm)}]
  \draw[chain] (-.78,-1.04) -- (-.10,-1.04);
  \node[right,font=\scriptsize] at (-.08,-1.04) {Upper residual path};
  \draw[proj] (2.87,-1.04) -- (3.55,-1.04);
  \node[right,font=\scriptsize] at (3.57,-1.04) {Projection onto the seam};
\end{scope}
\end{tikzpicture}}
\caption{\textbf{Projecting a residual path onto the seam.} A path in module A (black) and its projection (teal) join the same two seam contacts. Segments normal to the seam collapse and repeated edges cancel modulo two. The projection preserves the parity of left boundary crossings.}
\label{fig:projection}
\end{figure}

With repeated measurements the spatial seam extends across $T$ data intervals, even when B needs just one final frame. In the phenomenological model of Theorem~\hyperlink{theorem-7}{7}, keep noisy observations $1,\ldots,T-1$ and substitute the ideal terminal check for the last noisy observation, with no intervening data fault. Take the modulo-two difference of successive local observations, starting from zero. The triangular map on Bell masks preserves independent uniform bits. There are $T$ spatial planes and $T-1$ temporal edges per check. A data fault is a spatial edge, a readout flip a temporal edge. The graph has maximum degree six and separate degree-one rough terminals for each row and time. B receives only its share of each terminal seam check.

Minimize Hamming weight in the upper half with seam contacts and rough terminals free, even when $p\ne q$. A sends all masked contact incidences and one left parity. B solves a minimum-weight chain on its own half plus the interface plane subject to the residual incidence. The true chain guarantees feasibility. The left parity adds across the pieces. There are exactly $(L-1)T$ contact bits and one frame bit. The alternative that first minimizes both halves and then closes on the interface plane obeys the same estimate.

Decompose each free-half residual into edge-disjoint cycles and simple paths. On any specified residual path of length $j$ at least half its edges are physical faults by the exchange argument. Its probability is at most $2^j r^{j/2}$. Starting at a rough terminal, the first edge is forced and then at most five choices remain. Rough-to-rough crossings cost at most $2nT\eta^L/(1-\eta)$. Project onto the interface plane by erasing the coordinate perpendicular to it, keeping the spatial column and time. The projection annihilates perpendicular edges, preserves the left parity, and pushes the incidence to the contacts. Cycles and same-rough-side paths can be dropped as they have neither contact incidence nor frame. In the absence of a crossing within a half, add the projections of the paths touching a contact to the physical errors in the closing region. This effective chain has exactly B's constraint and correct adjusted frame. Figure~\ref{fig:projection} illustrates this projection.

If B's minimum fails, some simple rough-to-rough path $P$ in the final residual, of length $j\ge L$, is at least half occupied by the effective chain. Purely physical witnesses add at most $nT\eta^L/(1-\eta)$. Otherwise cover the required edges by $a$ marked physical faults on $P$ and chosen free-half paths whose projections cover the rest. Count each chosen path just once, and denote the sum of their physical lengths by $m$. Then $a+m\ge j/2$. The paths are edge-disjoint and separate from the marked closing-region edges, giving at least $k\ge a+m/2$ distinct physical faults. For counting retain each entire projected walk before cancelling repeated edges. The union of $P$, the chosen paths and their projections is connected since each projection meets $P$ and meets its original at a contact. Its size $s$ satisfies $L\le s\le j+2m\le8k$ and it meets the interface. The count uses independence only for the original physical faults.

There are at most $(L+1)T$ root choices. Doubling a connected support gives a walk of length $2s$ with at most $6^{2s}$ choices. A fixed support has at least $s/8$ physical faults with probability at most $2^s r^{s/8}$. Summing $s\ge L$ yields $(L+1)Th^L/(1-h)$. With $L+1\le2^L$ this gives the second term in Eq.~\eqref{eq:st-strip}. At $r=2^{-72}$, $h=9/64$, $H=9/32$, strictly below one. For logarithmic strips take $A>\max(1/|\log\eta|,1/|\log H|)$.

\subsection{One final parity from jointly encoded noisy rows}\label{app:strow}
\paragraph*{1. Invertible reduction.} Give both modules the exterior bit faults and readout faults. Write $G$ for these offsets together with the independent protocol coins. The exterior adjusts the final target by a known bit. In the independent bit-flip model of Theorem~\hyperlink{theorem-7}{7}, subtract the offsets from the local readings, take differences in time and then spatial prefix sums from the left. Both triangular maps are invertible. Redundant ideal readings of the same noiseless check, if retained, can be generated using fresh shared masks. With $m=n-1$ the reduced observations are
\[
\begin{aligned}
 U_t&\sim{\rm Unif}(\{0,1\}^m), & W_t&=U_t\xor X_t,\\
 V_t&=W_t\xor Z_t{\bf1}, & \Lambda&=\bigoplus_{s=1}^T Z_s
\end{aligned}
\]
up to the revealed frame. The pivot $Z_t$ is the first row flip and $X_t$ contains the other $m$ flips. All flips are independent Bernoulli($p$). The uniform mask rows are independent of them and of $G$. Inverting the prefix sums and time differences and restoring the offsets recovers each module's original record locally. Allow any $M=f(U_1,\ldots,U_T,G)$ with at most $2^b$ values. The receiver uses $(M,V^T,G)$.

\paragraph*{2. How much information reaches one row.} Set $F_t=(G,W_{-t})$ and $d_t=I(M;U_t\mid F_t)$ in nats. Given $F_t$, the row $U_t$ is uniform and $M-U_t-W_t$ is a Markov chain. For any input law $\nu$ on a row let $\mu$ be uniform and $T_p$ the product BSC. Then $\DK(T_p\nu\Vert\mu)\le\gamma^2\DK(\nu\Vert\mu)$, with $\gamma=1-2p$. Indeed, for one bit of bias $x$, divergence to uniform is $\sum_{j\ge1}x^{2j}/[2j(2j-1)]$, and the channel replaces $x$ by $\gamma x$. For a row, expand divergence by the chain rule. At each coordinate the noisy past mixes the input laws conditional on the clean past, so convexity and the single-bit bound give the same coefficient after summation.

Apply this contraction in each cell $(F_t,M)$ and average to obtain $I(M;W_t\mid F_t)\le\gamma^2d_t$. The Markov property then gives $(1-\gamma^2)d_t\le I(M;U_t\mid G,W^T)$. The input rows are independent conditional on $(G,W^T)$, so summing their information costs gives
\[
 (1-\gamma^2)\sum_t d_t\le I(M;U^T\mid G,W^T)\le H(M\mid G)\le b\ln2 .
\]

\paragraph*{3. Cost of reversing one pivot.} Fix a cell $(F_t,M)$ of positive probability. Let $f$ be the conditional input density relative to $\mu$, and let $P_i=g_i\mu$ be the output law of $V_t$ when $Z_t=i$. Write $d=\int f\ln f\,d\mu$. Contraction and invariance of $\mu$ under complementation give $\DK(P_i\Vert\mu)\le\gamma^2d$ for either sign. For $j=1-i$ put $\tilde g=g_i/g_j$, which is well defined by full support. In the product inequality of Section~\ref{app:bellrow} under sign $j$, the left side for $f,\tilde g$ is $\int g_j\tilde g\,d\mu=1$.

For the two factors on the right, apply Jensen's inequality under the input law $f\,d\mu$ and the output law $g_i\,d\mu$, respectively. This gives
\[
 \begin{aligned}
 K\ln\int f^{1/K}\,d\mu &\ge -(K-1)d,\\
 K\ln\int\tilde g^{1/K}\,d\mu &\ge \DK(P_i\Vert P_j)-K\DK(P_i\Vert\mu).
 \end{aligned}
\]
The first bound uses the support of $f$. Adding the two and using the product inequality yields $\DK(P_i\Vert P_j)\le(K-1+K\gamma^2)d$. Averaging the input divergence $d$ over cells gives $d_t$.

\paragraph*{4. From one pivot to the final decision.} Reflect $Z_t$ in the joint law of $(G,M,V^T,Z^T)$ while keeping the receiver transcript fixed. Given the other pivots and observations, $W_{-t}$ is known and $(F_t,M)$ is independent of all pivots. By the divergence chain rule, the reflection costs at most $D_p+(K-1+K\gamma^2)d_t$, including $D_p$ for the pivot prior. Reflection interchanges the correct and wrong masses $c(1-R)$ and $cR$ and preserves rejection. Data processing to these three outcomes gives $c(1-2R)\ln[(1-R)/R]$ as a lower bound on the cost. Taking the row with the smallest $d_t$ proves the one-way inequality in Theorem~\hyperlink{theorem-7}{7}. For $R\le e^{-\kappa n}$ its left side is at least $\alpha(\kappa n-o(1))$. Thus a single decision postponed to the end still requires $\Omega(nT)$ bits, even with the exterior revealed.

For $n=3$, $T=2$, the local inverse reproduces the raw records of both modules for all $2^{16}$ configurations of flips, masks and known offsets. Across all $2^{15}$ binary partitions of the $16$ sender records up to relabelling, the entropy and reflection inequalities hold with coefficients $2p$ and $2K-1$ at $p\in\{0.001,0.05,0.15,0.30,0.45\}$. These finite comparisons use $2p\le1-\gamma^2$ and $2K-1\ge K-1+K\gamma^2$. The corresponding selective bound holds at every posterior-ranked acceptance breakpoint and, by joint convexity of divergence in the linearly interpolated outcome masses, between breakpoints.

\subsection{Irrevocable decisions and collection}
For independent cycles with separate budgets $b_i$, earlier observations are independent of the current faults. At common coverage and noise, Eq.~\eqref{eq:bell-floor} gives $R_i\ge C_\alpha 2^{-2Kb_i}$. A common target $e^{-\kappa n}$ requires a sum of budgets proportional at least to $n$ times the number of cycles.

\hypertarget{corollary-2}{\emph{Corollary 2 (a network of modules).}} Consider $k$ modules with a collector, local faults, a fixed schedule, public contact graphs and one additive binary frame. If $C$ bounds the total number of binary contact incidences per round, the modules can expose a feasible closure problem with $O(TC+k)$ originating bits. For interfaces of physical lengths $\ell_e$, uniformly bounded contact density gives $C=O(\sum_e\ell_e)$ and hence payload $O(T\sum_e\ell_e+k)$. The bound counts bits at their source. Forwarding costs and the suppression exponent depend on the network.

For a network, minimize with all module faces free. Send the incidence, shares and frame contributions for all faces. A public closure graph must represent all realizable zero-interior contact changes (one can publish a generating family per module). XORing face constraints gives an affine system with a solution because the true chain is one completion. Count a contact at each module that reports it, identifying shared corners once per reporting module. Each incidence contributes a bounded number of bits per round and each module sends one frame bit for the block. Summing over modules and rounds gives the stated payload.

\subsection{Parallel Bell interfaces in one measurement round}\label{si:parallelbands}
The same square can expose several spatial interfaces in a single ideal measurement round. Take odd $n$ and $1\le k\le\lfloor(n-1)/4\rfloor$. Number check rows from one. For $j=1,\ldots,k$, A owns the $n-1$ ordinary bit checks in row $4j-1$. The adjacent rows $4j-2$ and $4j$ have fresh, independently masked Bell shares, one per module per check. B owns the other ordinary bit checks. A combines its separated bands freely. Site errors are i.i.d., with bit-flip probability $0<p<1/2$ and independent phase components. If phase checks are observed, their Bell masks are independent of the bit-sector masks. B estimates the parity of the horizontal edges at the left rough boundary.

Put $\eta=6\sqrt{p(1-p)}<1$. For fixed coverage $0<\alpha\le1$ and fixed $0<\kappa<-\ln\eta$, the minimum worst-case communication for $R\le e^{-\kappa n}$ is $\Theta(kn)$, uniformly over the allowed $k$. The lower bound allows adaptive conversations and shared randomness. One forward message attains the upper bound.

To see the lower bound, reveal all bit faults except the horizontal edges of the $s=2k$ shared rows, and reveal the independent phase faults and phase masks. All ordinary checks are now known. In shared row $i$, write $x_{i,0},\ldots,x_{i,n-1}$ for the remaining independent bit faults. Subtracting the known contributions leaves check $j$ equal to $x_{i,j-1}\oplus x_{i,j}$. Taking prefix parities of the two sets of shares, with the known offsets removed on B's side, gives
\[
 Z_i=x_{i,0},\qquad V_{i,j}=U_{i,j}\oplus Z_i\oplus x_{i,j},\qquad 1\le j<n.
\]
The $U_{i,j}$ are independent fair bits, independent of the faults. First differences and the revealed offsets recover each local record. The rows are independent and the target is $\bigoplus_i Z_i$ up to a known bit. This is precisely the row experiment of Eq.~\eqref{eq:interactive5}, with $s$ spatial rows in place of $T$ time intervals. For actual coverage $c\ge\alpha$ and $R\le1/2$, it gives
\[
 c(1-2R)\ln\frac{1-R}{R}\le D_p+
 \frac{(2K-1)(1-p)}{ps}(b\ln2+\ln3),
\]
where $K=\max\{2,\lceil1/(2p)\rceil\}$.
At the target risk the left side is at least $\alpha(\kappa n-o(1))$, giving $b=\Omega(kn)$.

For sufficiency, A sends its $k(n-1)$ ordinary checks and its $2k(n-1)$ Bell shares. With these $3k(n-1)$ bits B reconstructs the entire bit syndrome, applies joint minimum-weight decoding and always accepts. A logical failure leaves a simple crossing, of length $j\ge n$, with at least half its edges faulty by minimality of the correction. Its probability is at most $(2\sqrt{p(1-p)})^j$ for each path, and there are at most $n3^{j-1}$ paths of length $j$. Summation gives $O_p(n)\eta^n$, uniformly in $k$. In particular, $k$ proportional to $n$ makes the budget quadratic for a single parity in one round. The companion software verifies the affine reconstruction on a basis of inputs for $(n,k)=(5,1),(9,2),(13,3)$.

\onecolumngrid
\section{Clifford memory with destructive readout}\label{app:clifford}

\thm{9}{Area law for a deferred frame under destructive readout}On an odd unrotated square of distance $n$, use the Clifford schedule of Section~\ref{sc:geom} with $T\ge1$ noisy rounds, independent fault locations, local rates $r_b\le0.001$ and total Pauli probability $r_l\le0.01$ on each Bell link. For stored bit $\ell$ and destructive readout word $m$, the frame is $\Lambda=\ell\xor\mathcal{L}(m)$ with $\mathcal{L}$ the left parity. For $2\le L\le W\le n$, the unit-weight decoder with lexicographic free-edge representatives accepts every block. At local width $W$ and reported width $L$ it sends $b_L=(L-1)(T+1)+1$ bits. With $h=sv$,
\begin{equation}
 R_{L,W}\le\min\{1,(T+1)[A s^{-L}+Bn h^{-W}]\}.
 \label{eq:widthbound}
\end{equation}
The last column below replaces $A$ only when $L=W=n$.
\begin{center}
\begin{tabular}{@{}lrrrrr@{}}
\toprule
Bell channel & $s$ & $v$ & $A$ & $B$ & $A_{\rm full}$\\
\midrule
Depolarizing & 1.24 & 2.10 & $13{,}000{,}000$ & 86 & 101\\
Arbitrary Pauli & 1.11 & 2.21 & $45{,}000{,}000$ & 57 & 820\\
\bottomrule
\end{tabular}
\end{center}
A separate finite calculation in Section~\ref{sc:finite} gives $R_{n,n}<0.842\%$ for all odd $n=T\ge29$ with depolarizing links. The uniform formula gives $R_{n,n}<1\%$ for all odd $n=T\ge157$ with arbitrary Pauli links. Under depolarization, one choice $L=W<n$ for each odd $n\ge31$ suffices for $R_{L,L}<1\%$ over $8\le T\le n$.

For a fair hidden input independent of the faults and a fixed positive data-memory rate at the start of each round, risk at most $\exp(-\kappa n)$ at fixed positive coverage requires $\Omega(nT)$ bits for any fixed $\kappa>0$, including replies. For $\ln(nT)=o(n)$, Eq.~\eqref{eq:widthbound} gives a full-strip exponent of at least $\ln s$. Thus the cost for some positive exponent is $\Theta(nT)$.

The packets estimate the frame. Given A's share $\mathcal{L}_A(m_A)$ of the measured parity, B can add its own share and convert either estimate, of the frame or of the stored bit, into the other. The communication budgets therefore differ by at most one bit.

\paragraph*{How the two costs arise.} Sections~\ref{sc:geom}--\ref{sc:count} construct the decoder and separate paths confined to one module from paths that touch the seam. Only the interior term in Eq.~\eqref{eq:widthbound} carries the factor $n$. Section~\ref{sc:finite} sharpens the finite bounds. Section~\ref{sc:tradeoff} chooses $W$ and $L$ to attain the optimal orders. A hidden sign in each round forces communication (Sections~\ref{sc:row} and~\ref{sc:signs}). Strings that change one detector force local reads (Section~\ref{sc:access}).

For Fig.~\ref{fig:tikz_spacetime}d, go from Section~\ref{sc:access} to Section~\ref{sc:rawcost} for the whole block and Section~\ref{sc:late} for the final stage. Section~\ref{sc:clock} brings together communication, access, work and decision time. Sections~\ref{sc:sharp}--\ref{sc:scaling} study how the leading coefficient depends on which operations are noisy.

\subsection{Circuit schedule and detector geometry}\label{sc:geom}
Use columns \(x=0,\ldots,n\), rows \(y=0,\ldots,n-1\), and \(k=(n-1)/2\). A horizontal data edge \(H_{i,y}\) joins columns \(i,i+1\), \(0\le i<n\). Vertical data edges \(V_{x,y}\), \(1\le x<n,\ 0\le y<n-1\), join rows \(y,y+1\). The two rough sides carry separate horizontal edge ends. A Z star at \((x,y)\), \(1\le x<n\), measures the incident edges. An X face acts on the existing sides of a cell, including the three-edge cells at a rough boundary. Opposite-type checks intersect evenly. There are \(n^2+(n-1)^2\) data qubits and \(n(n-1)\) independent checks of each type. Independence follows from the free horizontal ends for the stars and elimination row by row for the faces. An undetectable X chain of odd left parity connects the two rough sides and has weight at least \(n\), attained by a horizontal row. The \(n\) disjoint horizontal row representatives force any conjugate Z logical to have weight at least \(n\), attained by \(\mathcal{L}(m)=\bigoplus_y m(H_{0,y})\). Thus both quantum distances are \(n\).

A owns the horizontal and vertical data edges with $y\ge k$ and B the rest. Only the $Z$ stars on row $k$ and the $X$ faces immediately below it are split. To prepare the memory, reset the data to zero and select the private input by a logical $X$ on the central row if needed. This input translation is external to the timed noise locations. Reset faults are included. The first $X$ sweep projects onto recorded signs that a known $Z$ frame can make positive without changing the $Z$ populations. Starting from an encoded state with known $X$ signs fixes those first signs and gives the same communication bounds.

Each round charges one independent idle location per data qubit at its start. Four CNOT layers extract $X$ faces in the order north, east, south, west. Four more extract $Z$ stars in the order west, north, east, south. Omit missing edges. The gates within a layer are disjoint and Stim can serialize them without extra idle charges. This schedule confines an $X$ hook to one cell before the $Z$ sweep. Each hook signature in the $Z$ sector has horizontal span at most one.

Local X checks use reset, H, ancilla-control CNOTs, H and Z measurement. Local Z checks use a reset Z target, data-control CNOTs and Z measurement.

For each split check prepare fresh \(\lvert\Phi^+\rangle=(|00\rangle+|11\rangle)/\sqrt2\), one ancilla per side. The circuit represents supply of this resource by two resets, H on B's half and one factory CNOT B to A. The factory CNOT has the designated two-qubit link Pauli channel. It never touches data. For Z, each data control addresses the ancilla on its own side and both ancillas are read in Z. For X, use the two halves as local controls and read both in X with H followed by Z measurement. In either case each ideal output pair has a uniform first bit and XOR equal to the stabilizer result. In the Z gadget this follows by translating the two-bit support of the Bell state by the local data parities. In the X gadget, the two cat branches give a measurement operator proportional to \(I+(-1)^{a+b}X_{\rm face}\). Thus the individual bits give independent fresh masks conditional on the check results. This instrument statement also describes its back-action on data.

All fault locations are independent. Data idles and H gates have one-qubit depolarizing rates $p_{\rm data}$ and $p_1$. Local CNOTs have total rate $p_2$, with probability $p_2/15$ for each nonidentity Pauli. A $Z$ reset has an $X$ error with probability $p_{\rm reset}$. Ancilla and final $Z$ readings flip with probabilities $p_{\rm meas}$ and $p_{\rm final}$. Each of these local rates is at most $r_b$. Only the factory CNOT uses the link channel, with total rate $p_{\rm link}\le r_l$ and either depolarizing or arbitrary Pauli noise.

After the \(T\)-th Z sweep measure every data qubit destructively in Z. For measurement projector \(P_m\), \(XP_mX=P_{m\oplus1}\). After tracing out the measured qubit, the unnormalized state of all other systems for outcome \(m\) is identical under a preceding X or a relabelled reading. Tensoring independently across sites proves equality of the full joint instrument, including selective processing. It makes the last noisy data word an exact syndrome of the \textbf{effective} final data error (including readout flips). A noisy last ancilla result is still present. At $n=3,5,7$ and $T=2,3,4$, Stim also returns identical undecomposed DEMs with classical final readout flips and with preceding X faults.

\begin{figure}[!htb]
\centering
\begin{tikzpicture}[x=1cm,y=1cm,font=\footnotesize,
 head/.style={anchor=west,font=\sffamily\bfseries\small,inner sep=0pt},
 smallnote/.style={anchor=west,font=\footnotesize,inner sep=0pt},
 gate/.style={draw=teal!65!black,fill=teal!22,minimum width=5mm,minimum height=4mm,inner sep=1pt},
 orderlabel/.style={font=\scriptsize,inner sep=3.2pt},
 op/.style={-{Stealth[length=1.6mm]},thick,teal!65!black}]
\node[head] at (0,5.52) {a\quad Split checks and Bell-pair preparation};
\node[head] at (8.65,5.52) {b\quad Detector planes at the seam};
\fill[blue!7] (0,3.32) rectangle (7.94,4.77);
\fill[orange!9] (0,1.90) rectangle (7.94,3.32);
\draw[teal!65!black,dashed] (0,3.32)--(7.94,3.32);
\node[smallnote] at (.15,4.54) {A};
\node[smallnote] at (.15,2.29) {B};
\node at (2.12,5.01) {$X$ face};
\node at (5.91,5.01) {$Z$ star};
% Directions are viewed from the centre of each check.
\draw[gray!65] (1.48,2.26) rectangle (2.76,3.54);
\foreach \dir/\dx/\dy/\num/\anchor in {N/0/.64/1/south,E/.64/0/2/west,S/0/-.64/3/north,W/-.64/0/4/east}{
  \draw[op,shorten >=1.8pt,shorten <=5.8pt] (2.12,2.90)--++(\dx,\dy);
  \fill[teal!65!black] (2.12+\dx,2.90+\dy) circle (1.8pt);
  \node[orderlabel,anchor=\anchor] at (2.12+\dx,2.90+\dy) {\num\,\dir};}
\node[draw=teal!65!black,fill=teal!22,inner sep=1.4pt] at (2.12,2.90) {$X$};
\foreach \dir/\dx/\dy/\num/\anchor in {W/-.86/0/1/east,N/0/.66/2/south,E/.86/0/3/west,S/0/-.66/4/north}{
  \draw[op,shorten <=2pt,shorten >=6pt] (5.91+\dx,3.54+\dy)--(5.91,3.54);
  \fill[teal!65!black] (5.91+\dx,3.54+\dy) circle (1.8pt);
  \node[orderlabel,anchor=\anchor] at (5.91+\dx,3.54+\dy) {\num\,\dir};}
\node[draw=teal!65!black,fill=teal!22,inner sep=1.4pt] at (5.91,3.54) {$Z$};
\node[smallnote] at (.10,1.64) {Fresh ancillas for each split check};
\node[anchor=east] at (1.08,1.06) {B: $|0\rangle$};
\node[anchor=east] at (1.08,.40) {A: $|0\rangle$};
\draw[gray!65] (1.15,1.06)--(4.04,1.06) (1.15,.40)--(4.04,.40);
\node[gate] at (1.95,1.06) {$H$};
\draw[thick,purple!65!black] (3.14,1.06)--(3.14,.4);
\fill[purple!65!black] (3.14,1.06) circle (2pt);
\draw[thick,purple!65!black,fill=white] (3.14,.4) circle (3.4pt);
\draw[purple!65!black] (3.02,.4)--(3.26,.4) (3.14,.28)--(3.14,.52);
\node[anchor=west,align=left] at (4.12,.73) {$|\Phi^+\rangle$ resource\\link Pauli rate $\le r_l$};
% Each plane has L-1 spatial ports. Time runs from bottom to top.
\foreach \y/\lab in {1.56/0,2.32/1,3.60/{T-1},4.47/T}{
  \ifdim\y pt>4pt\def\shade{teal!22}\else\def\shade{blue!7}\fi
  \filldraw[fill=\shade,draw=gray!65] (9.15,\y)--(11.50,\y)--++(.39,.28)--(9.54,\y+.28)--cycle;
  \draw[teal!65!black] (9.48,\y+.12)--(11.48,\y+.12);
  \foreach \x in {9.60,10.16,10.72,11.28}{\fill[teal!65!black] (\x,\y+.12) circle (1.65pt);}
  \node[anchor=west] at (12.12,\y+.12) {$t=\lab$};}
\node at (10.5,3.05) {$\vdots$};
\draw[->,gray!65] (8.93,1.51)--(8.93,4.85);
\node[smallnote] at (13.67,4.59) {Final data readout};
\node[smallnote] at (13.67,3.72) {Ancilla round $T$};
\node[smallnote] at (13.67,2.44) {Ancilla round 2};
\node[smallnote] at (13.67,1.68) {Ancilla round 1};
\node[smallnote] at (9.16,.93) {$L-1$ contacts per plane, plus one frame bit in total};
\node[smallnote,text=teal!65!black] at (9.16,.38) {Packet length: $(L-1)(T+1)+1$ bits};
\end{tikzpicture}
\caption{\textbf{From a split check to the destructive readout frame (Theorem~9).}
\textbf{a}, The dots are data qubits. Each arrow denotes a local CNOT between that data qubit and its module's ancilla half. The numbers give the four layers of the $X$ sweep followed by the four layers of the $Z$ sweep. The two resets, $H$ on B and the $B\to A$ factory CNOT prepare a Bell pair before the local gates. Each half is measured in the check basis. \textbf{b}, The first $T$ planes difference successive ancilla parities from an initial zero syndrome. Plane $t=T$, the $(T+1)$st, compares the final noisy data parity with the last ancilla result.}
\label{fig:clifford_readout}
\end{figure}
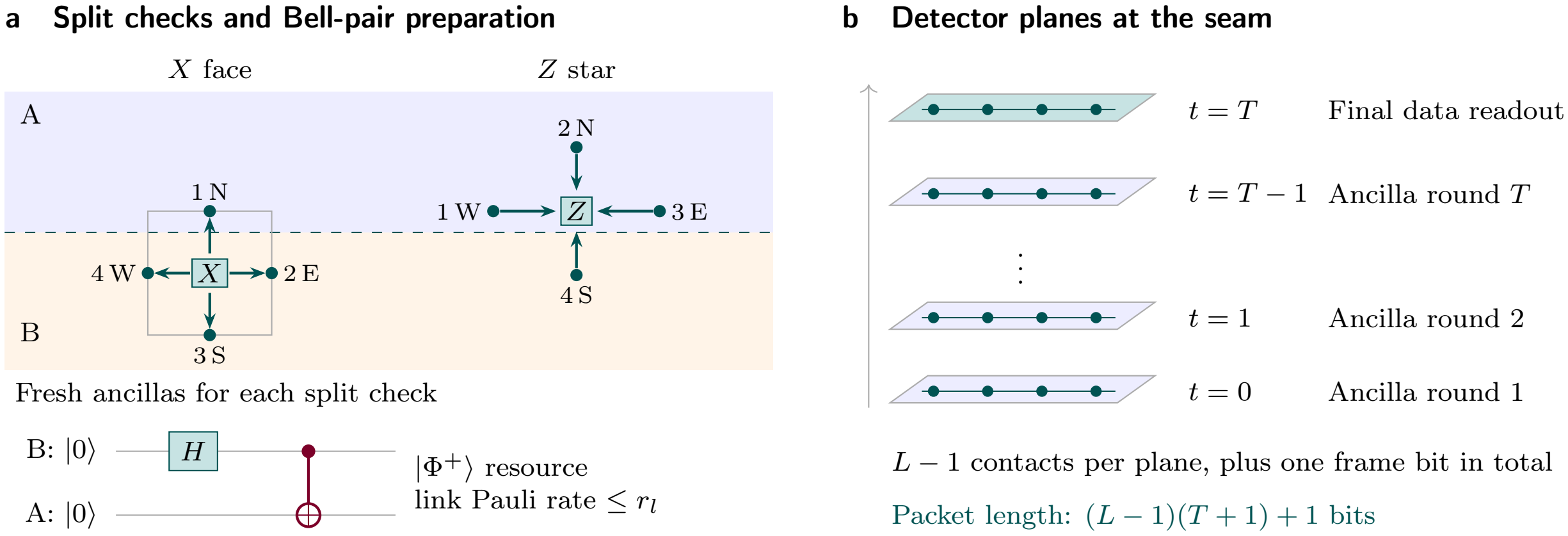

Index detector planes by $t=0,\ldots,T$. At each star take the XOR of successive parities, starting from zero and ending with the parity reconstructed from the destructive data. Each module computes its own contribution, including its preceding share. Interior detectors are local. At the seam the contributions sum to the detector bit even on the last plane. The frame records the change in left parity. Figure~\ref{fig:clifford_readout} shows the check schedule and the final detector plane.

The Clifford circuit includes all $X$ ancillas and their measurements. We obtain $Z$-sector detector signatures in Stim with decomposition and approximate disjoint errors disabled. To retain individual fault locations, we propagate detector and logical masks backwards through H, CNOT, measurement and reset over $\mathbb F_2$ for each allowed Pauli at each location. At a CNOT, for example, the pre-gate X-control response is the XOR of the post-gate X-control and X-target responses. The pre-gate Z-target response likewise adds the Z-control response. A measurement flip toggles its measurement column. Propagation gives the same nonzero signatures and logical labels as Stim and supplies the location multiplicities used in the crossing bound.

Two detectors give a graph edge. A single detector receives a distinct geometric endpoint at its own row and time on the left rough side if it has a logical label, on the right otherwise. A double detection has zero label. There is no undetected single-location logical. The complete list of possible nonzero displacements, orienting by lexicographic coordinate order, is
\[
 (0,0,1),\ (0,1,-1),\ (0,1,0),\ (1,-1,0),\ (1,0,0),\ (1,0,1).
\]
The spatial diagonal includes ancilla hooks. Temporal diagonals arise from hitting data during the staggered Z sweep. This list immediately bounds the degree by 12 and the in-plane degree by 6. For \(T=2,3,4\) the whole-graph / seam degrees are \(10/5\) at \(n=3\), \(12/6\) at \(n=5,7\). In every one of these nine instances the maximum physical Z signature has size 2, the maximum alternative count is 43, and the maximum location counts are \(9,8,1\) for all, nonlink and Bell locations, respectively. For example, the left boundary edge at row \(k\), intermediate time, on the five-square has six local CNOT, one reset, one memory and one resource location. Several alternatives at one location can have the same signature.

\textbf{Local templates.} Detector signatures have bounded range even though the final Pauli frame persists in time. A data X entering a later X extraction is on a target and cannot copy to another data qubit. In a Z extraction it copies only to target ancillas, where an X cannot propagate to a later data control. A pre-existing data Z cannot turn into a data X in this CSS schedule. An X ancilla fault can put Xs only on the remaining sides of its own face. A two-qubit error there can also hit the current side. A Bell factory error acts on the two parts of that same face or star. For a Z extraction, a data X and an ancilla bit flip can affect the current measured star or the second endpoint of that same data edge. Following this sweep every subsequent ideal Z parity shift is constant until differenced, including the destructive terminal check. A fault's effects are therefore confined to its own and the next detector plane. The frame label only tests whether the affected data include an odd number of left edges.

In particular, to list the locations incident on a given real detector, one needs only the stars on its incident data, the faces of those data, the location on such a face/star that can affect them, and the stars at the ends of the affected edges. All lie within three coordinate steps in the sup norm of the specified detector (a face corner is at most one unit from its incident edge ends). The relative CNOT order, the cut, the two rough and smooth boundaries and the start/end planes determine every such signature. For projection one compares this neighbourhood with the neighbourhood at the same column and time on the seam. In space keep each signed distance to a boundary or the cut if at most three, and otherwise record its side and that it is at least four. For \(n\ge17\) these neighbourhoods, including the pair formed with the seam, occur in the square \(n=17\) because each half has eight spacings, allowing four on both sides of an interior representative. Column and row representatives can be selected independently. In time the first and last two planes suffice to describe all exceptional roles. All possibilities for larger \(T\) occur at \(T=5\). Local stars, faces, gates and labelled edges correspond by translation, including omissions at boundaries and the distinction between reset and final readout. Thus the templates for odd \(3\le n\le17,\ 1\le T\le5\) cover every size for this sweep and idle placement.

\subsection{Local correction and physical fault weights}\label{sc:match}
For a local width $2\le W\le n$, keep all real vertices with $0<x<W$ and the edges incident on them inside $0\le x\le W$. At an artificial right cut retain the actual endpoints at column $W$ as free terminals, omitting edges entirely on that boundary. Retaining distinct edges here matters for the multiplicity bound. Since steps have horizontal span at most one, no omitted edge affects any retained detector or carries left frame. Its retained syndrome can be computed from the original local raw records.

Set \(\pi(x,y,t)=(x,k,t)\). Map an edge to its projected edge, or to zero if both ends coincide. Existence of each noncollapsed image on the actual seam graph is tested for every physical edge of every local template, including at the first and last planes. A purely perpendicular edge collapses, a perpendicular-temporal diagonal gives a temporal edge, and a spatial hook diagonal gives a horizontal edge. A horizontal-temporal diagonal retains its tilt. The check for the full strip implies the strip assertion because a surviving projected edge retains its original columns. Extending linearly over \(\mathbb F_2\) gives
\[
 \partial\pi E=\pi\partial E,\qquad \mathcal{L}(\pi E)=\mathcal{L}(E).
\]
The second equality counts incident left rough ends modulo two, and projection preserves their columns. No edge connects strictly opposite sides of the seam.

Partition the edges into upper and lower halves and edges entirely in the seam plane. In each half minimize Hamming weight with the observed interior detector boundary and rough and seam vertices free. For parallel unit-weight boundary edges the decoder uses the lexicographically first geometric representative. Denote the resulting chains by $C_A,C_B$. The report uses their incidences at the seam and their left parities, as specified in Section~\ref{sc:count}.

\textbf{Physical edge probabilities.} Let \(H\) denote edges off the seam plane and \(S\) edges in that plane. A Bell Pauli on a split Z star can flip its measured Z parity, affecting only the temporal edge at that star. On a split X face, an X component on one control propagates to its local data support. The upper support is the single horizontal edge at row \(k\), and the lower support differs from it by the whole X face, which has zero detector and frame signature. X on both halves therefore has zero signature. Phase components do not alter the Z-sector conclusion. Thus every nonzero Bell signature lies in \(S\), including on the first and last planes.

For each physical location and each edge, sum the probabilities of the alternatives at that location giving that edge. In fifteenths of the corresponding upper rate, a reset or measurement alternative contributes 15, a one-qubit depolarizing alternative 5 and a two-qubit depolarizing alternative 1. The local templates give separate maxima \((53,0)\) on \(H\) and \((68,8)\) on \(S\) for the nonlink and depolarizing-link sums. The local-template translations preserve the gate types and the counts of alternatives, so the maxima bound all sizes. For an arbitrary Pauli distribution on a link use its entire fault mass and at most one Bell location per edge. For the XOR \(E\) of actual physical edges and any prescribed set \(F\), this gives
\[
 \Pr(F\subset E)\le q_H^{|F\cap H|}q_S^{|F\cap S|},\qquad
 q_H=53r_b/15,\quad q_S=68r_b/15+\lambda_{\rm B}r_l .
\]
Here $\lambda_{\rm B}=1$ covers an arbitrary link Pauli distribution and $\lambda_{\rm B}=8/15$ suffices for a depolarizing link. Each occupied edge must have a witnessing physical location. In an admissible assignment these locations are distinct, since only one Pauli alternative occurs per site. Probabilities factor over distinct locations. Summing these assignments and then dropping injectivity in the resulting positive sum bounds it by the product of the individual edge sums. This includes the possibility of cancellations.

\subsection{Counting crossings of the reported strip}\label{sc:count}
Let $E_W$ be the chain retained in Section~\ref{sc:match}. To report a width $2\le L\le W$, use only the first $L-1$ seam columns (Fig.~\ref{fig:tikz_spacetime}a,b). Set $P=\{(x,k,t):1\le x<L,\ 0\le t\le T\}$. Each module $i$ forms the contact vector $(d_i\xor\partial C_i)|_P$ from its contribution $d_i$ to the seam detectors and the incidence of its local correction $C_i$. A sends its vector and the left parity $\mathcal{L}(C_A)$. B adds its corresponding vector and finds a minimum unit-weight correction $C_S$ on the seam between $0$ and $L$ with these demands on $P$ and free ends. Horizontal paths ensure feasibility. The output is the XOR of the three left parities. The exact message length and number of input values per module are
\[
 b_L=(L-1)(T+1)+1,\qquad Q_{L,W}=[k(W-1)+L-1](T+1),\qquad k=(n-1)/2 .
\]
An extra local column adds $k$ reads per plane. An extra reported column adds one seam read and one transmitted bit per plane. In Fig.~\ref{fig:tikz_spacetime}a,b, $n=9$, $W=5$, $L=3$ and $T=3$ give 72 reads per module and nine transmitted bits. In panel~\textbf{c} we keep $T=L=3$ and vary $n$. At $W=n$ the read count rises from 40 to 1,808 between distances 5 and 31.

In the figures, \emph{Equal width} means $W=L$ and \emph{Wider local strip} means $W>L$. The \emph{full strip} has $W=L=n$. With \emph{full local matching}, $W=n$ but $L<n$. The direct message uses all planes and is complete only after destructive readout.

\subsubsection*{How the two widths enter the risk}
A failure requires a crossing. A path confined to one half can start in any of order $n$ rows and must cross width $W$. For a path that visits the reported seam we count from its first visit there. The starting row is then fixed by the initial segment. Such a path need only reach column $L$. These are the origins of the $n h^{-W}$ and $s^{-L}$ terms in Eq.~\eqref{eq:widthbound}.

\paragraph*{Path weights.} Translate the seam to row zero. Call the vertices of $P$ ports, whether marked or unmarked. On failure, $E_W\xor C_A\xor C_B\xor C_S$ has odd left parity. Its only possible odd vertices away from the left are on the cut $x=W$ or on the omitted seam $L\le x<W$. In a component with odd left parity take a simple path from its last left vertex to its first such sink. All intermediate seam visits lie in $P$. Each half segment has free endpoints in the width-$W$ problem. Toggling it preserves the local constraints, so at least half its edges are physical errors, including in a tie. A prescribed set of marked edges (edges in $E_W$) costs at most the product of the individual site sums by Section~\ref{sc:match}. The only unmarked edges of a residual path are corrections.

\textbf{Boundary edges selected by the decoder.} Each half check matrix has one row per internal vertex. Edges from the same vertex to free terminals have identical columns. The lexicographic rule in Section~\ref{sc:match} chooses a representative from each group of parallel unit-weight columns and preserves the minimum weight for every syndrome. Write the seam as row zero. If a retained edge from the first positive layer ends on an interior port, it is perpendicular to the seam. On the negative side, from \((x,-1,t)\) the retained port is \((x-1,0,t)\) for \(t<T\), or \((x,0,t-1)\) for \(t=T\), whenever the retained end is an interior port. For \(x>1\) this follows by comparing the three possible seam neighbours. The spatial diagonal is absent on the last plane, where the time diagonal precedes the perpendicular edge. At \(x=1\) the horizontal edge to the left rough side takes priority over any exception to this rule. Making the right cut artificial can add a competing free end. Every candidate interior seam edge incident to the given real vertex is still present in this comparison. The edge order fixes the free-end representative on every strip.

For edges between real columns the following upper coefficients are in fifteenths of \(r_b\). A time axis has coefficient 46 off the seam and 61 on it. A spatial axis off the seam has coefficients \(45,34,19\) on the initial, intermediate and final planes, respectively. On the seam the spatial coefficients are \(60,49,19\). Diagonals have coefficient 8. Add \(r_l\) for a seam axis with a Bell location. A final-plane horizontal seam edge receives no Bell fault. The local templates of Section~\ref{sc:geom} give these coefficients. They allow all twelve directions when both real endpoints lie in the box, except for the spatial diagonal on the final plane. The larger rough-end coefficient \(53/15\) still applies.

\paragraph*{Runs and jumps.} Orient a crossing from left to right. Between the first and last ports, split the walk into runs of seam correction edges and intervening jumps. A jump is a marked physical seam edge or an excursion through one half. Empty runs are allowed. On the seam the shortest path length for displacement $(x,t)$ is $d(x,t)=\max(|x|,|t|,|x-t|)$. A shortest path exists in the box spanned by its endpoints. Every internal correction run is geodesic since it could otherwise be shortened. Its displacement determines all contacts required for the fault count, so no multiplicity of shortest routes is needed.

\paragraph*{Exchange.} Removing the old seam corrections on the path and inserting shortest paths for each jump and horizontal replacements for both ends preserves the imposed port boundary. For a final half end reaching a sink at $x'\ge L$ from column $x$, the replacement to the free column $L$ costs only $L-x\le x'-x$. Use $s,v$ from Theorem~9. Let $c$ denote the number of removed edges, $D$ the sum of the jump distances, and $e$ the total horizontal cost of the two half ends. Direct seam ends are charged as single edges. Minimality gives $c\le D+e$.

A pair of consecutive unit jumps with empty intervening run can be replaced by one seam edge if their combined displacement has distance one. Let $N$ count these opportunities. Taking alternate adjacency indices gives two disjoint-pair packings whose sizes sum to $N$. Use the larger packing to obtain $c\le D+e-N/2$. No overlapping pair is required.

The product of $s^{\Delta x}$ along the path is at least $s^L$. Combining this with $v^{D+e-c-N/2}\ge1$ charges each run $a$ by $s^{a_x}v^{-d(a)}$ and each jump $j$ by $s^{j_x}v^{d(j)}$ times its marked-edge mass. Each certified shortcut contributes $v^{-1/2}$. Omitting a discount only increases the bound. This charges only net progress across the strip. Replacing $s^{\Delta x}$ by a factor per step would penalize motion in time and backtracking as well.

\paragraph*{Geometry retained in the count.} \phantomsection\label{sc:pairing}Two runs $a,b$ separated by a jump $j$ obey
\[
 d(a)+d(b)\le\min\{d(a+j+b)+d(j),\,d(a+j)+d(j+b)\}
\]
by pairing their four ends in either alternative way. Simplicity excludes zero values of $a+j$, $j+b$ and $a+j+b$. If one run lies on a lattice axis ($x=0$, $t=0$ or $x=t$), it has a unique shortest route. Neither endpoint of the other run may belong to it. For such a run from $P$ to $Q$, membership of $U$ is exactly $d(U-P)+d(Q-U)=d(Q-P)$.

For a remembered preceding jump $k$, set the new jump origin to zero. The earlier port $-a-k$ cannot coincide with $j$ or $j+b$, or lie on a forced axial run between them. Only forced intersections are excluded. Empty runs share an endpoint with their own adjacent jumps, as required.

\subsubsection*{Bounding the weight of one excursion}
A return leaves a port, stays strictly on one side and reaches another port. For at most 17 steps the count below combines finite tables directly. Beyond 17 steps it sums all lengths by a positive recursion. Both parts use the same local tests.

\paragraph*{Finite words.} For a block of $j$ steps and $f$ marked edges, use the integer product of marked coefficients in units of $u=0.001/15$. Group words by endpoint and unordered marked edge set, retaining the largest valid upper product for the group. The physical requirement is common to all words in this group. For an actual concatenation the marked sets of distinct blocks are disjoint. The product bound is applied before allowing extra concatenations.

A subset of the unmarked edges of a half correction is minimum for its relative boundary. The enumeration rejects a cheaper pairing of its odd ends using monotone paths of length at most
\[
 |x|+|y|+|t|-\min\{|t|,\ |x|{\bf1}_{xt>0}+|y|{\bf1}_{yt<0}\}.
\]
For terminal blocks it also allows independent perpendicular shortcuts to free ports at the corresponding depths. These tests and the free-edge rule are inherited from the physical templates. An unmarked first contact is perpendicular on the positive side and diagonal on the negative side. For exact short returns the negative contact from depth one goes to the preceding column, or to the preceding time on the final plane, if the chosen free end is an interior port.

Enumerate first returns of lengths 2--6 by the remaining and elapsed time classes $\min(T-t,6),\min(t,2)$. Keep at least half the edges marked and use the cheaper-pairing test for at most three marks, allowing direct word counts for more marks. Exclude words outside a known time end or using a last-plane spatial diagonal. A six-step return cannot advance six time units, since the positive-time directions have only one sign of nonzero row displacement. An interior spatial edge receives coefficient 45 only at a word minimum, and in a short return only if compatible with the initial time. Other spatial edges use 34, or 19 on a known final plane. Longer lengths have the following unique splits, with both terminal words directed towards the join.
\begin{center}\small
\begin{tabular}{@{}lll@{}}
\toprule
Length $m$ & Terminal lengths & Interior\\
\midrule
7--12 & $\lfloor m/2\rfloor,\ \lceil m/2\rceil$ & Meet at one depth\\
13--17 & $6,6$ & One block of $m-12$ steps\\
$m\ge18$ & $6,6$ & $j+5k$, $1\le j\le5$, $k\ge1$\\
\bottomrule
\end{tabular}
\end{center}
For $m\le17$ impose the half-fault requirement on the combined counts. Subtract the second terminal displacement and require nonzero net port displacement. For $m\ge18$ use the transfer below, relaxing the nonzero-displacement requirement.

\paragraph*{Long returns.} For each block multiply the physical mass by $17^{2f-j}$ and track the residue of $2f-j$ modulo 12. At the end divide by $17^{r}$ for the final residue $0\le r<12$. On a half-occupied return the remaining power is at least one. To bound $v^{d(x,t)}$, sum over the six linear exponents $\nu=\pm x,\pm t,\pm(x-t)$. Use the same $\nu$ throughout a return and its negative on the reversed terminal. Apply $s^x$ to each interior block and $s^{|x|}$ separately to both terminals. Their product dominates the signed horizontal factor on the concatenation. This last relaxation permits the same terminal table in both directions.

\paragraph*{Half transfer.} For a chosen half and linear form, let $K_j$ be the resulting kernel for $j$ internal steps on positive depth and residue. Let $P_6,Q_6$ be the two terminal transfers, with the residue adjustment in $Q_6$. For each side and linear exponent the long-return sum is bounded by
\[
 P_6\Big(\sum_{j=1}^5 K_j\Big)K_5(I-K_5)^{-1}Q_6 .
\]
Round $K_5$ and the terminal right-hand side upwards at scale $10^9$. For maximum row sum $\sigma<1$, start from the constant ceiling $\|Q_6\|_\infty/(1-\sigma)$. Keep that ceiling above depth 38. On the remaining depths apply the positive recursion $u\mapsto Q_6+K_5u$ with upward rounding 150 times. Every iterate dominates the solution, including paths that leave the finite depth range and later return. The comparison applies to the infinite series, with no length cutoff.

\subsubsection*{Summing the seam paths}
The half transfer bounds one jump through the interior. The seam transfer below joins jumps and intervening correction runs. Its state stores only the displacements needed to test the local geometric restrictions.

\paragraph*{Seam transfer.} Record the incoming run $a$ up to distance 11. Also remember the preceding jump $k$ if $d(k)=1$ and $d(a)\le2$. All larger runs share one state. There are $397+19\cdot6+1=512$ states. Resolve jump displacements through distance six in the finite table. Larger displacements and the long-return sum can precede any run with no remembered jump. For each of the 20 possible starting time classes (exclude the pair of zeros) enforce the geometric tests on the resolved transitions, including possible times of their endpoints. Unknown portions carry no shortcut discount. The first run has no preceding jump. For a start at time $t$, require $t-a_t$, $t-a_t-k_t$ when known, $t+j_t$ and $t+j_t+b_t$ to lie inside any explicitly known time ends. Saturated limits impose no test. Here $j$ is the jump and $b$ the following run.

The total initial run weight is
\[
 G=1+\sum_{i=1}^6\frac{r_i}{(1-r_i)(1-r_{i+1})},\quad
 (r_1,\ldots,r_6)=(s,s,1,s^{-1},s^{-1},1)/v,\quad r_7=r_1.
\]
Indeed the cyclic rays $(1,0),(1,1),(0,1),(-1,0),(-1,-1),(0,-1)$ form unimodular adjacent pairs. Every nonzero displacement uses a positive integer multiple of one and a nonnegative multiple of the next, with distance the sum of the two coefficients. Subtract the exact finite run weights through distance 11 from $G$ for the aggregate state.

For the resulting nonnegative transition matrices $M_i$, find a common positive integer vector $p$ and check $M_i p\le \xi p$ for every class. For any sequence of $q$ classes, iterating this inequality bounds the corresponding product applied to the all-ones vector by $\xi^q p/\min p$. The bound also holds when the next class depends on the state, since the inequality holds for every row of every class. Summing over $q$ and including the initial run gives $U=G(\max p/\min p)/(1-\xi)$. Matrix masses are rounded up at scale $10^8$, the factor $v^{-1/2}$ at $10^7$ and the products of run weights and integer vector entries at $10^3$. Floating point is used to propose the vector. The final row inequalities use integers.

\begin{center}\small
\begin{tabular}{@{}lrrrr@{}}
\toprule
Upper estimates & $K_5$ row & Long returns & $\xi$ & $U$\\
\midrule
Arbitrary Pauli&0.88324&0.003081&0.99768&12,005\\
Depolarizing&0.92342&0.003788&0.97138&1,553\\
\bottomrule
\end{tabular}
\end{center}

\subsubsection*{Adding the ends of a crossing}
\paragraph*{Half ends.} Split off the first and last steps, leaving internal five-step blocks and one remainder of length zero through four. For the whole half end the mark factor $17^{2f-j}$ suffices, with no residue discount. Use the tilt $h^{\pm x}$ in the horizontal direction prescribed by the orientation from its port. Let $S_j$ be the unrestricted mass of an interior block, $S_0=1$. With $\ell'=\lambda_{\rm B}/100$ and a cap $q_e$ of $53u$ for a half axis or $8u$ for a diagonal, in a single unrestricted step use $17q_e+1/17$ times the displacement tilt, with the rough-axis or diagonal mass cap. Let $D$ be the sum over directions. Then
\[
 H=\max_{\text{two signs and zero}}\left[1+D+D^2\frac{\sum_{j=0}^4 S_j}{1-S_5}\right]
\]
bounds each end on a prescribed side. The same sum bounds a crossing contained in one half. The denominators are positive by direct evaluation. A direct seam end (including a free correction step) costs at most $J=1+6s/v+6sv(68\cdot0.001/15+\ell')$.

\paragraph*{One anchor per time and first segment.} For a path visiting a port, fix only the time of the first port. Enumerate its initial half end backwards to the left boundary. Each encoded step or block includes its displacement. If the total horizontal displacement in that direction is $-x$, the port must be in column $x$. There is at most one such column. The upper tables are independent of horizontal translation and already sum over all displacements. Therefore the initial cost summed over all first columns is at most $2H$ for the halves. A direct seam step forces the first column to be one. The bound from each possible first port onwards is uniform in its column. The contribution is at most $(T+1)s^{-L}U(J+2H)^2$.

A path without a port and reaching $W$ contributes at most $2H n(T+1)h^{-W}$ by counting left starts. For an end on the omitted seam, reverse at its column $x\ge L$ and use $2H(T+1)\sum_{x\ge L}h^{-x}$. This last sum in $x$ is at most $s^{-L}v^{-2}/(1-1/h)$ for $L\ge2$. We may therefore take
\[
 A\ge U(J+2H)^2+\frac{2Hv^{-2}}{1-1/h},\qquad B\ge2H .
\]
For arbitrary Pauli and depolarizing links, respectively, the outward estimates for $H$ are $28.209$ and $42.694$. The respective ceilings needed for $A$ are $44{,}147{,}897$ and $12{,}596{,}122$. We round further upwards in the statement.

The factor $n$ thus enters only for paths confined to a half and reaching $W$. Both visits to the reported seam and exits on the omitted seam contribute to the $s^{-L}$ term. We use the integer bounds for $A$ and $B$ before rounding the entries in the table.

\subsection{Physical endpoints and finite distances}\label{sc:finite}
At $L=W=n$ the horizontal displacements of the two end segments give the uniform coefficient $A_{\rm full}$. Retaining the column of each port yields a sharper coefficient $A_n$ for small squares. Applying $A_n$ to a strip cut from a larger patch requires counting the extra ways a path can leave the strip.

\paragraph*{Free correction ends.} When the path starts on a seam correction, absorb the whole initial correction run up to the first jump or the opposite end segment. If its last port is at $x$, it costs exactly $x$ edges and $x\le n/2$. Indeed $x$ is a lower bound on its length, and a horizontal route to either free side is available. The right analogue costs $n-x\le n/2$. No faults are specified on such runs. Once the inner port is fixed, all choices of free time and shortest route impose the same marked-edge requirements. Count them once.

\paragraph*{Other ends.} A marked seam step to a rough side has span one. Every other end follows a strict half from an inner port and takes a last horizontal step of known sign to its rough side. Let $e$ sum the spans of these non-correction ends only, $D$ sum the jump distances and $c$ count all seam correction edges, including free runs. Replacing those corrections by shortest jump connections and horizontal routes for the other ends preserves the required interior boundary. Minimality gives nonnegative slack $\Delta=D+e-c$.

Charging net displacement by $s$ and slack by $v$ gives $s^n v^\Delta\ge s^n$. Runs and jumps retain their weights from Section~\ref{sc:count}. A free end run of length $i$ contributes $z^i$ with $z=s/v<1$. Every other end of span $i$ contributes $h^i$ with $h=sv$.

Write $E_-$ and $E_+$ for the total charged masses of non-correction ends, summed from a fixed port time towards the left and right. The port column is determined by the horizontal span. Set $u=1/15000$ and $\ell'=\lambda_{\rm B}/100$ as above. A direct marked seam step contributes $h(68u+\ell')$. The rough step of a half end has marked mass at most $53u$ and unmarked mass one. No such step has a diagonal displacement.

\paragraph*{Short ends.} Enumerate a terminal word of length $j=1,\ldots,5$ from the seam towards either strict half. Use the terminal table of Section~\ref{sc:count}. Each entry specifies displacement $(x,y,t)$, mark count $f$ and integer mass $m$. The table groups paths by endpoint and unordered marked edges and bounds each group by its largest mass. Unmarked contacts obey the lexicographic free-edge rule. Shortcuts cheaper than the unmarked subchain exclude impossible words. For direction $\sigma\in\{-1,1\}$ and final mark $g=0,1$ include
\[
 m u^f(53u)^g h^{1+\sigma x}
 \quad\text{if}\quad 1+\sigma x>0,\qquad 2(f+g)\ge j+1.
\]
Fixing the port time determines the placement of all marks from the displacements. The relative end time at the free side is unconstrained. The product estimate applies first to encodings of actual simple paths, whose distinct pieces have disjoint marked edges. Dropping that disjointness afterwards adds only nonnegative terms.

\paragraph*{Long ends.} Every remaining end has a six-step terminal word, zero or more interior five-step blocks, a remainder of length zero through four, and the rough step. These lengths are unique. For any piece of length $j$ multiply the marked mass by $h^{\sigma x}17^{2f-j}$ and track $2f-j$ modulo 12. The last step has $\sigma x=1$. If the total excess of marks is $a\ge0$, dividing at the end by $17^{a\bmod 12}$ leaves a factor at least one.

Let $P$ be the six-step table summed over the two halves, $K$ the interior five-step table, $D_1$ the last step, and $I$ the sum of all remainder tables including the empty one. With cyclic convolution $*$ the long-end bound is
\[
 \sum_{r=0}^{11}17^{-r}\left(P*D_1*I*\sum_{i\ge0}K^{*i}\right)_r .
\]
For the uniform estimate solve $V_r=17^{-r}+\sum_{j=0}^{11}K_j V_{(r+j)\bmod12}$ over the rationals and take the scalar product with $P*D_1*I$. The mass of $K$ is below $0.750$ for both link cases.

\paragraph*{Keeping the column.} For the finite estimate keep the span modulo $n$ as a second coordinate. Every physical span lies in $1,\ldots,n-1$, so reducing modulo $n$ can only add weight to its cell. Let $Z=P*D_1*I$. Round $Z,K$ upwards at scale $10^9$ and check $Y\ge Z+K*Y$ componentwise. Starting from the ceiling of $\max Z/(1-\sum K)$ gives an upper iterate. The resulting entries after residue division and addition of the direct and short terms are denoted $E_\sigma(i)$.

\paragraph*{One anchor time.} With at least one jump, choose the time at its first origin. If the path starts with a free correction, the ending column determines its length. Otherwise choose the initial physical end and an ordinary run. Their displacements determine the first jump's origin, including its column. No separate factor of $n$ is needed. For an ordinary run of fixed horizontal displacement $k$ the sum over time displacements is
\[
 g(k)=s^k v^{-|k|}\left(|k|+1+\frac{2}{v-1}\right).
\]
There are $|k|+1$ times at the shortest length and two at each longer length. Set $G=\sum_k g(k)$ and $g_0=g(0)$. Both choices of $s,v$ below obey $z(g_0+1)\le g_0$, hence $g(k)\le g_0$. The initial factor is at most $P=z/(1-z)+E_-G$. At the last jump's destination the remaining span is fixed. A free correction then costs at most $z$, and for each physical end span the last ordinary run has fixed horizontal displacement. Thus the final factor is at most $Q=z+E_+g_0$.

\paragraph*{Counting jumps.} In this subsection $J$ denotes a bound on the total charged mass of one jump uniformly over the 20 time classes above. For an initial ordinary run followed by any number of jump--run pairs we use the same bound $U$ and 512-state comparison from Section~\ref{sc:count}, with no remembered predecessor at entry. Its disjoint shortcut discounts apply only to internal pairs. The first and last jump receive no discount. For one jump we obtain $PJQ$. With at least two, the intervening portion costs at most $U$, giving $PJUJQ$.

With zero jumps two free corrections alone are impossible by $\Delta\ge0$. With one free correction, anchor at the opposite physical end. With two physical ends the horizontal span of the connecting run is fixed. Adding the no-port estimate $Bn h^{-n}$ per time from the half series yields
\begin{align}
 R&\le(T+1)\left(A s^{-n}+Bn h^{-n}\right), \label{eq:all}\\
 A&\ge z(E_-+E_+)+g_0E_-E_++PQ(J+UJ^2). \notag
\end{align}

\begin{center}\small
\begin{tabular}{@{}lrrrrrrrrr@{}}
\toprule
Link & $s$ & $v$ & $E_-$ & $E_+$ & $J$ & $U$ & $A$ & $B$\\
\midrule
Depolarizing & 1.24 & 2.10 & 0.165 & 0.241 & 0.119 & 1,553 & 101 & 86\\
Arbitrary Pauli & 1.11 & 2.21 & 0.141 & 0.195 & 0.165 & 12,005 & 820 & 57\\
\bottomrule
\end{tabular}
\end{center}
The displayed masses are rounded up for reading only. Using the unrounded masses gives right-hand sides for $A$ below $100.616$ and $819.553$. At $T=n$, \eqref{eq:all} first falls below $0.01$ at odd $n=63$ and $157$, respectively. The two positive terms then decrease, as $(n+2)/(n+1)<s$ and $(n+2)/n<h$.

\subsubsection*{Keeping the column at finite distance}
\paragraph*{Finite comparison.} For depolarizing links and fixed $n=T$ retain the current column and the residue of $\Delta$ modulo $M$. Write $\md u$ for the least nonnegative residue. Discard the shortcut discount in this calculation. Dividing the final path weight by $v^{\md\Delta}$ is safe since $\Delta\ge0$. The slack may be negative on a prefix. No prefix is rejected on that basis.

At port $x$ just after a run, let $V_i(r,x)$ bound the remaining sum for incoming state $i$ and residue $r$. The state records the run displacement $a$ through radius $R_0$ and the preceding jump $k$ if $d(k)=1$ and $d(a)\le m_0$. Longer runs share one state. An initial free correction has state $F$. A direct exit contributes $E_+(n-x)v^{-\md{r+n-x}}$ in every row.

For jump $j$ set $y=x+j_x$ and $q=\md{r+d(j)}$. Write $\delta(y)=\min\{y,n-y\}$ for the distance to the nearer rough boundary. At interior $y$ multiply the jump mass by the sum of the allowed continuations.
\begin{itemize}\setlength{\itemsep}{3pt}
\item A final free correction gives $z^{n-y}v^{-\md{q-(n-y)}}$ when $2(n-y)\le n$.
\item Each ordinary run $b$ to $y'=y+b_x$ contributes
$s^{b_x}v^{-d(b)}V_{i'}(\md{q-d(b)},y')$ for the updated state $i'$. Keep $1\le y'<n$ and $d(b)\le\delta(y)+\delta(y')$. For a long run of given displacement $b_x$ and length $d$, use multiplicity $d+1$ when $d=|b_x|$, two when $d>|b_x|$ and zero otherwise.
\end{itemize}

\paragraph*{Compatibility.} For $d(j)\le H$ and two resolved ordinary runs, apply the \hyperref[sc:pairing]{two alternative pairings of Section~\ref*{sc:count}}. Retain the same tests for repeated ports, forced axial intersections and the remembered port $-a-k$. Free runs require different pairings because their outer endpoints may move.

For $F$ entering and ordinary $b$ leaving, removing both runs allows the pairing of $x$ with $y$ or $y'$ and the remaining port with a free side. Using the left side yields $d(b)\le\min\{d(j)+j_x+b_x,d(j+b)+j_x\}$. For ordinary $a$ and a free exit, using the right side gives $d(a)\le\min\{d(j)+j_x+a_x,d(a+j)+j_x\}$. With two free runs one needs $n-j_x\le d(j)$. Unresolved runs may bypass these tests.

\paragraph*{Why the residue helps.} A path with $\Delta=3$ initially receives the factor $v^3$ even though the proof needs only a factor of one. With $M=4$ or $8$ the residue removes that entire excess. Even if $\Delta\ge M$ the remaining factor is still at least one.

\paragraph*{Time and long excursions.} Unit jumps use four possible origin classes, $t=0$, $1\le t\le T-2$, $t=T-1$ and $t=T$. Within a class take the largest mass for each displacement. Enforce the known initial or final time limits on the jump and resolved neighboring endpoints. Sum unit jumps within each class before maximizing over classes. Larger resolved jumps use the maximum over all time classes. For $d(j)>H$ keep the horizontal shift and slack increment and forget the geometry.

The jump tables enumerate physical returns through 17 steps. At 18 and above the infinite half-transfer bound of Section~\ref{sc:count} controls their total charged mass. Multiply it by the largest continuation over all new columns and residues, with no remembered jump. This includes the final free option. The long-return tail is included at every iteration.

\paragraph*{Integer verification.} Let $\mathcal F$ sum the direct term and the allowed transitions with the upper envelopes above. For a floating-point proposal rounded to the integer grid, let $\widehat p$ be the upward-rounded update of $p$. We check $\mathcal F(p)\le\widehat p\le p$ in every row, using scale $10^8$ ($10^9$ for half transfers) and bounding products before fixed-width arithmetic. By positivity, iterating from zero bounds the continuation by $\widehat p$ for every jump count and hence in the limit.

Let $D_p(q,y)$ sum ordinary runs with no prior jump and continuation bounded by $p$. Anchor time at the inner end of a free left run or at the first port of a physical left end. A physical end of span $x>n/2$ can also close directly by a free right run, with no intervening jump. Its length is $n-x$, so the full slack $\Delta=2x-n$ is known. Removing the entire factor $v^\Delta$ gives the last term in the coefficient replacing $A$ in \eqref{eq:all},
\[
 A_n=\sum_{x=1}^{(n-1)/2}z^x\widehat p_F(\md{-x},x)
     +\sum_{x=1}^{n-1}E_-(x)D_p(\md{x},x)
     +\sum_{x=(n+1)/2}^{n-1}E_-(x)z^{n-x}v^{-(2x-n)} .
\]
The first sum includes a free left run followed directly by a physical right end. The second includes two physical ends joined by an ordinary run. Paths without a port retain $B=86$.

For the physical boundary, take $v=2.10$. The tuple $(s,R_0,H,m_0,M)$ is $(1.22,8,6,2,12)$ for odd $29\le n\le49$ and $(1.19,6,4,1,4)$ for odd $51\le n\le61$. For the former group the coefficient ceilings appear in the strip table below, before the cut adjustment. For the latter they are $0.111806,0.111888,0.111960,0.112031,0.112095,0.112157$ in order. The largest risk bounds in these groups are below $0.766\%$ and $0.082\%$, respectively. For all odd $n\ge63$ the decreasing bound~\eqref{eq:all} at $s=1.24$ is below $0.842\%$. This proves the claim for the full strip without assuming monotonicity of the decoder risk.

\subsubsection*{Cutting the patch before the physical edge}
Now take $L=W<n$ and keep the depolarizing link model. A path crossing to $x=L$ may use a diagonal at its last step. We compare the additional exits to those of the width-$L$ physical problem.

From $x=L-1$ a physical exit is horizontal. At the cut, displacement $(1,0,0)$ in $(x,y,t)$ competes with $(1,0,1)$ and $(1,-1,0)$. Write $u=1/15000$ and $\ell'=8(0.01)/15$. The two diagonal contributions are at most $8u$ each and carry no link mass. The horizontal bounds follow from the physical edge templates of Theorem~9. Adding the possible marked exits gives
\begin{center}\small
\begin{tabular}{@{}lccc@{}}
\toprule
Origin & Physical end cap & Cut end cap & Ratio bound\\
\midrule
Strict half & $53u$ & $(45+8+8)u$ & $61/53$\\
Seam & $68u+\ell'$ & $(60+8+8)u+\ell'$ & $61/53$\\
\bottomrule
\end{tabular}
\end{center}

\paragraph*{Unmarked exits.} From a strict half all edges from the same vertex to free terminals have the same detector column. The unit-weight decoder keeps the lexicographically first representative. Given the interior endpoint there is at most one unmarked exit. A step from the seam to a strict half at $x=L$ has two free ends in the half problem and cannot occur in a minimum correction. A free seam run has length equal to its horizontal span. All its possible routes impose the same empty set of marked edges.

\paragraph*{The comparison.} Fix the last interior vertex and the preceding marks. Summing its marked exits or retaining its unique correction option costs at most $\gamma=61/53$ times the corresponding physical-end allowance. Each exit advances by one column, and the terminal time and row are free. The horizontal charge and mark count therefore agree in the comparison. In particular, if a half end has $f$ marks before the last step and a final mark flag $g$, then the same half-occupancy test $2(f+g)\ge\text{length}$ applies. The factor occurs only once, at the end of the crossing.

\paragraph*{Paths visiting a port.} Use the same decomposition as for physical endpoints. At width $L$ the interior seam metric and free distances are unchanged. The half-word tables already allow unrestricted intermediate rows, subject to staying in the chosen half. Enlarging the physical height from $L$ to $n$ introduces no factor for a path anchored at the seam. The time of its first port, or of the first jump after a free run, has $T+1$ choices. Its column follows from the initial displacement.

If an edge to an interior port wins the lexicographic comparison, it also wins among the interior port candidates alone. Thus the original contact restrictions still apply. Shortest interior replacements fit in the coordinate box between their endpoints. For a free end a horizontal replacement to the cut is always available. These facts preserve the comparisons used to discard impossible crossings.

\paragraph*{Positive comparison.} For each initial segment the remaining sum consists of a nonnegative ending term and nonnegative transitions to further runs. The calculation retains the column and the residue of the unused correction length. Only the right ending term changes. For each jump and run the replacement with the same terminal span uses the same residue. Let $\mathcal F$ act on the continuation bounds for the physical end and $\mathcal F_{\rm cut}$ on those for the artificial end. Every ending option increases by at most $\gamma$. All coefficients multiplying further continuations keep their old upper bounds. Sums and maxima preserve the comparison. The bound $\mathcal F(p)\le p$ then gives
\[
 \mathcal F_{\rm cut}(\gamma p)\le \gamma\mathcal F(p)\le\gamma\widehat p\le\gamma p .
\]
The zero-jump term with a free right exit is unchanged. Thus the same factor $\gamma$ bounds all three sums. For the uniform estimate apply the exit comparison before summation.

\paragraph*{Time classes.} For all $T\ge8$ the possible pairs $(\min(6,T-t),\min(2,t))$ are exactly $(6,0),(6,1)$ and $(i,2)$ for $0\le i\le6$. The resolved unit-jump filters test relative time offsets of magnitude at most $8+1$. Thus using $L\ge29$ as an inactive time limit in the comparison is valid also when $T>L$. Runs beyond the retained radius use an upper sum over time offsets.

\paragraph*{Paths avoiding ports.} A crossing with no port stays in one half. Its original end series allows all step directions at each end, including both diagonals. Its two-half coefficient is below 86. Here the number of possible starting rows scales with the actual height $n$. Let $\capA_L$ denote the physical coefficient $A_L$ just computed, or the uniform coefficient for the full strip for larger widths. With $v=2.10$ the combined estimate is
\begin{equation}
 R_{L,L}\le \risk(n,T,L)
  =(T+1)\left[\gamma\capA_L s^{-L}+86n(sv)^{-L}\right].
 \label{eq:strip}
\end{equation}

\paragraph*{Finite range.} For $31\le n\le1{,}097$ use the table at $s=1.22$. The third column rounds the physical-end coefficient upwards. The final column evaluates \eqref{eq:strip} at the largest odd distance in the row with $T=n$. Both terms increase with $n$ at fixed $L$ when $T=n$. Shorter durations down to eight rounds obey the same ceiling.

\begin{center}\small
\renewcommand{\arraystretch}{1.08}
\begin{tabular}{@{}rrrr@{}}
\toprule
Odd distances & $L$ & $\capA_L$ & Risk ceiling\\
\midrule
31--33 & 29 & 0.081545 & $0.9989\%$\\
35--47 & 31 & 0.083694 & $0.9724\%$\\
49--69 & 33 & 0.085665 & $0.9752\%$\\
71--103 & 35 & 0.087493 & $0.9942\%$\\
105--151 & 37 & 0.089358 & $0.9971\%$\\
153--221 & 39 & 0.090975 & $0.9961\%$\\
223--325 & 41 & 0.092420 & $0.9984\%$\\
327--477 & 43 & 0.093820 & $0.9985\%$\\
479--701 & 45 & 0.095176 & $0.9994\%$\\
703--1,029 & 47 & 0.096490 & $0.9988\%$\\
1,031--1,097 & 49 & 0.097813 & $0.7252\%$\\
\bottomrule
\end{tabular}
\end{center}

\paragraph*{All larger odd distances.} For $n\ge1{,}099$ use the uniform coefficient $\capA_L=101$ at $s=1.24$. Choose $L=77+2j$ with the least integer $j\ge0$ for which $n+1\le1{,}100s^{2j}$. Then $L=O(\ln n)$. Since $sv>s^2$,
\[
 \risk(n,T,L)\le1{,}100\cdot101\gamma s^{-77}
                  +86(1{,}100)^2(sv)^{-77}<0.008191 .
\]
The change of coefficients at 1,099 is a choice of sufficient bounds.

\paragraph*{Savings.} The ratio $Q_{L,L}/Q_{n,n}=(b_L-1)/(b_n-1)=(L-1)/(n-1)$ decreases across each constant-width interval. For $j=0$ it is at most $76/1{,}098$. For $j\ge1$ the denominator exceeds $1{,}100s^{2j-2}-2$. This gives a ratio below $11/125$ at $j=1$, and the denominator bound increases by more than $250/11$ per step while the numerator increases by two. Checking the finite intervals shows that this ratio is at most $8.8\%$ for $n\ge501$.

\medskip\noindent\begin{minipage}{\linewidth}
\phantomsection\label{sc:interface31}\textbf{A direct report at distance 31.} The first row covers $n=T=31$ with depolarizing links and full coverage. It gives $W=L=29$, or 897 bits, for $R<1\%$. Below we keep that target and change how the contacts are represented. The \hyperref[sc:samedecision]{seven-column comparison} in Section~\ref{sc:rawcost} instead keeps the decision fixed.\par\medskip
\phantomsection\label{sc:interface}\textbf{A distance-65 interface.} For $n=T=65$, the row $49$--$69$ in the table gives $L=W=33$. Substituting its rounded physical coefficient in Eq.~\eqref{eq:strip} gives
\[
 R_{33,33}\le 66\left[\frac{61}{53}\,0.085665\,(1.22)^{-33}
                    +86\cdot65\,(2.562)^{-33}\right]<0.00920 .
\]
The first term includes the artificial exit. The second uses the actual height 65. With $k=32$, the counts in Section~\ref{sc:count} give
\begin{center}\small
\begin{tabular}{@{}lrrrr@{}}
\toprule
Strip & Bits & Payload rate & Values per module & Values per cycle\\
 & & ($\mathrm{Gbit\,s^{-1}}$) & & (mean)\\
\midrule
$L=W=65$ & 4,225 & 4.225 & 139,392 & 557.568\\
$L=W=33$ & 2,113 & 2.113 & 69,696 & 278.784\\
\bottomrule
\end{tabular}
\end{center}
The rates assume a window $\Delta=1\,\mu{\rm s}$ for the entire packet after readout, excluding framing and propagation. Spreading the same 4,225 bits over 65 rounds of $1\,\mu{\rm s}$ would average $65\,{\rm Mbit\,s^{-1}}$ if the bits were ready earlier. Section~\ref{sc:late} asks which bits must wait. Appendix~\ref{app:contract} considers a decision due before readout.\par
The local query bound counts values inspected. Converting this count to a rate requires a schedule. If all $Q$ reads take place within $\Delta_Q$, a clock frequency $f$ and capacity $u$ values per cycle must satisfy $u f\Delta_Q\ge Q\ge Q^*$ (Section~\ref{sc:tradeoff}). The table gives $Q_{L,W}/(f\Delta_Q)$ at $250\,{\rm MHz}$ and $\Delta_Q=1\,\mu{\rm s}$. For $W=L=33$, at least one cycle supplies $\lceil278.784\rceil=279$ values. Earlier reads can reduce this peak.
\end{minipage}

% finite projection
\subsubsection*{A random 193-bit projection at distance 31}\phantomsection\label{sc:projection}

Instead of reporting a list of individual contacts, A can exploit the geometry of the \emph{sum} of both modules' contact vectors. Its nonzero entries are endpoints of residual error paths (Fig.~\ref{fig:contracted}). We first reduce the seam to a central interval. Two distinct failures then need bounds. B can infer the wrong boundary from its parities, or a correction consistent with the right boundary can connect the two sides incorrectly.

\paragraph{Finite guarantee.} In the circuit of Section~\ref{sc:geom}, take a uniform hidden bit, all local rates $0.001$ and depolarization $0.01$ on both Bell link types. With independent public randomness, one message of exactly 193 bits gives frame error $R<0.6062\%$ at full coverage. Decoding can take exponential time.

\begin{wideexplanation}
\resizebox{.95\linewidth}{!}{%
\begin{tikzpicture}[x=1cm,y=1cm,>=Stealth,font=\sffamily\small,ink/.style={teal!65!black},arr/.style={->,line width=.75pt,teal!65!black},head/.style={font=\sffamily\bfseries\small,anchor=west}]
\node[head] at (-.1,4.1) {a\quad Contract the two ends of the seam};
\begin{scope}[yshift=5pt]
\fill[blue!7] (0,.60) rectangle (2.08,3.12);
\fill[teal!22] (2.08,.60) rectangle (5.72,3.12);
\fill[orange!9] (5.72,.60) rectangle (7.80,3.12);
\foreach \k in {0,...,30}{\draw[gray!65,very thin] (.26*\k,.60)--++(0,2.52);}
\foreach \j in {0,...,8}{\draw[gray!65,very thin] (0,.60+.315*\j)--++(7.8,0);}
\draw[teal!65!black,thick] (2.08,.60) rectangle (5.72,3.12);
\foreach \x/\v in {1.04/1--8,3.9/9--22,6.76/23--30}{\node at (\x,3.43) {\v};}
\draw[arr] (1.75,1.86)--(.32,1.86);
\draw[arr] (6.05,1.86)--(7.48,1.86);
\node[fill=teal!7,inner sep=3pt,align=center] at (3.9,1.86) {$14\times 32$\\active contacts};
\node at (1.04,.25) {Left};
\node at (3.9,.25) {448 positions};
\node at (6.76,.25) {Right};
\end{scope}
\draw[gray!65] (8.1,.1)--(8.1,4.28);
\node[head] at (8.38,4.1) {b\quad Combine the two projected records};
\foreach \y/\m/\fillc in {3.15/A/blue,1.63/B/orange}{
\node[draw=\fillc!60!black,fill=\fillc!8,rounded corners=2pt,minimum height=.77cm,minimum width=1.45cm] at (9.32,\y) {$u_{\m}$};
\draw[arr] (10.1,\y)--(11.05,\y);
\node[draw=teal!65!black,fill=teal!8,minimum height=.77cm,minimum width=1.65cm] at (11.96,\y) {$\Phi u_{\m}$};}
\node[font=\sffamily\footnotesize] at (11.95,2.47) {192 bits each};
\draw[arr] (12.8,3.15) -| (13.52,2.71);
\draw[arr] (12.8,1.63) -| (13.52,2.07);
\node[draw=teal!65!black,circle,inner sep=3pt] at (13.52,2.39) {$\oplus$};
\draw[arr] (13.85,2.39)--(14.57,2.39);
\node[draw=purple!65!black,fill=purple!6,minimum width=1.35cm,minimum height=.8cm] at (15.29,2.39) {$\Phi\eta$};
\node[align=center] at (12.17,.54) {Only A sends a projection.\\One frame bit completes its 193-bit message.};
\end{tikzpicture}}
\caption{\textbf{How the projection uses both records.} Each active seam column includes all 32 detector planes. Horizontal grid lines group planes for clarity. B knows $u_B$, so receiving $\Phi u_A$ is enough to compute $\Phi(u_A\xor u_B)$. The decoder estimates the joint boundary $\eta$ without reconstructing A's masked record.}\label{fig:contracted}
\end{wideexplanation}

\paragraph{Contracting the seam.}
Use the local corrections $C_A,C_B$ of Section~\ref{sc:match} with $W=31$. Write $a_i=d_i\xor\partial C_i$ on the seam and let $u_i$ be its restriction to columns 9 through 22. These $14\times32=448$ ports remain active. Contract columns 1 through 8 of the seam into the left rough side and columns 23 through 30 into the right. Each side becomes a single terminal.

The residual chain $E'=E\xor C_A\xor C_B$ has even degree away from ports and rough sides. Its active boundary is $\eta=u_A\xor u_B$. For each module set
\[
 g_i=\mathcal L(C_i)\xor\bigoplus_{x=1}^{8}\bigoplus_{t=0}^{31}a_i(x,k,t).
\]
The left terminal now has degree $\Lambda\xor g_A\xor g_B$ modulo two. Summing degrees over the contracted vertices counts each internal edge twice and each outgoing edge once.

For a shared binary matrix $\Phi$ of size $192\times448$, A sends $(\Phi u_A,g_A)$. B forms $\Phi\eta$ and $g_A\xor g_B$. From $\Phi\eta$, B estimates $\eta$ and finds a minimum unit-weight correction on the central seam with the estimated boundary $\widehat\eta$ and free terminals. In coordinates $i=x-8$, the free sides are at 0 and 15 and the steps are $(1,0),(0,1),(1,1)$ and their inverses. B adds the left parity of this correction to $g_A\xor g_B$. Use fixed tie rules throughout.

Each module queries $(15\cdot30+22)\cdot32=15{,}104$ values. All 193 bits may wait for readout. The seven-column decoder in Section~\ref{sc:rawcost} uses this budget for 192 individual contacts and a frame bit (Table~\ref{tab:widthdetail}).

\subsubsection*{How residual paths constrain the contacts}
For analysis, split $E'$ into edge-disjoint paths and cycles independently of the public seed. Cut at every port and rough side. Discard interior cycles and paths with both ends contracted to the same vertex. Each has zero active boundary and even left parity. Neither module needs this decomposition. Use two tables before applying the distance weights of the central seam.

For displacement $j=(j_x,j_t)$ from time $t$, $J_t(j)$ sums the weights of a direct seam edge and returns of lengths 2--17 through either half (Section~\ref{sc:count}, $s=v=1$, time class $(\min(6,31-t),\min(2,t))$). For a path to the left ($-$) or right ($+$) rough side at distance $d$, use $e_\pm(d)=E_\pm(d)/h^d$ from Section~\ref{sc:finite} with span modulus 31 and $h=1.22\cdot2.10$. This includes the direct step and all longer ends.

\paragraph{Pieces charged separately.} First set aside returns of length at least 18. In the half transfer of Section~\ref{sc:count} set $s=v=1$, retaining the mark factor and its residue. One linear form suffices because all six now agree. The five-step kernel has maximum row sum below $0.202$. Summing the two halves gives a bound $p_{18}$ per starting port. Each return between distinct ports contributes at both ends, so the probability of any is at most $(30\cdot32/2)p_{18}\le0.001446891786$.

Also set aside any single piece connecting the contracted terminals without an active port. The three possibilities are two physical ends, one physical end and an opposite omitted port, or two opposite omitted ports. Their combined probability is at most
\[
 32\cdot31\cdot86h^{-31}
 +32\sum_{d=23}^{30}\bigl[e_-(d)+e_+(d)\bigr]
 +\sum_{x=1}^{8}\sum_{t=0}^{31}\sum_{j:\,x+j_x\ge23}J_t(j)
 \ \le\ 0.000000018433 .
\]
The first term uses the no-port estimate of Section~\ref{sc:count}. The last term counts short jumps from left to right. Let $\mathcal G$ denote absence of both kinds of exceptional piece.

\paragraph{Labels and their weights.} On $\mathcal G$, group the remaining pieces by their unordered endpoints after contraction and let $Z_e$ be the parity of the number with label $e$. For the incidence matrix $D$ restricted to active ports, $DZ=\eta$. Labels from the same port to opposite terminals remain distinct even though their columns in $D$ agree. They contribute differently to the left parity.

For a pair of active ports in increasing $(x,t)$ order use $q_e=J_t(j)$ from the first port. For the two terminal labels at $(x,t)$ use
\[
 q_{x,t,-}=e_-(x)+\sum_{j:\,x+j_x\le8}J_t(j),\qquad
 q_{x,t,+}=e_+(31-x)+\sum_{j:\,x+j_x\ge23}J_t(j).
\]
There are 70,679 labels of positive weight, all with $q_e<1/2$. Set $Z=0$ outside $\mathcal G$ for the probability calculation only. For any label set $I$,
\[
 \Pr(Z_e=1\ \text{for all }e\in I)\le\prod_{e\in I}q_e .
\]
Indeed choose one path per occupied label. Their marked edges are disjoint. For each possible collection, first bound the joint requirement on these edges by Section~\ref{sc:match}. Only then enlarge the sum over witnesses to a product of sums by allowing all combinations. The same argument permits any prescribed orientation of each path if its weight is taken from that origin.

\subsubsection*{Recovering the active boundary}
Order the active ports by $(x,t)$ and take $\Phi=[I_{192}\mid U]$ with $U_{ij}=\xi_{i+255-j}$ for zero-based indices. The 447 bits $\xi$ are independent fair public coins, independent of the block. Two distinct boundaries cannot collide if their difference is confined to the identity block. Otherwise let $j_0$ be the first nonzero position in the last 256 coordinates of the difference. Row $i$ introduces the fresh bit $\xi_{i+255-j_0}$ and uses only lower indices for the other nonzero positions. The collision probability is therefore $2^{-192}$ in this case.

B maximizes $P(z)=\prod_e q_e^{z_e}(1-q_e)^{1-z_e}$ over binary vectors with $\Phi Dz=\Phi\eta$ and sets $\widehat\eta=Dz$. A terminal label at each port guarantees feasibility. The product ranks candidates even when the labels are dependent.

\paragraph{Cost of compression.} Set $\Pi(z)=P(z)^{4/5}/S_0$ with $S_0=\prod_e[q_e^{4/5}+(1-q_e)^{4/5}]$. Fix a block in $\mathcal G$ with $Z=z$. Since $\sum_{z'}\Pi(z')=1$, at most $1/\Pi(z)$ candidates score at least as highly as $z$. Only those with a different boundary can change the estimate. A union bound over these candidates gives conditional error over the public seed at most
$\min\{1,2^{-192}/\Pi(z)\}\le 2^{-48}\Pi(z)^{-1/4}$.

To average this inequality, put $a_e=((1-q_e)/q_e)^{1/5}\ge1$. Expanding $\prod_e[1+(a_e-1)Z_e]$ gives only nonnegative coefficients. Applying the joint occupancy bound term by term gives $\E\prod_e a_e^{Z_e}\le\prod_e(1-q_e+q_ea_e)$. Extending the expectation of the positive upper bound to all blocks therefore gives
\[
 \Pr(\mathcal G,\widehat\eta\ne\eta)
 \le 2^{-48}S_0^{1/4}\prod_e (1-q_e)^{-1/5}(1-q_e+q_ea_e)
 = 2^{-48} S_0^{5/4}\le 0.000222577080 .
\]
The last inequality uses upward rounding of the fifth roots and successive products at scale $10^{22}$, followed by an integer comparison of fourth powers.

\subsubsection*{When can the correct boundary still give the wrong frame?}
On $\mathcal G$ with $\widehat\eta=\eta$, superpose the occupied labels and the seam correction. All active ports have even degree. A wrong frame gives odd degree at each terminal, hence a simple path between them. We can keep parallel edges distinct. A label counts as one edge between its contracted endpoints regardless of the route of its physical witness.

\paragraph{A crossing of width 15.} Use the finite comparison of Section~\ref{sc:finite} on this path. In the central coordinates the distance to a free side is the horizontal span. Replacing the correction runs by shortest connections for the labels preserves the imposed boundary, so the sum of label distances minus the total run length is $\Delta\ge0$. Here $s=1$ and $v=12/5$. The path factor $v^{\Delta-(\Delta\bmod24)}$ is at least one. This comparison needs no discount for consecutive jumps.

For an internal jump $j$ use $J_t(j)v^{d(j)}$ in the direction of traversal. For a terminal at central distance $i$ use
\[
 \widetilde E_\pm(i)=v^i\left[e_\pm(8+i)
       +\max_t\sum_{j:\,\pm j_x\ge i}J_t(j)\right],
 \qquad 1\le i\le14 .
\]
The physical ends retain their original distances $8+i$, whereas the correction pays only $i$. Returns of at least 18 steps have already been charged. The central transfer thus uses only the finite jump tables.

In the continuation and initial sums of Section~\ref{sc:finite}, substitute width 15, $\widetilde E_\pm$ for $E_\pm$, and $(R_0,H,m_0,M)=(6,6,2,24)$. Keep the four time classes for unit jumps with $T=31$. There are 127 resolved run displacements, $19\cdot6$ additional states remembering a preceding unit jump, one unresolved state and one free state. The integer comparison at scale $10^8$ gives $\mathcal F(p)\le\widehat p\le p$ in all $243\cdot24\cdot14=81{,}648$ entries. Summing the three initial terms, including the direct free exit, and allowing 32 anchor times bounds the probability of this crossing by $0.004391567570$.

\paragraph{Total frame error.} Adding the central crossing, long returns, crossings without an active port and projection errors gives
\[
 R\le 0.004391567570+0.001446891786+0.000000018433+0.000222577080
   =0.006061054869<0.01 .
\]
The displayed terms are rounded up separately. The companion software sums before rounding up, giving $0.006061054867$. Averaging over faults and the public seed guarantees that some fixed matrix achieves this bound for the stated noise law. The calculation does not select a matrix.

The 193 bits suffice to infer the frame. The minimum remains open. Recovering the hidden input can cost one additional bit. The linear projection follows nonlinear local matching, whereas the lower bound in Section~\ref{sc:rawcost} applies to parities of raw measurements.
% end finite projection

% begin integration fraction
\subsubsection{How many projections meet the target?}\label{sc:fractions}

The preceding score bound treats every path pattern separately. Counting only patterns that can beat the true one gives a shorter sufficient message and controls the fraction of unsuccessful matrices. The rule still searches for a highest-scoring pattern. Section~\ref{sc:fixedpacket} instead specifies a single matrix with a different, directly implementable receiver.

Let $m$ be the number of projected bits, $1\le m<448$, and $k=448-m$. Use $\Phi_m=[I_m\mid U]$, with $U_{ij}=\xi_{i+k-1-j}$ for $0\le i<m$, $0\le j<k$. All 447 seed coordinates occur in the first row or first column, so the matrices are distinct and equiprobable. Changing $m$ resizes both blocks. Simply truncating rows of $\Phi_{192}$ could leave input coordinates uncovered. The earlier collision argument gives probability at most $2^{-m}$ for each distinct pair of syndromes.

\paragraph{A list determined before the matrix is drawn.}
The three geometric terms above, including closure with the true syndrome, sum to at most $a=0.005838477789$. The remaining event is $\mathcal G\cap\{\widehat\eta\ne\eta\}$. Write $L_0=64$, $a_e=\lfloor L_0\log_2((1-q_e)/q_e)\rfloor$, $w_e=a_e+1$, and $J=\sum_e w_e Z_e$. If $P(z)\ge P(Z)$ then $\sum_e a_e z_e\le J$. The number of such candidates, including ties, is bounded by
\[
 N(j)=\sum_{i=0}^j [x^i]\prod_e(1+x^{a_e})\quad\text{at } j=J.
\]
For any family $\mathcal F$ of matrices of uniform mass $\mu>0$, conditioning on membership raises each collision bound by at most a factor $1/\mu$. A union bound for each physical block followed by averaging gives
\[
 \E[R(\Phi_m)\mid\Phi_m\in\mathcal F]\le
 a+\E\min\{1,N(J)/(\mu\,2^m)\}.
\]
The physical block is independent of the chosen seed, even when membership in $\mathcal F$ is determined by the population risk of a matrix.

\paragraph{Controlling dependent labels.}
For each occupied label on $\mathcal G$, choose one path piece. Each marked edge requires one realized physical signature. Distinct edges have distinct witnessing locations, as a location contributes at most one nonempty signature. A witness requires only these signatures. Its occurrence places no conditions on other locations or on how a matching is chosen. The pieces have disjoint marked edges, hence their witnesses can be chosen with disjoint location sets. For each label the sum of witness probabilities is bounded by $q_e$. Indeed, sum first over injective assignments of locations to marked edges and then relax injectivity in the sum of products. When paths give the same required marks, one occurrence suffices. The return counts and exit bounds of Section~\ref{sc:count} include every admissible set of marks. In particular the exit weight after removal of the residue is $17^{2f-j-[(2f-j)\bmod12]}\ge1$ for $f$ marks on an admissible piece of length $j$.

Let $B_e$ be independent Bernoulli variables of parameters $q_e$ and $Y=\sum_e w_e B_e/L_0$. For any nondecreasing convex function $g$,
\[
                        \E g(J/L_0)\le \E g(Y).
\]
To prove this, let $V_A$ be the largest total weight of disjoint realized witnesses from labels in $A$, allowing at most one per label, with weights $v_e=w_e/L_0$. Then $V_{\rm all}\ge J/L_0$, also outside $\mathcal G$ by our zero convention. For $e\in A$ put $V_0=V_{A\setminus\{e\}}$. For each witness $h$ of $e$, define $V_h$ by excluding from this last maximum every witness touching the support of $h$. If adding $e$ increases the maximum, some realized $h$ gives $V_A=v_e+V_h$. Hence
\[
 0\le g(V_A)-g(V_0)
 \le\sum_{h\text{ of }e}\mathbf1_{\{h\text{ occurs}\}}
       [g(V_h+v_e)-g(V_h)] .
\]
The event in the indicator is independent of $V_h$. Convexity makes the bracket nondecreasing in $V_h\le V_0$. Taking expectations gives the upper bound
$(1-q_e)\E g(V_0)+q_e\E g(V_0+v_e)$ for $\E g(V_A)$. Induction, applied to both translated functions, proves the claim. This step uses disjoint physical witnesses in addition to the joint occupancy bounds.

\paragraph{Finite comparison.}
For each $(b,t)$ in the table, with $x_+=\max(x,0)$, set
\[
 g_t(x)=2^{-20}+2^{-12}(x-t+26)_++\tfrac5{49}(x-t+10)_+ .
\]
Integer coefficient counts verify $\min\{1,4N(j)/(3\cdot2^b)\}\le g_t(j/L_0)$ for $0\le j<tL_0$. Above this range the last term exceeds one. Whenever $m\ge b$ and $\mu\ge(3/4)2^{b-m}$, the right-hand column bounds the conditional mean risk.
\begin{center}\small
\begin{tabular}{@{}rrrr@{}}
\toprule
$b$ & $t$ & Upper bound on $\E g_t(Y)$ & Upper bound on $a+\E g_t(Y)$\\\midrule
155 &151&0.004113449984&0.009951927773\\
179 &179&0.000158321470&0.005996799259\\
192 &195&0.000020411895&0.005858889684\\\bottomrule
\end{tabular}
\end{center}
The script \texttt{interface/projection/fraction.py} checks each floor by integer powers, counts the coefficients through degree $195L_0$, and groups equal Bernoulli parameters and weights. For a group with count $B$, weight $w$ and independent previous sum $S$, it evaluates $\E(S+wB-d)_+$ by averaging the previous positive parts at $d-wB$. When $wB>d$, the term is $\E S+wB-d$, so the binomial tail enters through its mass and first moment. The script encloses rounding errors at scale $10^{36}$. A separate check using only joint occupancy bounds and the exponential envelope $2^{5(j/L_0-163)/32}$ at $m=165$ gives $R\le0.009917455724$ on average.

Taking $\mathcal F$ to be the set with risk at least $0.01$, the first row rules out mass $(3/4)2^{155-m}$ or larger. Thus
\[
 \Pr_{\Phi_m}\{R(\Phi_m)\ge0.01\}<\tfrac34\,2^{155-m},
 \qquad 155\le m<448.
\]
Including the frame bit, 156 bits suffice on average. At 193 bits the bad fraction is below $3/2^{39}$. Even after fixing any 37 seed coordinates, the conditional mean stays below $1\%$ when the other 410 coordinates are uniform. None of these averages selects the matrix used in the timing study.
% end integration fraction

% begin integration fixed
\subsubsection{A fixed 193-bit message at distance 31}\label{sc:fixedpacket}

At $n=T=31$, the direct strip with $W=L=29$ certifies frame error below $1\%$ with 897 bits (Section~\ref{sc:finite}). B only needs the parity at one end of the seam. Pairing contacts in time lets B infer it on a smaller graph.

\paragraph*{Finite guarantee.}
Take the circuit of Section~\ref{sc:geom} with a fair hidden bit, independent local faults at $0.10\%$ and depolarization at $1\%$ in both types of Bell factory. A fixed one-way message gives
\[
 b=193,\qquad Q_A=Q_B=15{,}072,\qquad R_Z\le 0.007243022774
\]
at full coverage. Here $R_Z$ is the risk of misidentifying the frame $\Lambda$. Recovering the hidden bit itself can require one further bit. The direct seven-column strip and the window of Section~\ref{sc:pairedwindow} spend the same payload on different reports. The bound applies to the pairs below. The minimum budget remains open.

\par\medskip\noindent\textbf{The packet and the receiver.} Both modules use minimum unit-weight half corrections $C_i$ at $W=31$, retaining the free-edge representatives of Section~\ref{sc:match}. On the seam, $a_i=d_i\xor\partial C_i$ combines the detector share with the local correction. For columns $10\le x\le21$ and $0\le r<16$, form
\[
 m_i(x,r)=a_i(x,k,2r)\xor a_i(x,k,2r+1),\qquad
 g_i=\mathcal L(C_i)\xor\bigoplus_{x=1}^{9}\bigoplus_{t=0}^{31} a_i(x,k,t).
\]
A sends $(m_A,g_A)$. This specifies the matrix completely. Each of its $12\cdot16$ rows selects a disjoint temporal pair. The parities act on the output of local matching. Each module inspects $(15\cdot30+21)32$ detector values or shares. The entire message may depend on readout.

Identify the physical left side and all ports at $x\le9$ with terminal L, and the right side and all ports at $x\ge22$ with terminal R. The remaining vertices are the pairs $(x,r)$. In the residual chain $E'=E\xor C_A\xor C_B$, every vertex outside the ports and rough sides has even degree. Summing degrees in a group cancels its internal edges. Thus the interior boundary after contraction is $m_A\xor m_B$, and the degree of L modulo two is $\Lambda\xor g_A\xor g_B$.

Use a rectangular grid on these 12 columns and 16 time pairs, with horizontal exits to the two terminals. B finds a minimum correction $C$ with this interior boundary, at cost 254 per horizontal step and 255 per vertical step. It returns $g_A\xor g_B\xor\mathcal L(C)$, where $\mathcal L(C)$ counts exits at L modulo two. B may choose among minimum half corrections using the received contacts. We use the final choice to define $E'$ throughout. Section~\ref{sc:fixedtest} gives the implementation and its tie rules.

\paragraph*{Why a tied closure gives a unique answer.}
The cost is $254\ell+v$ for length $\ell$ and $v\le12\cdot15=180$ vertical edges. All optima have the same length and the same number of horizontal steps. The parity of that number is the sum modulo two of horizontal coordinates over the odd vertices. With terminals at 0 and 13, this fixes the oddness of the terminal at 13 and hence of the other terminal. We may therefore choose the most convenient optimal closure for the proof.

\par\medskip\noindent\textbf{What a wrong frame requires.} Split $E'$ into edge-disjoint paths and cycles, cutting at every port and rough side. Discard cycles and pieces with both ends in one contracted vertex. Of the remaining pieces keep the parity of their multiplicity for each unordered pair of contracted endpoints. Call each surviving pair a label. A label can skip several grid steps. A path in a strict half between two free endpoints must have at least half its edges marked by physical errors, since otherwise toggling the path would shorten the half correction. A direct seam edge in $E'$ is itself marked.

For any specified list of distinct labels choose one witnessing piece per label. Their required physical edges are disjoint. Apply the joint bound of Section~\ref{sc:match} to these edges before summing over witnesses. Allowing arbitrary combinations of the witnesses in the resulting positive sum gives a product upper bound. This step uses independence of physical locations and remains valid when B's choice depends on A's contacts.

\paragraph*{Weights before contraction.}
For a port at time $t$, let $J_t(\delta,\tau)$ sum the weights of a direct seam step and returns of lengths 2 through 17 with column and time increments $(\delta,\tau)$. Use Section~\ref{sc:count} with $s=v=1$ and the starting class $(\min(6,31-t),\min(2,t))$. Write $e_-(d),e_+(d)$ for the left and right physical end weights of Section~\ref{sc:finite}, divided by $h^d$, with $h=1.22\cdot2.10$ and span modulus 31.

Charge returns of at least 18 steps separately. In the half transfer set $s=v=1$, retaining the mark factor and residue. One linear form suffices and the five-step kernel has row sum below $0.202$. If $p_{18}$ bounds the sum over both halves per starting port, the cost is at most $(30\cdot32/2)p_{18}$. Each relevant return has two distinct end ports and is counted from both. We also charge any single piece linking the two terminals. The three possible costs are bounded by
\[
 32\cdot31\cdot86h^{-31},\quad
 32\sum_{d=22}^{30}\bigl(e_-(d)+e_+(d)\bigr),\quad
 \sum_{x=22}^{30}\sum_{t=0}^{31}\sum_{\delta,\tau:\ x+\delta\le9}J_t(\delta,\tau).
\]
They cover a physical crossing without a port, a physical end reaching an opposite absorbed port and a short jump between absorbed ports, respectively.

\paragraph*{Weights on the smaller grid.}
Count crossings from R to L, using coordinate $i=22-x$. For each pair $(i,r)$ sum $J_t(\delta,\tau)$ for $t=2r,2r+1$ and $0\le t+\tau\le31$. Assign each term to its destination column $i-\delta$ and time $\lfloor(t+\tau)/2\rfloor$. Discard loops. For interior destinations take the largest sum for each displacement $j$ over starting pairs, giving $J(j)$. For destinations at columns at most 0 or at least 13, take the corresponding total on each side, maximize over $r$ at fixed $i$, and add $2e_+(9+i)$ or $2e_-(22-i)$, respectively. Denote the two end weights by $q_R(i),q_L(i)$. Counting an end from its active port allows either direction of traversal.

\par\medskip\noindent\textbf{Excluding shortcuts in an optimal closure.} Keep label and correction edges as separate copies. On failure their union has odd degree at both terminals and even degree elsewhere. Among all simple crossings and optimal closures choose a crossing using the fewest labels. At least one is needed, since a pure correction crossing could be removed. Between labels the correction runs are geodesics, possibly empty. For displacement $a$, write
\[
 D(a)=|a_x|+|a_t|,\qquad K(a)=254|a_x|+255|a_t|.
\]
For a terminal connection use horizontal distance to the terminal. Replacing the correction runs on the crossing by geodesics for its labels preserves the required interior boundary. As the price minimizes length first, the sum of label distances minus the sum of run lengths, $\Delta$, is nonnegative.

For an interior label $j$ between runs $a,b$, the four endpoints relative to the label origin are $-a,0,j,j+b$. The two other pairings give
\[
 \begin{aligned}
 K(a)+K(b)&\le K(a+j)+K(j+b),\\
 K(a)+K(b)&<K(j)+K(a+j+b).
 \end{aligned}
\]
For the strict inequality, equality would allow us to replace the two runs by an inner and an outer geodesic. Any cancellation would lower cost. Otherwise the outer geodesic bypasses $j$ in an optimal closure. Removing loops gives a crossing with fewer labels.

An ordinary run $a$ between columns $i,i'$ also satisfies $K(a)\le254[\min(i,13-i)+\min(i',13-i')]$ by using two free exits. A free run itself goes horizontally to the nearer terminal. If the incoming run starts at R, its variable outer endpoint gives
\[
 K(b)\le254j_x+K(j+b),\qquad K(b)<K(j)+254(j_x+b_x).
\]
These follow by cancelling the initial horizontal length in the same two exchanges. For a free outgoing run use $a$ in place of $b$ by reversal and reflection. For two free runs the test is $254(13-j_x)<K(j)$, since an equal-cost replacement by the label geodesic would change the terminal parity.

\par\medskip\noindent\textbf{Summing the crossings.} Put $v=5/2$. Multiply each label of length $d$ by $v^d$ and each run of length $b$ by $v^{-b}$. At termination multiply by $v^{-(\Delta\bmod 22)}$. The net factor is at least one. Each displacement fixes the next endpoint, so a choice among geodesics adds no multiplicity.

Before each label let $U(a,i,r)$ bound the continuation at column $i$ with balance $r$ modulo 22. For the incoming run $a$, store the 85 displacements with $D\le6$ and one symbol each for long and free runs. Sum the following contributions.
\begin{itemize}\setlength\itemsep{2pt}
\item A final label to L of length $d=13-i$ contributes $q_L(i)v^{d-[(r+d)\bmod22]}$.
\item An interior label $j$ of length $d=D(j)$ ending at $i'=i+j_x$ in $1,\ldots,12$ contributes a factor $J(j)v^d$. Follow it by an ordinary run $b$ of time displacement between $-15$ and 15 to a column $i''=i'+b_x$ in the grid. Multiply by
$v^{-D(b)}U(b,i'',[r+d-D(b)]\bmod22)$, using the stored symbol for $b$.
\item Alternatively finish after this label by a free run to L if $i'\ge7$. For $l=13-i'$ its factor is $v^{-l-[(r+d-l)\bmod22]}$.
\end{itemize}
Apply the two-exit bound to every ordinary run. Test the adjacent pairings when $D(j)\le5$ and both run types are resolved, including free runs. Dropping the other restrictions only enlarges the sum.

Let $\mathcal F$ be this positive update. On a grid of step $10^{-8}$ the integer comparison gives $\mathcal F(U)\le U$ in all $87\cdot12\cdot22=22{,}968$ entries. Iteration from zero then bounds crossings of every finite length in labels and their increasing limit. Start either with a free run of length $i\le6$ and continuation $v^{-i}U(\mathrm{free},i,(-i)\bmod22)$, or a label of weight $q_R(i)v^i$ followed by the same ordinary or final run options with balance $i$. No adjacent-pair test is needed at this first terminal label. Sum over $i$ and multiply by 16 possible anchor times.

\paragraph*{Frame risk.} In units of $10^{-12}$ the five upper bounds certify $R_Z\le0.007243022774$.
\begin{center}\small
\begin{tabular}{@{}lr@{}}
\toprule
Event & Upper bound\\\midrule
Return of length at least 18 & 1,446,891,786\\
Physical crossing without a port & 18,411\\
Physical end at an opposite absorbed port & 61\\
Short jump between absorbed sides & 59\\
Crossing on the contracted grid & 5,796,112,457\\\midrule
Total & 7,243,022,774\\\bottomrule
\end{tabular}
\end{center}
% end integration fixed

\subsection{The hidden row and the final data word}\label{sc:row}
Do the destructive measurements reveal the hidden signs of Section~\ref{app:strow}? We isolate independent flips on the central row. With a fair hidden input the modules can simulate the final word locally from the two row records and independent randomness. Any decoder using that word then gives a row protocol at the same communication cost.

\paragraph*{Factoring a Pauli channel.} Write Pauli labels additively modulo phase. A law $\pi$ admits an independent shift by $P$ with probability $\tau<1/2$ whenever the residual masses
\[
 \pi_{\rm res}(v)=\frac{(1-\tau)\pi(v)-\tau\pi(v+P)}{1-2\tau}
\]
are nonnegative. They sum to one, and mixing the residual law with its translate in proportions $1-\tau,\tau$ recovers $\pi$. This requires $\tau$ at most the smaller conditional mass in each supported pair. For $d$ labels with total error $a$ equally distributed over nonidentity labels and $a<(d-1)/d$, a nonzero shift permits up to $a/[d-1-(d-2)a]$. Independent locations give independent switches.

\paragraph*{Central row.} Each central data idle at the start of a round has masses $1-a,a/3,a/3,a/3$ on $I,X,Y,Z$. Factor out an $X$ switch at rate $p_0=a/(3-2a)$, or any smaller positive rate. A fixed positive lower bound on $a$ permits a common $p_0$. This factorization preserves the joint law of bit and phase faults. Reveal the residual Pauli, all other idle and gate faults, resets, readout faults, hooks and Bell resource faults. Each contributes a known additive offset by Clifford covariance. Only the switches, the input and intrinsic measurement randomness remain hidden. The reduction works for any link rate $p_{\rm link}<1/2$ in the specified Pauli model.

Write \(x_{t,i}\) for the remaining row switches and \(s_{t,i}\) for the cumulative central Z syndrome. Removing known offsets, \(s_{t,i}\oplus s_{t-1,i}=x_{t,i-1}\oplus x_{t,i}\) for \(1\le i<n\). Each split-Z measurement produces a fresh uniform share on A and a share on B equal to that bit XOR the cumulative parity. All ideal interior Z parities are zero in the revealed experiment. Intrinsic X-check signs in the first round are uniform, independent of the row flips, and repeat afterwards up to known offsets. Split-X checks also have independent masks. Their records can be generated with independent coins. X switches commute with the measured X stabilizers.

Set $m_0=n-1$, $Z_t=x_{t,0}$ and $X_t=(x_{t,1},\ldots,x_{t,n-1})$. Take temporal differences and then spatial prefix sums of each side's $Z$ shares. Both maps are invertible, so the masks $U_t$ on A remain independent and uniform. B obtains $V_t=U_t\oplus X_t\oplus Z_t{\bf1}$. This is the row model of Section~\ref{app:strow} with $m=m_0$ and independent Bernoulli$(p_0)$ switches. The masks and switches are independent of the disclosed information and auxiliary coins $G$. Up to the known offset, $\Lambda=\bigoplus_t Z_t$. The first switch in each round matters because it lies on the left edge. The other switches affect what the two records reveal about it.

\textbf{Local reconstruction of the extra destructive readings.} Write \(H_Z\) for the star-incidence matrix on final data words. After one ideal X sweep, conditioned on its signs and on the input, the final noiseless Z word is uniform on the orbit of the X-face generators in the input sector. Their signs change phases only. Their independent rank is \(n(n-1)\), equal to \(\dim(\ker H_Z)-1\). Adding the independent hidden input translation (one entire horizontal row) makes the word uniform on a coset of \(\ker H_Z\). Conditional on a particular hidden error history and preceding ancilla readings, the coset is precisely the one with the cumulative final syndrome. The offsets absorb Pauli measurement back-action. At a publicly fixed input the error history also fixes the logical sector.

For each side define the local linear map taking its data to its interior stars and its contributions to the seam stars. Let \(a,b\) be the two last ancilla share vectors, after offsets. With a fresh public uniform vector \(r\), prescribe final seam parts \(a\oplus r,b\oplus r\). Their sum is the required terminal syndrome and their orientation is fresh even conditional on the earlier shares. Independently on each side sample a uniform raw word in the local fiber for its interior syndrome (zero here) and its prescribed seam part. Each elementary seam entry can be adjusted on A by the horizontal prefix from the left rough side to that seam vertex. On B use its vertical edge below the vertex continued horizontally to the left rough side one row below. Both adjustments leave all local interior stars unchanged. Thus all seam-part choices are feasible. The fiber sizes are the fixed kernel sizes of the two maps. As \(r\) ranges uniformly and the private fiber draws are independent, every global raw word with the prescribed syndrome is obtained with equal probability. Restore the revealed offsets at the end. These are local functions of \(U^T,G\) on A and \(V^T,G\) on B once simulation coins are included. We include the independent reconstruction seeds in $G$ for the row lower bound.

Each module reconstructs its own record before the first message. Applying the original protocol to these records preserves the joint law of frame, transcript and decision. The reflection bound in Section~\ref{si:feedback} applies even with full local raw records, and Section~\ref{app:strow} gives a sharper bound for one forward message.

\paragraph*{Public and hidden inputs.} If the stored bit $\ell$ is public, A sends $\mathcal{L}_A(m_A)$ and B adds $\mathcal{L}_B(m_B)$ and $\ell$ modulo two. This one transmitted bit gives zero readout-frame risk. With $\ell$ hidden, the two shares determine only the measured parity. The lower bounds use the uniform input to average over both logical sectors.

If the desired frame excludes final readout flips and refers to the actual pre-readout data error, replacing a noisy readout by a preceding X preserves the observations but changes the target. There is a separate obstruction when \(p_2,p_{\rm final}>0\). At each left logical data edge take its last data-control CNOT in the final Z sweep. Factor its two-qubit depolarizing channel into an independent data-only X switch \(U_i\) of small fixed probability \(s>0\) and a residual Pauli. The same Pauli factorization applies with \(s\le p_2/(15-14p_2)\) at the certified rates. The selected CNOTs are distinct, and the data qubit undergoes no further coupling. A classical final flip \(F_i\) and \(U_i\) now produce exactly the same change in its measured word. Give a joint decoder all other faults, the noiseless reference trajectory and each \(U_i\oplus F_i\). Conditional on this information, the \(U_i\) remain independent, and both conditional probabilities for each \(U_i\) are bounded below by some \(\epsilon>0\) because all four pairs \((U_i,F_i)\) have positive mass. The parity of the \(U_i\) has absolute bias at most \((1-2\epsilon)^n\) on every such transcript. Even the joint decoder therefore has risk at least \([1-(1-2\epsilon)^n]/2\) after postselection for this pre-readout target.

\subsection{Communication and local access for arbitrary durations}\label{sc:tradeoff}
\noindent\textbf{Corollary to Theorem~\hyperlink{theorem-9}{9} (communication and logical error).}
Assume a fair hidden bit, a fixed positive data-memory depolarizing rate $a$ and coverage at least a fixed $\alpha>0$. Budgets include rejected blocks. For $d\in\{\to,{\rm int}\}$, $b_d^*$ is the least budget attaining $R\le\varepsilon$ with full local records. For the same target, we measure local access in two ways, each allowing unlimited communication.

Each query inspects one recorded interior detector value or local seam share and may depend on earlier answers and messages. The count excludes physical acquisition. The decoder receives no free defect index or precomputed summaries. Write $Q^*$ for the least worst-case number of queries per module and $W^*$ for the minimum strip width from the left rough boundary given all raw measurements in the strip (Section~\ref{sc:access}).

As odd $n$ grows, uniformly for integers $T\ge1$ and targets
\[
 (T+1)[A_{\rm full}s^{-n}+Bn h^{-n}]\le\varepsilon\le \varepsilon_0<1/2
\]
with fixed $\varepsilon_0$, one all-accepting protocol attains all three optimal orders given by
\begin{equation}
\begin{aligned}
 b_d^*&=\Theta\!\left(T\ln((T+1)/\varepsilon)\right),\\
 W^*&=\Theta\!\left(\ln(nT/\varepsilon)\right),\qquad
 Q^*=\Theta\!\left(nT\ln(nT/\varepsilon)\right).
\end{aligned}\label{eq:threecosts}
\end{equation}
The local lower bounds apply to each side separately, and the query bound also holds in expectation. Constants may depend on $a,\alpha,\varepsilon_0$ and the circuit bounds. All three lower bounds extend to attainable targets below the displayed range.

When $\ln(nT)=o(n)$, this range eventually includes every $\varepsilon\le\varepsilon_0$ with $\ln(1/\varepsilon)\le n(\ln s)/2$. For fixed targets it extends to $\limsup_{n\to\infty}(\ln T)/n<\ln s$. Equation~\eqref{eq:horizon} gives a separate obstruction for very long storage.

\paragraph*{Distance and the error budget.} Let $\lambda_{\rm FT}=\ln[(T+1)/\varepsilon]$. For the full strip the message length is $b_n=(n-1)(T+1)+1$ and each module reads $Q_{n,n}=(k+1)(n-1)(T+1)$ detector values, including seam shares. Using $\ln(nT/\varepsilon)=\ln n+\lambda_{\rm FT}-\ln(1+1/T)$ in Eq.~\eqref{eq:threecosts} gives
\[
 \frac{b_d^*}{b_n}=\Theta\!\left(\frac{\lambda_{\rm FT}}{n}\right),\qquad
 \frac{Q^*}{Q_{n,n}}=\Theta\!\left(\frac{\ln n+\lambda_{\rm FT}}{n}\right).
\]
Both fractions stay bounded away from zero for $n=\Theta(\lambda_{\rm FT})$ and vanish for $\lambda_{\rm FT}=o(n)$. Section~\ref{sc:finite} compares \hyperref[sc:interface31]{the guarantee and simulation at distance 31} and gives \hyperref[sc:interface]{a sufficient budget at distance 65}.

At full coverage, $M$ memory blocks with error at most $\varepsilon=\delta/M$ each have probability at most $\delta$ of any error, by the union bound regardless of dependence. At $T=M=n$ and $\delta=1/n$, this gives $\varepsilon=n^{-2}$. Like fixed error at $T=n$, this costs $\Theta(n\ln n)$ bits and $\Theta(n^2\ln n)$ reads per module. For $\varepsilon=e^{-\kappa n}$ with fixed $0<\kappa\le(\ln s)/2$ at $T=n$, the corresponding costs are $\Theta(n^2)$ and $\Theta(n^3)$.

\paragraph*{One choice of widths attains the three bounds.} Only the term for paths within a module carries a factor of $n$ in Eq.~\eqref{eq:widthbound}. We can absorb this factor by widening the local strip without adding a column to the message. Set $C=A+B$. Choose $L$ for the target error, then $W$ so that $nh^{-W}\le s^{-L}$. This gives
\[
 L=\min\{n,\lceil\log_s[C(T+1)/\varepsilon]\rceil\},\qquad
 W_{\rm bal}=\max\{L,\lceil\ln(ns^L)/\ln h\rceil\}.
\]
Since $v^n\ge n$, $W_{\rm bal}\le n$. For $L<n$ the two terms sum to at most $C(T+1)s^{-L}\le\varepsilon$. At $L=n$ we have $W_{\rm bal}=n$, and the lower endpoint of the stated target range bounds their sum with $A_{\rm full}$. In Section~\ref{sc:count} the message length is of order $TL$ and the read count of order $nTW$. Substituting $L=O(\ln[(T+1)/\varepsilon])$ and $W_{\rm bal}=O(L+\ln n)$ gives all three upper bounds.

\paragraph*{Simulated widths.} Appendix~\ref{app:data} uses two rules with $g=1.001$ and $h_0=2.2022$.
\[
 W_0=\max\{L,\lceil\ln(ng^L)/\ln h_0\rceil\},\qquad
 W_+=\min\{n,L+\lceil\ln n/\ln h_0\rceil\}.
\]
Both satisfy $nh^{-W}\le g^{-L}$ since $h\ge h_0$, $h_0/g=2.2$ and $2.2^n\ge n$. Using base $g$ in the choice of $L$ before clipping yields the same asymptotic orders.
\subsection{Information required for one final parity}\label{sc:signs}
Section~\ref{sc:row} reduces the decision to the product of $T$ signs. Reflecting one sign bounds suppression at a given budget. At fixed error this alone gives only a linear lower bound in $T$. To obtain $T\ln T$ we convert a test of the product into $T$ individual tests whose conditional errors have bounded sum.

\paragraph*{Risk floors.} Use the local reconstruction in Section~\ref{sc:row} and the reflection inequality~\eqref{eq:interactive5} with hidden switch rate $p_0$. For $R\le1/4$ its left side is at least $(\alpha/2)\ln[3/(4R)]$. For $R>1/4$ we already have $-\ln R<\ln4$. Thus every protocol satisfies $-\ln R\le C_\alpha(1+b/T)$ for a constant depending also on $p_0$. This gives a positive risk floor along every subsequence on which $b/T$ is bounded.

Complement all $n$ hidden switches in one round. This complements both $Z_t$ and every bit of $X_t$ in Section~\ref{sc:row}, leaving $U_t,V_t$ unchanged and reversing $\Lambda$. Fixing the reconstruction and protocol coins therefore preserves the observation, transcript and decision. Conditional on the coins and all independent variables outside this row, the complemented switch pattern has probability at least $[p_0/(1-p_0)]^n$ times that of the original. The map is one-to-one from correct accepted patterns to wrong accepted patterns. Summing and averaging yields $R\ge(1-R)[p_0/(1-p_0)]^n$, hence $-\ln R\le n\ln[(1-p_0)/p_0]+\ln2$. Both upper bounds on $-\ln R$ hold uniformly and pass to the optimum.

\subsubsection*{The information needed for one hidden sign}
Take one pair $(U,V)$ from Section~\ref{sc:row} with pivot $Z$, $m=n-1$ and $p=p_0=a/(3-2a)$. The information revealed by a test of $Z$ bounds its accuracy. We sum these costs across jointly encoded rounds.

The transcript $\Pi$ includes the announced answer. Conditioning on the public seed $G$ and averaging over private coins gives the internal cost $\mathsf{IC}$ in bits, with mutual information $I$ in nats.
\[
 (\ln 2)\mathsf{IC}=I(\Pi;U\mid V,G)+I(\Pi;V\mid U,G),
 \qquad J=I(\Pi;U,V\mid Z,G).
\]
To relate these quantities, use the auxiliary variable $S$ of Section~\ref{si:feedback}. At each site, $U$ and $V\oplus Z{\bf1}$ use a shared fair bit with probability $1-2p$ and independent fair bits otherwise. The variable $S$ records the shared bits and an erasure elsewhere. Given $(Z,S,G)$ the inputs are independent. Conditioning the two terms defining $\mathsf{IC}$ additionally on $(Z,S)$ can only decrease them, since $\Pi$ is independent of $(Z,S)$ given $(U,V,G)$. The chain rule and conditional independence give
\[
 (\ln 2)\mathsf{IC}\ \ge\ I(\Pi;U,V\mid Z,S,G)=J-I(\Pi;S\mid Z,G).
\]
Given the corrected pair at one site, $S$ discloses equal bits with probability $(1-2p)/(1-p)$ and otherwise records an erasure. The independent-subset argument preceding Eq.~\eqref{eq:interactive4} therefore bounds $I(\Pi;S\mid Z,G)$ by $(1-2p)J/(1-p)$. Hence $J\le(1-p)(\ln 2)\mathsf{IC}/p$.

For each fixed public seed and transcript, the probability of that transcript given the inputs factors as $f(U)g(V)$ by multiplying the conditional message probabilities of each party. Thus the one-sign reflection calculation in Section~\ref{si:feedback} applies with private coins. The divergence from the law of $(Z,G,\Pi)$ to that of $(1-Z,G,\Pi)$ is at most $D_p+(2K-1)J$, where $D_p=(1-2p)\ln[(1-p)/p]$ and $K=\max\{2,\lceil1/(2p)\rceil\}$. For a ternary estimate of coverage $w$ and absolute signed advantage $u$ (absolute difference between correct and incorrect masses), reflection interchanges the masses $(w+u)/2$ and $(w-u)/2$ and leaves rejection unchanged. Data processing gives
\begin{equation}
 u\ln\frac{w+u}{w-u}\le D_p+A_p\mathsf{IC},\qquad
 A_p=(2K-1)\frac{1-p}{p}\ln 2 .
 \label{eq:single}
\end{equation}

\subsubsection*{From the final parity to one test per round}
\paragraph*{A direct parity bound.} The proof below uses the idea of cutting a sequence of instances from work on distributional XOR bounds~\cite{sherstov}. We derive the parity inequality directly for latent signs, allowing the receiver to reject a block. Put $H_t=(-1)^{Z_t}$, and let $D\in\{-1,0,1\}$ be the receiver's decision after removing the disclosed offset, with zero for rejection. For $s_0=|\E[D\prod_t H_t]|=c|1-2R|$ we will show
\begin{equation}
 s_0 T\ln\!\left(1+\frac{2s_0 T}{1-s_0}\right)
 \le TD_p+A_p(b+T\log_2 6).
 \label{eq:finite}
\end{equation}
Conditioning only on a transcript may couple independent pivots. For example, with $T=m=2$ and $p=1/5$, let each party announce the parity of its two first coordinates. Given two zero replies, $(Z_1,Z_2)$ has probabilities $(272,32,32,17)/353$ in binary order. To recover independence across a cut, we also condition on complementary parts of the two records.

\paragraph*{Views at a cut.} Include all original random tapes in a public seed $G$ for analysis, leaving the players' actions unchanged. Let $M$ include $G$ and the transcript. For $t=0,\ldots,T$ put
\[
 C_t=(M,U_{\le t},V_{>t}),\quad S_t=\prod_{i>t}H_i,\quad
 r_t=\E[S_t\given C_t],\quad g_t=\sgn r_t,\quad a_t=\E|r_t|
\]
with $S_T=1$ and $\sgn 0=1$. Since the original decision $D$ is a function of $C_0$, $s_0=|\E[D r_0]|\le a_0$, while $a_T=1$.

At a fixed seed a leaf is a rectangle, obtained by intersecting the constraints imposed by each speaker. Conditional on $C_t$, the two groups of triples on either side of $t$ are independent. Indeed, with $U_{\le t}$ and $V_{>t}$ fixed, the leaf constraint on A involves only the suffix and the constraint on B only the prefix. The original law is a product across rounds. In particular, $H_tg_{t-1}$ depends only on the prefix and the fixed quantities, so
\begin{equation}
 \E[H_tg_{t-1}r_t]=\E[H_tg_{t-1}S_t]=\E[g_{t-1}S_{t-1}]=a_{t-1}.
 \label{eq:cross}
\end{equation}

\paragraph*{Local implementation.} Given only $(U_t,V_t)$, the parties publicly draw $G$ and $P_t=(U_{<t},V_{>t})$ from their product distribution, independently of the input pair. A privately samples $U_{>t}$ given $V_{>t}$, and B privately samples $V_{<t}$ given $U_{<t}$. Running the original tree reproduces the joint law of $(M,U^T,V^T,H_t)$. A knows $C_t$ and B knows $C_{t-1}$. They can compute the conditional means from the known law. The fresh private samples and coins in this test stay private.

Using fresh private randomness A announces $g_t$ with probability $|r_t|$ and zero otherwise. B multiplies a nonzero sign by $g_{t-1}$ and announces the result. Zero means rejection. A's mean announcement given the simulated records is $r_t$. Thus coverage is $a_t$ and by \eqref{eq:cross} the signed advantage is $a_{t-1}$. The unconditional incorrect mass is $\Delta_t/2$, where
\[
 \Delta_t=a_t-a_{t-1},\qquad \sum_t\Delta_t=1-a_0\le1-s_0 .
\]
Since $\Delta_t/2$ is an error mass, $a_t\ge a_{t-1}\ge s_0$. For $s_0>0$ every test accepts with positive probability. Either sign is possible at every input pair, so $\Delta_t>0$. The case $s_0=0$ is immediate.

\paragraph*{Information accounting.} Let $I_t$ be the internal information in bits of test $t$, with public seed $(G,P_t)$. Before the two announcements the total cost is bounded by
\[
 \sum_t\bigl[I_2(M;U_t\given V_t,P_t)+I_2(M;V_t\given U_t,P_t)\bigr]
 \le I_2(M;U^T\given V^T)+I_2(M;V^T\given U^T)\le b.
\]
By independence across rounds, adding $V_{<t}$ to the first conditioning and $U_{>t}$ to the second can only increase the terms. The chain rule sums the $U$ terms in increasing order and the $V$ terms in decreasing order. At fixed $G$, each bit contributes at most one bit to its sender's term and zero to the other.
Given $M$ and $P_t$, A's announcement depends only on $U_t$ and fresh private coins. Given the first announcement as well, B's reply depends only on $V_t$. The two cross terms therefore vanish. A has three possible outputs and B at most two given A's output. The added cost per test is at most $\log_2 3+1=\log_2 6$ bits, so $\sum_t I_t\le b+T\log_2 6$.
\paragraph*{Summation.} Apply \eqref{eq:single} to each test with coverage $a_t$ and signed advantage $a_{t-1}$. As $a_{t-1}\ge s_0$, this gives
\[
 D_p+A_p I_t\ \ge\ a_{t-1}\ln(1+2a_{t-1}/\Delta_t)
 \ \ge\ s_0\ln(1+2s_0/\Delta_t).
\]
The last function is convex and decreasing in $\Delta_t>0$. Jensen's inequality and the bound on $\sum_t\Delta_t$ prove \eqref{eq:finite}.

For $c\ge\alpha$ and $R\le \varepsilon_0<1/2$, every test accepts with probability at least $s_0\ge\sigma=\alpha(1-2\varepsilon_0)$. Its incorrect mass is $\Delta_t/2$. The sum of conditional errors is therefore at most $(1-\sigma)/(2\sigma)$, giving the $1/T$ scale for their mean. Equation~\eqref{eq:finite} yields $\liminf b/(T\ln T)\ge\sigma/A_p$. Conversely, $b=o(T\ln T)$ forces $s_0\to0$ and hence $R\to1/2$ at fixed positive coverage.

\paragraph*{Combining the costs.} \phantomsection\label{sc:curve}Equation~\eqref{eq:finite} gives $\Omega(T\ln T)$ for large $T$. When $T$ is bounded, silence would allow B to decide with zero queries at A, excluded by Section~\ref{sc:access} for large $n$. Thus $b=\Omega(T\ln(T+1))$ uniformly. The risk floor also gives $T\ln(1/\varepsilon)\le C_\alpha(T+b)=O(b)$. Adding these two bounds proves the communication part of Eq.~\eqref{eq:threecosts}.

Suppose $\ln(nT)=o(n)$ and $b/T\ge B_0\ln(T+1)$ for a sufficiently large constant $B_0$. Choose $L=\min\{n,\lceil b/(T+1)\rceil\}$ and $W=W_{\rm bal}$. The packet fits because $(L-1)(T+1)<b$, and $L\ge\frac12\min\{b/T,n\}$. When $L<n$, the choice of $B_0$ ensures $\ln[C(T+1)]\le L(\ln s)/2$. At $L=n$ the same inequality holds eventually because $\ln(T+1)=o(n)$. Thus Eq.~\eqref{eq:widthbound} gives $-\ln R_d^*\ge L(\ln s)/2$. The two risk floors give the matching upper order, proving
\[
 -\ln R_d^*=\Theta\!\bigl(\min\{b/T,n\}\bigr).
\]
Bits per round limit suppression for $b/T=o(n)$ in this range. For $b/T=\Omega(n)$ distance sets the scale. For bounded $T$ the risk can vanish exactly when $b\to\infty$. For growing $T$ a sufficiently large multiple of $T\ln T$ suffices in this regime.

\paragraph*{A joint limit on storage time.} Write $\theta=\Pr(Z=1\mid U,V)$ and $e_n=\mathbb E\min(\theta,1-\theta)$. The two switch patterns consistent with a pair of records are complements. The lighter one is more probable, giving $e_n=\Pr\{\operatorname{Bin}(n,p)>n/2\}$. The disclosed offsets and simulation coins provide no additional information about the pivots. Conditional parity bias factors over the independent copies. Multiplying by the acceptance indicator and bounding by the absolute bias before averaging gives, even for a joint observer,
\begin{equation}
 c|1-2R|\le(\mathbb E|1-2\theta|)^T=(1-2e_n)^T\le e^{-2Te_n}.
 \label{eq:horizon}
\end{equation}
Thus $Te_n\to\infty$ forces $R\to1/2$ at fixed positive coverage. For instance $e_n\ge p^n$ rules out $T=\lceil p^{-2n}\rceil$. The exact lifetime between this obstruction and the guarantee in Eq.~\eqref{eq:widthbound} remains open.

\subsection{Access to local measurements}\label{sc:access}
\paragraph*{A change affecting one detector.} Fix one side and allow the protocol the full record of the other. There are $m=kT$ groups of horizontal data idles on the chosen side, one per round in each row strictly above or strictly below the seam, respectively. Factor out the independent X switches of Section~\ref{sc:row} on all these sites with $p=a/(3-2a)$ and put $\delta=p/(1-p)$. Complementing the first $w$ switches in one group reverses the frame. The string commutes with the X sweep. Both incident flips cancel at internal Z stars because the string precedes all four layers. The shift persists through destructive readout. After temporal differencing the only changed detector is at column $w$ of that row in that round, or none if $w=n$. Neither the seam shares nor the other module's raw measurements change.

\paragraph*{Adaptive queries.} For this lower bound we may give the chosen side its X readings, uncorrected seam contributions and last detector plane for free. Corrected contacts depend on the local decoding and are not additional inputs. Fix all random tapes and a complete execution leaf, including private queries and answers. In group $i$, take $w_i$ to be the first unqueried column, or $n$ if all $n-1$ detectors were queried. Complementing any subset of these prefixes preserves every answer on the leaf. Induction over queries and messages therefore preserves the leaf itself, including the chosen $w_i$, acceptance and decision.

Partition the underlying histories at the leaf into orbits of these transformations. Every orbit contains all $2^m$ orientations. Holding fixed the unordered complementary pairs and all remaining randomness, the orientation weights factor because the groups are disjoint and every orientation stays in the leaf. For $j$ active switches among $w_i$, the smaller-to-larger mass ratio is $\delta^{|w_i-2j|}\ge\delta^{w_i}$. The frame changes with the parity of orientations. If $q$ distinct detector values were queried on this leaf, $\sum_i(w_i-1)\le q$. Each orbit, and hence the leaf, has absolute frame bias at most
\begin{equation}
 \prod_i\frac{1-\delta^{w_i}}{1+\delta^{w_i}}
 \le \exp\left(-2\sum_i\delta^{w_i}\right)
 \le \exp\left(-2m\delta^{1+q/m}\right).
 \label{eq:leafcost}
\end{equation}
The last step uses the arithmetic--geometric mean inequality. If $q\le Q$ on every leaf, this bound applies on each accepted leaf. Averaging their absolute biases bounds the conditional advantage $1-2R$ from above. Hence $1-2\varepsilon\le\exp(-2m\delta^{1+Q/m})$, giving
\[
 Q\ge m[D(\varepsilon)-1],\qquad D(u)=\frac{\ln[2m/(-\ln(1-2u))]}{\ln(1/\delta)} .
\]
The same order applies to the mean number of readings at each module. To see this, choose $1<\xi<1/(2\varepsilon_0)$. By Markov's inequality, at least a fraction $1-1/\xi$ of accepted executions lie on leaves with conditional risk at most $\xi\varepsilon$. Each requires $q\ge m[D(\xi\varepsilon)-1]$. These executions account for a fraction at least $\alpha(1-1/\xi)$ of all blocks. These blocks alone give the lower bound in expectation, since $m=\Theta(nT)$ and $-\ln(1-2u)\le 2u/(1-2\xi \varepsilon_0)$ for $u\le\xi \varepsilon_0$.

\paragraph*{Raw measurements in a strip.} Now give the chosen side all its Z-star measurements with $x<W$, horizontal data readings $H_{i,y}$ with $i<W$, vertical readings $V_{x,y}$ with $x<W$, and all X readings. These include every input to its width-$W$ matching. The other record can again be complete. Complementing a prefix of length $W$ alone could change visible final data. Combine it with flipping the hidden input and translating the ideal destructive word by that entire horizontal row.

The input is fair. By Section~\ref{sc:row}, given the X signs and logical sector, the ideal Z word is uniform on an orbit of X faces. The sum of the faces between the central row and the chosen row equals the difference of their two logical representatives. Translation by the entire row therefore maps the word to the opposite sector with the correct conditional law and preserves the X signs and Bell masks. The remaining Pauli offsets are fixed. Together with the switch change this alters only the Z readings at $x=W$ from that round onwards and the horizontal suffix $i\ge W$. Both are outside the strip and are absent at $W=n$. The observed left parity stays fixed while the input flips, reversing the target.

The translations commute even in different rounds of one row. Their disjoint switch groups distinguish the orientations. Applying the same orbit argument at $w_i=W$ gives $W\ge D(\varepsilon)$, proving the width bound. The two bounds concern different inputs. The width bound permits all raw measurements within a strip. Equation~\eqref{eq:leafcost} counts individual detector queries at arbitrary locations.

\paragraph*{Why separating the widths saves bits.} With equal width ($W=L$), the local width bound forces a packet of order at least $T\ln(nT/\varepsilon)$. Equation~\eqref{eq:widthbound} matches this order with $L=\min\{n,\lceil\log_s[Cn(T+1)/\varepsilon]\rceil\}$, using the full strip estimate if clipped. At fixed duration and target error, equal width therefore needs order $\ln n$ bits. Allowing $W>L$ reduces this to a constant while retaining the optimal order of local access.

This completes Eq.~\eqref{eq:threecosts}. The distinction matters for the next two questions. Sections~\ref{sc:sharp}--\ref{sc:scaling} refine the communication coefficient with local processing. Section~\ref{sc:rawcost} returns to the interior rows to bound communication when A can send only raw parities.

\subsection{Sharp communication cost of hidden signs}\label{sc:sharp}
We now hold the order of growth fixed and ask for the leading coefficient. This section treats the hidden signs alone. Section~\ref{sc:physical} identifies the physical setting in which the modules can reproduce this experiment. Section~\ref{sc:fixed} bounds the coefficient when the entire circuit is noisy.

\paragraph*{Experiment.} In round $t$, A and B observe $m$-spin words $X_t,Y_t$, corresponding in Section~\ref{sc:row} to $(-1)^{U_t},(-1)^{V_t}$ coordinatewise. A hidden sign $H_t$ gives $Y_{ti}=H_t X_{ti}N_{ti}$. The $X_{ti}$ are independent fair signs and the $N_{ti}$ are independent signs with $\Pr(N_{ti}=-1)=p$, for fixed $0<p<1/2$. These arrays are mutually independent and independent of the signs. Given the initial public information, the $H_t$ remain mutually independent with each sign probability bounded below by a positive constant. The two arrays retain their independent product laws conditional on this information and the signs. B estimates $\prod_t H_t$ or abstains. All informative signals, including feedback, count towards a worst-case budget of $b$ bits. Independent public and private coins are allowed.

\paragraph*{Proposition (interactive coefficient).} Fix minimum coverage $0<\alpha\le1$ and allow conditional error targets $0<\varepsilon=\varepsilon_T\le\varepsilon_0<1/2$. In Sections~\ref{sc:sharp} and~\ref{sc:physical} we use $\rho=1-2p$ for the spin correlation and $\lambda=\ln(T/\varepsilon)$ for the required precision. As $T\to\infty$ with $\lambda=o(m)$, the optimal interactive budget satisfies
\begin{equation}
 \lim\frac{b_{\rm int}^*(m,T,\alpha,\varepsilon)}{T\ln(T/\varepsilon)}
 =\coef(p):=\frac{(1-\rho^2)^2}{4\rho^2\ln2}
 =\frac{4p^2(1-p)^2}{(1-2p)^2\ln2}.
 \label{eq:sharp}
\end{equation}
The lower bound holds for \emph{every} width sequence $m(T)$, including when the target is unattainable. In the stated range every strictly larger coefficient permits full coverage and risk $o(\varepsilon)$. With only a forward message, the coefficient has lower limit at least $\coef(p)$ and upper limit at most $4\coef(p)$. Its exact value is open.

\paragraph*{Interpretation.} A fixed error target costs $\coef(p)T\ln T$ to leading order. Reducing the target to $T^{-\gamma}$, $\gamma>0$ fixed, multiplies this cost by $1+\gamma$. Accepting any fixed positive fraction preserves the leading cost.

\paragraph*{Proof strategy.} How much does the probability of the same transcript change when one hidden sign is reversed? We first bound that change for one pair of spins and then for an entire row. To use the comparison under post-selection, we identify a set of accepted inputs that has positive probability and still factors across the two parties at each cut. A second, smaller change of correlation controls the bias introduced by this selection. We then charge the resulting divergence to transmitted bits. The matching protocol at the end of this section is the only step requiring $\lambda=o(m)$.

\subsubsection*{1. Comparing two correlations for a single pair}
Divergences in this proof are in nats. Let $P_\rho(x,y)=(1+\rho xy)/4$ on signs and let $\mu$ be the fair sign law. A transcript restricts the inputs by a factor depending on $x$ and a factor depending on $y$. To compare correlations under such restrictions, fix both marginal laws $r,s$ and set $\eta=2\operatorname{arctanh}\rho$. Define
\[
 \psi(v)=\min_{L_X=r,L_Y=s}D(L\Vert P_{\tanh(v/2)}),\qquad
 F(v)=2\psi(v)-D(r\Vert\mu)-D(s\Vert\mu).
\]
For positive marginals the minimizer is unique and positive. Varying the single free cell of the two-by-two table while fixing the marginals yields a law proportional to $P_{\tanh(v/2)}(x,y)f(x)g(y)$. Conversely, every such tilt minimizes for its own marginals by the divergence identity. Degenerate marginals follow by continuity. Write $k(v)$ for the minimizing mean of $XY$.

\paragraph*{Single-pair comparison.} For every real displacement $h$,
\begin{equation}
 \psi(\eta+h)-\psi(\eta)\le \sinh^2(h/2) F(\eta)
 -\tfrac12\sinh(h)\,[k(\eta)-\rho].
 \label{eq:binary}
\end{equation}
For $h=-2\eta$ this reverses the correlation. Its two coefficients are $\sC=\sinh^2\eta=4\rho^2/(1-\rho^2)^2$ and $\sB=\tfrac12\sinh(2\eta)$. The centred term matters at a single leaf. A small positive displacement will control it after selection.

\paragraph*{Curvature.} At parameter $v$ write $z=\tanh(v/2)$, $L$ for the minimizing law. Differentiation at the minimum gives $F'=z-k$. The odds ratio of $L$ is $\exp(2v)$, and the cell derivatives at fixed marginals are $xy\,k'/4$. Differentiating the log odds gives $k'=8/\sum_{x,y}1/L(x,y)$. We prove $F''\le F$ below. Integrating the differential inequality in either direction gives
\[
 F(\eta+h)\le F(\eta)\cosh h+F'(\eta)\sinh h .
\]
The remainder $\int_0^h\sinh(h-u)(F''-F)(\eta+u)\,du$ is nonpositive for either sign of $h$. Subtract $F(\eta)$ and divide by two to obtain \eqref{eq:binary}.

\paragraph*{Reduction to a series.} Reflect $Y$ if necessary so $0\le z<1$. Parametrize the tilt by
\[
 L(x,y)=P_z(x,y)\,\frac{(1+ax)(1+by)}{1+zab},\qquad |a|,|b|<1.
\]
Then $16/\sum 1/L=(1-z^2)(1-a^2)(1-b^2)/(1-z^2a^2b^2)$. Set $S=a^2+b^2$. The desired inequality becomes
\begin{equation}
 \frac{2(1+zab)}{1-z^2} F(v)\ \ge\
 \frac{S-(1+z^2)a^2b^2}{1-zab}.
 \label{eq:curvature}
\end{equation}
Here $F(v)$ is the sum of the two conditional divergences to the binary channel. Thus it is the $L$-mean of
$\ln[(1+aX)(1+bY)/((1+zaY)(1+zbX))]$.
Expanding the logarithms, using $\E_L X=(a+zb)/(1+zab)$ and the symmetric expression for $Y$, gives the following series.

\paragraph*{Completing the curvature bound.} With $A_j=1+z^2+\cdots+z^{2j-2}$, the left side of \eqref{eq:curvature} is
\[
 \sum_{j\ge1}\frac{A_j}{j}(a^{2j}+b^{2j})
 \left(\frac{1}{2j-1}-\frac{zab}{2j+1}\right).
\]
Replacing $ab$ by $l=|ab|$ decreases this sum and increases the required lower bound. For $l>0$ write $a^2,b^2=l e^{\pm h}$. Since $\cosh(jh)-1\ge j^2(\cosh h-1)$,
\[
 a^{2j}+b^{2j}\ge 2l^j+j^2 l^{j-1}(S-2l).
\]
All weights are positive. The first part of the resulting sum is at least $2l$ and the coefficient of $S-2l$ is at least $1/(1-zl)$. Indeed for $j\ge2$ the respective coefficients of $l^j$ and $l^{j-1}$ are
\[
 \frac{2}{2j-1}\left(\frac{A_j}{j}-\frac{zA_{j-1}}{j-1}\right)\ge0,\qquad
 \frac{jA_j-z(j-1)A_{j-1}}{2j-1}\ge z^{j-1}.
\]
For $z=e^{-d}$, $A_j/(jz^{j-1})=\sinh(jd)/(j\sinh d)$ is increasing and at least one. This proves both comparisons, with leading coefficients $2,1$. Their sum bounds \eqref{eq:curvature} since $2l+(S-2l)/(1-zl)$ exceeds its right side at $ab=l$ by $(1-z)^2l^2/(1-zl)$. Zero parameters follow by continuity.

\subsubsection*{2. Extending the comparison to a row}
Let $f(X)g(Y)$ be nonnegative product weights on the two $m$-spin words. With $\rho_h=\tanh((\eta+h)/2)$ write $q_h=\E_{P_{\rho_h}^{\otimes m}}f(X)g(Y)>0$. Under the weighted law $L=P_\rho^{\otimes m}fg/q_0$ the sites need no longer be independent. Fixing $D_i=(X_{<i},Y_{>i})$ restores the form needed at site $i$. Summing over $X_{>i}$ and $Y_{<i}$ gives separate factors on $X_i$ and $Y_i$, respectively. Denote the value of $F(\eta)$ for this conditional pair by $F_i$. We claim that
\begin{equation}
 \ln(q_0/q_h)\le \sinh^2(h/2)\sum_i \E_L F_i-
 \tfrac12\sinh(h)\,\E_L\sum_i (X_iY_i-\rho).
 \label{eq:row}
\end{equation}

The comparison must keep both word marginals fixed so that the expectations of $\ln f(X)$ and $\ln g(Y)$ cancel. Start with $Y$ of law $L_Y$. At step $i$ the state $(X_{<i},Y_{\ge i})$ has its $L$ law. Given $D_i$, couple the two conditional marginals at site $i$ using the minimizer for $\rho_h$ and sample $X_i$ conditional on the current $Y_i$ from this coupling. The new state $(X_{\le i},Y_{>i})$ has its $L$ law because the marginal of $X_i$ given $D_i$ is preserved. Induction gives a path law $L'$ with the original $Y$ marginal at the start and the original $X$ marginal at the end. The same procedure at $h=0$ reproduces $L$ itself, since under $L$ the conditional law of $X_i$ given the current state is independent of $Y_{<i}$ by the product restriction.

By nonnegativity of divergence to $P_{\rho_h}^{\otimes m}fg/q_h$ and equality of the two expected log factors,
\[
 \ln(q_0/q_h)\le D(L'\Vert P_{\rho_h}^{\otimes m})-D(L\Vert P_\rho^{\otimes m}).
\]
The chain rule cancels the initial $Y$ cost. At each step the difference of conditional costs is the difference of the two minima, since the $Y_i$ marginal cost cancels. Summation gives \eqref{eq:row}.

\subsubsection*{3. Selecting accepted inputs and reflecting one sign}
We seek a total log likelihood ratio at least $T\lambda-O(T)$. Selecting correct decisions could destroy the product form in Eq.~\eqref{eq:row}. Selecting by the bias of the remaining parity preserves it.
\paragraph*{Cuts between rounds.} We adapt the cuts of Section~\ref{sc:signs} to keep track of acceptance. Work under the original law $\Prob$. Write $G$ for the initial public information together with all random tapes, revealed for analysis, and $M$ for the transcript with B's acceptance bit appended. The appended bit makes acceptance known at every cut and costs at most one additional bit. Write $A$ for acceptance, $c=\Prob(A)\ge\alpha$ and $R\le\varepsilon$ for the conditional error. Let
\[
 C_t=(G,M,X_{\le t},Y_{>t}),\qquad
 S_t=\prod_{j>t}H_j,\quad r_t=\E[S_t\given C_t],\quad g_t=\sgn r_t
\]
for $0\le t\le T$, with $r_T=1$ and $\sgn0=1$. Set $a_t=\E[{\bf1}_A|r_t|]$. The decision is measurable given $C_0$. Hence $a_0\ge c(1-2R)$ by taking its correlation with $S_0$, and $a_T=c$.

Given $C_t$, the transcript rectangle constrains only the suffix of A and the prefix of B. The two groups of triples are conditionally independent as in Section~\ref{sc:signs}. The cuts are not nested, so for stopping we use the filtration $\mathcal F_t=(G,M,X_{\le t},Y^T)$. Adding the remaining prefix data leaves the mean of $S_t$ unchanged. Since $S_{t-1}=H_tS_t$, the tower property gives
\[
 \E[S_t\given\mathcal F_t,H_{\le t}]=r_t,\qquad
 r_{t-1}=\E[H_t r_t\given\mathcal F_{t-1}].
\]
Consequently $|r_t|$ is a bounded submartingale. Also
\[
 2\E\big[{\bf1}_A |r_t|\,{\bf1}_{g_{t-1}g_t\ne H_t}\big]
 =a_t-\E[{\bf1}_A H_tg_{t-1}r_t]=a_t-a_{t-1}.
\]

\paragraph*{Select a set of paths.} Fix $0<\delta<1-2\varepsilon_0$. Let $E$ require acceptance and $|r_j|\ge\delta$ at every cut, including zero. Stop at the first violation or at $T$. Since acceptance is known at time zero, summing the conditional increments before stopping gives $a_0\le\delta c+(1-\delta)\Prob(E)$. Summing the error identity above gives
\[
 \Prob(E)\ge\frac{c(1-2\varepsilon_0-\delta)}{1-\delta},\qquad
 \sum_t\Prob(E,\ g_{t-1}g_t\ne H_t)\le\frac{c-a_0}{2\delta}\le\frac{c\varepsilon}{\delta}.
\]
Define $\tilP=\Prob(\cdot\given E)$ and $d=\ln(1/\Prob(E))=O(1)$. The event $E$ is used only for analysis. It need not be visible to the receiver.

\paragraph*{Reflect a single sign.} Let $P_t=(X_{<t},Y_{>t})$ and define $W_t=(G,H^T,M,P_t,{\bf1}_E,g_t,g_{t-1})$. Let $\Prob_t$ and $\tilP_t$ be its laws before and after conditioning on $E$, respectively. Write $\bar P_t$ for the law obtained from $\Prob_t$ by negating $H_t$ in this tuple only. For $\ell_t=\ln(d\Prob_t/d\bar P_t)$,
\[
 \sum_t \E_{\tilP}\ell_t
 =\sum_t \big[D(\tilP_t\Vert\bar P_t)-d\big]
 \ge T\lambda-O(T).
\]
Under $\tilP_t$ the event $E,\ g_{t-1}g_t=H_t$ has probability $1-O(e^{-\lambda})$ on average over $t$. Under $\bar P_t$ its average probability is $O(e^{-\lambda})$. Apply the log-sum inequality to the event and its complement with a uniform random $t$. The divergence per row is at least $(1-O(e^{-\lambda}))(\lambda-O(1))-\ln2$. The subtraction is exactly $d$ since $W_t$ includes the event flag.

\paragraph*{The rectangle after selection.} Fix $G$, the other signs $H_{-t}$ and $P_t=(X_{<t},Y_{>t})$. Let $\mathcal R$ be the event that $E$ occurs and $M,g_{t-1},g_t$ take prescribed values. For $j<t$, the prefix $X_{\le j}$ is fixed, so the test $|r_j|\ge\delta$ depends only on B's remaining inputs. For $j\ge t$, the suffix $Y_{>j}$ is fixed and the test depends only on A's remaining inputs. The two sign constraints split in the same way. Intersecting these restrictions with the transcript rectangle, which already specifies acceptance, leaves one condition on $(X_t,X_{>t})$ and one on $(Y_{<t},Y_t)$.

Conditional on $(G,H_{-t},P_t)$ alone, the words $X_{>t}$ and $Y_{<t}$ are independent of each other and of $(H_t,X_t,Y_t)$. Averaging the two indicators over these words gives the same weights $f,g$ for both $\sigma=\pm1$. Thus
\[
 \Prob(\mathcal R,X_t=x,Y_t=y\given G,H_{-t},P_t,H_t=\sigma)
 = f(x)g(y)P_{\sigma\rho}^{\otimes m}(x,y).
\]
Let $\sigma$ be the realised sign. In summing over the two words, use the change of variable $y\mapsto\sigma y$ in both likelihoods. The weights remain $f(x)g(\sigma y)$ while the correlation changes from $\rho$ to $-\rho$. Since $P_t$ and $H_{-t}$ give no further information about $H_t$ given $G$, the prior is $\pi_t(\sigma)=\Prob(H_t=\sigma\given G)$. On $E$ this gives
\[
 \ell_t=\ln\frac{\pi_t(\sigma)}{\pi_t(-\sigma)}+\ln\frac{q_0}{q_{-2\eta}} .
\]
The prior term is uniformly bounded. For the second term, the conditional law of $(X_t,\sigma Y_t)$ given $W_t$ is precisely the tilted law $L$ of Eq.~\eqref{eq:row}. Order sites first by time, then by column. Put $J=\sum_i\E_{\tilP}F_i$ and $V=\E_{\tilP}\sum_{t,j}(H_tX_{tj}Y_{tj}-\rho)$. Summing Eq.~\eqref{eq:row} at $h=-2\eta$ gives
\begin{equation}
 T\lambda-O(T)\le \sC J+\sB V.
 \label{eq:upper}
\end{equation}

\subsubsection*{4. Bounding the selection bias and the information cost}
The centred term $V$ vanishes before selection, but a bound proportional to the number of sites after selection could overwhelm $T\lambda$ for large $m$. The same comparison with a small positive $h$ bounds $V$ using the information $J$ and the cost $d$ of conditioning.

\paragraph*{Perturb one row.} For each $t$ change only the conditional correlation in row $t$ from $\rho$ to $\rho_h$ for $h>0$, keeping its true orientation and prior. Use the original protocol and the original functions defining $E$ and $g_j$ even under this change. Write $\Prob_t^{(h)}$ for the resulting law of $W_t$. The same factors $f,g$ apply. Nonnegativity of divergence and \eqref{eq:row} give
\[
 -Td\le\sum_t [D(\tilP_t\Vert\Prob_t^{(h)})-d]
 \le \sinh^2(h/2)J-\tfrac12\sinh(h)V .
\]
Consequently $V\le \tanh(h/2)J+2Td/\sinh h$. This controls the effect of the selected paths even if a row is arbitrarily long.

\paragraph*{Internal information.} Set $Z=(G,H^T)$ and flatten the arrays to $X,Y$. In the conditional-divergence form of $F_i$, the first term for site $i$ in row $t$ compares the law of $X_i$ under $\tilP$ given $(Z,M,X_{<i},Y_{\ge i},g_t,g_{t-1})$ with the original channel given $Z,Y_i$. The second term reverses the parties and the order.

Revealing $Y_{<i}$ in the first term can only increase the mean divergence by convexity. Given $Z,M,Y,X_{<t}$, the sign $g_{t-1}$ is known. By the chain rule, the extra information from $g_t$ summed over all columns of row $t$ is $I_{\tilP}(g_t;X_t\given Z,M,Y,X_{<t})\le\ln2$. In the reverse direction $g_t$ is known and $g_{t-1}$ costs at most $\ln2$ per row.

After removing these signs, the first sum over sites is
\[
 \E_{\tilP}D(\tilP_{X\mid Z,Y,M}\Vert\Prob_{X\mid Z,Y})
 = I_{\tilP}(M;X\mid Z,Y)
 +\E_{\tilP}D(\tilP_{X\mid Z,Y}\Vert\Prob_{X\mid Z,Y}).
\]
The last term is at most $D(\tilP\Vert\Prob)=d$ by the chain rule. Adding the reverse direction and both sign costs gives
\[
 J\le 2T\ln2+2d+I_{\tilP}(M;X\given Z,Y)+I_{\tilP}(M;Y\given Z,X).
\]

Pad $M$, including the acceptance bit, to $b+1$ bits with deterministic zeros. At each fixed $(Z,M_{<k})$ the next speaker is known. If A speaks, $X$ determines $M_k$, so that bit conveys no information about $Y$ given $X$. If B speaks, the roles reverse. Conditioning on $E$ preserves these deterministic rules. At each prefix only one term can contribute, by at most $\ln 2$ because $M_k$ is binary. Averaging both terms over the same law of $(Z,M_{<k})$ under $\tilP$ gives
\[
 I_{\tilP}(M_k;X\given Z,Y,M_{<k})+I_{\tilP}(M_k;Y\given Z,X,M_{<k})\le\ln2 .
\]
Summing over $k$ by the chain rule yields $J\le 2T\ln2+2d+(b+1)\ln2$.

\paragraph*{Lower coefficient.} Take $h=\lambda^{-1/2}$. Then $V\le O(J/\sqrt{\lambda})+O(T\sqrt{\lambda})$. Substituting in Eq.~\eqref{eq:upper} gives
\[
 T\lambda\le(\sC+o(1))((b+1)\ln2+2T\ln2+2d)+O(T\sqrt{\lambda}).
\]
Since $\lambda\to\infty$, division by $T\lambda$ gives the lower coefficient $1/(\sC\ln2)=\coef(p)$ independently of $m$.

\subsubsection*{5. Attaining the coefficient with feedback}
A sends a hash of one projection index per row. B can reconstruct the indices because correlated inputs produce short lists of likely indices. B uses feedback to ask for additional evidence on rows where the recovered projection is weak.
\paragraph*{Input promise.} Suppose A and B hold unit vectors $x_t,y_t$ such that all $H_t\langle x_t,y_t\rangle\ge r$ with probability $1-o(\varepsilon)$, for fixed $0<r<1$. Work conditionally on fixed inputs satisfying this promise. For the hidden rows divide each word by $\sqrt m$. Every $r<\rho$ works since the probability of any violation is at most $T\exp[-m(\rho-r)^2/2]=o(\varepsilon)$ when $\lambda=o(m)$. This tail follows by integrating the tilted variance bound of one for a spin and optimizing the exponential moment.

\paragraph*{Public projections.} Write $D=e^\lambda=T/\varepsilon$. Independently for each row draw $K=\lceil D^u\rceil$ public standard Gaussian vectors. Let $A_j,B_j$ be the projections onto $x_t,y_t$. A selects the index $J_t$ maximizing $A_j$. Put $h=\sqrt{2\ln D}$ and choose
\[
 0<z<\sqrt u,\qquad 0<d<rz,\qquad (rz+d)^2>1-r^2 .
\]
A standard Gaussian exceeds $zh$ with probability $D^{-z^2+o(1)}$ by integration over an interval of length $1/h$ and the exponential upper bound. The chance that the maximum misses $zh$ is at most $\exp(-D^{u-z^2+o(1)})$ per row. Otherwise, given the A projections, $H_tB_{J_t}$ is Gaussian with mean at least $rzh$ and variance at most $1-r^2$. Thus the conditional probability of a confident error $H_t B_{J_t}\le-dh$ is at most $D^{-(rz+d)^2/(1-r^2)}$. The probability of a weak projection $|B_{J_t}|<dh$ is at most $D^{-(rz-d)^2/(1-r^2)}$. Across rows the probability of a missed maximum or a confident error is $o(\varepsilon)$.

\paragraph*{Recover the indices.} B lists the indices with $|B_j|\ge dh$ in each row. The expected size is at most $2K D^{-d^2}$. Fix $0<\xi<1$ and treat lists larger than $D^{u-d^2+\xi}$ as empty. By Markov's inequality and the projection bounds, the probability of either an oversized list or a weak projection in a given row is at most $D^{-\beta}$ for some $\beta>0$ and large $D$. Since the projections are independent between rows conditional on the inputs, the chance that more than $\xi T$ rows have either problem is at most $2^T D^{-\beta \xi T}=o(\varepsilon)$.

B enumerates tuples respecting the lists outside at most $\xi T$ exceptions. There are at most
\[
 2^T K^{\xi T}\, D^{T(u-d^2+\xi)}
\]
tuples. A sends the value of an independent public hash on its tuple, using the ceiling of the base-two log of this bound plus $\lceil 2\log_2 D\rceil$ bits. A uniform random map suffices. Conditional on the lists and true tuple, a collision costs at most $D^{-2}=o(\varepsilon)$ in probability. On ambiguous or impossible decoding B sends an all-zero request mask and returns a default answer.

\paragraph*{Weak projections.} After decoding the indices B tests $|B_{J_t}|<dh$ in every row, including rows whose lists were discarded. B requests these weak rows with a $T$-bit mask. If more than $\lfloor\xi T\rfloor$ requests would be needed, B sends the all-zero mask and returns a default answer. For spin words A sends $\lceil6\ln D/r^2\rceil$ signs per request at fresh public positions sampled uniformly with replacement. B takes the majority of their pair products. The error is at most $D^{-3}$ per row. For general vectors use signs of fresh Gaussian projections and replace $r$ in the count by $2\arcsin(r)/\pi$ by planar rotational symmetry. B multiplies the recovered signs and always decides.

The error probability is bounded by the sum of the probabilities of a failed input promise, a missed maximum, a confident error, too many exceptional rows, a hash collision and an erroneous reply on a weak row. The last contribution is at most $TD^{-3}$. Together the terms are $o(\varepsilon)$.

\paragraph*{Reaching the coefficient.} The hash costs at most $(u-d^2+\xi(1+u))T\ln D/\ln2+O(T+\ln D)$ bits. The mask uses $T$ bits and the replies cost $O_r(\xi T\ln D)$ bits even in the worst case. For fixed $0<r<\rho$ and $0<\theta<1$, choose
\[
 z=\frac{(1+\theta)\sqrt{1-r^2}}{2r},\qquad
 d=(1-\theta)rz,\qquad u=(1+\theta)z^2 .
\]
These choices give $z^2<u$, $0<d<rz$ and $rz+d=[1+\theta(1-\theta)/2]\sqrt{1-r^2}>\sqrt{1-r^2}$. First let $T\to\infty$ with the parameters fixed, then let $\xi\downarrow0$. The resulting upper bound on the coefficient is $(u-d^2)/\ln2$. As $\theta\downarrow0$ it tends to $(1-r^2)^2/(4r^2\ln2)$. Taking $r\uparrow\rho$ matches Eq.~\eqref{eq:sharp}.

\paragraph*{One forward message.} Double $z$ in this choice and recompute $d,u$. B uses all recovered signs, including weak ones, and defaults if decoding fails. For the true index $J_t$, whenever $\max_j A_j\ge zh$, we have $\Pr(H_t B_{J_t}\le0\given (A_j)_j)\le D^{-(rz)^2/(1-r^2)}=D^{-(1+\theta)^2}$. Summing over rows gives $o(\varepsilon)$, and the same list and hash bounds control index errors. Both $u$ and $d^2$ quadruple, giving the one-way upper bound $4\coef(p)$.

\subsection{From hidden signs to noisy Bell pairs}\label{sc:physical}
Can the phase record of a faulty Bell pair reduce the cost of learning the frame? For depolarization on $X$ links alone, a phase flip carries information about the data flip. Yet the leading communication cost is unchanged. The modules can reproduce the joint observations locally using two noisy columns per site. Section~\ref{sc:sharp} gives the same leading coefficient for either number of columns.

Throughout Sections~\ref{sc:physical}--\ref{sc:scaling} the input is fair and hidden. Fix $0<\alpha\le1$ and $0<\varepsilon\le\varepsilon_0<1/2$, with $\lambda=\ln(T/\varepsilon)=o(n)$ as $T\to\infty$. Write $C_d^-$ and $C_d^+$ for the lower and upper limits of $b_d^*/(T\lambda)$, where $d={\rm int}$ allows interaction and $d={\to}$ allows one message from A. The budget counts every bit, including replies and rejected runs. All logarithms are natural except those marked with base two. We take size limits at fixed noise rates first.

\paragraph*{Simulating a correlated record.} Use bits for the signs of Section~\ref{sc:sharp}. In one round let $H$ be the flip of the leftmost central edge. Each independent source to its right contributes a data flip $E$ of rate $0<p<1/2$ and a vector $F$ of additional flips of split readings. Suppose
\[
 \Pr(E=0,F=f)=\Pr(E=1,F=f)\quad(f\ne0),\qquad
 \Pr(F\ne0)\le 2p(1-p).
\]
Take two independent columns conditional on $H$, with A holding fair $U_i$ and B holding $V_i=U_i\op H\op N_i$, where the $N_i$ are independent Bernoulli$(p)$ bits drawn separately from the masks and pivot. The first column supplies shares of $H\op E$ with $E=N_1$. Draw a public vector $G$, independently, with mass $\Pr(E=1,F=f)/[p(1-p)]$ at each $f\ne0$ and the remaining mass at zero. The two local vectors
\[
 G(U_1\op U_2),\qquad G(V_1\op V_2)
\]
sum to $F=G(N_1\op N_2)$, since the common sign $H$ cancels. For $f\ne0$, each value $e$ of $N_1$ gives $\Pr(N_1=e,F=f)=p(1-p)\Pr(G=f)$, as $N_2$ must differ from $N_1$. This is the required mass. Subtracting these probabilities from the marginal of $N_1$ fixes the two masses at $F=0$. Neither module needs to know the noise bits.

\paragraph*{Reconstructing the observations.} Use fresh pairs and selectors for each column and round. Prepend a zero for the pivot. Adjacent differences of the first-column shares cancel $H$, and cumulative sums in time give shares of the central star syndromes. Save the final data syndrome before adding any ancilla readout shifts. As in Section~\ref{sc:row}, randomize its two parts with a common fresh mask and draw each local destructive word by a linear section plus a uniform kernel element. The fair input supplies the missing logical sector. Generate the initial face signs and their ideal repetitions, add the local shares of every auxiliary shift to the affected readings, and give each split reading a fresh common mask. Finally restore disclosed Pauli offsets. This reproduces the joint law of both records and the frame. With the simulation coins fixed, A's record is affine in its $U$ array and B uses only its $V$ array and the coins.

\paragraph*{Exact coefficient for depolarizing links.} Suppose only the split $X$ factories have faults, with independent depolarization of total probability $0<l_X<1/2$. On a Bell pair, $P_B\otimes P_A$ acts as $I\otimes(P_BP_A)$ up to phase. Each nonidentity Bell label has mass $4l_X/15$. The $X$ component (including $Y$) propagates to A's single data target and the phase component flips a split reading. Thus for $q=8l_X/15$ the three nonzero $(E,F)$ pairs each have probability $q/2$. Disclose only the pivot phase in each row. The two conditional pivot rates are $q/[2(1-q)]$ and $1/2$. The other columns retain their product laws.

Here $p=q$, and the selector is nonzero with probability $1/[2(1-q)]$. In particular, observing a phase flip changes the conditional bit-flip probability from $q$ to $1/2$. To bound the communication from below, run any physical protocol on the locally reconstructed records. It now solves the hidden-sign problem with $2(n-1)$ columns per row at exactly the same cost. For the upper bound, ignore the phase record and apply the sign protocol to the $n-1$ columns obtained from the $Z$ shares. Since $\lambda=o(n)$, both widths satisfy the achievability condition of Eq.~\eqref{eq:sharp}. Thus
\[
 C_{\rm int}^-=C_{\rm int}^+=\coef(q),\qquad C_\to^+\le4\coef(q).
\]
At $l_X=0.01$ this gives $\coef(2/375)=0.000165921181\ldots$. Only the interactive coefficient is exact. The bound $4\coef(q)$ gives a one-way construction for the comparison in Section~\ref{sc:affine}.

\paragraph*{Target flips and a uniform guarantee.} The same equality with $q$ replaced by $r$ holds for pure $IX$ faults of rate $0<r<1/2$ (control first). It also gives the minimax coefficient when independent $X$ factories have odd bit component with probability at most $r$ and $Z$ factories have even bit component. The latter preserve the star XOR. Up to a whole face, an odd component on an $X$ factory flips one central edge. For every $0<\gamma<1-2r$ the chance of any oriented row correlation below $\gamma$ is at most $T\exp[-(n-1)(1-2r-\gamma)^2/2]=o(\varepsilon)$. Section~\ref{sc:sharp} applies conditionally on the remaining inputs. Letting $\gamma\uparrow1-2r$ gives the upper bound and pure $IX$ attains the lower one. At $r=0$ the frame is zero.

\subsection{Bounds for the full circuit at fixed noise}\label{sc:fixed}
With local faults throughout the circuit, several locations can hide the same row flip, raising the lower bound. Most contact differences vanish, allowing one-way compression. At local rates $0.001$ and link rates $0.01$ these arguments give the following outward bounds on $C_{\rm int}^-\le C_{\rm int}^+\le C_\to^+$. The last two columns bound the compression step.

\begin{center}\small
\begin{tabular}{@{}lrrrr@{}}
\toprule
Link law & Lower bound on $C_{\rm int}^-$ & Upper bound on $C_\to^+$ & Pair bound & Bits per contact\\
\midrule
Depolarizing & $0.0003301972$ & $0.917929$ & $0.011505$ & $0.197457$\\
Pauli, worst case & $0.0008737198$ & $2.450450$ & $0.016172$ & $0.255729$\\
\bottomrule
\end{tabular}
\end{center}
The upper bounds hold throughout the respective rate ceilings, at full coverage, with polynomial computation. The lower bounds use the specified positive rates. The second row uses one allowed law for the converse and covers all allowed laws for achievability. The full-circuit coefficient remains open.

\subsubsection*{Seven physical sources of the same flip}
For a depolarizing channel of total mass $a$ on $D$ Pauli labels, extract the conditional law on a subgroup of size $d$. Each nonzero member has probability $a/[D-1-(D-d)a]$. Independently sample the residual law obtained by moving all original subgroup mass to zero. Convolution restores the channel because all other cosets are uniform. We disclose only the residual label at each selected location.

For $1\le i\le n-2$ and $2\le t\le T$ use the central edge $H_{i,k}$ of Section~\ref{sc:geom}. The three middle columns give generators of the selected subgroup, with the factory link taken modulo Bell equivalence. Pauli pairs are ordered control then target, immediately after each gate. Set $a=p_{\rm data}$, $z=p_{\rm reset}$, $u=p_2/(15-14p_2)$, $v_0=4p_2/(15-8p_2)$ and $p_0=a/(3-2a)$.

\begin{center}\small
\begin{tabular}{@{}lcccc@{}}
\toprule
Location & Data & Auxiliary & Invisible & Flip rate\\
\midrule
Data idle & $X$ & --- & --- & $p_0$\\
A reset at split $X$ factory & $X$ & --- & --- & $z$\\
Split $X$ factory link & $IX$ & $IZ$ & --- & $q$\\
Split $X$ data CNOT & $IX$ & $ZI$ & $XI$ & $v_0$\\
Other $X$ data CNOT & $IX$ & --- & --- & $u$\\
First $Z$ coupling in round $t$ & $XX$ & $IX,ZZ$ & --- & $v_0$\\
Last $Z$ coupling in round $t-1$ & $XI$ & $IX$ & $IZ$ & $v_0$\\
\bottomrule
\end{tabular}
\end{center}
The reset flip passes through the factory CNOT on its target and reaches the sole data target of A's ancilla. Data $X$ commutes through the face sweep. The preceding last $XI$ reaches the idle without another coupling, and $XX$ after the first star coupling is $XI$ before it. Thus all seven data generators have the same record and frame shifts. Each rate $v_0$ sums the four nonzero data-flip labels in a subgroup of size eight. Adjacent columns and successive intervals use distinct gates.

The other generators leave the destructive $Z$ word unchanged. On the split face, ancilla $X$ after its only coupling is invisible and ancilla $Z$ flips a split reading. On the stars, $IX$ flips A's reading and the previous last $IZ$ is invisible. After the first star coupling, $ZZ$ leaves phases on the west, north and east data. Each upper face meets these edges twice. Only split faces $i,i+1$ change sign in later sweeps.

Keep the auxiliary labels in separate coordinates of $F$, even if their effects cancel. Conditional on any nonzero auxiliary label the corresponding data bit is fair. Independence then makes their parity $E$ fair given any $F\ne0$. For depolarizing links,
\begin{equation}
 p_{\rm eff}=\Pr(E=1)=\frac{1-(1-2p_0)(1-2z)(1-2q)(1-2u)(1-2v_0)^3}{2}.
 \label{eq:effective}
\end{equation}
Here $\Pr(F\ne0)=1-(1-q)(1-v_0)^2(1-3v_0/2)$. For the minimax lower bound take pure $IX$ on the split $X$ links, with $q=0.01$, and replace $1-q$ by one in the auxiliary probability. The two values of $p_{\rm eff}$ are $0.0075070969\ldots$ and $0.0121532563\ldots$, respectively. Both give $\Pr(F\ne0)/[2p_{\rm eff}(1-p_{\rm eff})]<0.421$.

Retain only the idle switches at the two endpoints in these intervals. Reveal their XOR and all faults outside the selected factors. The left pivot retains both probabilities bounded away from zero since $p_0>0$. The public XOR supplies the last transformed column. Section~\ref{sc:physical} now uses $T-1$ rows of $2(n-2)$ columns. Shifts to earlier readings are available because communication follows destructive readout. Since $(T-1)\ln((T-1)/\varepsilon)\sim T\lambda$, the lower bound is $\coef(p_{\rm eff})$. Disclosing all link labels instead gives the common floor $0.0000279826$ at the same local rates.

\subsubsection*{Compressing the contact differences in polynomial time}
Keep both local corrections and the final decision of Section~\ref{sc:count}. Write $A_P,B_P$ for the two contact vectors and $D_P=A_P\op B_P$. It suffices to recover $D_P$ and A's left parity. Use $L=\lceil\log_s[4(A+B)T/\varepsilon]\rceil$ and $W=W_{\rm bal}$ from Section~\ref{sc:tradeoff}. Eventually $L\le W\le n$, the physical risk is at most $\varepsilon/2$, and $M=|P|\sim T\lambda/\ln s$. We bound the number of bits per contact by
\[
 {\cal H}=\sum_{\delta>0} H_2(p_\delta)+H_2(2q_*),\qquad q_*=3.015\times10^{-6},
\]
where $H_2$ is binary entropy in bits. The last two columns above bound $\max_\delta p_\delta$ and $\mathcal H$, respectively. The construction gives $C_\to^+\le{\cal H}/\ln s$ with the same local readings.

\paragraph*{Where disagreements occur.} In each half decompose the sum of physical errors and the correction into edge-disjoint cycles and simple paths, cutting at every seam or free-side visit with a fixed rule. Interior cycles contribute nothing. Toggling a path preserves the interior constraints, so at least half its edges are physical. Include physical seam edges as single steps. Each path contributes its port endpoints to $D_P$ by parity.

Send the margin within 40 sites of the four sides of the reported rectangle literally. Keep only paths incident on the remaining interior at a port. Those of at most 17 steps have both endpoints in $P$. Orient each such pair by lexicographically positive displacement $\delta=(\Delta x,\Delta t)$ and mark origins of odd multiplicity on a binary map $Z_\delta$. For any set $I$ of distinct origins,
\[
 \Pr(Z_\delta(i)=1\ \text{for all }i\in I)\le p_\delta^{|I|}.
\]
Indeed each origin requires a path, and simultaneous paths have disjoint physical marks. Apply Section~\ref{sc:match} to their union before relaxing disjointness in the positive sum. Grouping paths with the same marked edges and displacement preserves the bound. The tests of Section~\ref{sc:count} use minimality of each correction subset for its relative boundary and hold even on successful shots.

For $p_\delta$ take the short and intermediate return tables of Section~\ref{sc:count} in the saturated time class $(6,2)$ with unit tilts. Add the direct masses $49/15{,}000+\ell'$, $61/15{,}000+\ell'$ and $8/15{,}000$ for $(1,0),(0,1),(1,1)$, respectively, with $\ell'=8/1{,}500$ or $1/100$. There are 423 positive displacements with nonzero weight. For longer returns the six exponents coincide at unit tilt, so one term suffices. The five-step kernel has row sum below $0.202$ and the depth-38 recursion gives less than $3.01436\times10^{-6}$ per origin. Paths to free sides add at most $4Hh^{-40}$ per interior endpoint, with $H<43$ and $h>2.45$. Record remaining endpoints on two maps, one per orientation end, putting a lone port on just one map. Each map obeys the same product bound with $q_*$ because distinct entries require distinct paths. For the numerical bounds use $-(1-x)\ln(1-x)\le x-x^2/2$. After rescaling logarithm arguments to $[1,2]$, bound $\ln y$ by the first 31 terms of $2\operatorname{arctanh}[(y-1)/(y+1)]$ and the geometric remainder. Divide by $\ln s$ before rounding the displayed values.

\paragraph*{Local lists.} Tile the interior with disjoint $w\times h_0$ rectangles, sending uncovered positions literally. Choose
\[
 d=\lceil\log_2(4M)\rceil,\qquad h_0=\lfloor\sqrt{\min(d,T)}\rfloor,\qquad
 w=\lceil d/h_0\rceil,\qquad a_0=wh_0.
\]
Then $a_0\sim\log_2 M$, both sides diverge, $h_0/T,w/L\to0$ and the number $N$ of rectangles satisfies $Na_0\sim M$. This choice allows $\lambda$ to exceed $T$. Set $\eta=1/\lfloor\min(a_0,T)^{1/5}\rfloor$.

For a rectangle $U$, all contributing origins lie in $U\cup(U-\delta)$ of size $m_\delta=a_0+o(a_0)$, extending the maps by zeros. Enumerate subsets of at most $(p_\delta+\eta)m_\delta$ origins for each displacement and add the endpoints lying in $U$. Allow a further $2(q_*+\eta)a_0$ arbitrary positions for the two remaining maps combined. Let $K_U$ be the product of the corresponding Hamming ball sizes with radii rounded down. A sends a public random binary linear hash of its block using $\lceil\log_2 K_U\rceil+\lceil\eta a_0\rceil$ independent uniform rows, or the raw block if shorter. B adds its own hash and looks for a unique distinct difference on the list, defaulting on failure. The binomial bound gives $\limsup(\log_2 K_U)/a_0\le{\cal H}$.

\paragraph*{Controlling errors across blocks.} In the enlarged regions of $k$ fixed blocks each origin has multiplicity $w_i\le2$. For any one map of parameter $p$, expansion in nonnegative terms gives
\[
 \E\exp(u\textstyle\sum_i w_i Z_i)\le\prod_i[1+p(e^{uw_i}-1)],\qquad u>0 .
\]
Each log factor has initial slope $pw_i$ and second derivative at most $w_i^2/4$. Since $\sum_i w_i^2\le2\sum_i w_i$, the probability that all $k$ regions exceed their thresholds on this map is at most $e^{-\eta^2 k a_0}$. Test the two endpoint maps separately. Conditional on the records, independent hashes collide on in-list differences with probability at most $2^{-\eta a_0}$ per block. If more than $e=\lfloor\eta N\rfloor$ guesses fail, at least $(e+1)/426$ share one cause. A union over subsets costs at most $426\exp[N\ln2-c\eta^3Na_0]=o(\varepsilon)$ for some $c>0$, since $\eta^3a_0,\eta^3T\to\infty$.

\paragraph*{One-way repair.} The lists give B an estimate $\widehat D_i$ of the contact difference in each rectangle. Adding its own block $B_i$ gives a guess $\widehat A_i=B_i\op\widehat D_i$. A cannot know which guesses failed. It sends $2e$ check symbols that allow B to correct any $e$ erroneous blocks without identifying them in advance.

Regard the $a_0$ bits of a block as one symbol in $\mathbb F_{2^{a_0}}$. Since $2^{a_0}\ge4M>N$, assign distinct nonzero labels $z_i$ to the blocks. For $0\le j<2e$, A appends $\sum_i A_i z_i^j$. B subtracts the same sums of its guesses, leaving
\[
 S_j=\sum_{i\in I}u_i z_i^j,\qquad
 u_i=A_i-\widehat A_i,\qquad I=\{i:u_i\ne0\}.
\]
For $|I|\le e$, B solves $\sum_{\ell=0}^e f_\ell S_{j+\ell}=0$ for $0\le j<e$ with $f_e=1$. A solution exists because one can extend $\prod_{i\in I}(x-z_i)$ to a monic polynomial of degree $e$ by multiplying by $x^{e-|I|}$. Every solution satisfies $\sum_{i\in I}z_i^j u_i f(z_i)=0$. The Vandermonde matrix on $I$ has full column rank, so $f(z_i)=0$ for each error.

B tests all labels for roots. At most $e$ labels remain. A second Vandermonde solve using the first moments gives the error values on these labels, with zeros at any extra roots. Adding the corrections recovers A's blocks and hence all contact differences. A failed solve or an inconsistent syndrome gives a fixed output. The preceding tail bound already charges the entire event $|I|>e$.

The extra $2ea_0$ bits, margins and frame bit cost $o(M)$. Enumeration is used only if $K_U\le2^{a_0}=M^{1+o(1)}$. Field construction by trial, linear solves and minimum-weight corrections all take polynomial time. This proves the claimed rate without an independence assumption on the contact vectors.

\subsection{Stability of the coefficient under local noise}\label{sc:continuity}
Keep the depolarizing rate $0<l_X<1/2$ fixed at the split $X$ factories. Bound every other rate, including arbitrary Pauli noise on the $Z$ links, by $\nu$. The protocol below uses feedback to check only the estimates selected by a correction on a coarser grid.

\paragraph*{Proposition (continuity).} With $q=8l_X/15$, for any family of these channels,
\[
 \lim_{\nu\downarrow0} C_{\rm int}^-(\nu)
 =\lim_{\nu\downarrow0} C_{\rm int}^+(\nu)
 =\coef(q)
 \qquad\text{if }\alpha<1\ \text{or }\lambda=o(T).
\]
For all $\lambda=o(n)$, including full coverage, the corresponding upper limits are at most $2\coef(q)$ with feedback and $8\coef(q)$ in one direction. Computation is polynomial in record size for fixed design parameters.

Disclosing the other faults gives the lower bound of Section~\ref{sc:physical} for each $\nu$. The order of limits matters. Retain also an independent target reset flip of fixed rate $0<z<1/2$ at each split $X$ factory. It commutes through preparation, changing the bit rate to $p_z=q+(1-2q)z$ while the two masses with a phase flip remain $q/2$. Since $q\le2p_z(1-p_z)$, the same simulation yields the strictly larger floor $\coef(p_z)$.

\subsubsection*{A coarse grid that preserves the frame}
Use width $n$ in Section~\ref{sc:match} with ties fixed by the interior syndrome alone. The bit components of the split $X$ links contribute independent horizontal seam steps $Z_{x,t}$ of rate $q$, $0\le x<n$, $0\le t<T$, and $Z_{x,T}=0$. They leave interior detectors unchanged. Project the rest of the physical chain plus both corrections onto the seam, splitting a space--time diagonal from its smaller column into a horizontal step followed by a temporal step. Drop collapsed edges and temporal steps on the free sides. The projection preserves interior contact sums and left parity.

\paragraph*{Choosing a representative.} An interior cycle can change several coarse bits while preserving both syndrome and frame. Before assigning coarse labels, apply the path decomposition of Section~\ref{sc:fixed} to the two half residuals. Project only paths with an endpoint at a real seam vertex and the remaining direct seam steps. Call this projection $F^\circ$ and the one before removal $F_{\rm raw}$. If $N_{\rm cr}$ counts omitted paths between opposite rough sides, then
\[
 \partial_{\rm int}F^\circ=\partial_{\rm int}F_{\rm raw},\qquad
 \mathcal L(F^\circ)\op\mathcal L(F_{\rm raw})=N_{\rm cr}\bmod 2.
\]
Omitted cycles and same-side paths have zero left parity. We analyse the representative $Z\op F^\circ$ under the full noise law. The modules use their actual records, adding the two correction parities to the estimated left parity. Section~\ref{sc:match} gives probability at most $(6\nu)^d$ for $d$ prescribed physical edges after removing the $X$ links, since $68/15+1<6$. At least half of each residual path is physical. With degree at most 12,
\[
 \Pr(N_{\rm cr}>0)\le O(n(T+1))\sum_{j\ge n}(24\sqrt{6\nu})^j=o(\varepsilon)
\]
for sufficiently small $\nu$, as $\ln[n(T+1)/\varepsilon]=o(n)$.

\paragraph*{Coarse syndrome.} Fix a large integer $K$ and put $m=w=K^2$. Divide the $T+1$ planes into $R=\lfloor(T+1)/m\rfloor$ groups of heights $m\le h<2m$. Choose $J$ cuts $c_j=(j-1)(w+1)$ with $c_J+w<n$. Each horizontal bit is the parity of the representative across one cut in one group. Between cuts $j,j+1$, sum contacts over columns $c_j+1,\ldots,c_{j+1}$ in the group to form a vertex. Sum temporal steps crossing each group boundary over the same columns for the vertical bits. A sends its vertex sums. Internal incidences cancel, giving B the exact coarse syndrome. There are $V=RJ$ horizontal edges, fewer than $V$ vertical edges and distinct free ends for each group. The first cut gives the left parity.

\paragraph*{Two estimates per horizontal edge.} In each plane each side forms prefixes of its corrected contacts from $c_j+1$ through $x$ for $c_j<x\le c_j+w$. If no retained step affects these contacts or the cut, the two prefixes sum to $Z_{c_j,t}\op Z_{x,t}$. Their sign products have orientation $(-1)^{Z_{c_j,t}}$ whenever the mean of $(-1)^{Z_{x,t}}$ over the $w$ tail sites is positive. In the final plane all clean products equal one.

Fix $\zeta>0$ and $0<r<1-2q$ sufficiently close to $1-2q$. For every fixed pair of input arrays whose oriented row correlations are at least $r$, part 5 of Section~\ref{sc:sharp} estimates the product of the $h$ signs with error at most $e^{-K}$, using at most $(\coef(q)+\zeta)hK$ bits or $(4\coef(q)+\zeta)hK$ in one direction. Indeed the precision there is $K+\ln h\sim K=o(w)$ and the error is $o(e^{-K})$ uniformly in these heights. Use independent coins across rectangles and the same budget on all inputs. Predict zero on vertical edges. To confirm a horizontal estimate, A sends its $wh\le2K^4$ signs and B multiplies the signs chosen by majority in each row, breaking ties deterministically.

\paragraph*{Joint error bound.} Give a horizontal edge a strong mark if a retained step affects its prefixes or cut, or if any tail mean falls below $r$. Mark a vertical edge strongly if a retained step enters its sum. Count contributions before cancellations. Every confirmation on a horizontal edge without a strong mark is correct. Let $\mathcal G$ be the strongly marked edges and $\mathcal M$ their union with the initially mistaken horizontal edges. For any fixed $B_0>2$, large enough $K$ and then small enough $\nu$, disjoint prescribed sets $U,H$ satisfy
\[
 \Pr(U\subseteq\mathcal M,\ H\subseteq\mathcal G)
 \le (2e^{-K})^{|U|}e^{-B_0 K|H|}.
\]
A retained path of length $j$ projects to at most $2j$ steps and affects at most $16j$ marks. To hit a given rectangle it must have a seam endpoint within $j+1$ steps. There are at most $C(w+j+2)(2m+j+2)12^j$ such paths, for an absolute $C$. For a simultaneous collection of total length $l$, disjointness of physical witnesses bounds its probability by $2^l(6\nu)^{l/2}$. To hit $d$ prescribed marks requires $16l\ge d$. Multiply by $z^{16l-d}$ for $z>1$, then drop disjointness in the sum over collections. Bounding the product of one plus each path weight by an exponential gives
\[
 z^{-d}\exp\!\left[d\sum_{j\ge1}C(w+j+2)(2m+j+2)
                   (24\sqrt{6\nu}\,z^{16})^j\right].
\]
Set $z=e^{(B_0+3)K}$ and choose $\nu$ so the sum is below one. The disjoint tails have independent failure probabilities at most $2m\exp[-w(1-2q-r)^2/2]$. The retained paths are independent of these tails because both corrections and the path decomposition depend only on the other faults. Summing over the $2^d$ assignments to paths or tails costs at most $e^{-B_0Kd}$ in total. Conditional on the records and faults, mistakes on the remaining rectangles use independent coins, proving the joint bound.

\subsubsection*{Feedback without transmitting addresses}
Fix an integer $D\ge2$ and take $B_0\ge2D+2$. Give unconfirmed horizontal edges weight one and all other edges weight $D$. B returns the discrepancy between the coarse syndrome and the boundary of the predictions. Both sides now compute the same minimum-weight correction with a fixed tie rule. They confirm all unconfirmed horizontal edges it uses, in a fixed order. B sends one bit per edge indicating whether the prediction changed. Both sides update the discrepancy by the boundaries of the changes, raise the weights of all confirmed edges to $D$ and repeat until the correction uses only weight-$D$ edges. B adds the final correction to the predictions.

Each active iteration confirms at least one new edge. Both modules know the next batch before transmitting it. If it would bring the count above $\lfloor\delta V\rfloor$, $\delta=K^{-6}$, stop and reject when $\alpha<1$, or return a fixed decision at full coverage. This needs no extra address or stopping signal.

\paragraph*{Why the cap suffices.} In the uncapped procedure, at every iteration the prediction errors $E$ relative to $Z\op F^\circ$ lie in $\mathcal M$. If $C$ is the current correction, $E\op C$ decomposes into simple cycles and paths between free ends. A queried edge in $E$ is marked. Each other queried edge lies in $C\setminus E$. On its path or cycle, exchange bounds the weight of the correction edges by that of the error edges. Thus every query belongs to a simple walk of length $j$ with at least $j/(D+1)$ marks, allowing a single marked edge. This necessary condition holds simultaneously for all iterations.

There are at most $C_0 V4^j$ such candidate walks of length $j$. For each, the union over marked subsets costs at most $2^j(2e^{-K})^{j/(D+1)}$. For disjoint walks these bounds multiply by the joint estimate. With $\beta=1/[2(D+1)]$ and $K$ large, including the $4^j$ choices gives at most $e^{-\beta Kj}$ per starting vertex. A walk longer than $H_0=\lceil\sqrt{\delta V}\rceil$ has total probability $O(V)e^{-\beta KH_0}$.

Around the start of each qualifying walk of length at most $H_0$ take a square of radius $j$ in the maximum norm. Greedily retain disjoint squares in decreasing order of radius. Tripling their radii covers all the shorter walks, with at most $A_0j^2$ edges per enlarged square. Let $W_0$ sum $j^2$ over the retained squares and put $t=\beta K/(2H_0)$. Expand the exponential as a product of $1+(e^{tj^2}-1)$ over the selected squares and sum over all possible disjoint subfamilies. The joint estimate and $e^x-1\le xe^x$ give
\[
 \E e^{tW_0}\le
 \exp\!\left[C_0V\sum_{j=1}^{H_0}(e^{tj^2}-1)e^{-\beta Kj}\right]
 \le \exp[tV O_D(e^{-\beta K/2})].
\]
For large $K$ the last coefficient is below $\delta/(2A_0)$. Markov's inequality at $W_0=\delta V/A_0$ and the long-walk bound give overflow probability at most $\exp[-\Omega_{K,D}(\sqrt V)]$.

\paragraph*{Risk and cost.} On completion, a wrong left parity for the representative requires a simple residual crossing of length $j\ge J$. On this crossing let $u$ count unconfirmed edges, $h$ count errors of weight $D$ and $f$ count correction edges of weight $D$. Every unconfirmed edge on the crossing is wrong. The final exchange gives
\[
 j=u+h+f,\qquad Df\le u+Dh,\qquad u+2h\ge j/(1+1/D).
\]
The $u$ edges are marked and the $h$ errors are strongly marked. Summing over at most $R4^j$ paths and $3^j$ assignments bounds the probability of such an error without overflow by
\[
 P_{\rm grid}\le R\sum_{j\ge J}24^j e^{-Kj/(1+1/D)}=o(\varepsilon),\qquad
 J=\left\lceil\frac{\lambda+\sqrt\lambda}{K/(1+1/D)-\ln24}\right\rceil .
\]
The cuts fit since $J=O_{K,D}(\lambda)$ and $\lambda=o(n)$. With $V=\Theta_{K,D}(T\lambda)$, overflow has probability $o(1)$ and even $o(\varepsilon)$ if $\lambda=o(T)$. For acceptance $\mathcal A$ and overflow $\mathcal D$, the physical risk is at most
\[
 \frac{P_{\rm grid}+\Pr(N_{\rm cr}>0)+\Pr(\mathcal A\cap\mathcal D)}{\Pr(\mathcal A)} .
\]
For $\alpha<1$, rejecting only on overflow gives coverage tending to one. At full coverage and $\lambda=o(T)$ the default decision has negligible cost in risk. Both cases give $o(\varepsilon)$.

Including the frame bit, coarse sums, discrepancy and confirmations, the worst-case budget is at most
\[
 1+2V+(\coef(q)+\zeta)(T+1)KJ+(2K^4+1)\delta V .
\]
Divide by $T\lambda$, take the size limit superior and then let $\nu\downarrow0$. The bound is
$[(\coef(q)+\zeta)K+(2+(2K^4+1)\delta)/m]/[K/(1+1/D)-\ln24]$.
Let $K$ grow, then $D$ grow and $\zeta$ decrease to zero. This matches the lower bound.

\paragraph*{All precisions.} Omitting confirmations and using unit weights requires at least $j/2$ marks on any residual crossing by exchange. Replace $K/(1+1/D)$ by $K/2$ in the crossing estimate and the choice of $J$. There is no overflow, so the risk is $o(\varepsilon)$ throughout $\lambda=o(n)$. The limiting upper bounds are $2\coef(q)$ with the interactive estimate and $8\coef(q)$ with the one-way estimate. In the latter case A appends its vertex sums and frame bit to the same message.

At fixed design parameters the rectangle protocol is a distribution on finitely many bounded-depth trees. A dyadic approximation within $e^{-K}/2$ in total variation preserves its error guarantee using the slack in $o(e^{-K})$. For rational $r$ one can even find a suitable distribution by finite search on all aligned inputs. Minimum-weight corrections reduce to matching with free boundaries, with at most $V+1$ coarse solves. The polynomial bound in record size allows a large constant depending on the design precision.

\subsection{When affine messages cost strictly more}\label{sc:affine}
Even a single logical parity can cost more to recover if A can report only parities of its raw measurements. The restriction applies before local decoding. For example, a linear hash of contacts after matching in Section~\ref{sc:fixed} need not be a parity of the raw record. We compare the protocols at fixed risk by bounding how much evidence about the hidden signs survives in each set of records that yields the same transcript.

\paragraph*{Proposition (affine cells).} Use the bit version of Section~\ref{sc:sharp} with $k\sim T$ rows. Given the initial public information and the fixed random tapes $G_0$, the pivots $H_t$ are independent with both probabilities at least $c>0$. Conditional on $G_0,H$, the arrays $U,N$ retain their independent product laws of rates $1/2,p$, respectively, and $V_{ti}=U_{ti}\op H_t\op N_{ti}$. These conditional laws hold in the simulations above. In particular the selectors are independent of the arrays.

Suppose the A side of every potentially accepting transcript rectangle (Section~\ref{si:rect}) is an affine cell in $U$. An adaptive parity protocol has this property. On a fixed transcript every requested parity and its reply are fixed, and Section~\ref{sc:physical} makes A's raw measurements affine in $U$ at fixed coins. B's replies may be arbitrary. For $0<r<p$ put $L_r=\ln((1-r)/r)$ and $D_r=-\tfrac12\ln(4r(1-r))$. We obtain three lower bounds on $\liminf b/(T\lambda)$,
\[
 \begin{array}{ll}
 \text{interactive, fixed positive coverage} & (p-r)/[(1-2p)(1-r)L_r],\\
 \text{one-way affine partition, fixed positive coverage} & 2(p-r)/[(1-2p)L_r],\\
 \text{one-way affine partition, full coverage} & 2(p-r)/[(1-2p)D_r].
 \end{array}
\]

\paragraph*{Rank before selection.} Write the A cell of leaf $\tau$ as $F_\tau U=y_\tau$ with rank $a_\tau$. B's acceptance restricts only its own side. Rank can exceed transcript length. For example, the four cells $0{*}{*},10{*},110,111$ need two bits to identify, but two have rank three. Before conditioning on $V$, the marginal mass of each A cell is $2^{-a_\tau}$ given $G_0$. With at most $2^b$ leaves and $\bar b=b+\lceil\log_2(T\lambda)\rceil$, the fraction of accepted runs with $a_\tau>\bar b$ is at most $2^{b-\bar b}/\alpha=o(1)$ after averaging. This union bound permits overlapping A cells.

\paragraph*{Evidence left in a leaf.} Generate each noise bit using an independent flag of probability $\theta=2(p-r)/(1-2r)$. Use a fair bit if flagged and a Bernoulli$(r)$ bit otherwise. Reveal the flags only after the dialogue for a lower bound. Given $G_0$, $V$ is uniform and independent of pivots, noise and flags. Fix $V$, the flags and an accepting leaf. In $FU=y$ substitute $U=V\op H^{\rm rep}\op N$, where each pivot is repeated across its row. Integrating out the fair bits gives the constant factor $2^{-\dim L}$ when the equation holds modulo the span $L$ of the flagged columns of $F$, and zero otherwise.

In row $t$ let $S_t$ contain the $d_t$ columns nonzero in this quotient and put $d=\sum_t d_t$. Reveal also $W_t=(N_{ti}\op H_t)_{i\in S_t}$. The quotient equation now imposes no further constraint on the pivots. Their posterior factors by row. With $j$ ones in $W_t$ and $\pi_t(h)=\Pr(H_t=h\given G_0)$ the weights are
\[
 \pi_t(0)r^j(1-r)^{d_t-j},\qquad \pi_t(1)r^{d_t-j}(1-r)^j.
\]
The smaller normalized probability is at least $ce^{-L_rd_t}$. Multiplying the biases and applying Jensen's inequality gives conditional parity error at least
\[
 \tfrac12\left[1-\prod_t(1-2ce^{-L_rd_t})\right]
 \ge \tfrac12\left[1-\exp(-2ck e^{-L_rd/k})\right].
\]

\paragraph*{Surviving columns under interaction.} Now fix the actual run, including $G_0,U,V,H,N$. The matrix is fixed. Conditional flags are independent with probabilities $\theta/[2(1-p)]$ or $\theta/(2p)$ according as the noise bit is zero or one. Write $q_0$ for the smaller value. Scan columns in fixed order, checking a flag only for a column outside the span of previously flagged columns. Each success raises the rank and every survivor was a failure. For $a_\tau\le\bar b$, coupling by independent uniforms bounds $d$ by the number of failures before $\bar b$ successes at rate $q_0$.

It suffices to treat $b=O(T\lambda)$ along the subsequence in question. The comparison count has mean $\bar b(1-q_0)/q_0$ and variance $\bar b(1-q_0)/q_0^2$. Except on an $o(1)$ fraction of accepted runs,
\[
 d\le\bar b(1-q_0)/q_0+(T\lambda)^{2/3}.
\]
This event depends only on the leaf and flags at fixed $G_0$. Below $q_0/[(1-q_0)L_r]$ by a fixed margin in normalized cost, $L_rd/k\le(1-\eta)\lambda$ there for some $\eta>0$. The conditional risk is at least
$(1-o(1))[1-\exp(-2c(k/T)\varepsilon e^{\eta\lambda})]/2$.
This tends to $1/2$ on subsequences with target bounded away from zero and exceeds the target by a diverging factor when it tends to zero. Substituting $q_0$ gives the first bound.

\paragraph*{One message with selection.} A's input $U$ and the coins $G_0$ fix the cell and its matrix before B sees the message. Conditional on these variables, the flags retain their independent rate $\theta$. Apply the same counting argument before selection with $\theta$ in place of $q_0$. Atypical runs have probability $o(1)$ and therefore conditional probability at most $o(1)/\alpha$ after acceptance. This proves the second bound.

\paragraph*{One message at full coverage.} With every block retained, we can average the posterior error over all words $W_t$. Condition on $U,G_0$ and the flags only in this outer average, leaving $V$ random. The sets $S_t$ are then fixed and the words are independent across rows. For $l=d_t$, at least $2^l/(1+l)$ words have $\lfloor l/2\rfloor$ ones. By the two likelihood weights above their contribution to the mean minority probability is at least
$c\sqrt{r/(1-r)}\,e^{-D_rl}/(1+l)$
because the word probability cancels the posterior normalisation. Multiply the mean biases and use convexity of $e^{-D_rx}/(1+x)$. On the typical event $\ln(1+d/k)=o(\lambda)$, so the extra denominator leaves the leading coefficient unchanged. Replacing $L_r$ by $D_r$ gives the third bound.

\paragraph*{Comparing like protocols.} All entries below are lower bounds rounded down. The first column of numbers applies to unrestricted interaction. The next three constrain only A's messages. We use the two effective rates in Eq.~\eqref{eq:effective} and $p=2/375$ for $1\%$ depolarization on $X$ links alone. Disclosing additional independent faults preserves the last row as a lower bound.
\begin{center}\small
\begin{tabular}{@{}lrrrr@{}}
\toprule
Source & Unrestricted & Adaptive affine & One-way affine & One-way affine, $\alpha=1$\\
\midrule
Depolarizing & $0.00033019$ & $0.00095764$ & $0.00191347$ & $0.00479625$\\
Pure $IX$ example & $0.00087371$ & $0.00168340$ & $0.00336124$ & $0.00861941$\\
$X$ links alone & $0.00016592$ & $0.00064554$ & $0.00129026$ & $0.00319023$\\
\bottomrule
\end{tabular}
\end{center}
For the last three columns take $10^5r=(95,94,118)$, $(166,164,210)$ and $(64,64,79)$ in successive rows.

For $X$ links alone, compare protocols with the same direction of communication. Write $C=\coef(2/375)<0.000165922$. With feedback, Section~\ref{sc:physical} gives the exact coefficient $C$. For one message we use the upper bound $4C$, including at full coverage. The ratios of the leading costs therefore obey
\[
 \frac{0.00064554}{C}>3.89,\qquad
 \frac{0.00129026}{4C}>1.94,\qquad
 \frac{0.00319023}{4C}>4.80 ,
\]
in the order of the three restricted columns. The unrestricted constructions accept every block. The last ratio imposes the same requirement on the parity protocol.

\paragraph*{Additional faults.} For sufficiently weak independent noise elsewhere, $2C<0.00064554$ and Section~\ref{sc:continuity} give a strict interactive advantage over adaptive parities even with postselection, throughout $\lambda=o(n)$. Similarly $8C<0.00319023$ separates the two one-way classes at full coverage. At the full circuit rates the bounds from a single row overlap. Section~\ref{sc:rawcost} uses all interior rows to separate the orders. The numerical factors above apply to the case of $X$ links alone.

\subsection{Which noise rates decrease together?}\label{sc:scaling}
Section~\ref{sc:continuity} holds one link rate fixed while the other rates decrease. Here we also consider reducing all rates in the same proportion. In each case we first take the size limits defining $C_d^\pm$.

\paragraph*{Positive noise at every location.} At fixed risk and coverage, Section~\ref{sc:continuity} lets us choose, for each small $q>0$, a positive common remaining rate $\nu(q)\le q^2$ so that the interactive coefficients lie between $\coef(q)$ and $(1+q)\coef(q)$. Along this family they equal $(4/\ln2+o(1))q^2$ as $q\downarrow0$. The choice may require $\nu(q)$ much smaller than $q^2$. Taking $r=p/\ln(1/p)$ in Section~\ref{sc:affine} gives asymptotic floors of $1,2,4$ times $p/\ln(1/p)$, respectively. With $p=q$ the ratio of the adaptive affine floor to the interactive upper bound therefore diverges.

\paragraph*{A common noise scale.} Now take all local rates equal to $0.001\sigma$ and both depolarizing link rates equal to $0.01\sigma$. Equation~\eqref{eq:effective} gives $p_{\rm eff}=(113/15{,}000)\sigma+O(\sigma^2)$. The resulting bounds as $\sigma\downarrow0$ are
\[
 \left[\frac{4}{\ln2}\left(\frac{113}{15{,}000}\right)^2+o(1)\right]\sigma^2
 \le C_{\rm int}^-(\sigma)\le C_\to^+(\sigma)
 \le \left(\frac{6{,}536}{1{,}875}+o(1)\right)\frac{\sigma}{\ln(1/\sigma)} .
\]
The single-row parity bound has the order of the last expression. Section~\ref{sc:rawcost} proves a larger cost for raw parities at every fixed $\sigma>0$ by retaining the interior rows. Here we prove the unrestricted upper bound by allowing A to alter contacts while preserving the frame.

\subsubsection*{Sending enough information for the parity}
Retain the local corrections, rectangles and field repair of Section~\ref{sc:fixed}, now separating active rectangles by gaps of $2l+2$ rows or columns, $l=\lfloor\sqrt{\min(h_0,w)}\rfloor$. Send the gaps and margins literally. They cost $o(M)$ bits since $Na_0\sim M$. In each rectangle A may replace its contact word by $U=A_P\op\partial G$, with $G$ an artificial chain on interior seam edges. A keeps its original left parity, since $\mathcal L(G)=0$. B corrects $U\op B_P$.

\paragraph*{Admissible changes.} Independently mark each interior edge in the three directions $(1,0),(0,1),(1,1)$ with probability $r_0=2^{-19}$. Allow at most $0.005a_0$ marks per rectangle and at most $l/4$ on every simple $l$-step path of the three-dimensional grid. The first condition has probability at least $1/2$ by Markov's inequality. For the second, anchor paths at rectangle edges and sum over marked subsets. The sum of forbidden probabilities is $O(a_0 l(24r_0^{1/4})^l)$, with $24r_0^{1/4}<1$. The constraints are decreasing events under a product law. Their joint probability dominates the product of their probabilities, by induction conditioning on one bit at a time since the two conditional means of decreasing functions vary in the same direction. Using $\ln(1-x)\ge-2x$ for small $x$, admissibility has probability at least $2^{-o(a_0)}$.

A length-$l$ path meets marks from at most one rectangle. Hence any length-$j$ path uses at most $j/4+l$ artificial edges by subdivision. On a failed crossing, Section~\ref{sc:count} bounds each half segment below by half its length in physical marks. The edges used solely by the seam correction occupy at most half the crossing. Indeed they can be replaced by the other seam edges and the projections of the half segments, ending freely at the cut, without changing the required interior boundary. Even counting every overlap with $G$ as artificial leaves at least $j/8-l/2$ physical marks.

Put $q_s=(68+80)\sigma/15{,}000$ and $u=24q_s^{1/8}<1$ for sufficiently small $\sigma$. A path touching the seam starts within $j$ rows of it and needs length at least $L$. All others must reach $W$. Counting paths and marked subsets gives the physical bound, uniform over allowed changes,
\[
 q_s^{-l/2}(T+1)\left[\sum_{j\ge L}(2j+1)u^j+n\sum_{j\ge W}u^j\right].
\]
Choose $L=\lceil(\lambda+\sqrt\lambda)/\ln(1/u)\rceil$ and $W=L+\lceil\ln n/\ln(1/u)\rceil$. Then $l=O((\ln M)^{1/4})=o(\sqrt\lambda)$, $W\le n$ eventually and this bound is $o(\varepsilon)$.

\paragraph*{Counting single faults.} Approximate $D_P$ by adding the individual contributions of independent locations. Use both ends of a seam edge. For a half edge from port $p$ to interior vertex $v$, use $p$ and the free representative of $v$, cancelling repeated ends. Other edges contribute zero. In the upper adjacent layer the representative of $(x,k+1,t)$ is $(x,t)$ in seam coordinates, and below it the representative of $(x,k-1,t)$ is $(x-1,t)$. Propagating the labels of Section~\ref{sc:geom} gives the following weights per interior origin in units of $\sigma/15{,}000$.
\begin{center}\small
\begin{tabular}{@{}lrrrr@{}}
\toprule
Contribution & $(1,0)$ & $(0,1)$ & $(1,1)$ & $(1,-1)$\\
\midrule
Seam & $49+80$ & $61+80$ & $8$ & $0$\\
Upper return & $8$ & $8$ & $0$ & $0$\\
Lower return & $34$ & $0$ & $0$ & $8$\\
\bottomrule
\end{tabular}
\end{center}
The upper terms come from two diagonals. Below, the perpendicular and temporal diagonal survive. Realize $(1,-1)$ with two steps, one horizontal and one vertical. The total step intensity is $\beta\sigma$ with $\beta=344/15{,}000$.

An edge also used by its local correction has zero individual contribution when incident on the seam. A two-step return with one fault gives exactly the representative pair. Thus every residual discrepancy away from margins requires a path of length $j$ with at least $\max(2,\lceil j/2\rceil)$ physical marks. The witness sum per port is bounded by $\sum_{j\ge2}24^j q_s^{\max(2,\lceil j/2\rceil)}=O(\sigma^2)$. A path affects only its port ends and their nearby representatives. For $k$ rectangles there are $O(ka_0)$ possible anchors. Expanding the exponential moment of the path count using the edge-disjoint witnesses of Section~\ref{sc:continuity}, bounds it at argument one by $\exp[O(\sigma^2ka_0)]$. Consequently the probability that each rectangle needs more than a constant times $\sigma^{3/2}a_0$ residual bits is at most $e^{-c_\sigma ka_0}$ for some $c_\sigma>0$. The same tail holds for exceeding $k_0=\lceil(\beta\sigma+2\sigma^{3/2})a_0\rceil$ individual steps per block, by the exponential moment of independent bounded location contributions. Charge pairs crossing block boundaries to arbitrary perimeter bits.

\paragraph*{Covering and identifying a word.} Let $\mu$ be the unconditioned distribution of the boundary of the marked edges in one rectangle. Among boundaries with an admissible realization, group by $\lfloor\log_2\mu\rfloor$ and take a class $S$ of largest mass. There are $O(a_0)$ classes since every positive mass is at least $r_0^{3a_0}$. Thus $m_0\le\mu(z)<2m_0$ on $S$ with $m_0|S|\ge2^{-o(a_0)}$. Toggling at most $k_0$ edges is a bijection on all configurations and reduces any probability by at most a factor $[(1-r_0)/r_0]^{k_0}$. For the set $B_{k_0}$ of their boundaries this gives
\[
 |S\op B_{k_0}|\le |S|\,2^{o(a_0)}[(1-r_0)/r_0]^{k_0}.
\]
The perimeter and residual bits form a further list $\mathcal F$ with $\log_2|\mathcal F|/a_0=O(\sigma^{3/2}\ln(1/\sigma))+o_{a_0}(1)$ by the Hamming ball bound.

Draw $K_0=\lceil a_0 2^{a_0}/|S|\rceil$ uniform public words per block. A takes the first $U$ with $U\op A_P\in S$, using the unaltered contacts if none exists, an event of probability at most $e^{-a_0}$. B lists the words with $U\op B_P\in S\op B_{k_0}\op\mathcal F$. Given the records, the expected list size is at most $J_0=K_0 2^{-a_0}|S\op B_{k_0}|\,|\mathcal F|$. A sends an independent linear hash of length $\lceil\log_2(1+J_0)\rceil+\lceil\eta a_0\rceil$. Averaging over the public words before conditioning on covering success gives collision probability at most $2^{-\eta a_0}$.

Use independent coins per rectangle and the same $2e$ repair sums on the chosen words. The joint tails above and the subset bound of Section~\ref{sc:fixed} again give decoding error $o(\varepsilon)$. All enumerations cost $2^{O(a_0)}$ per block. Since $K_0 2^{-a_0}|S|\le a_0+1$, the limiting bits per contact are at most $19\beta\sigma+o(\sigma)$. Multiplication by $L/\lambda\to1/\ln(1/u)\sim8/\ln(1/\sigma)$ gives $8\cdot19\beta=6{,}536/1{,}875$. For the uniform Pauli guarantee replace both occurrences of 80 in the seam counts by 150 and use $q_s=(68+150)\sigma/15{,}000$. The corresponding coefficient is $8\cdot19\cdot484/15{,}000=9{,}196/1{,}875$. These bounds require $24q_s^{1/8}<1$. At the original rates ($\sigma=1$) Section~\ref{sc:fixed} gives the applicable upper bounds.

\subsubsection*{A comparison with noise confined to data memory}
The quadratic order can also be proved directly when only the data memory is noisy. Keep depolarizing idles of rate $a>0$ throughout the patch. Gates, preparation, Bell links, ancilla readings and the final destructive reading are ideal. Independent bit components on data edges have probability $q=2a/3\le1/1500$. Ignore the phase records. In each time difference the Z syndrome is the boundary of a fresh chain $E$ of those components. The X projection preserves logical Z parity. The frame is the parity of the left-end changes over the rounds.

\paragraph*{Two local spin words.} Per round each half takes a minimum-size correction of its interior syndrome, leaving seam and rough terminals free. Exclude the middle horizontal row from both halves. Each module adds its correction incidence to its seam shares. Its bit at column $i=0,\ldots,n-1$ is the left parity of its correction plus the prefix of its corrected shares through $i$, modulo two. Let $C$ be the sum of the two corrections and $\mathcal{L}(E)$ the true left parity. The XOR of the two bits is
\[
 \mathcal{L}(E)\op\bigoplus_y (E\op C)(H_{i,y}).
\]
Indeed the prefix of the residual boundary equals the difference between the residual horizontal parities at columns zero and $i$, by cancellation of all internal edges. Thus the two sign words have orientation $(-1)^{\mathcal{L}(E)}$ except at columns with odd residual parity.

\paragraph*{Concentration.} Decompose each half residual into edge-disjoint simple paths and cycles. Cycles and paths on the same rough side have zero column parity. A rough crossing costs at least $n$ steps. Every residual path of length $j$ between free ends has at least $\lceil j/2\rceil$ true faults, since toggling it preserves feasibility. Put $b_j=\binom{j}{\lceil j/2\rceil}q^{\lceil j/2\rceil}$. A specified path therefore occurs with probability at most $b_j$ and disjoint path collections obey the product bound. The number of rough crossings of length $j$ is at most $2n3^j$, giving exponentially small total probability.

A seam-to-seam path has $j\ge3$ and contributes at most $j-2$ columns. Across both halves the count is at most $n c_j$, where $c_3=c_4=2$ and $c_j=3^{j-2}$ otherwise. The first and last steps are forced, and double counting orientations cancels the two halves. For lengths three and four the interior steps run straight along the adjacent row. Seam-to-rough paths contribute at most $j$ columns with $O(j3^j)$ possible paths, since the start is within $j$ columns of an end.

Let $B$ count seam faults plus these path contributions using the stated length bounds. Expanding the exponential as a product of $1+(e^{\theta l}-1){\bf1}_{\rm path}$, keeping only disjoint collections before bounding their probabilities, gives for small $\theta>0$
\[
 \ln\E e^{\theta B}\le n\left[q(e^\theta-1)+\sum_{j\ge3} c_j b_j(e^{\theta(j-2)}-1)\right]+O_q(1).
\]
The series converges near zero. The derivative at zero of the sum over $j\ge3$ is at most $36q^2$, so the derivative of the entire bracket is at most $q+36q^2$. Lengths three and four contribute $30q^2$, and lengths five and six contribute at most $4.86q^2$. For $j\ge5$ the ratio two steps apart is at most $9q\cdot 4j/(j-2)\le60q$ by the binomial ratio. The exponential moment bound therefore puts the fraction of wrong columns below any fixed threshold above $q+36q^2$, except with exponentially small probability per round. When $\ln(T/\varepsilon)=o(n)$ the probability of any violation is $o(\varepsilon)$. The projection protocol gives upper coefficient $\coef(q+36q^2)$ by continuity. Together with the lower coefficient $\coef(a/(3-2a))$ from the idle switches, this proves quadratic order as $a\downarrow0$, taking $n,T\to\infty$ first.

\subsection{The cost of sending parities of the raw record}\label{sc:rawcost}

Section~\ref{sc:access} finds an unread detector in each row. That argument alone cannot bound communication, since one parity can involve every detector. We use the same rows but now count how much evidence survives a set of linear constraints. We treat ideal local operations separately at the end of this section.

\paragraph*{Proposition (positive local noise).}
Use the fair hidden input and coverage of Section~\ref{sc:tradeoff}. Fix $0<\sigma\le1$, local rates $a=0.001\sigma$ and both depolarizing link rates $0.01\sigma$. Each bit from A may be an affine function over $\mathbb F_2$ of all its raw readings, mixing bases and times. Coefficients may depend on coins independent of the experiment and the preceding transcript. B's replies are arbitrary. Both directions count towards the worst-case budget. For either one message or interaction, throughout the target range of Eq.~\eqref{eq:threecosts},
\[
 b_{\rm raw}^*=\Theta_\sigma\!\big(nT\ln(nT/\varepsilon)\big),\qquad
 b^*=\Theta_\sigma\!\big(T\ln((T+1)/\varepsilon)\big).
\]
In particular the result includes $\sigma=1$. The ratio grows at least linearly in $n$ at each fixed noise scale. Choosing a parity privately as a function of the record can encode a nonlinear bit and lies outside the restriction.

\paragraph*{One hidden bit per interior row and round.}
In each of the $m=kT$ row--round pairs strictly above the seam, take the independent horizontal switches of Section~\ref{sc:access} with rate $p=a/(3-2a)$. In group $j$, write $H_j$ for the first switch and $N_{ji}$ for the others, $1\le i<n$. Set $U_{ji}=N_{ji}\op H_j$. Let $R_{ji}$ be the change of the entire measurement record under switch $i$, including $i=0$. It is confined to A. Summing all $n$ responses cancels every star change and flips only the final horizontal row $L_{y(j)}$. This follows because the switches precede the whole sweep and commute with the $X$ checks.

Let $Y^0$ be the ideal record. Conditional on the ideal ancilla outcomes, its final word is uniform on $\ker H_Z$ after averaging the fair input (Section~\ref{sc:row}). Translation by any $L_y$ preserves this law. Thus the shifted record $Y^0\op\bigoplus_j H_j L_{y(j)}$ is independent of all switches. Give the analyst this record, the remaining faults and the random tapes, jointly denoted by $G$. The original input stays hidden. With $G$ fixed,
\[
 Y_A=A_0(G)\op\bigoplus_{j,i>0} U_{ji}R_{ji,A},\qquad
 Y_B=B_0(G),\qquad
 \Lambda=\Lambda_0(G)\op\bigoplus_j H_j .
\]
The ideal left parity cancels the stored bit. In each group only the first switch reverses the measured left parity. All $H_j,N_{ji}$ retain their independent Bernoulli laws. In particular $U$ itself need not be uniform.

\paragraph*{What survives a parity transcript.}
Fix $G$. For each reachable leaf $\tau$, the coefficients of A's replies are fixed along the path and B's record is fixed. The leaf therefore imposes exactly $F_\tau U=z_\tau$ with rank at most the budget $b_A$ from A. We bound the evidence in these equations in two steps.

First isolate the informative coordinates. For $0<r<p$, mark each $N_{ji}$ independently with probability $2(p-r)/(1-2r)$. Draw marked bits fairly and the others at rate $r$. Keep the marks hidden during communication. Fix the set of marks $\mathcal M$ and a candidate leaf $\tau$. Let $P$ be the span of the marked columns of $F_\tau$ and write $s=\dim P$. Let $\mathcal D$ index the columns outside $P$ and reveal $U_{\mathcal D}$. Let $d_j$ count these survivors in group $j$, with $d=\sum_j d_j$.

Before conditioning on the leaf, the marked entries of $U$ are independent fair bits given the pivots and marks. Their contribution is uniform on $P$. The remaining unrevealed columns only translate this contribution within $P$. Thus, writing $F_{\tau,\mathcal D}$ for the columns indexed by $\mathcal D$,
\[
 \Pr(F_\tau U=z_\tau\mid G,H,\mathcal M,U_{\mathcal D}=\xi)
 =2^{-s}\mathbf 1\{z_\tau\op F_{\tau,\mathcal D}\xi\in P\}.
\]
For compatible values this likelihood is constant in the pivots. Hence the posterior factors across groups even for an adaptive transcript. With $u$ ones among $d_j$ revealed entries, the two weights are proportional to
\[
 (1-p)r^u(1-r)^{d_j-u},\qquad p r^{d_j-u}(1-r)^u .
\]
The posterior minority probability is at least $p\exp(-L_r d_j)$ for $L_r=\ln((1-r)/r)$. Multiplying the absolute biases and applying Jensen's inequality shows that even this better informed receiver has error at least
\[
 f_m(d)=\tfrac12\{1-\exp[-2mp\exp(-L_r d/m)]\}.
\]

Next bound the number $d$ of survivors. Condition on $G,H,N$ to fix the leaf and its matrix. The marks remain independent, with conditional probabilities at least $q_0=(p-r)/[(1-2r)(1-p)]$ by Bayes' rule. Scan its columns, inspecting a mark only if the column is outside the span of earlier marked columns. Each marked inspection increases the rank of that span. Every survivor was inspected and unmarked. Coupling inspections to independent uniforms and extending the trials after the scan bounds the number of survivors by the failures before $b_A$ successes at rate $q_0$. For $b_A=0$ there are no survivors. Hence for every integer $D\ge0$,
\[
 R\ \ge\
 \left[1-\frac{\Pr\{\mathrm{Bin}(b_A+D,q_0)< b_A\}}{\alpha}\right]_+ f_m(D).
\]
Indeed, the binomial tail bounds $\Pr(d>D)$ before selection. Among accepted runs its contribution is at most that tail divided by $\alpha$. On the rest, $f_m(d)\ge f_m(D)$. We condition on $H,N$ only to count survivors, leaving the receiver's information unchanged.

\paragraph*{Matching orders.}
Put $M=m\ln(m/\varepsilon)$. We claim
\[
 \liminf\frac{b_A}{M}\ \ge\ \frac{q_0}{(1-q_0)L_r}.
\]
Otherwise along a subsequence $b_A\le (1-2\eta)q_0M/[(1-q_0)L_r]$ for some $0<\eta<1/2$. At $D=\lfloor(1-\eta)M/L_r\rfloor$ the binomial mean exceeds $b_A$ by at least $\eta q_0M/L_r-O(1)$ and its variance is $O(M)$. The tail tends to zero. The risk is then at least
\[
 (1-o(1))\{1-\exp[-2p\varepsilon(m/\varepsilon)^\eta]\}/2.
\]
This tends to $1/2$ along any subsequence with targets bounded away from zero. Its ratio to the target diverges if $\varepsilon\to0$. Both contradict $R\le\varepsilon\le\varepsilon_0<1/2$. Taking $r=p/2$ gives the explicit constant $p/[(1-2p)(2-p)\ln((2-p)/p)]$.

For the upper bound choose $W=L$ as in Section~\ref{sc:access}. A sends its $k$ interior detectors and one seam share per column and plane, all affine functions of raw measurements. With $(k+1)(L-1)(T+1)$ bits B can perform both local corrections and the seam correction. Equation~\eqref{eq:widthbound} gives the target risk. This proves the first order, and Eq.~\eqref{eq:threecosts} gives the second. The lower bound uses fixed positive $p$ before any limit $\sigma\downarrow0$.

\paragraph*{Nonlinear work at the sender.}\phantomsection\label{sc:work}
Let $G_A(\omega)$ count A's two-input AND evaluations and $b_i(\omega)$ the bits sent by module $i$ on execution $\omega$. Allow free XORs, copies, constants and negations. Public history and independent random tapes fix the circuit. Private data-dependent choices must be implemented within it. Count all informative signals and include rejected blocks. Under the positive local noise assumptions above,
\[
 \sup_\omega[b_A(\omega)+G_A(\omega)]
 =\Omega_\sigma\!\big(nT\ln(nT/\varepsilon)\big).
\]
Adapt Kulikov's elimination of AND gates in parity trees (Lemma~5 of Chistopolskaya and Podolskii~\cite{paritytree}). Share A's random tape. On each extended branch the inputs $u,v$ of the next AND are affine in A's record. A sends $u$, reducing the product to zero or $v$. Iterating in circuit order makes every original emission affine on its branch. B ignores the extra bits for replies, acceptance and decision. This preserves every outcome and costs A at most $b_A+G_A$ bits, so the sender bound applies.

For interaction this gives $b_{\rm raw}^*=\min_\Pi\sup_\omega[b_A(\omega)+b_B(\omega)+G_A(\omega)]$ over protocols meeting the target. The simulation gives one inequality. An optimal parity protocol gives the reverse with $G_A=0$, since the coins and transcript determine each parity.

Even a single decoder with both records requires the same lower bound on AND evaluations alone. Given $G$, B's record is fixed. Revealing one input per AND leaves at most two affine equations for acceptance and decision. Apply the survivor bound with rank at most the worst-case AND count plus two.

\paragraph*{How often is the work necessary?}\phantomsection\label{sc:frequency}
Write $G_i$ for the number of AND evaluations at module $i$ and $K_i=G_i+b_i+2$. Use two accounting periods, the whole block and its part after readout. For the whole block use the $m=kT$ groups and rate $p$ above. For the stage starting just before destructive readout, take $m=k$ strictly interior rows per side and $p=p_{\rm final}$ (Section~\ref{sc:late}). For each choice take $r=p/2$ in $q_0,L_r,M$ above. For any fixed $0<\eta<1/2$, on a fraction at least $1-2\varepsilon-o(1)$ of accepted blocks, each module in both periods satisfies
\[
 K_i>J=\left\lfloor(1-2\eta)\frac{q_0 M}{(1-q_0)L_r}\right\rfloor .
\]
The threshold depends on the period. For a single-stage protocol use just the two whole-block costs.

To count the error once, assign each accepted execution violating any inequality to its first violation in a fixed order. For each class use the hidden rows of that side and period. The argument for B uses rows strictly below the seam. A full row of switches there also changes only that side's record and reverses the frame. For the last stage fix the earlier records as well. The other module's record is fixed under each such conditioning. Reveal one input per AND on the selected side and refine the leaf by acceptance and decision, costing at most two further equations. The rank is at most $K_i$. The transcript and tapes fix the counts in both periods because private controls count as gates. Thus each class is a union of refined leaves in its own reduction.

Set $D=\lfloor(1-\eta)M/L_r\rfloor$. Conditional on the underlying bits and tapes the class is fixed before marking. The survivor scan therefore bounds the fraction with $d>D$ within that class by $\tau=\Pr\{\mathrm{Bin}(J+D,q_0)<J\}=o(1)$, as above. For the error bound condition instead on the leaf, marks and revealed survivors. A class of mass $\theta$ among accepted blocks contributes at least $\theta(1-\tau)f_m(D)$ to $R$. These contributions add over disjoint classes. Since $1/(1-e^{-x})\le1+1/x$ for $x>0$,
\[
 \frac{\varepsilon}{f_m(D)}
 \le 2\varepsilon+p^{-1}(\varepsilon/m)^\eta .
\]
The sum of class masses is at most $\varepsilon/\min[(1-\tau)f_m(D)]$, with the minimum over the four tests. This gives the stated fraction.

At fixed $T$, bounded communication and $\varepsilon=0.01$, the fraction of accepted blocks requiring $\Omega(n\ln n)$ AND evaluations on both sides is at least $98\%-o(1)$. The limiting guarantee is sharp across families allowed different constant bit budgets. Mix an always-accepting protocol of risk at most $\delta<\varepsilon$ from Section~\ref{sc:tradeoff} with a fair guess of probability $(\varepsilon-\delta)/(1/2-\delta)$. The guess uses no data or gates. As $\delta$ decreases this probability approaches $2\varepsilon$, with the bit budget allowed to depend on $\delta$.

\paragraph*{Same decision at finite distance.}\phantomsection\label{sc:samedecision} At $n=T=31$ and $W=L=7$ (Fig.~\ref{fig:cert}c,f), A reads 15 interior detectors and one seam share at each of $6\times32$ positions. Forwarding these 3,072 bits lets B perform both local corrections. Alternatively, A performs its own correction and sends 192 contacts and one frame bit. With the same edge representatives and tie rule, B reconstructs the 193-bit packet exactly from the longer message. The 15.92-fold reduction compares two implementations of the same decoder. The lower bound for all adaptive parity protocols concerns the large-distance limit.

\paragraph*{Both Bell factories noisy, local operations ideal.}
With ideal local operations the interior switches have zero rate. We can still compare the exact minima at two finite durations. Set both link rates to $l=0.01$ with depolarizing faults and take any odd $n\ge5$.

Represent each Bell fault on A's half. Each of the three nonidentity labels has probability $4l/15$. In an $X$ factory the bit component $E_{it}$ flips one central horizontal datum, and the phase component changes the $X$ reading. A $Z$ factory can change a check or propagate phase without changing the final $Z$ population (Section~\ref{sc:match}). Put
\[
 N_i=\bigoplus_{t=1}^T E_{it},\quad \Lambda=N_0,\quad
 \rho=1-16l/15,\quad r=\rho^T,\quad x=(1-r)/2.
\]
The $N_i$ are independent with rate $x$. Prefixes $U_i,V_i$ of the two contributions to the final seam stars satisfy $U_i\op V_i=N_0\op N_i$ for $1\le i<n$. The fiber argument of Section~\ref{sc:row} makes $V$ uniform and independent of the faults. Even after revealing all $Z$-factory faults, B's full record is independent of the $X$-factory labels. Their effects on shared readings can all be assigned to A by translating the fresh masks. The optimal zero-bit risk is $x$.

Fix the revealed faults, coins and B's record. An affine bit from A is either uniform on the translated ideal fiber or constant on each translate. In the latter case, after removing a known sign it is a character $W$ of the $X$ labels. It contains an even number of bit components in each round. Indeed, toggling every bit component of that round preserves all star outcomes and translates the final word by a complete logical row within the fiber. For $h=(-1)^\Lambda$, let $a,d$ count the factories involved in $W,hW$, respectively. Each nontrivial single-factory character has mean $\rho$, including the mixed character. Odd bit support in every round of $hW$ gives $d\ge T$, and $|a-d|\le T$. Thus $u=\E(hW)=\rho^d\le r$ and $v=\E W=\rho^a$ satisfy $v\ge ru$ and $u\ge rv$. The posterior biases $(r\pm u)/(1\pm v)$ on nonempty branches lie between zero and $2r/(1+r^2)$. Their mean is $r$. With one bit in total, fixing the coins fixes the speaker. A's parity cannot depend on feedback, and B's own bit leaves its bias at $r$. Averaging over the coins preserves the bounds and the mean. At coverage $\alpha$ the optimal one-parity risk is therefore
\[
 R_{\rm raw,1}^*=\tfrac12\left[1-\min\{2r/(1+r^2),r/\alpha\}\right].
\]
Sending $U_1$ attains it. Accept agreements with $V_1$ first, of mass $c_0=(1+r^2)/2$, randomizing at the quota.

Instead send the majority of $U_1,U_2,U_3$. When B's three bits agree, B takes their common value XOR the message. Otherwise B estimates zero. Agreement has probability $1/4$, independent of errors. The majority noise has bias $M_3=(3r-r^3)/2$, giving full-coverage bias $r+(M_3-r)/4$. At $T=12$, mix this rule with the agreement-only parity rule, using the majority with probability $(0.9-c_0)/(1-c_0)$ to reach coverage $0.9$. Two raw bits suffice by taking the majority of $0,U_1\op V_1,U_2\op V_2$. Its three errors are independent with rate $x$. Retain unanimous votes first, of mass $1-3x(1-x)$ and error mass $x^3$, then fill the quota at error rate $x$.
\begin{center}\small
\begin{tabular}{@{}ccrrrr@{}}
\toprule
$T$ & Coverage & Silence & Best raw parity & Majority protocol & Two raw bits\\
\midrule
2 & $100\%$ & $1.0610\%$ & $1.0610\%$ & $0.8041\%$ & $0.0335\%$\\
12 & $90\%$ & $6.0376\%$ & $1.1529\%$ & $0.9885\%$ & $0.4953\%$\\
\bottomrule
\end{tabular}
\end{center}
The last two columns give achieved risks. For a $1\%$ target the minima are exactly one unrestricted bit and two raw parity bits in both rows, even with interaction. The asymptotic comparison with ideal local operations and both link types noisy remains open.

\subsection{Communication before and after destructive readout}\label{sc:late}
Fig.~\ref{fig:tikz_spacetime}d changes both the error target and the time at which we count bits. Here we require exponential suppression and count the traffic still needed after the last ancilla round. The late lower bounds grant both parties all earlier records for free.

\paragraph*{Proposition (two messages).}
Take $T=n$, all local rates $0.001$, both links depolarizing at $0.01$, a fair hidden input and fixed minimum coverage $\alpha>0$. Separate the transcript just after the last ancilla round, before any destructive outcome is available. Count both directions, including informative stopping signals. A query costs one detector value or one local seam share, as in Section~\ref{sc:tradeoff}. For any fixed $0<\kappa<\ln(1.24)$ and target $R\le e^{-\kappa n}$, one protocol attains the following optimal worst-case orders as odd $n$ grows.
\begin{center}\small
\begin{tabular}{@{}lcc@{}}
\toprule
Resource & Entire block & Portion after readout\\
\midrule
Bits exchanged & $\Theta(n^2)$ & $\Theta(n)$\\
Reads per module & $\Theta(n^3)$ & $\Theta(n^2)$\\
\bottomrule
\end{tabular}
\end{center}
Restricting A to adaptive raw parities \emph{only in the last stage} raises the late cost to $\Theta(n^2)$ bits. With local processing, one message per stage attains both columns of bit and query bounds at full coverage. This is an asymptotic result. The construction uses cubes of side $10^{10}$ and $10^{15}$ lattice units, and sampling a conditional fault history by enumeration can take exponential time.

\subsubsection*{What the previous record cannot reveal}
Write $p=p_{\rm final}$ and $\delta=p/(1-p)$. Conditional on the preceding faults and ideal ancilla outcomes, the ideal final word $M^0$ is uniform on $\ker H_Z$ by Section~\ref{sc:row}. The observed word is $M^0$ plus earlier Pauli offsets and the independent readout flips. The target includes those flips.

\paragraph*{Communication.}
Reveal the past and every final flip except those $X_i$ on the central horizontal row. Subtract the offsets. The target is $Z=X_0$ up to a known bit. Taking prefixes of the two final seam contributions gives $U$ uniform on $\{0,1\}^{n-1}$ and $V_i=U_i\op Z\op X_i$ for $i>0$. The two local fibers can be sampled independently from these prefixes as in Section~\ref{sc:row}. The fresh mask here comes from the destructive word even if all ancilla masks were shared beforehand.

For $K=\max\{2,\lceil1/(2p)\rceil\}$, $h=2K$ and the laws $P_z$ given $Z=z$, Section~\ref{app:bellrow} gives $P_{1-z}(C\times D)\ge[\mu(C)\mu(D)]^K\ge P_z(C\times D)^h$ using uniform marginals $\mu$. Fix the auxiliary information and coins. Each transcript selects a rectangle, and B's decision refines only its side. For either answer at most $2^b$ rectangles occur with at most $b$ late bits. The incorrect mass on a rectangle answering $z$ is at least $\delta\,\Pr(Z=z)P_z(C\times D)^h$. The weights $\Pr(Z=z)$ sum over these rectangles and both answers to at most $2^b$. Convexity, including averaging over the auxiliary information, gives
\[
 cR\ge\delta\,2^{-(h-1)b}
 \Pr(\text{accepted, correct and at most }b\text{ late bits})^h
\]
at coverage $c$. For a worst-case budget the probability is $c(1-R)$, giving $\liminf b/n\ge\kappa/[(h-1)\ln2]$.

\paragraph*{Local access.}
Fix a complete execution leaf, including private queries, and take the $m=k+1$ horizontal rows of A or the $m=k$ rows of B. In row $y$ let $s_y$ be the length of the prefix up to the first unqueried final star, or $n$ if all were queried. For the central row use A's seam share. Then $\sum_y(s_y-1)\le q$ for $q$ queries on that side. Translate $M^0$ by the whole row, reversing the hidden input, and complement its first $s_y$ readout flips. The measured left parity is unchanged. Only the suffix of the observed row changes. All answers on the leaf, the other record and the past are preserved, while the frame reverses. These row transformations commute. Applying the orbit bound of Eq.~\eqref{eq:leafcost} gives absolute bias at most $\exp[-2m\delta^{1+q/m}]$. Thus each side needs $\liminf Q_{\rm late}/n^2\ge\kappa/[2\ln(1/\delta)]$. If raw data queries are allowed, join neighbours at queried stars. Replace the prefix by the union $S_y$ of components containing position zero or a queried horizontal datum. In this forest each edge requires a star query and each component beyond the one containing zero requires a raw query. Counting vertices as edges plus components gives $|S_y|\le1+q_y$ for $q_y$ queries in row $y$.

\paragraph*{Late parities.}
Apply Section~\ref{sc:rawcost} to the $k+1$ rows of A, with the first readout flip in each row as pivot. The shifted ideal seed absorbs the full rows. B's record and the earlier transcript are fixed independently of the final flips. Now $m=k+1$ and $\ln(m/\varepsilon)=\ln m+\kappa n$ at the target. The survivor bound therefore forces $\Omega(n^2)$ bits from A. Sending the final detector plane after sharing all earlier detectors attains this order.

Fix all earlier records, private states and random tapes as part of the analyst's information. These states are functions of the earlier records and coins. Conditional on the preceding faults and ideal ancilla outcomes, shifting the uniform final word by entire rows still hides every pivot. Apply the gate simulation of Section~\ref{sc:rawcost} only to operations following readout. Thus a budget of $O(n)$ late bits requires $\Omega(n^2)$ AND evaluations at A in the last stage, even with unlimited earlier work.

\subsubsection*{Reconstructing one full-strip decision}
Equation~\eqref{eq:threecosts} gives the total lower bounds. To attain the bit and query bounds, B recomputes earlier contacts once it knows how readout changed a provisional correction. The first packet describes a region containing the earlier seam sites. The second updates the correction across its boundary. We first prove exact reconstruction for a given region and then choose one that keeps both packets small.

Use A's full geometric half-graph before merging boundary representatives, with $0\le x\le n$, $k\le y<n$, $0\le t\le n$ and at least one endpoint of each edge above $y=k$. Permanent free vertices lie at $x=0,n$ or $y=k$. Set
\[
 a(v)=n-t,\qquad d(v)=\min\{x,n-x,y-k\},\qquad V=\{v:a(v)>d(v)\}.
\]
Both distances vary by at most one per edge. The first plane and outer row retain their interior constraints. A permanent terminal can be reached in $d(v)$ axial steps.

Let $C^-$ minimize weight with the final plane free, and $C^+$ with all measured interior constraints. Number A's $M$ edges once in lexicographic order of their sorted endpoint pairs. Edge $j=0,\ldots,M-1$ keeps its cost $2^M-2^{M-1-j}$ in both problems and every restriction. These costs minimize cardinality first and break all ties uniquely, preserving the free-edge representatives of Section~\ref{sc:match}. Every nonempty component of $P=C^-\triangle C^+$ meets the final plane. Otherwise toggling the component in both solutions gives feasible changes of opposite nonzero cost.

For any region $R_0\subseteq V$ containing all earlier seam sites, let $\partial_E R_0$ be its edge cut. Before readout A sends the region, its $n(n-1)$ earlier seam shares, the interior syndrome in the region and the mask of $C^-$ on the cut. After readout it sends the changes $P$ on the cut, its $n-1$ corrected final contacts and the left parity of $C^+$.

Once the late update arrives, B recovers the cut of $C^+$ by XOR and subtracts its incidences from the interior demands. It minimizes separately in every connected component of the induced graph. Components without free vertices have even residual demand by feasibility of $C^+$, and the others constrain only interior vertices. Replacing any component by a better solution would improve $C^+$. Uniqueness thus recovers the restriction of $C^+$, every earlier seam incidence and the full-strip decision for this order.

Minimum cardinality alone can leave the contacts ambiguous. At $n=T=5$ and $R_0=V$, solving the full and restricted problems independently with unit weights in PyMatching 2.4.0 can change the contact at $(2,2,1)$ and reverse the decision even with the cut and frame fixed.

\paragraph*{A compatible history.}
Let $E$ be A's effective fault chain and $Y$ its earlier interior syndrome. Before readout A independently samples $E_0$ from the conditional law of $E$ given $Y$, including simulated terminal faults. Enumeration suffices. Averaging over $Y$ restores the physical law of $E_0$, including joint probabilities of events at prescribed locations. We use that marginal law for spatial independence. The two histories share $Y$.
Write $D^\pm=E\triangle C^\pm$ and $D_0^\pm=E_0\triangle C^\pm$. Then
\[
 P=D^-\triangle D^+=D_0^-\triangle D_0^+,\qquad D_0^+\subseteq P\cup D_0^- .
\]
The chain $D_0^+$ combines a sampled history with the actual final correction. A path in it ending at readout need not be dense in sampled faults. We use the inclusion above to treat it separately.

\subsubsection*{Two estimates for changes of a minimum correction}
Call a chain edge marked if it belongs to the history defining the difference. Within a difference, unmarked edges belong to the correction. On cycles and paths between free vertices at least half the edges are marked, by toggling. No subset of unmarked edges can be replaced by a shorter chain with identical boundary. From the local templates of Sections~\ref{sc:geom} and~\ref{sc:match}, the masses $q_e$ for distinct prescribed marks multiply as upper bounds. In units of $1/15{,}000$ use 8 for diagonals, 46 for temporal edges, 45, 34 and 19 for spatial axes on the initial, intermediate and final planes, respectively, and 53 at rough ends. Bell signatures lie outside this half-graph.

\paragraph*{Paths.}
For a simple path or cycle of length $j$ through a prescribed point with $f\ge j/2-g$ marks the sum of probability bounds is at most
\[
 4(j+1)23^{2g}\rho^j,\qquad
 \rho=6(1/23+23\cdot46/15{,}000)+5(1/23+23\cdot8/15{,}000)<0.963 .
\]
Weight every marking by $23^{2f-j+2g}\ge1$. Excluding immediate reversals leaves at most six axial and five diagonal steps or five axial and six diagonal steps. The first step and the two possible rough endpoints cost a factor below four. There are at most $j+1$ positions for the prescribed point. For edge-disjoint pieces in a single history apply the product bound to their distinct marks before relaxing disjointness in the sum.

\paragraph*{Connected cycles.}
In one history, colour cycles by correction, with disjoint edges within each colour. If they connect a point to distance $D$ in maximum norm, follow a shortest alternating sequence of monochromatic components. Each occurs once and is Eulerian, supplying two edge-disjoint simple arcs between distinct successive transition vertices. Their union is even, hence at least half marked.

Fix the vertices and colours. Let $\mathcal E_c$ be the event that all transitions of colour $c$ admit edge-disjoint admissible pairs. Let $K_i(v)$ bound the mass of unordered pairs at start time $i$ and displacement $v\ne0$ under the replacement test below. Apply the union bound within each colour, using the product bound for distinct marks before relaxing disjointness. For transitions $(c_r,i_r,v_r)$,
\[
 \Pr(\mathcal E_c)\le U_c:=\prod_{r:c_r=c}K_{i_r}(v_r),\qquad
 \Pr(\mathcal E_1\cap\mathcal E_2)\le\min(U_1,U_2)\le\sqrt{U_1U_2}=\prod_r\sqrt{K_{i_r}(v_r)}.
\]
We prove $\sup_{i\ge0}\sum_{v\ne0}1.001^{\|v\|_\infty}\sqrt{K_i(v)}\le0.895751254<0.9$ below. Summing over displacements and both initial colours then gives $2\sum_{j\ge1}0.9^j\,1.001^{-D}=18(1.001)^{-D}$ by the triangle inequality. The bound multiplies over disjoint regions by requiring distinct marks within each colour. The corrections need not be independent. We work away from permanent terminals and readout, allowing $t=0$ and $y=n-1$.

\subsubsection*{Choosing what to send early}
Use fixed cube sides $r=10^{10}$ and $s=10^5r$ in this construction only. Put $g=10r$, $L_n=\lceil\ln(n+1)\rceil$ and $H_n=1000sL_n$. Index cubes by dividing $(x,y-k,a)$ by the side and taking floors. Clip at the graph boundary. Cube neighbours have index distance one in maximum norm. Write $Q^{+u}$ for enlargement by $u$ in vertex coordinates. The large fixed sides simplify the probability estimates.

On the coarse grid of side $s$, let $\mathcal W$ be the connected set of cubes with $\min_Q d<4s$. It has $O(n^2)$ cubes. For a cube outside $\mathcal W$ meeting $V$, the minima of $a,d$ are at least $3s,4s$, respectively. A flags such a cube if the sampled history $E_0$ passes either of two tests.
\begin{enumerate}
\item In $Q^{+2s}$, starting in $Q$, there is an alternating sequence of arc pairs as above reaching distance at least $s$. Require edge disjointness within each colour, at least half the edges marked in each pair and the block replacement test below.
\item A simple path or cycle of length $s\le j\le H_n$ meeting $Q^{+s}$ has at least $j/2-g$ marks. Allow rough terminals only at endpoints.
\end{enumerate}
Both tests use just $E_0$ and the graph. Add to $\mathcal W$ every flagged cube connected to it through flagged cubes, obtaining $\mathcal U$. Choose $R_0=V\cap\bigcup_{Q\in\mathcal U}Q$. All earlier seam sites belong to $R_0$. A neighbour outside $R_0$ that still lies in $V$ belongs to an unflagged cube outside $\mathcal W$.

\paragraph*{Size of the first packet.}
Give the first test radius index $i=1$ and a path of length $j$ in the second test index $i=\lceil j/s\rceil$. At a fixed centre the probability of a flag of index $i$ is at most $e^{-5000i}$. Indeed the first contribution is at most $18s^3(1.001)^{-s}$. Since $\rho\,23^{2g/s}<0.97$, the second is at most
\[
 27s^3\sum_{j\ge\max\{s,(i-1)s\}}4(j+1)(0.97)^j .
\]
The sum of both bounds also suffices at $i=1$. By locality of the signatures, each test at index $i$ uses physical locations within $5i$ cubes. Disjoint such balls are independent under the marginal law of $E_0$.

A flagged path from a prescribed cube to index distance $D\ge1$ has probability at most $e^{-10D}$. Choose one witnessing ball per centre on the path. Greedily retain disjoint balls in decreasing radius order. Tripling the retained radii covers the path. A nonrepeating chain of these enlarged balls, consecutive balls within one step, connects its endpoints. For sum $J$ of their radius indices, $D\le31J$. There are at most $2^J$ compositions, at most $(30i_1+1)^3$ choices of first centre and at most $[30(i_j+i_{j+1})+3]^3$ choices at each transition. Together these cost less than $e^{40J}$. The original disjoint balls cost at most $e^{-5000J}$ in probability. Summation proves the claim.

For each exterior cube count the indicator of a flagged path from it to distance $\min\{L_n,\operatorname{dist}(Q,\mathcal W)-1\}$, taking one at zero. Every added cube contributes. The sum $Z$ has expectation $O(n^2)$ by the layer sizes $O(n^2)$ and the remainder $O(n^3)e^{-10L_n}$. Stop a path on first reaching its required distance. The indicators depend on balls of radius at most $6000L_n$, so colouring indices by residues gives $K=O(L_n^3)$ classes with independence within each. H\"older's inequality gives $\E e^{Z/K}\le\exp[(e-1)\E Z/K]$. Thus for sufficiently large fixed $C_1$,
\[
 \Pr(|\mathcal U|>C_1n^2)\le \exp[-\Omega(n^2/L_n^3)]\le e^{-3n}
\]
eventually. A traversal with returns from the origin takes five bits per move for 26 directions or stop. The region and its incident edges use at most $13s^3|\mathcal U|$ entries. This gives a quadratic cap. An overflow indicator triggers a fixed answer.

\subsubsection*{Where the final changes can occur}
For each edge of $P\cap\partial_E R_0$, call its endpoint $v$ outside $R_0$ a target. If $v\notin V$ then $0\le d(v)-a(v)\le1$ by adjacency, and a path in $P$ reaches the final plane. Such targets lie along a sloping cut. We next handle targets left inside $V$ by trimming the early region.

For a target $v\in V$, follow $P$ until first reaching distance $s$ from $v$. This is possible since $a(v)>d(v)\ge4s$. Its cube $Q$ is unflagged. Decompose $D_0^-,D_0^+$ once per colour into edge-disjoint simple cycles and simple paths, cutting at every visit to $\{a=0\}\cup\{d\le g\}$. All other degrees are even because the sampled history agrees with the earlier syndrome. If every piece touching this segment had length less than $s$, they would be cycles in $Q^{+2s}$, away from both cut sets. Toggling each even subchain is feasible in its correction. Their union would trigger the first test. Hence a touching piece has length $j\ge s$. Assign one such piece to $v$.

If the piece meets $a=0$, follow it from a vertex $w$ shared with the segment ($\|w-v\|_\infty\le s$) to readout. Since $D_0^+\subseteq P\cup D_0^-$, either colour gives a route in this union with $d>g$ until the last step. We count this target under \emph{Routes to readout} without assuming that half the piece is marked.

Otherwise an open piece has both endpoints at $d\le g$. Completing it to permanent terminals costs at most $2g$ edges. Minimality gives $0\le2f-j+2g$, also valid for a cycle. Since the second test failed, $j>H_n$. Count each distinct such piece once per colour. With $\theta=1.01$, a sum over anchors and paths tilted by $\theta^j$ costs at most
\[
 p_n=(n+1)^3\sum_{j>H_n}4(j+1)(0.97\theta)^j=o(1).
\]
Impose disjoint marks within a colour before summing over ordered lists. The chance that their total length exceeds $1000n$ is at most $\theta^{-1000n}\sum_{i\ge1}p_n^i\le e^{-4n}$ eventually per colour. Thus $O(n)$ steps and $O(n/\ln(n+1))$ starting addresses suffice for these pieces. The bound sums over possible descriptions before conditioning on any selected region.

\paragraph*{Routes to readout.}
A fine cube of side $r$ is interior if both $a,d$ have minimum at least $4r$. Call it active if a path from it reaches readout in $P\cup D_0^-$. For $m$ prescribed distinct interior cubes we claim
\[
 \Pr(\text{all active})\le e^{-400m}.
\]
Follow such a path to distance $r$. If it uses $P$, start at that change and follow $P$ for a displacement $r$, possible because its component reaches readout. This second segment lies in the $2r$ enlargement and is covered by $D^-,D^+$ from the true history. Otherwise the first segment uses $D_0^-$, for which the terminal plane is free. Fix decompositions of these three differences into cycles and paths with free endpoints. If a touching piece has length at least $r$, it gives one of three long types. Otherwise the pieces are cycles inside the $3r$ enlargement, giving one of two short types, using either the true history or the sampled history.

At least $j\ge m/5$ cubes have a common type. For a prescribed subset of a short type, residues modulo seven give at least $j/343$ disjoint enlargements. Their joint bound is $[18(3r)^3(1.001)^{-r}]^{j/343}$. For a long type, a piece of length $l\ge r$ can meet the $2r$ enlargements of at most $1458l/r$ cubes. Split it into at most $2l/r$ segments of at most $r$ steps and allow $9^3$ cubes per starting point. The distinct pieces thus have total length at least $jr/1458$. Choose one per cube and associate each distinct piece with just one of the cubes choosing it. The associated cubes are distinct. Allowing a cube to serve as no anchor gives the bound
\[
 \theta^{-jr/1458}
 \left[1+(5r)^3\sum_{l\ge r}4(l+1)(\theta\rho)^l\right]^j .
\]
The bracket is below two since $\theta\rho<0.98$. Using $\ln(1.001)>0.0009$ and $\ln\theta>0.009$, both estimates give the claim after summing over at most $5\cdot2^m$ choices. Each bound used only one history.

\paragraph*{Connecting the targets.}
Let $F$ be the connected line of fine cubes meeting $a=d=0$. It contains the origin and has size $O(1+n/r)$. Treat the sloping-cut targets and those assigned routes to readout together. If $a(v)\le10s$, then $d(v)\le10s+1$ and the target is within a fixed number of cubes of $F$.

For $a(v)>10s$, take the active interior component containing the cube of $v$ on the slope or of $w$ on the assigned route. In the latter case $d(w)\ge3s$ and $a(w)\ge a(v)-s$. For component size $m_i$,
\[
 a(v)/r\le 2m_i+14 .
\]
Indeed, follow the route up to the first noninterior cube. Every interior cube along it is active. On the slope the starting distance to the nearer free set or final plane is $a(v)$, so $a(v)\le(m_i+6)r$. On the assigned route $d>10r$ up to the last step, so $a(v)-s\le(m_i+6)r$. Use $a(v)>10s$ to absorb $s$.

Choose just one associated target per distinct component. Its starting cube connects to $F$ in at most $(2a(v)+2s+1)/r+3\le10m_i$ axial steps since $d(v)\le a(v)+1$. The resulting rooted connected set has size at most $|F|+11M$, $M=\sum_i m_i$. A traversal with returns encodes a rooted set of $l$ cubes in at most $26^{2(l-1)}$ ways. Marking the active subset and applying the preceding estimate to fixed sets gives
\[
 \Pr(M>|F|+n)\le
 \sum_{m>|F|+n}e^{-400m}\sum_{l=1}^{12m}26^{2(l-1)}2^l
 \le e^{-4n}.
\]
Now enlarge this set by the constant radius $25s/r+10$. It covers the nearby targets and those displaced from $w$ by at most $s$, with size still $O(n)$.

\paragraph*{A code using only the sender's data.}
A computes the targets from $C^-,C^+$ and $R_0$. Both parties know the list of cut edges with exterior endpoint in each fine cube, at most $12r^3$ per cube. Charge one for a neighbouring move and $J_n=1+3\lceil\log_2(n+1)\rceil$ for a jump anywhere. Build a minimum spanning tree on the target cubes and the root in the metric $\min(\|u-v\|_\infty,J_n)$ on cube indices.

Outside the exceptional events the enlarged rooted set connects its targets at cost $O(n)$. Each remaining long piece of length $j>H_n$ reaches within $2s$ of each target assigned to it. Enlarge its cube path by the fixed radius $\lceil2s/r\rceil+2$ and pay one jump per piece. The total additional cost is $O(\sum j+J_n\,\#\mathrm{pieces})=O(n)$. Doubling this network and shortcutting to first visits bounds the tree cost by twice the network cost. This proves the length bound without giving A any of the unknown witness paths.

Traverse each tree edge once each way, using shortest paths for short links. The traversal cost $D_*$ is twice the tree weight. Send the mask of changed cut edges on the first visit to each cube. Unvisited masks are zero. Five bits specify a direction, jump or stop, with three coordinates appended for a jump. Including the overflow flag, final contacts and parity, the code uses at most $n+1+(5+12r^3)(D_*+1)$ bits. Above a sufficiently large fixed cap $C_2n$, send just the overflow flag and return a fixed decision. Both overflow stages together have probability at most $e^{-2n}$ eventually. The full-strip bound therefore gives
\[
 R\le(n+1)\left[101(1.24)^{-n}+86n(2.604)^{-n}\right]+e^{-2n}.
\]
For $\kappa<\ln 1.24$ the exponential margin absorbs the polynomial factors as $n$ grows. Reading both full arrays costs $O(n^3)$ per side with $O(n^2)$ new entries after readout. The conditional draw uses only the earlier syndrome. It remains to prove the cycle estimate used for both packet caps.

\subsubsection*{Cycle estimate including the initial plane}
We give the finite calculation and the bound on omitted terms. Use physical time $t$ in the step vectors of Section~\ref{sc:geom}, retaining the half-space $t\ge0$. Outside the spatial walls we only enlarge the candidate list. For each arc starting at time $i$, split the steps into blocks of four and a final block of one to four. For length $j$ enumerate simple words and all marking masks. Discard a block if the odd vertices of its unmarked edges admit a pairing of total length strictly less than the number of those edges, using the monotone paths of length
\[
 |x|+|y|+|t|-\min\big\{|t|,|x|\mathbf1_{xt>0}+|y|\mathbf1_{yt<0}\big\}
\]
for displacement $(x,y,t)$. These use axial steps and the allowed temporal diagonals and stay in each pair's box, even at the initial plane and outer row. Such a replacement would shorten the correction. The witnesses used here stay away from rough ends, seam and final plane.

For each length retain a key consisting of displacement and the set of marked edges relative to the start once if any surviving realization stays at nonnegative time. A key specifies a single required marking event. With $f$ marks, add weight $17^{2f-j}\prod q_e$ to the table $B_{i,j}$ indexed by displacement and excess $2f-j$ modulo 12. Use 45 for spatial axes at time zero and 34 thereafter in the units above. The tables stabilize for $i\ge4$. Set $A_i=\sum_{j=1}^4 B_{i,j}$, $B_i=B_{i,4}$ and $F_i=B_{i,1}$. The arc and pair sums are
\[
\begin{aligned}
 W_i(v,z)&=A_i(v,z)+\sum_{u,l} B_i(u,l)W_{i+u_t}(v-u,z-l),\\
 K_i(v)&=\tfrac12\sum_{l,z}17^{-[l+z]_{12}}
 \big[W_i(v,l)W_i(v,z)-F_i(v,l)F_i(v,z)\big]\quad(v\ne0).
\end{aligned}
\]
Here $[\,\cdot\,]_{12}$ takes residues in $0,\ldots,11$. A pair of direct edges is impossible on the simple graph. On each realizable pair the excess is nonnegative, so removing its residue leaves weight at least the product of mark probabilities. A pair has a mark and its two arcs have disjoint edges, hence two distinct ordered descriptions. Restrict first to realizable descriptions with disjoint marks in a colour, then bound the sum by the products above. This justifies the factor $1/2$ even after identical block keys are merged.

\paragraph*{Truncation.}
Direct enumeration gives $\|B_{i,j}\|_1\le m_j=\|B_{4,j}\|_1$ for each length. Hence $\|W_i\|_1\le S=\sum_j m_j/(1-m_4)$. From $S$ iterate the scalar upper bounds $U_i\gets\|A_i\|_1+\sum_{u,l}B_i(u,l)U_{i+u_t}$ ten times for $0\le i\le12$, keeping $S$ above. For a lower table $\widehat W_i$, sum zero through eight full blocks followed by a final block. Keep intermediate displacements in $[-9,9]^3$ and round coefficients and convolutions down at scale $1{,}900{,}000{,}000$. Prefix masses are at most $m_4^j$ after $j$ full blocks. The scaled product sums fit signed 64-bit integers since $\max(\sum_jm_j,m_4)(1.9\times10^9)^2<2^{63}$. For $i\ge13$ all retained block starts have time at least four, so use the same lower table and $U_i=S$.

Subtract the exact direct term in the lower-table pair expression and take its positive part. Writing $w_v=\sum_z W_i(v,z)$ and similarly $\widehat w_v$, the missing mass before taking the square root is bounded by $(w_v^2-\widehat w_v^2)/2\le w_v(w_v-\widehat w_v)$. Subadditivity and Cauchy--Schwarz bound the total deficit by $\sqrt{S(U_i-\|\widehat W_i\|_1)}$.

For $h=1.001$, use $\sqrt{K_i(v)}\le w_v$. Arcs with $l$ full blocks and last length $j$ have mass at most $m_4^l m_j$ by the uniform bounds for each length. Thus the surcharge for weighting displacements is at most
\[
 \sum_{l\ge0}\sum_{j=1}^4(h^{4l+j}-1)m_4^l m_j
 =\frac{\sum_{j=1}^4h^jm_j}{1-h^4m_4}-S\le0.011206267 .
\]
Here $h^4m_4<1$ and the comparison is termwise with nonnegative coefficients. Rational arithmetic and upward integer square roots give the following upper bounds on the weighted row sum, taking the largest total within each group.
\begin{center}\small
\begin{tabular}{@{}lrrrrrr@{}}
\toprule
Start $i$ & 0 & 1 & 2 & 3 & 4 to 12 & 13 or higher\\
\midrule
Bound & 0.585349 & 0.783750 & 0.852944 & 0.876697 & 0.895650 & 0.895752\\
\bottomrule
\end{tabular}
\end{center}
Before rounding for display the largest upper bound is $0.895751254<0.9$. This proves the estimate used for the two packet caps.

\paragraph*{Finite reconstruction tests.}
For predetermined regions, the two packets reproduced all 126,048 reference bits in 5,216 comparisons at $n=3,5,7,9$, including 1,378 cases with changed cut edges. At $n=3$ reconstruction agreed for all 256 interior syndromes in each of 1,024 admissible regions. We also tested disconnected regions at $n=5,13$.

At $n=T=31$ one cube covers the half-graph at each scale, so $R_0=V$. The root mask records all 1,996 cut edges even when none changes. Without overflow, 30 final contacts, one frame bit, one flag and a five-bit stop code bring the late packet to 2,033 bits. The direct full-strip message takes 961 bits in total. The window in Fig.~\ref{fig:timing} fixes earlier corrections instead of reconstructing them. Its disagreement with the single-message decoder at finite size measures the effect of that choice. Its asymptotic accuracy remains open. Section~\ref{sc:clock} uses a different decoder to bound the decision time for a restricted range of exponents.
\subsection{Local processing beyond a planar cut}\label{sc:hgp}
Does a short message require growing local work even without a planar boundary? We exhibit a cut in a family of quantum low-density parity-check codes of positive rate and distance $d=\Theta(\sqrt N)$ on $N$ qubits. For one logical observable, $\Theta(1)$ bits suffice at fixed target error. Restricting A to adaptive parities costs $\Omega(d\ln d)$ bits from A. With bounded communication each module needs $\Omega(d\ln d)$ two-input AND evaluations. We assume ideal operations up to the final readout, with independent errors of sufficiently small fixed probability. The cut and observable are part of the construction.

\paragraph*{Readout and disjoint logical flips.}
Let $H_XH_Z^\top=0$ over $\mathbb F_2$. A uniform hidden choice of all logical computational basis bits makes the ideal $Z$ readout $X$ uniform on $C=\ker H_Z$, since the logical basis states give uniform samples from the cosets of $\operatorname{row}H_X$ in $C$. Observe $Y=X\op E$, with independent Bernoulli errors of rate $0<p<1/2$ independent of $X$. B estimates the change in logical parity $\Lambda=z\cdot E$ for $z\in\ker H_X\setminus\operatorname{row}H_Z$. Require coverage at least $\alpha>0$ and conditional error at most $\varepsilon\le\varepsilon_0<1/2$.

Suppose one side $S$ contains $m$ disjoint supports $I_j$ of words $g_j\in C$ with $z\cdot g_j=1$. Pick $a_j\in I_j\cap\operatorname{supp}z$, set $H_j=E_{a_j}$ and put $U_{ji}=E_i\op H_j$ for $i\in I_j\setminus\{a_j\}$. Reveal to the analyst the coins, the errors outside the groups and $X'=X\op\bigoplus_j H_jg_j$. For each error pattern this translation preserves the uniform law on $C$. Hence $X'$ is independent of the errors. The opposite record is fixed and the record in $S$ is affine in $U$. Each overlap is odd, so for a known exterior contribution $c_0$,
\[
 \Lambda=c_0\op\bigoplus_j H_j\op L_z(U),\qquad
 L_z(U)=\bigoplus_j\ \bigoplus_{i\in I_j\setminus\{a_j\}} z_i U_{ji}.
\]
Refine each leaf by the single bit $L_z(U)$ for the analysis. This costs at most one extra equation and leaves the original decision and acceptance unchanged. The remaining target is the parity of the pivots, up to a known bit.

For affine replies from A take $S={\rm A}$. For general circuits on either side, reveal one input per AND as in Section~\ref{sc:rawcost}. On each branch the other side's behaviour is fixed. The rank is at most $\sup_\omega[b_S(\omega)+G_S(\omega)]+3$, allowing two more equations for acceptance and decision if $S$ is the receiver. For a single decoder with both records take $S$ to be the whole code and set $b_S=0$. Section~\ref{sc:rawcost} uses only the number of groups and the rank bound, so each such budget is $\Omega_p(m\ln(m/\varepsilon))$ as $m$ grows. The same argument counts adaptive queries to raw bits or parities, one equation per answer.

\paragraph*{A cut in a hypergraph product.}
Take binary $r\times s$ matrices $P$ of full row rank, bounded row and column weights, $s-r=\Theta(s)$ and classical distance $d(P)=\Theta(s)$. For even $s$, pair three sockets per bit with six per check in a uniform random matching. Each occupied check must see at least two of the $3l$ edges from a codeword of weight $l$, and their number at every check must be even. Thus $l$ is even and at most $3l/2$ checks are occupied. For $l\le\delta s$ the probability of any such word is at most
$\binom{s}{l}\binom{s/2}{3l/2}(3l/s)^{3l}\le(C_1\sqrt{l/s})^l$.
For small fixed $\delta$ these terms are dominated by a summable geometric sequence and each tends to zero. Reduce multiplicities modulo two and remove dependent rows.

Choose $c\in\ker P$ with $c_a=1$. Use the hypergraph product~\cite{hgpcode} of $H$ and $P$ with
\[
 H=\begin{pmatrix}P&0\\0&P\\e_a^\top&e_a^\top\end{pmatrix},\qquad
 \begin{aligned}
 H_X&=[H\otimes I_s\mid I_{2r+1}\otimes P^\top],\\
 H_Z&=[I_{2s}\otimes P\mid H^\top\otimes I_r].
 \end{aligned}
\]
The last row acts nontrivially on $(c,0)$ and is independent. Both factors have full row rank and nontrivial kernels. Thus $N=2s^2+(2r+1)r$, the dimension is $[2(s-r)-1](s-r)$ and the product distance is $\min\{d(H),d(P)\}=\Theta(s)$, since any nonzero word of $H$ contains a nonzero word of $P$. Check weights and degrees stay bounded.

Arrange the qubits as arrays $V,W$ of sizes $2s\times s$ and $(2r+1)\times r$, respectively, in row-major order. A takes the first $s$ rows of $V$, the first $r$ rows of $W$ and its last row. B takes the rest. The link row gives $s$ mixed $X$ checks. The $r$ mixed $Z$ checks lie in row $a$ of B. Stack two copies of $c$ in $f$ and take $z=(f e_a^\top,0)$. For each $f_i=1$ the word $g_i=(e_i c^\top,0)$ lies in $\ker H_Z$ and meets $z$ only at $(i,a)$. Since $Hf=0$, we have $H_Xz=0$. The odd overlap excludes $z\in\operatorname{row}H_Z$. Hence $z$ is logical and each module has $m=\operatorname{wt}(c)=\Theta(d)$ disjoint flips with $L_z=0$.

One cannot split this observable into two local logical operators by changing its representative. For any $Z$ operator $(V',W')$ commuting with the $X$ checks, $HV'+W'P=0$, so $V'c\in\ker H$. This projection vanishes on $Z$ stabilizers and equals $f$ for $z$. For an operator confined to one module, the last row of $H$ forces both linked coordinates of the projection to vanish. The projections of two local operators therefore cannot sum to $f$.

\paragraph*{Why a bounded message suffices.}
Join qubits sharing a $Z$ check and bound the graph degree by $\Delta\ge2$. Let $h(x)$ be distance to a qubit in a mixed $Z$ check, possibly infinite. At most $A_0B_0^k$ sites of $\operatorname{supp}z$ have $h(x)\le k$ for uniform constants $A_0,B_0\ge1$. Indeed, project each array site to its row in the bipartite graph of $H$, using variables for $V$ and checks for $W$. One step projects to at most two edges. The mixed checks project within one edge of B's linked variable. The ball of radius $2k+1$ has at most exponential size and each row contains at most one site of $z$.

On a domain $D$, let $C_D$ be a minimum-weight correction matching $H_ZY$ on checks wholly in $D$, supported in $D$. Such a correction exists because $E\cap D$ is feasible. Break ties by minimizing $\sum_{i\in C_D}2^i$ with fixed global indices. Write $C_*$ for the full minimum. Fix an integer radius $R\ge0$. On sites of $z$ with $h\ge R$ each module uses its own minimum and A sends the parity of its contributions. On the remaining sites B uses one minimum on the union of their radius-$R$ balls. A forwards its raw bits in that union. B combines the parities and always accepts. A ball contains at most $(1+\Delta)^R$ sites. The packet has at most $1+A_0[B_0(1+\Delta)]^R$ bits.

Identify vectors with supports. Each component of $E\triangle C_*$ or $(E\cap D)\triangle C_D$ in its respective check graph has zero syndrome there. Toggling it preserves feasibility and exchanges errors with clean sites in the correction. Minimality therefore forces errors on at least half the sites. If $C_D$ and $C_*$ differ at $x\in D$, take the component $U$ through $x$ of the union of the two differences in the full graph. It contains entire components of each kind. Counting an error at most twice and each clean site at least once gives $3|E\cap U|\ge |U|$.

This component touches a check omitted from $D$. Otherwise it lies inside $D$ and exchanging the two corrections on $U$ preserves both syndromes and improves one minimum under the common tie rule. For a distant site the component must reach a mixed check. For a near site every check touching a point less than $R$ steps from $x$ lies in its ball. Thus in both cases $l=|U|\ge R+1$ and $h(x)\le l$. If $C_*$ fails, some component of $E\triangle C_*$ changes the logical parity. It has zero syndrome and cannot be an $X$ stabilizer because $H_Xz=0$. Its size is at least $d$.

There are at most $\Delta^{2(l-1)}$ connected sets of size $l$ at a given root, by walking a spanning tree in both directions. The probability of at least $l/4$ errors on any one is at most $2^lp^{l/4}$. With $\lambda=2\Delta^2p^{1/4}$ and $B_0\lambda<1$, summing first over all roots for global failure and then over the possible sites of disagreement gives
\[
 \Pr(\mathrm{error})\le
 \frac{N\lambda^d}{1-\lambda}
 +\frac{A_0(B_0\lambda)^{R+1}}{1-B_0\lambda}.
\]
Choose $R$ for the fixed target, then take $N$ large. With no message, the independent parity on A's $\operatorname{wt}(c)$ sites gives risk at least $[1-(1-2p)^{\operatorname{wt}(c)}]/2$ even after selection. Thus the message cost is $\Theta(1)$.

\paragraph*{A finite comparison.}
Take the three-bit binary columns $7,2,3,4,5,6,1$ for $P$, $c=\mathbf 1_7$ and $a=1$. This gives a $[[119,28,3]]$ code. Set $p=0.001$ and accept every block. This rate lies outside the sufficient condition $B_0\lambda<1$, so we evaluate the two decisions directly. Each module forms its internal $Z$ syndromes, seven triples in A and six in B. It sets a bit if exactly one triple is $111$ and all others are zero. A transmits its bit. B uses the XOR of the two bits as its estimate.

For an exact count let $D_i$ map local errors to the visible syndrome and $F_i$ be the set of syndromes triggering the bit on side $i$. With $k_i$ syndrome bits and $\rho=1-2p$, expansion of the indicator in parity characters gives the bias of the local decision relative to its error parity,
\[
 \beta_i=\rho^7-2^{1-k_i}\sum_{u\in\mathbb F_2^{k_i}}
 \rho^{\operatorname{wt}(z_i+D_i^\top u)}
 \sum_{v\in F_i}(-1)^{u\cdot v}.
\]
Here $z_i$ denotes the local restriction. Evaluate the $2^{21}+2^{18}$ terms using $\rho=499/500$. Independence across modules gives risk $(1-\beta_A\beta_B)/2=0.166708\%$ to six decimal places.

For any affine bit $M$, reveal $X_B,E_B$ and the coins to B. If the mask of $M$ overlaps a flip in A on an odd number of sites, translating $X$ by that word makes $M$ fair even at fixed error. Otherwise the mask differs from $z_A$ at least once on each of seven disjoint supports. In both cases $|\E[(-1)^{\Lambda+M}]|\le\rho^7=|\E[(-1)^\Lambda]|$ conditional on this information. Writing these signed expectations as $a,b$, the best bias is $(|a+b|+|a-b|)/2=\max\{|a|,|b|\}$ by conditioning on the message. Thus the affine risk is at least $(1-\rho^7)/2\simeq0.695814\%$. At target $0.20\%$ one nonlinear bit suffices and one affine bit cannot suffice.

\subsection{From late bits to decision time}\label{sc:clock}

A bound on the number of bits still leaves open the time needed to compute them. We now give two implementations that agree on every record. The difference is which module processes A's final plane. We first derive the limits imposed by the link and the gates, then construct a decoder that attains both.

\paragraph*{Corollary (decision time).}
Use the circuit, input distribution, noise and coverage of Section~\ref{sc:late}. In particular, $T=n$, the local rates are $0.001$ and both link types have depolarizing rate $0.01$. There exists $\kappa_*>0$ such that, for any fixed $0<\kappa\le\kappa_*$ and target $R\le e^{-\kappa n}$, the optimal worst-case delays from readout to B's decision satisfy
\[
\begin{aligned}
 D^*_{\rm general}(n,u)&=\Theta(\log n+n/u),\\
 D^*_{\rm affine}(n,u)&=\Theta(\log n+n^2/u).
\end{aligned}
\]
The bounds hold uniformly for integer link capacities $u=u(n)\ge1$ as odd $n$ grows. In the second class only A's \emph{late} transmissions are restricted to raw parities with an optional constant. Their coefficients can depend on the public transcript so far and independent coins. B can respond arbitrarily. In both classes the lower bounds allow interaction and fixed positive coverage. The constructions accept every run, send one message per stage from A to B and use $\Theta(n^2)$ bits in all. The construction below establishes a positive $\kappa_*$, which may be smaller than $\ln 1.24$ in Section~\ref{sc:late}.

\paragraph*{Four resources in one decoder.}\phantomsection\label{sc:four}
With unrestricted late processing at A, one protocol attains the following worst-case orders together for $0<\kappa\le\kappa_*$, decreasing $\kappa_*$ if necessary.
\begin{center}\small
\begin{tabular}{@{}lcc@{}}
\toprule
Resource & Whole block & After readout\\
\midrule
Bits across the cut & $\Theta(n^2)$ & $\Theta(n)$\\
Values inspected per module & $\Theta(n^3)$ & $\Theta(n^2)$\\
Two-input gates per module & $\Theta(n^3)$ & $\Theta(n^2)$\\
Decision time at $u=n$ bits per cycle & No earlier deadline & $\Theta(\log n)$\\
\bottomrule
\end{tabular}
\end{center}
Section~\ref{sc:late} gives the first two lower bounds. At these bit budgets, the bound on accepted blocks in Section~\ref{sc:frequency} gives the third even for AND alone. Indeed $m=\Theta(n^2)$ for the block and $\Theta(n)$ after readout, while $\ln(m/\varepsilon)=\Theta(n)$ in both. Every Boolean gate on two inputs is affine plus at most one product over $\mathbb F_2$. We bound the size of the whole binary circuit, including its control. The fourth row starts at readout, with earlier processing complete. The \hyperref[sc:workupper]{gate bound} uses a refinement of the parallel decoder below.

\paragraph*{Clock.}
The earlier state is ready when all final measurements become available. In one cycle each module can apply a layer of Boolean gates of fan-in at most two, including XOR. The link can simultaneously carry up to $u$ ready bits in total across both directions, available next cycle. Storage, copies and fixed connections are free. We allow nonuniform circuits, chosen by size and capacity. For each past and random tape there is a fixed schedule of wires and transmission slots. Computed controls include the choice of a source, even if that choice uses a new public reply. Informative timing, direction and stopping signals count towards communication. B outputs acceptance and an estimate by the deadline.

\paragraph*{Two lower bounds.}
In $D$ cycles at most $uD$ bits cross the link. The late lower bounds in Section~\ref{sc:late} immediately give the respective transport terms. To bound the gate depth even at unlimited bandwidth, trace the two output bits backwards through \emph{both} circuits. A wire crossing the cut copies one bit. Each gate at most doubles the number of ancestors. At most $2^{D+1}$ final entries can influence the outputs. Only raw readings, individual detectors and their local shares are available as fresh inputs. Each involves at most two horizontal data positions. Some horizontal row therefore has at most $2^{D+2}/n$ such positions in the ancestry.

Fix the past and the coins and choose the first row of minimum count. Add the whole row to the ideal final word. This preserves its conditional mass by the uniform kernel law in Section~\ref{sc:row}. Complement the fresh readout flips on the positions in the ancestry on this row and on its left endpoint, counting that endpoint once. All used entries and the observed left parity are unchanged, while the hidden input and hence the frame reverse. The choice of row is unchanged, so this is an involution preserving acceptance. With $p=p_{\rm final}$ and $\gamma=\ln((1-p)/p)$ the mass ratio within each pair is at most $\exp[\gamma(1+2^{D+2}/n)]$ in either direction. One member of every accepted pair fails, giving
\[
 R\ \ge\ \frac{1}{1+\exp[\gamma(1+2^{D+2}/n)]},
 \qquad D\ \ge\ 2\log_2 n-O(1).
\]
The maximum of the gate and transport bounds is at least half their sum, even when the two activities overlap.

\subsubsection*{A parallel decoder with two messages}

The construction combines local estimates of a correction by voting across the memory. First solve all windows in parallel to establish the delay. We then \hyperref[sc:workupper]{restrict the expensive solves} to attain the gate bound as well. A reference decoder on the entire graph will serve only to bound the probability that many votes fail together.

\paragraph*{A short-range reduction of the noise.}
Write $\partial$ for parity of incidence at real vertices and $\ell$ for the parity of left exits. Give every free exit its own leaf. In the $Z$ sector each Pauli alternative contributes at most one edge (Section~\ref{sc:geom}). At a depolarizing location with $m=4$ or $16$ Pauli labels and rate $v$, activate each nonidentity label independently with probability
\[
 a_m(v)=\tfrac12[1-(1-mv/(m-1))^{2/m}].
\]
Exactly $m/2$ labels reverse any nontrivial character, giving mean $1-mv/(m-1)$ as required. Combining the switches for each edge by XOR thus gives independent edge bits with the physical syndrome and frame law. Binary reset and measurement flips already have this form.

Here are the numerical details of the decay estimate. For $v\le0.01$, $a_m(v)\le 1.02\,v/(m-1)$ by bounding the derivative. Count each alternative as in Section~\ref{sc:match}, weighting a link alternative by ten in units of $1/15000$. Separating the double-detection templates by direction gives the following maxima before the factor $1.02$.
\[
\begin{array}{c|ccccc}
 & \text{diagonal} & \text{other spatial} & \text{other temporal}
 & \text{seam spatial} & \text{seam temporal}\\ \hline
 \text{weight} &8&45&46&140&141
\end{array}
\]
For an internal edge of weight $z$, $p_e\le1.02z/15000$. For two histories of physical marginal law with arbitrary coupling, a prescribed simple path lies in their difference with probability at most $\prod_e 2\sqrt{p_e}$. Indeed, assign each edge to the history containing it and apply Cauchy--Schwarz to each assignment. Independence within either history supplies the product.

Bound each internal factor by $a(y,d)=196/1000$ for a seam axis, $112/1000$ for any other axis and $47/1000$ for a diagonal. Here $y$ is height relative to the physical seam and $d$ ranges over the twelve signed steps of Section~\ref{sc:geom}. For a forbidden first step $f$ set
\[
 F_0(y,f)=1,\qquad F_{j+1}(y,f)=\sum_{d\ne f} a(y,d)F_j(y+d_y,-d).
\]
The maximum of $F_{10}$ is $970433382815056611369850425337/10^{30}<0.971$. For each initial $|y|\le10$ and $f$, multiply each step weight by 1,000, iterate in integers and divide the final maximum by $10^{30}$. More distant starts cannot reach the seam during these steps. Concatenating groups of ten bounds paths from a given site of length at least $r$ by $O(e^{-cr})$ for some $c>0$. The first unrestricted step, incomplete group and at most two exit edges cost only a constant factor.

\paragraph*{Local sampling.}
Given the full syndrome, draw an ideal posterior copy of the edge history independently of the actual history, one edge at a time. Order edges by colour and then by fixed labels. Use orientation, leaf type and coordinates modulo $4r+5$ so edges of a colour are separated by more than $2r$. The implemented rule uses only the syndrome and earlier sampled edges within distance $r$, with its conditional probability rounded to precision $2^{-r}$. Use independent uniforms at the edges. At fixed $r$ these are finite tables, defined arbitrarily for impossible contexts. The $O(r^3)$ colours give dependence radius $O(r^4)$.

To compare the two thresholds, first give the local rule the ideal earlier values. Conditional on the full context, draw two independent histories, one from that context and one conditioned on its local restriction alone. Their expected bit difference is the difference of the thresholds before rounding. In the product law, exchange the disagreeing component containing the tested edge if it misses all omitted constraints. The exchange preserves both conditioning events. In particular the histories agree on prescribed earlier edges in the common context and the component has even incidence at common checks. The product weight is unchanged and the signed difference cancels. A remaining difference requires a path to distance $r-O(1)$. Averaging over the ideal context restores the physical marginal law for each history. The path bound therefore controls the \emph{mean absolute} threshold difference by $O(e^{-cr})$.

Couple the sequential ideal sampler and the local rule with the same uniforms. A first mismatch among the ancestors of any tested neighbourhood still has ideal earlier values there. A union bound over polynomially many ancestors and the rounding error gives a mismatch probability $\mathrm{poly}(r)e^{-c'r}$ for a neighbourhood of polynomial size in $r$, with $c'>0$. The true history and the ideal sample also have physical marginals, and their difference has zero syndrome.

\paragraph*{Coarse cells.}
Subtract the local sample by XOR. Its syndrome and left contribution $\ell_0$ are computable. For analysis only, delete residual components of zero syndrome and diameter below $4r$. These cannot join opposite exits for large $n$. Group vertices in boxes of sides between $S_0$ and $2S_0$, where $S_0=O(r^4)$ exceeds four times the dependence radius plus $20r$. Discard loops and combine parallel edges by parity. In each cell, combine exits on the same side by parity into one edge with its own free leaf.

A surviving edge requires a nearby residual defect or a path of length at least $r$ nearby. The probability of either event is at most $\mathrm{poly}(r)e^{-c''r}$ by the comparison above and the path bound for the ideal residual. These events can be tested in a bounded number of neighbouring cells. From any prescribed set of coarse edges a constant fraction can be selected with disjoint underlying physical and random inputs, by bounded degree and bounded dependence range in cell units. Their tests are independent. This allows an arbitrarily large fixed occupancy exponent by choosing $r$ large enough.

Complete the axial mesh with empty edges and replace each diagonal by a fixed path of at most three axial steps. Parity and syndrome are preserved. Each output edge has a bounded number of possible local sources and $k$ occupied outputs require at least $k/3$ distinct sources. A union bound over at most $C^k$ choices preserves the freedom to choose any fixed $\mu>0$. Thus the observable coarse syndrome $s$, the target and the hidden axial chain $E_3$ satisfy
\[
 s=\partial E_3,\qquad \Lambda=\ell_0\op\ell(E_3),\qquad
 \Prob(F\subseteq E_3)\le e^{-\mu |F|}\quad\text{for each fixed edge set }F.
\]
The decoder uses only $s$ and $\ell_0$. We prove the error bound averaging over the sampling coins. Full acceptance then permits fixing one tape per size without increasing the risk.

\paragraph*{The spatial and temporal cuts.}
Write $x=1,\ldots,w$ for coarse columns, with $w=\Theta(n)$. Put $t=0$ at the most recent coarse layer, with $t>0$ earlier. Place the spatial separator $y=0$ inside A by a constant physical distance greater than the dependence radius, leaving A at $y>0$. The thickness of the last layer ensures that all coarse syndromes at $t>0$ can be computed before readout, including contributions from edges incident on the last layer. A can form its local inputs without help from B. B receives a strip of A's records wide enough to form the remaining inputs, including the needed Bell shares. The width depends only on $r$. Its cost is $O(n^2)$ bits overall and $O(n)$ after readout. Assign each term of $\ell_0$ once, according to location and availability. For shared local tables the fixed sampling tape is known to both sides.

Give a site level $1+\mathbf{1}_{y\ne0}+\mathbf{1}_{t>0}$. Assign an edge to the higher level of its endpoints and a free exit to its site. The two earlier volumes have level three. Level two consists of the earlier seam and the two final half-planes. The common line has level one. Treat each edge to the next lower level as a contact with a distinct free leaf during the higher solve. Restore its endpoint when passing the selected incidence down. A domain's demand is its original syndrome plus incoming incidences modulo two. Paths to the left ensure feasibility.

\paragraph*{A reference for the vote.}
Minimize cardinality separately in each domain in descending order, using the common choice of minima below. The union $C^*$ has boundary $s$. Suppose $E_j$ is the remaining hidden chain at level $j$ and below. In each level-$j$ domain, form the difference of its restriction and the reference correction $C^*_j$ there. Every connected component contains at least half its edges in $E_j$, since toggling it preserves the demand and cannot improve the minimum. Keep the components meeting contacts or having odd left parity and write $H'$ for their union.

Reconnect contacts and project onto the remaining lower levels by
\[
 \rho_3(x,y,t)=\big(x,\sgn(y)(|y|-t)_+,(t-|y|)_+\big),
 \qquad \rho_2(x,y,t)=(x,0,0).
\]
Both maps fix every lower site, preserve the exit side and send an axial step to at most one step. For $\rho_3$ this follows by following $|y|-t$ through zero. The image of an exit is an exit. Define, modulo two,
\[
 E_{j-1}=E_j|_{<j}\op\rho_j(H').
\]
Incidences at the solved sites cancel. At lower sites the projected boundary gives precisely the updated demand. The discarded components contribute neither contacts nor left parity, so $\ell(E_j)=\ell(C^*_j)\op\ell(E_{j-1})$.

The occupancy bound descends from $\mu$ to at least $\mu/2-\ln(4C)$ for a geometric constant $C$ and large $\mu$. To see this, cover the first uncovered edge in a prescribed nonempty $F$ by a copied lower edge of cost one or the image of a retained component of length $l$ and cost $l$. Remove all edges covered by this source and repeat. A component with a contact has a fixed point within $l$ steps of the chosen image edge. Without a contact, odd left parity forces a crossing of the full width, so $l\ge w$ and the bounded-aspect box has diameter $O(l)$. Either way there are $O((l+1)^3)$ possible roots. A doubled walk describing the component and marks for its faulty edges thus give at most $C^l$ choices. Distinct sources in one realization are edge-disjoint before projection. Total cost $a$ covers at most $a$ edges and fixes at least $a/2$ occupied inputs. Summing over at most $2^a$ compositions gives
\[
 \Prob(F\subseteq E_{j-1})\le\sum_{a\ge |F|}(2C e^{-\mu/2})^a
 \le \exp[-(\mu/2-\ln(4C))|F|].
\]
After two descents we can still prescribe any sufficiently large common exponent $\mu_0$ for all three levels. On the line, two solutions of different left parity differ along all $w+1$ edges. A wrong reference answer therefore costs at least $(w+1)/2$ occupied edges, with probability at most $2^{w+1}e^{-\mu_0(w+1)/2}$.

\subsubsection*{Local minima and a vote across the memory}

\paragraph*{The implemented rule.}
Set $a=\lceil\log_2 n\rceil$. Partition each domain into blocks of side $a$, allowing partial last blocks and aligning the $x$ divisions. Anchor each edge at a domain endpoint, the left one when the columns differ. For each block include all sites within $8a$ in maximum norm inside its domain and all incident edges. Assign a separate free leaf to each edge cut artificially. Solve for a minimum on this window and retain only edges anchored in the block. Pass the resulting contact incidences to the next level. This uses the actual demands resulting from the previous windows.

Write $\widetilde C$ for the assembled choices. They need not solve the full syndrome. Instead, at every cut $i=a,2a,\ldots<w$ take the vote
\[
 V_i=\bigoplus_{v:\,x(v)\le i}s_v\ \op\
     \bigoplus_{e:\,x(e)=\{i,i+1\}}\widetilde C_e ,
\]
where the second sum uses internal horizontal edges. With $C^*$ every vote equals $\ell(C^*)$ by cancellation in the prefix. B returns the majority plus $\ell_0$ modulo two with fixed tie breaking.

\paragraph*{A common choice when minima tie.}
For any domain or window take the union of the supports of \emph{all} minima. The minima factor over its connected components. Indeed each restriction is feasible there, replacing it by a shorter solution would improve the whole, and all combinations of the component minima have the same total cardinality. Choose a minimum on each component using only its labelled edges, free leaves and demands. The same component always uses the same function, irrespective of the surrounding window. For reference components too large to occur in a window any fixed choice suffices.

For now give a window the reference demands. Within the window take the union of its optimal support and the full domain's optimal support restricted to its incident edges, cutting both at the same artificial leaves. A component of this union avoiding the artificial cut has the same demands in both problems. All optimal edges incident there are present. Each minimum in either problem restricts to a minimum there and any component minimum can be substituted in either problem. Hence the two supports coincide there and the common choice agrees. Any discrepancy on an anchored edge has a path in the union to the artificial cut.

\paragraph*{A witness for one discrepancy.}
Different edges of this path might belong to different minima. For each edge choose a minimum containing it and take the whole component of the union of that minimum with the hidden chain in its problem. Here the hidden chain is the domain part of $E_j$, restricted to the incident edges for a window. It has the required boundary. In a component $P$, replacing the minimum by this chain is feasible, hence $|P|\le 2|P\cap E_j|$. Restore cut endpoints. Choose a shortest chain of intersecting pieces connecting the anchor to the exterior. Nonconsecutive pieces are disjoint, since an intersection would shorten this chain. In their connected union $F$ of length $l\ge a$ each faulty edge is counted at most twice. Thus
\[
 l-|F\cap E_j|\le\sum_P |P\setminus E_j|
 \le\sum_P |P\cap E_j|\le 2|F\cap E_j|.
\]
This yields at least $l/3$ occupied edges without requiring one minimum to contain the entire path.

\paragraph*{Disagreement with the reference.}
An actual discrepancy either occurs on reference demands or its window contains a changed incoming contact. Follow such contacts back up the levels. At most two changes of level lead to a discrepancy on reference demands. At each step the horizontal distance is at most $10a$ for large $n$ by the block size and margin. Consequently the projection on $x$ of a witness for the originating discrepancy, enlarged by $64a$ on both sides, covers the whole interval $[i-a,i]$ of a vote it can affect. The enlarged interval has length at most $129l$.

There are six domains. If at least half the votes disagree with the reference, one domain accounts for at least $\delta n/a$ distinct votes, with $\delta>0$ fixed after choosing the coarse scale. Their intervals have union length at least $\delta n$. Keep a minimal subfamily of enlarged witness intervals preserving that union. In order of left endpoints the right endpoints strictly increase, and two nonconsecutive intervals cannot meet, since then an intervening one could be removed. Either the odd or the even members have total length at least $\delta n/2$. The corresponding witnesses are disjoint and their total edge count $b$ is at least $\delta n/258$.

For fixed $b$ there are at most $b/a$ such witnesses. Each has at most $C_1 n^3$ roots. Counting connected shapes by doubled walks, occupied subsets and length compositions costs at most $C_2^b$. In one domain the joint occupancy estimate now bounds the probability, up to the six choices of domain, by
\[
 \sum_{b\ge\delta n/258}
 \left[C_2(C_1 n^3)^{1/a}e^{-\mu_0/3}\right]^b .
\]
Since $n^{3/a}\le8$, we can first choose $\mu_0$ large enough for geometric decay and then fix the cell scale and $\delta$. Together with the reference bound this gives failure at most $e^{-\kappa_* n}$ for some fixed $\kappa_*>0$ and all sufficiently large $n$, reducing $\kappa_*$ to absorb prefactors. The argument uses the hidden chain only under reference demands.

\paragraph*{Computing the common choice.}
A window has $O(a^3)$ edges. Find the minimum cardinality $m$ and, in parallel for each edge $e$, the optimum with weight one on $e$ and two elsewhere. The latter is $2m-1$ exactly when $e$ occurs in some minimum. Compute the resulting support components by transitive closure. Sort each component by its original labels and use a common padded representation, including free leaves. One circuit per possible least label suffices.

For each solve, temporarily merge free leaves into a sink whose demand is the parity of the other demands. In each connected component match the odd sites with shortest-path distances. A feasible chain decomposes into paths and cycles, and the XOR of matched paths is feasible with at most the matching cost. This proves equality of the optima. Repeated min-plus squaring gives distances. To reconstruct paths, choose the least-labelled successor decreasing the distance by the edge weight and use repeated doubling. Positive weights prevent cycles. Keep parallel edges distinct and restore the individual leaves.

The integer weights and distances are polynomial in $a$. Absolute site labels take $O(\log n)=O(a)$ bits each. The parallel minimum-weight perfect matching algorithm of Mulmuley, Vazirani and Vazirani~\cite{mvv87} for unary weights has polynomial size, polylogarithmic depth and constant success probability. Check candidates for feasibility, take the lightest valid one and break ties by trial index. The empty instance is immediate. With a padded input of $L=\mathrm{poly}(a)$ bits, $O(L+1)$ parallel trials make failure on any given feasible input less than $2^{-L-1}$. A union bound over all inputs fixes a single list of tapes that works for every feasible input of that format. This yields an exact common choice with nonuniform wiring. Comparisons, routing by computed labels, minimum selection and connectivity all use polynomial size and depth polynomial in $\log a$ with fan-in two.

\paragraph*{Communication and depth.}
Before readout A solves its volume and sends strip data, seam contacts, partial votes and its available share of $\ell_0$. B uses the strip data to complete its volume, then solves the seam with both sets of contacts. Each module saves its incidences into the final plane. After readout A solves its face and sends the remaining strip data, line contacts, partial votes and remaining share of $\ell_0$. B finishes its face and the line. Each vote vector uses $O(n/a)$ bits. Contacts occupy a plane before readout and a line afterwards, giving fixed packet lengths $O(n^2)$ and $O(n)$, respectively. Each module inspects $O(n^3)$ distinct entries overall and $O(n^2)$ late.

All windows of one level run in parallel. Their depth is polynomial in $\log a$, hence $o(\log n)$ for large $n$. There are a constant number of levels. Balanced XOR trees give all partial votes in parallel, and a tree of carry-save adders followed by a binary comparison gives the majority in $O(\log n)$ depth. The total circuit size is polynomial. For a late packet of length $b_2\le Cn$, even a schedule without overlap takes at most $C^{\prime}\log_2 n+\lceil Cn/u\rceil+O(1)$ cycles including computation.

\paragraph*{Moving A's last calculation to B.}
Write the late message as $f(s_A,x_A)$ with $x_A$ the raw final plane of A. The earlier state $s_A$ needed here has $O(n^2)$ bits \emph{before} making local copies. It includes the last physical layers in the fixed dependence radius, the earlier incidences into A's final face and any saved parity contributions. The rest of the earlier history enters only through these quantities or the first message. The wiring is fixed by size and known to B. Private choices enter at fixed ports as data, with all selectors evaluated by gates. Thus A can append the values of $s_A$ in a prescribed order to the first packet without transmitting addresses or one copy per window.

After readout A sends $x_A$ in fixed order, using only single-bit parities. B evaluates the same $f$ and completes the same decision for every history. Transmission and computation now take $O(n^2/u+\log n)$ cycles. Both implementations retain the optimal total communication order. This proves the delay bounds.

\subsubsection*{Attaining the gate bound with the same delay}\phantomsection\label{sc:workupper}

To attain the gate bound, we form a proposal in linear work and select windows for detailed matching to protect contacts and votes. On the line we still solve every window. We use reference demands until we account for changes in incoming contacts.

\paragraph*{A proposal with known residual syndrome.}
For $d=2,3$ set $B_0=10^8$, $J=\lceil2\log_{3/2}\ln a\rceil$ and start with domain demand $s_0$. At scale $j<J$ take each bit of $C_j$ from a minimum within radius $B_0$ of its anchor, using the same leaf convention and a common lexicographic order. Set $v_j=s_j\op\partial C_j$ and $s_{j+1}=\pi_jv_j$ by parity in cells of side $B_0$, clipped at the boundary. Discard loops and sum parallel edges modulo two. In each cell use one leaf per exit side or outgoing contact face, carrying the parity of its group. This leaves at most one edge per axial direction (degree $\le 2d$). Grouping is confined to the auxiliary mesh. Contacts keep their labels across domains. The map $F_j$ routes $v$ to cell roots along fixed trees. The lift $L_j$ uses a fixed fine edge per group and tree paths to the roots. For insertion $U_j$ at roots, $\partial F_jv=v\op U_j\pi_jv$ and $\partial L_j=U_j\partial$. Thus, from $P_J=0$,
\[
 P_j=C_j\op F_jv_j\op L_jP_{j+1},\qquad
 s_j\op\partial P_j=U_j(s_{j+1}\op\partial P_{j+1}).
\]
The proposal $P_0$ has a computable residual. At scale $j$ a contribution requires a demand within $O(B_0^{j+1})$ original spacings. Fixed tables and geometrically decreasing volumes give linear work.

\paragraph*{Counting rare requests.}
For an event, list sets of original domain edges, one of which must be fully occupied whenever the event holds. The sum of $e^{-\mu_0 |F|}$ over listed sets $F$ bounds its probability. For lists with disjoint regions multiply the sums, by applying the occupancy bound to unions. This avoids any independence assumption on projected errors.

For a domain at level $i$, start the analysis from its part of $E_i$. At each auxiliary scale subtract $C_j$, remove zero-syndrome components shorter than $\lfloor B_0/8\rfloor$, and contract cells as above. The new boundary is $s_{j+1}$. For any $k$ specified edges at scale $j$, a list for their joint occupancy has weight at most $e^{-\lambda_j k}$, supported within $8B_0^j$ original spacings of their cells, where
\[
 \lambda_0=\mu_0,\qquad
 \lambda_{j+1}=B_0\lambda_j/(256\cdot28\cdot11^3)>4\lambda_j .
\]
To verify the step, take a surviving fine edge and the minimum at its anchor. If this minimum agrees with the assembled bits within $2\lfloor B_0/8\rfloor+2$, a shorter component through the edge would have zero syndrome there and would have been removed. Otherwise the disagreement between two overlapping minima reaches the artificial boundary of their overlap by lexicographic exchange. In the first case take the component of the difference between the minimum and truth. In the second take the components of the two such differences covering a path to the boundary. Each has at least half its edges faulty by minimality, and each edge is counted at most twice. Either case gives a connected witness of length $l\ge B_0/16$ with at least $l/4$ faults within the cell enlarged by $4B_0$.

With degree bounded by 28, listing roots, doubled walks and faulty subsets costs at most
\[
 10^5 B_0^3 \sum_{l\ge B_0/16}(2\cdot28^2 e^{-\lambda_j/4})^l
 \le e^{-B_0\lambda_j/256}.
\]
Among $k$ coarse edges retain at least $k/(28\cdot11^3)$ by edge type and cell indices modulo 11. The enlarged cells are disjoint even with the inherited margins. Apply the induction hypothesis to the union of required fine edges. The radii fit within $8B_0^{j+1}$. A demand at one site therefore has list weight at most $28e^{-\lambda_j}$.

\paragraph*{Marking the places to repair.}
Use nested boxes of sides $r_{j+1}=B_0(j+1)^2r_j$ for large fixed $r_0$. Initially activate boxes containing anchors in $P_0$. An active box sends notice to its parent if another active box is at maximum-norm index distance between 2 and $h_j=512(j+1)^2$. Activate parents receiving notice and discard boxes sending none. At level $J$ mark the active boxes. Also mark residual sites and, deterministically, every site with an outgoing contact. Request a window for a block within $2a$ of a mark.

To bound the random marks, dominate the proposal support by the union of scale contributions before cancellation. The activation rule is monotone in this union. Let $p_j$ bound the list weight for an active level-$j$ box using contributions of scales below $j$. Initially $p_0=0$. Either a scale-$j$ contribution occurs in the parent's dependence region or a pair from earlier scales triggers activation. Thus
\[
 p_{j+1}\le C_{B_0}r_{j+1}^3 e^{-\lambda_j}
   +N_jp_j^2,\qquad N_j=B_0^3(j+1)^6(2h_j+1)^3.
\]
The pair lists lie in boxes enlarged by $r_j/4$ and are disjoint. Their margin $(h_j+3)r_j$ fits in $r_{j+1}/4$, as does the direct contribution radius $O(B_0^{j+1})$ for large $r_0$. Choose $v$ with $\ln(2N_j)\le v(3/2)^j/2$ for all $j$. Since $\ln r_{j+1}=O((j+1)\ln(j+2))$, large $\mu_0$ makes the first term at most $e^{-2v(3/2)^j}/2$. Induction gives $p_j\le e^{-v(3/2)^j}$. Now $r_J=a^{o(1)}$ and $(3/2)^J\ge(\ln a)^2$. Including residual sites, a request away from fixed marks therefore has list weight $\le a^{-k}$ for any fixed $k$ and large $n$, within the block enlarged by $3a$.

\paragraph*{Why unrequested corrections preserve the vote.}
Call a block bad if its window contains a connected set of $l\ge a/4$ edges with at least $l/8$ faults, or if its minimum disagrees with the domain minimum within $2a+3$ of the block. For a requested block replace a proposed bit by the window bit when their difference component reaches a mark within the ball of radius $a+2$ about the anchor, using paths inside that ball. Otherwise keep the proposal.

In a good block an unmarked path in the difference between proposal and domain minimum cannot reach distance $\lceil a/3\rceil$ from an anchor. Indeed, cover the path by components of the union of the window minimum with truth and by discarded boxes covering unmarked proposal edges. Group touching discarded boxes of each scale, including diagonal neighbours. Each group has index diameter at most one, since a distance of two would trigger a notice. Distinct groups of that scale are separated by at least $h_j r_j/2$ between their covered edges.

Follow the path up to its first such distance and take a chain of intersecting pieces without repetitions between its endpoints. Keep each selected component intact and shortcut passage through each group by an axial path of length at most $12 r_j$. If the components have total size $m'$ and $z_j$ groups are used at scale $j$, the resulting connected set in the window has size at least $a/3$ and at most
\[
 L=m'+12\sum_j r_jz_j,\qquad z_j\le1+2L/(h_jr_j).
\]
The second bound follows by traversing the chain in order, with each intervening distance charged once per scale. Hence $L-m'\le o(a)+24L\sum_j 1/h_j<L/4$. The distinct components contain at least $m'/2$ faults by minimality, contradicting goodness.

For comparison, toggle in the domain minimum every unmarked component of its difference with $P_0$ having real diameter below $a$. Such components have zero real boundary because residuals are marked. They avoid outgoing contacts and cannot span opposite exits, so every prefix vote is unchanged. The repaired output agrees with this comparison on good anchors. A missed mark beyond the search ball would give the excluded path before reaching the mark. In an unmarked component of diameter at least $a$, some site would be at least $a/2$ from the anchor, again giving that path. All outgoing contacts are themselves marked.

\paragraph*{Propagation and capacity.}
Before request limits apply, trace each disagreement with the reference vote back at most two levels to a bad block on reference inputs, within $12a$ per level. On the line only window discrepancies count. Even the wider discrepancy test leaves a path of length at least $a$ to the artificial boundary. Either cause gives a witness of length $l\ge a/4$ with at least $l/8$ faults. Enlarged intervals have length at most $513l$, so replace $258$, $1/a$ and $\mu_0/3$ in the geometric sum by $1026$, $4/a$ and $\mu_0/8$. Since $n^{12/a}\le 2^{12}$, disagreement on at least half the votes is exponentially unlikely for large $\mu_0$. Adding the reference error bound gives exponentially small risk.

We also need a bound on the number of requests inherited from earlier volumes. Only these volumes feed domains subject to a request limit. In them use a shared lexicographic tie rule for full and window minima. This is available before the clock starts by fixing successive edge choices at the optimal value. A discrepancy path to the cut then lies in the difference of the two selected minima by exchange. Cover it by complete components of their respective differences with truth. Count each full-domain component once, and add one witness for each density violation. In their union of size $z$, a constant fraction are faults, since the windows have bounded overlap. Every connected part has size at least $a/4$. Doubled walks cover these parts by $O(z/a)$ balls of radius $a$, each near a bounded number of blocks. Thus the number of bad volume blocks is $O(z/a)$. For $z\ge n$ the count by roots, walks and subsets gives
\[
 \sum_{z\ge n}\left[C(Cn^3)^{4/a}e^{-\mu_0/C}\right]^z=e^{-\Omega(n)} .
\]
Outside this event only $O(n/a)$ requests in lower domains can change, as a block affects a bounded number of neighbours across the next face.

Let $a^g$ bound the size of one window solve including repair for a fixed large $g$. In dimension $d=2,3$ always solve the $O((n/a)^{d-1})$ blocks near fixed marks. Among the other $M=O((n/a)^d)$ blocks allow $s_d=\lceil n^d/a^{2b_0}\rceil$ requests, where $b_0=g+8$. Since $s_d/n\to\infty$, a first overflow outside the volume exception requires at least $s_d/2$ requests on reference inputs. Selecting indices modulo 12 leaves $l=\lfloor s_d/(4\cdot12^d)\rfloor$ with disjoint lists. Their total probability is bounded by
\[
 \binom{M}{l} a^{-(2b_0+2)l}\le (C'a^{-4})^l=e^{-\omega(n)}.
\]
Including the volume exception gives an exponential bound. A signals overflow in its packet. B keeps its own flag and, on either overflow, accepts and returns a fixed bit.

\paragraph*{Paying for selection and return.}
A padded window record needs $h=\Theta(a^d)$ bits for its origin, demands, proposal and marks. Compact the records by their one-bit request keys using the selector circuit of Lin and Shi~\cite{linshi} (Lemma~6.1 and Theorem~14.1). Its size is $O(Mh)$ and depth $O(\log M+\log h)$ here because $h\ge\log_2 M$ bounds the iterated-logarithm factor. Solve the first $s_d$ slots, masking unused slots. Outgoing contacts already use fixed blocks. Each remaining block returns only the change to its one cut parity, or zero. For fixed keys the payload routing is a fixed permutation. Keeping its controls, transpose the routing to return these bits. A selector sends its answer back on the selected input with zero on the other, a reverse selector becomes a selector, and a copy becomes XOR. Bounded fan-in and fan-out preserve both orders of cost.

The proposal and marks cost $O(n^d)$ gates. At successive levels the number of boxes decreases geometrically while the neighbour counts grow only polynomially in $j$. Their depth is $O(J\log(J+2)+\log a)$. The fixed windows and selected slots cost $O(((n/a)^{d-1}+s_d)a^g)=o(n^d)$. The line costs $O((n/a)a^g)=o(n^2)$. In the late faces and line, connectivity, repair and the common minimum use depth polynomial in $\log a$. Sum each column once and compute all prefixes with a binary tree and a reverse pass. The request counts, votes and flags use linear work in the available volume and logarithmic depth. The refined decoder therefore achieves all four orders in two stages for some positive exponent. The fixed tables, gate layout and choice of scale give an asymptotic existence result.

\paragraph*{Scope of the clock.}
If the same link also has only $H$ cycles to prepare the earlier state, the total communication bound requires $u(H+D)=\Omega(n^2)$. For $H=O(n)$ and $D=O(\log n)$ this already requires $u=\Omega(n)$. Sufficiency under such an earlier deadline would also require a schedule for the arrival and processing of records. The clock starts after preparation. The finite windows in Fig.~\ref{fig:timing} use a different decision rule.

% begin integration recovery
\subsection{Keeping the logical qubit in B}\label{sc:keepqubit}

Does local processing still reduce communication when the output must retain a phase? Keep the cut and noisy storage rounds of Section~\ref{sc:geom}, but supply an encoded qubit with known positive stabilizers. A performs the usual noisy $Z$ readout and keeps only its classical record. B retains its data qubits and can perform an ideal local recovery. The decoding dialogue is classical, with no extra shared quantum system. Preparation of the encoded input, noise during any additional wait and the cost of implementing this recovery are outside this model.

\paragraph*{Result.}
Let $n=2k+1\ge7$. Use independent local faults at $0.10\%$ and depolarization at $1\%$ in both types of Bell factory. Encode half of a Bell pair, keeping the other half as reference. Require fixed positive minimum coverage and conditional infidelity $1-F_e\le\varepsilon$, where $F_e$ is the overlap with the original pair on acceptance. A's messages in the parity class are affine in its raw readings given earlier messages and independent coins. B can operate on its quantum state and reply adaptively. The optimal worst-case budgets are
\begin{center}\small
\begin{tabular}{@{}lccc@{}}
\toprule
Target & Bits, unrestricted & Bits, A restricted & Queries at A\\\midrule
Fixed $T$ and $0<\varepsilon<1/2$ & $\Theta(1)$ & $\Theta(n\ln n)$ & $\Theta(n\ln n)$\\
$T=n$, $\varepsilon=e^{-\kappa n}$ & $\Theta(n^2)$ & $\Theta(n^3)$ & $\Theta(n^3)$\\
\bottomrule
\end{tabular}
\end{center}
Here $0<\kappa<\ln 1.24$ is fixed. A single message attains the unrestricted communication and access orders at full coverage. At $n=T=31$, a separate choice of 193 bits gives $1-F_e<0.833\%$. We track both components of its error on the same qubit.

\subsubsection*{What the measurement leaves in B}
The bottom row $\overline X=X_B$ crosses the left column $\overline Z=Z_AZ_B$ once in B. A measures $Z_A$, commuting with both logical operators and revealing no logical value.

To see the surviving degree of freedom, index the computational basis in B by a word $b$ on $k(2n-1)$ edges. Let $D_B b$ list the $Z$ stars below the seam and B's parts of the seam stars, the individual verticals immediately below it. Let $l_B(b)$ be B's left-column parity. Use the reversible change of coordinates
\[
 b\longmapsto(D_B b,l_B(b),W_B b),\qquad
 (W_B b)_{x,y}=\bigoplus_{j=y+1}^{k-1} b(H_{x,j}),\quad
 0\le x<n,\quad 0\le y\le k-2 .
\]
The $(n-1)(k+1)$ rows of $D_B$ are independent. A dependence vanishes along each horizontal row by starting at its free end, leaving distinct verticals at the seam. In its kernel, adding the bottom row changes only $l_B$. Adding the boundary of one of B's $n(k-1)$ complete faces changes only its own suffix coordinate. These vectors exhaust the kernel by dimension, proving invertibility. B can read the first register and measure the last in the $X$ basis to learn the local face signs, leaving the middle qubit intact. The word $b$ is a basis label.

Fix the faults and the check outcomes. A Clifford history acts on the encoded state by a Pauli and shifts the recorded signs. Each check instrument in Section~\ref{sc:geom} measures a stabilizer, with a fresh random share for a split check. The signs and masks are independent of the logical amplitudes. Absorb A's readout flips into $X$ errors just before measurement. Let $a$ be the observed word of A, $l_A(a)$ its left-column parity, $u$ the parity of bit flips on the full left column and $v$ the parity of phase flips on the bottom row.

For logical zero, $l_B=l_A(a)\xor u$. The signs of B's $Z$ checks and seam parts are fixed by the branch, as are its internal $X$ face signs. They fix all auxiliary coordinates in their respective bases. Logical one is obtained by applying $X_B$, which leaves these registers unchanged and picks up sign $(-1)^v$ on commuting past the errors. Thus for any input $|\psi\rangle$ including a reference $R$, the unnormalized branch has the form
\[
 |\mathrm{aux}\rangle\otimes
   \bigl(X^{l_A(a)\xor u}Z^v\otimes I_R\bigr)|\psi\rangle .
\]
The common auxiliary vector includes the branch amplitude. The two logical basis branches are orthogonal with equal norm, so this record has input-independent probability.

\paragraph*{Changing one bit.}
Write the classical estimate as $\widehat u=g_A\xor f(m_A,Y_B)$, using a tie rule independent of $g_A$. The signs $D_B b$ close B's last $Z$ detector plane. A sends
\[
                 (m_A,\ g_A\xor l_A(a)).
\]
B now obtains $\widehat u\xor l_A(a)$ for the $X$ correction of its output and computes the phase correction $\widehat v$ from its own face signs. These calculations use commuting auxiliary measurements on the same block. The residual Pauli is $X^{u\xor\widehat u}Z^{v\xor\widehat v}$ up to global phase.

For this always-accepting channel $\mathcal N$ the branch weights are input independent. A Bell input distinguishes all four residual Paulis, and convexity gives the matching upper bound for arbitrary inputs. Consequently
\[
 \tfrac12\|\mathcal N-\mathrm{id}\|_\diamond=1-F_e
 =\Pr[(u,v)\ne(\widehat u,\widehat v)]\le R_Z+R_X ,
\]
where $R_Z$ bounds the bit error and $R_X$ the phase error. The union bound allows correlated errors. The diamond-norm identity concerns this constructed channel.

\subsubsection*{Bounding the phase error locally}
A virtual perfect $Z$ measurement of B would give exactly the terminal signs used to estimate $u$. The upper bounds of Appendix~\ref{app:clifford} still apply with the same graph, costs and free-edge representatives. Removing the initial data resets and B's final measurement faults decreases the positive sums over physical witnesses. This argument compares bounds without requiring monotonicity of the decoder's actual risk.

For $v$, use the faces of B in rows $0\le y<m=k-2$. Take their initial measured signs, differences between rounds and a final difference against the local face signs just extracted. These match the marginal distribution of the face parities under a virtual $X$ readout. A's measurement, averaged over its outcomes, leaves the marginal in B unchanged. In the graph of these detectors use free rows $-1$ and $m$. Keep the edges incident to the strip and estimate $v$ by the lower exit parity of a minimum correction with weights $\ln(1/q_e)$.

\paragraph*{Physical phase signatures.}
The table gives the masses $q_e$ defining the decoder, the upper bounds $p_e$ on the actual sums of single-location masses, and the factors used to count paths. Both step orientations are allowed. The last column rounds $(q_e+p_e)/\sqrt{q_e}$ upwards.
\begin{center}\small
\begin{tabular}{@{}llrrr@{}}
\toprule
Class & Step $(\Delta x,\Delta y,\Delta t)$ & $15{,}000q_e$ & $15{,}000p_e$ & Factor\\\midrule
Lower exit & to $y=-1$ & 43 & 42 & 0.105838\\
Spatial & $(1,0,0),(0,1,0)$ & 35 & 34 & 0.095230\\
Temporal & $(0,0,1)$ & 66 & 66 & 0.132665\\
Diagonal & $(1,0,-1),(0,1,-1),(1,1,0)$ & 8 & 8 & 0.046189\\
\bottomrule
\end{tabular}
\end{center}

In units of $1/15{,}000$, an idle phase component has mass 10 and each nonzero two-qubit phase pattern at a local CNOT has mass 4. At an $X$ face the data are targets. The lower-coordinate face visits a shared datum first, so a phase between visits gives the temporal tilt shown above. The two tilted contributions sum to 8. Straight contributions are at most 4 in each adjacent plane. Face reset, the two Hadamards, readout and at most four CNOTs contribute $15+10+10+15+4\cdot4=66$ to a temporal edge.

At a $Z$ star, an ancilla phase propagates to the remaining controls in west, north, east, south order. A joint phase also includes the current control. Modulo the full star, the two outer cuts each leave a west or south edge of mass 8, and the middle cut gives the spatial diagonal of mass 8. A datum can be west or south at only one star. Including data-only contributions of 4 at each incident star gives at most 16. In the bottom row the missing south interaction turns the two cuts into lower exits and the maximum becomes 24. The spatial bound is therefore $10+8+16=34$, or $10+8+24=42$ at the lower exit. The endpoint planes omit data preparation and final readout faults. Side boundaries remove incidences. A phase on a datum can pass to a face control but cannot then propagate to other data. The retained faces end at $k-3$, so neither split-check factory contributes to the strip or its bottom logical row.

\paragraph*{Path sum.}
A wrong phase creates a simple bottom-to-top path $P$ in the symmetric difference of errors and correction. Toggling $P$ shows that the physical edges $J$ on it carry at least half the path weight. Thus $1\le\prod_{e\in P}\sqrt{q_e}\prod_{e\in J}q_e^{-1}$. Each single fault supplies at most one phase edge in the strip. Using the witness argument of Section~\ref{sc:match} and then summing over all choices of $J$ gives the product of the last column along $P$.

There are $n(T+1)$ lower entries. After the entry, enlarge the sum to all walks with no immediate reversal, dropping the horizontal and temporal boundaries. For a family bound, use the looser factors $0.108,0.097,0.133,0.047$ in table order. For each of the twelve interior directions $j$, let $a_j$ be its factor, $d_j$ its row increment, $t_j=a_j(9/4)^{d_j}$ and $f_j=(1-t_{-j})/(1-a_j^2)$. These numbers are positive and
\[
 \sum_j t_j f_j=\frac{3330120973648778}{3359581064450919}<1,\qquad
 f_i+t_{-i}f_{-i}=1 .
\]
Hence $\sum_{j\ne-i}t_j f_j\le f_i$. Start with incoming direction $+y$ at row zero. Stop at the first upper hit, assigning zero to lower exits. At an upper hit $f_j\ge f_{+y}$ because $d_j=1$ and the axial step has the larger factor. Applying the inequality at each prefix, then increasing the length cutoff, gives
\[
                   R_X\le0.108\, n(T+1)(4/9)^{(n-5)/2}.
\]

\paragraph*{Distance 31.}
For $m=13$ use the sharper factors in the table. Write $F_i(y)$ for the continuation after direction $i$. Set $F_i(-1)=0$, $F_i(m)=1$ and for $0\le y<m$ solve
\[
 F_i(y)=\sum_{j\ne-i}a_j F_j(y+d_j).
\]
The twelve coefficients sum to less than one, so this system has a unique solution. Solving it over the rationals and including the lower entry gives
\[
 \begin{aligned}
 R_X&\le31\cdot32\cdot0.105838\, F_{+y}(0)\le0.001082701119,\\
 1-F_e&\le0.007243022774+0.001082701119=0.008325723893 .
 \end{aligned}
\]
Here $R_Z$ uses Section~\ref{sc:fixedpacket}. Computing $l_A$ can require up to $k+1=16$ additional data queries at A. It replaces $g_A$ by $g_A\xor l_A$ without increasing the message length. The classical delivery times in Section~\ref{sc:fixedtest} exclude the local quantum recovery.

\subsubsection*{Why a quantum receiver still needs the communication}
For fixed $T,\varepsilon$, take a sufficiently large constant $L$ and $W$ proportional to $\ln n$ in Theorem~\hyperlink{theorem-9}{9}. For $T=n$ take $W=L=n$. The phase exponent $\tfrac12\ln(9/4)$ exceeds $\ln 1.24$, so both terms of the error bound meet the stated asymptotic targets after accounting for polynomial factors. A can also forward its inspected data for B to perform the classical computation. These two protocols give the upper bounds, including the cost of forming $l_A$.

For the converse, a disagreement on measuring the reference and the accepted qubit in $Z$ lies in the orthogonal complement of the Bell state. Its conditional probability is at most $1-F_e$. Measuring the reference first prepares a uniform hidden bit $\ell$ before acceptance. We need a classical simulation that preserves the receiver's full information, including the ability to reject.

\paragraph*{Simulating B.}
In each reduction below the hidden faults are independent $X$ switches of rate $p_0$ from Section~\ref{sc:row}. Reveal the remaining faults. For a fixed computational input, a sampled virtual $Z$ word $b$ gives both $D_B b$ and $l_B(b)$. The revealed phase faults determine all local $X$ face signs. By the reversible coordinates above, these values specify B's conditional pure state up to a global phase, even though many words $b$ represent it. The simulator can sample every operation of a local quantum receiver from this state, with no restriction on computation. A has only classical data and the dialogue is classical. Fixing independent random tapes therefore gives the same transcript and acceptance law as a classical protocol. To convert its prediction of $\ell$ to one of $u$, let A also send $l_A(a)$ and let B add $l_B(b)$. This single extra parity is charged in the reduction.

\paragraph*{Arbitrary messages.}
Hide the central row switches. After removing known offsets, the two records give the independent rounds $U_t,V_t$ of Section~\ref{sc:row}. Initial $X$ signs are fixed. Averaged over $\ell$, the terminal word is uniform among words with the prescribed $Z$ syndrome. To sample it locally, add a common independent uniform mask to the last split-star shares. Each module samples uniformly subject to its resulting share and interior stars. Every share is attainable. A can change one star by a horizontal prefix on the central row. B can use the vertical just below that star followed by a horizontal route to the left. The linear fibres have equal size, and each compatible joint word determines one mask. Restoring the known offsets gives the exact law without further communication. The reflection bound in Section~\ref{si:feedback} thus gives $-\ln R\le C_\alpha(1+(b_{\rm com}+1)/T)$ for the simulated frame error at fixed positive coverage. This forces $\Omega(n^2)$ bits in the exponential regime. At fixed target below $1/2$, silence is impossible because a logical $X$ row supported entirely in A interchanges the two inputs while leaving B's reduced state and records unchanged.

\paragraph*{Parity messages and queries.}
Instead hide the $kT$ groups of idle switches on the rows strictly above the seam. Complementing a whole row changes the terminal word only in A and preserves every star. The ideal word averaged over $\ell$ is invariant under these translations. Absorb the row pivots into that word as in Section~\ref{sc:rawcost}. Given the auxiliary information, B's word, phase signs and earlier record are fixed. A's record is affine in the pivot-relative switches. With A restricted to parities, a transcript of $b_{\rm com}$ bits imposes at most $b_{\rm com}+1$ affine equations from A, including the last parity in the reduction. B's replies are unrestricted.

For unrestricted messages, refine the leaf by the answers to $q_A$ individual queries at A. Earlier answers, the transcript and the tapes determine each next index. The answers reproduce all of A's messages, so the rank is at most $q_A+1$ including the final parity. The extra equation accounts for rank, whereas computing its parity in the physical construction costs up to $k+1$ queries. The bound of Section~\ref{sc:rawcost} forces $\Omega(nT\ln(nT/\varepsilon))$ equations in both regimes. This proves the table for total communication and A's classical queries. The late-stage and circuit-depth results in Sections~\ref{sc:late} and \ref{sc:clock} concern the destructive frame decision.
% end integration recovery

% begin integration rotated
\subsection{Which costs survive a rotation of the patch?}\label{sc:rotated}

The separation in total communication also holds for a rotated memory with a different observation rule. Here B again estimates the classical $Z$ frame. We retain fixed positive minimum coverage, charge both directions even on rejection and allow arbitrary replies from B. For sufficiently weak fixed noise, the unrestricted and raw-parity costs are respectively $\Theta(1)$ and $\Theta(n\ln n)$ at fixed $T$ and fixed error target in $(0,1/2)$. They are $\Theta(n^2)$ and $\Theta(n^3)$ at $T=n$ and target $e^{-\kappa n}$ for sufficiently small fixed $\kappa>0$. Each side needs order $n\ln n$ and $n^3$ queries in the two regimes. We prove these orders without using the noise constants of Theorem~\hyperlink{theorem-9}{9}.

\paragraph*{Observation rule.}
Let $n=2k+1$ be odd. The $n^2$ data occupy $(2i-1,2j-1)$, $1\le i,j\le n$. The $Z$ detectors have coordinates $(2s,2j,t)$ with $0\le s\le n$, $1\le j<n$, $s+j$ even and $0\le t\le T$. Use the usual rotated $Z$ memory with fresh ancillas. Across the four CNOT layers the $X$ controls visit the north-east, north-west, south-east and south-west corners, and the $Z$ targets receive from north-east, south-east, north-west and south-west, omitting absent corners. The data have independent depolarization at a fixed positive rate before each round. All locations are independent, with Pauli gate noise and binary preparation and readout flips.

The reference input is zero. The label is the flip of the final parity on $j=1$. Each query reveals one detector or share. A and B see detectors on their respective sides $s<k$ and $s>k$, including intermediate $X$ detectors. At $s=k$ they receive a fresh uniform bit and its XOR with the detector, respectively. Masks are mutually independent and independent of faults. These shares model a classical partition of a single circuit. The individual destructive readings are withheld. If available, they would allow B to calculate the label from one parity of A.

\paragraph*{Columns replace rows in the lower bounds.}
Extract an independent $X$ switch of rate $p_0$ from each data idle as in Section~\ref{sc:row}. A switch affects the next adjacent $Z$ checks once after time differencing and leaves the $X$ detectors unchanged. Consecutive data in column $i$ share just one $Z$ check at each cut $j$, with $s\in\{i-1,i\}$ chosen by parity. Flipping a prefix of $w$ switches reverses the frame and changes only its end detector if $w<n$, or none for $w=n$.

Take alternate columns in $1,\ldots,k-1$ for A and in $k+2,\ldots,n$ for B. This gives $m=\Theta(nT)$ disjoint column-round groups per side. On a query leaf stop each prefix at the first unqueried end, using the entire column if needed. For $q$ queries, $\sum_g(w_g-1)\le q$. The orbit bound of Section~\ref{sc:access} limits the bias to $\exp[-2m(p_0/(1-p_0))^{1+q/m}]$. For parities, keep the groups of A and reveal the other faults and independent masks. Conditional on these variables B's record is fixed. A's is affine in the XORs of each switch with the first switch of its group, and the unknown frame is the parity of those first switches up to a fixed bit. The rank bound in Section~\ref{sc:rawcost} therefore applies. The query bound also rules out silence at fixed duration.

\paragraph*{Unrestricted messages.} Split column $i=k$ at the $k$ cuts with $j\equiv k\bmod 2$. Each of the $k+1$ blocks contains one or two data qubits. In each block factor out a simultaneous flip with probability
$r=p_0^2/[p_0^2+(1-p_0)^2]$. For the product mass $\mu$, the residual mass at $x$ is $[(1-r)\mu(x)-r\mu(\bar x)]/(1-2r)\ge0$ because the smaller ratio of complementary masses is at least $[p_0/(1-p_0)]^2$. These flips cancel within a block. Only adjacent-block differences reach the masked cuts. Reveal the residuals, keeping the cut masks private. 

Let $Z_t$ be the first block flip in round $t$ and $X_t$ the vector of the other $k$ flips. Taking successive prefix parities of the shares cancels the intermediate flips. After removing disclosed offsets, A has a uniform vector $U_t$, and B observes
\[
        V_t=U_t\xor X_t\xor Z_t\mathbf1,\qquad
        \Lambda=\bigoplus_t Z_t \quad\text{up to a known bit}.
\]
The first block touches the logical row once, which gives the second equality. The independent rounds now have the form of Section~\ref{sc:row}. The reflection bound of Section~\ref{si:feedback} gives $\Omega(n^2)$ bits for the exponential target.

\paragraph*{An auxiliary graph for the upper bounds.}
A physical fault can join the two interiors directly. To recover the seam geometry for the proof, place each $Z$ detector at $(x,y,t)=(j,n-s,t)$ in the classical graph of Section~\ref{sc:match} of side $N=n+2$. The seam maps to $y=k+1$. Fill the unused sites with zeros, keeping separate shares on the seam. Use the unit-weight decoder of that section, including its free-edge rule, with $2\le L\le W\le n$. It sends $(L-1)(T+1)+1$ bits and inspects $O(nTW)$ values per module.

For the proof, a data flip joins its two neighbouring detector events by at most three axial steps, since each coordinate differs by at most one, including time. A single end reaches $x=0$ or $n$ according to its frame bit. An ancilla readout flip gives a temporal step. A data $X$ cannot propagate to another datum, and a control fault reaches at most four data. Thus one fault contributes at most $4\cdot3+1=13$ steps. Their binary sum $E$ has the required boundary and left parity, also after cutting at $W$. Each auxiliary edge can arise from at most a constant $D$ of nearby locations, by the bounded check support and the two consecutive planes involved. If each fault probability is at most $\rho$, assigning a location to each of $|F|$ prescribed edges needs at least $|F|/13$ distinct faulty locations. Hence $\Pr(F\subset E)\le q^{|F|}$ with $q=D\rho^{1/13}$.

The residual chain has even degree away from the rough sides and omitted ports. A wrong frame gives odd left parity. Some component must then join the left side to $x=W$ or an omitted port. Take a simple path between the last left visit and the first such endpoint. In a path of length $\ell$, at least half of each excursion between free half endpoints belongs to $E$. If $c$ steps belong to the seam correction, toggling the projected path clipped to the reported seam removes those steps and adds at most $\ell-c$ others. Each step projects to one edge or collapses. Minimality gives $c\le\ell/2$, so at least $\ell/4$ steps are in $E$. Sum over subsets and use the degree bound 12. With $\lambda=24q^{1/4}$,
\[
 R_{L,W}\le(T+1)\left[N\sum_{\ell\ge W}\lambda^\ell+
                 \sum_{\ell\ge L}(\ell+1)^2\lambda^\ell\right].
\]
A path missing the seam must span $W$. For one meeting it, specify the first visit by its time, column and index along the path. There are at most $\ell+1$ choices each for the last two, and both directions can be traced from that visit. With $\lambda<1$, take $L$ sufficiently large and fixed and $W$ proportional to $\ln n$ for the first regime. For the second take $L=W=n$ and $0<\kappa<-\ln(\lambda)/2$. Forwarding the queried inputs gives the matching parity upper bounds. The rotated numerical comparisons in Appendix~\ref{app:data} use a different matching rule.
% end integration rotated

% begin integration caps
\subsubsection{Five explicit noise ranges for the rotated memory}\label{sc:rotatedcaps}

The factor $\rho^{1/13}$ above comes from charging a single location for several auxiliary edges. We can count an entire physical detector signature once, even if its endpoints lie in different halves. Here we specialize to independent depolarizing faults on gates and idles, with binary preparation and readout flips. Let $q\ge p$ bound the fault probability of a CNOT crossing the cut, and let $p$ bound all other locations. The circuit, the split of the detector record and the decoder are those of Section~\ref{sc:rotated}. A crossing CNOT rate refers to that circuit and cannot be identified with a Bell-factory error rate.

Put $s=101/100$. Each row of the table gives a sufficient pair of upper limits at full coverage. The constants $a,v,\lambda$ enter the proof below. At these rates
\begin{equation}\label{eq:rotcaps}
 R_{L,W}\le \min\left\{1,C(T+1)
       \left[(n+2)s^{-W}+\sum_{x=L}^{W-1}s^{-x}\right]\right\}.
\end{equation}
\begin{center}\small
\begin{tabular}{@{}rrrrrr@{}}
\toprule
Local $p$ & Crossing $q$ & $a$ & $v$ & Upper bound on $\lambda$ & $C$\\\midrule
$0.020\%$ & $0.020\%$ & $15/4$ & $7/5$ & 0.9894990372 & 5,018,302\\
$0.019\%$ & $0.038\%$ & $15/4$ & $7/5$ & 0.9898294678 & 5,676,674\\
$0.016\%$ & $0.080\%$ & $7/2$ & $3/2$ & 0.9582386186 & 625,343\\
$0.0135\%$ & $0.135\%$ & $7/2$ & $3/2$ & 0.9747783127 & 2,252,915\\
$0.010\%$ & $0.200\%$ & $13/4$ & $8/5$ & 0.9754132626 & 2,017,067\\\bottomrule
\end{tabular}
\end{center}
Use the two limits from the same row. At fixed duration and target, a sufficiently large constant $L$ and $W=O(\ln n)$ suffice. With $T=L=W=n$, any fixed $0<\kappa<\ln(1.01)$ is attainable eventually. Matching lower bounds require a fixed positive idle component as above. For perspective, in the first row the right-hand side at full width and $T=n$ is trivial at 31 and first falls below $1\%$ for odd $n$ at 3,663. This is a sufficient size for the estimate.

\paragraph{Physical marks.}
Use signed height $z=y-(k+1)=k-s_{\rm det}$ for a detector with first coordinate $2s_{\rm det}$. A nonempty signature in this sector joins two detectors or one detector and the physical side given by its frame bit. Retain the parity of occurrences of each signature. For distinct required signatures choose one witnessing location per signature. These locations must be distinct. Summing over injective choices and then dropping injectivity bounds the joint probability by the product of the separate sums of masses.

For a real pair orient the displacement $e=(X,Y,U)=(\Delta x,\Delta z,\Delta t)$ lexicographically. Its mass is at most $[c(e)p+c_\times(e)(q-p)]/15$. Triples in the next table give the initial, intermediate and final planes. Omitted crossing contributions are zero. The last column bounds the cost of a connecting path in the auxiliary graph.
\begin{center}\small
\begin{tabular}{@{}llll@{}}
\toprule
$e$ & $c$ & $(z,z')\mapsto c_\times$ & $g_0$\\\midrule
$(1,1,0)$ & $41,42,31$ & $(-1,0)\mapsto4,\ (0,1)\mapsto12$ & 2\\
$(1,-1,0)$ & $29,18,19$ & $(1,0)\mapsto4$ & 1 before the final plane, 2 there\\
$(0,0,1)$ & 46 & $(0,0)\mapsto8$ & 1\\
$(1,1,1)$ & 8 & $(0,1)\mapsto4$ & 2\\
$(1,-1,-1)$ & 16 & $(1,0)\mapsto8$ & 2\\
$(0,2,1)$ & 8 & $(-1,1)\mapsto4$ & 3\\\bottomrule
\end{tabular}
\end{center}

In these units a binary inversion has mass 15, a depolarized datum contributes 10 and each nonzero two-bit inversion pattern of a CNOT contributes 4. The two $Z$ interactions of a datum contribute up to 4 each to the spatial edges in the current and following planes, and $4+4$ to the inclined edge. The larger-$x$ neighbour is measured first for the positive spatial slope and second for the negative slope. The temporal edge receives at most $15+15+4\cdot4=46$ from reset, measurement and neighbouring gates.

For the four corners of an $X$ control in schedule order, denote the detector responses to a data inversion just after that interaction by $A,B,C,D$. With $E,N,O,S$ the east, north, west and south $Z$ checks, binary addition gives
\[
 A=E_t+N_t,\qquad B=O_{t+1}+N_t,\qquad
 C=E_t+S_{t+1},\qquad D=O_{t+1}+S_{t+1}.
\]
Delete absent checks and keep the frame contribution on the first row. Then $A+B+C+D=0$, including the frame. Propagating the three CNOT patterns gives $(A,A,0),(B,A+B,A),(C,D,C+D),(D,0,D)$. Thus $A,D$ each get 12, $B,C$ each get 4 and $A+B=C+D$ gets 8, producing the two-height jump. The control flip before all four gates cancels. For the first spatial type this gives $10+8+24=42$ on intermediate planes. For the second the extra weight lies on the inclined edge, giving 16 there and $10+8=18$ spatially. The endpoints give $25+4+12$, $25+4$, $15+4+12$ and $15+4$ from preparation and idle or from final measurement with the remaining gates. On a two-data $X$ face the two surviving responses coincide. Missing checks either remove a contribution or leave an endpoint on a physical side. Only the western corners of checks at the cut cross it. These are gates two and four of an $X$ control and three and four at a $Z$ target. The former give $(B,A+B,A)$ and $(D,0,D)$, the latter two temporal contributions and one per spatial type and inclination, giving $c_\times$ at the indicated heights.

Axial edges suffice except for the savings shown in $g_0$. Before the final plane an $X$ control flip after the first two interactions of a face yields $(1,-1,0)$. On a split face the lower control after the east interaction leaves south and west. Reading a horizontal edge first at the larger-$x$ star also supplies $(1,0,1)$ by an intermediate flip. Combine this with a height step for $(1,1,1)$, or step back one plane and use the spatial diagonal for $(1,-1,-1)$. All paths stay in the box spanned by their endpoints.

\paragraph{Two exchanges on a failing path.}
Add physical signatures and the three corrections modulo two, keeping track of which edges are physical. Cutting at $W$ preserves the interior boundary and left parity since $|X|\le1$. On failure use the simple path of Section~\ref{sc:rotated} and traverse it from its free destination at column $x_0$ back to the left. Mark the physical edges. Write $h,c$ for its numbers of half and seam correction edges. For a mark of endpoint heights $z,w$, put $H=|z|+|w|$ and $g=\min(g_0,H)$. Removing the half corrections along the path and replacing each mark by the table route or two vertical paths to the free seam preserves all required interior incidences. A route can be split at an auxiliary site. For the closure, project to the seam and use distance $d_S(X,U)=\max(|X|,|U|,|X-U|)$, realized by axial and $(1,1)$ steps. Keep the edges incident to $0<x<L$. Even a projected path leaving and re-entering this interval has the required incidences there. If $P_H$ is the projected cost of the half-correction runs, minimality gives
\[
                  h\le\sum_e g_e,\qquad c\le\sum_e d_{S,e}+P_H .
\]
A physical-side mark costs at most one in each sum. Set $u=av$, $a\ge v>s$. Multiply each witness weight by $u^{\sum g_e-h}v^{\sum d_{S,e}+P_H-c}\ge1$ and by $s^{|X|}$ for each mark and intervening displacement. The latter factors together are at least $s^{x_0}$.

\paragraph{A bound independent of the intervening corrections.}
Between two consecutive real marks write the displacement as $(X,Y,U)$ with $Y=w-z$. Both endpoint detectors are real, so $X+Y$ is even. Each of the twelve auxiliary steps changes each normalized linear form below by at most one. A lower bound on the length is
\[
 d=\max\{|X|,|Y|,|U|,|X+Y|,|Y+U|,|X-U|,\lceil |X-Y+U|/2\rceil\}.
\]
Set $j=\mathbf1_{z>0}+\mathbf1_{w>0}$, $m=\min(d,H)$. The contribution between marks is bounded by
\[
 B(z,w,d)=(s/a)^m(s/v)^{d-m}v^{-j\mathbf1_{d>H}}.
\]
Indeed, without a seam step the half length is at least $d$ and at most $H$, since vertical paths are available. Projection costs at most the half length. With seam steps there is just one consecutive seam run, since an intervening half run between free vertices could be removed. Each end reaches that run in exactly its absolute height by minimality, giving half length $H$ and at least $(d-H)_+$ seam steps. From the first positive row the lexicographically retained terminal edge into an interior port is perpendicular, so at least $j$ of the half steps collapse under projection. The bound before horizontal weighting is $a^{-H}v^{-(d-H)_+-j}$. Using $s^{|X|}\le s^d$ proves the expression in both cases.

These bounds depend only on the ordered marks and their coordinates. Existence of any realizing corrections suffices. First union bound over lists of distinct physical signatures, then enlarge the positive sums to allow repetitions. Counting separate correction paths here would charge the same physical requirement many times.

\paragraph{Height transfer.}
Let $K_{zw}$ sum $B(z,w,d)$ over all integer $X,U$ of allowed parity. Bound the mark mass from height $z$ to $w$ by $M_{zw}$ including weight $s u^g v^{d_S}$, even charging $s$ at $X=0$. With $\delta=q-p$ use
\[
\frac{15M_{zw}}{sv}=
\begin{cases}
u^{\min(H,1)}(92p+16\delta\mathbf1_{z=0}),&z=w,\\
u^{\min(H,2)}[(b_H+8+16v)p+c_{zw}\delta],&|z-w|=1,\\
u^{\min(H,3)}[8p+4\delta\mathbf1_{z+w=0}],&|z-w|=2,\\
0,&\text{otherwise}.
\end{cases}
\]
Here $b_1=70$, $b_H=50$ for $H>1$, while $c_{zw}$ is $20+8v$ at $z+w=1$, 4 at $z+w=-1$, and zero elsewhere. For neighbouring heights the two spatial contributions sum to at most 70 near the seam. Farther away, extracting $u^2$ leaves at most $41+29/u$, $42+18/u$ or $31+19$, each at most 50 since $u\ge5$. The inclined steps contribute $8+16v$ because the second has projected distance two. The remaining terms follow from the two orientations in the signature table.

The positive vector $f$ in \texttt{interface/rotated/noise.py} has 13 entries indexed by $-6,\ldots,6$, extended constantly on either side. The script checks $KMf\le\lambda f$ in rational arithmetic. For radius $d$, both $X,U$ lie in $[-d,d]\cap[-Y-d,-Y+d]$ and $U$ also lies in $[X-d,X+d]\cap[-2d-X+Y,2d-X+Y]$. Counting the allowed pairs and subtracting the count for $d-1$ gives the shell multiplicity. Sum to $R_0=80$. Since $B\le r^d$ for $r=s/v$, the entire omitted contribution to a row is bounded by
\[
 \|Mf\|_\infty\,\frac{(2R_0+3)^3 r^{R_0+1}}
 {1-r[(2R_0+5)/(2R_0+3)]^3}.
\]
This uses the decreasing ratios of successive cube bounds. It suffices to test $-89\le z\le89$. Beyond this interval all retained heights have the same sign, absolute value above eight and $d\le H$. There $Mf$ is constant and the truncated row agrees with the outermost tested row on that side.

\paragraph{Starting and stopping the list.}
A physical-side mark at either end can be removed at cost at most $suv$, dropping its probability. Its other endpoint is one horizontal step away. An artificial boundary $W<n$ retains the actual terminal detector position. Each outer correction run costs at most $r^{\|\Delta\|_\infty}$ for displacement $\Delta$. Summing possible first-mark positions from a fixed destination costs at most
\[
 B_0=1+\frac{24r(1+r)}{(1-r)^3}+\frac{2r}{1-r}.
\]
For the last run it suffices that a left termination exists, with uniform weight at most one. A list with $j\ge1$ real marks contributes the transfer $M(KM)^{j-1}$. Allowing also the empty list gives the endpoint factor
\[
 C=\left\lceil (1+suv)^2\left(1+
        \frac{B_0\|Mf\|_\infty}{(1-\lambda)\min f}\right)\right\rceil .
\]
Here $\lambda$ is computed before upward rounding for display. Multiplying by $s^{-x_0}$ and counting $(n+2)(T+1)$ possible starts at $W$ and $T+1$ per omitted seam column proves Eq.~\eqref{eq:rotcaps}.
% end integration caps
\clearpage
\twocolumngrid

\section{Feedback across a physical cut}\label{app:interact}
\subsection{Protocols and decision rectangles}\label{si:rect}
The modules may now exchange messages about their finite records $Y_A,Y_B$ before making a decision. Each protocol is a binary tree of worst-case depth $b$. The transcript determines the next speaker, which uses its local record, private coins and the public tape. The tree includes prefix-free variable-length packets and charges for every signal, including a choice of speaker or stopping time that conveys private information. For analysis we condition on a seed $G$ containing the public and private tapes, all independent of the records at the start of the protocol. Independent coins for local reconstruction may be included in $G$.

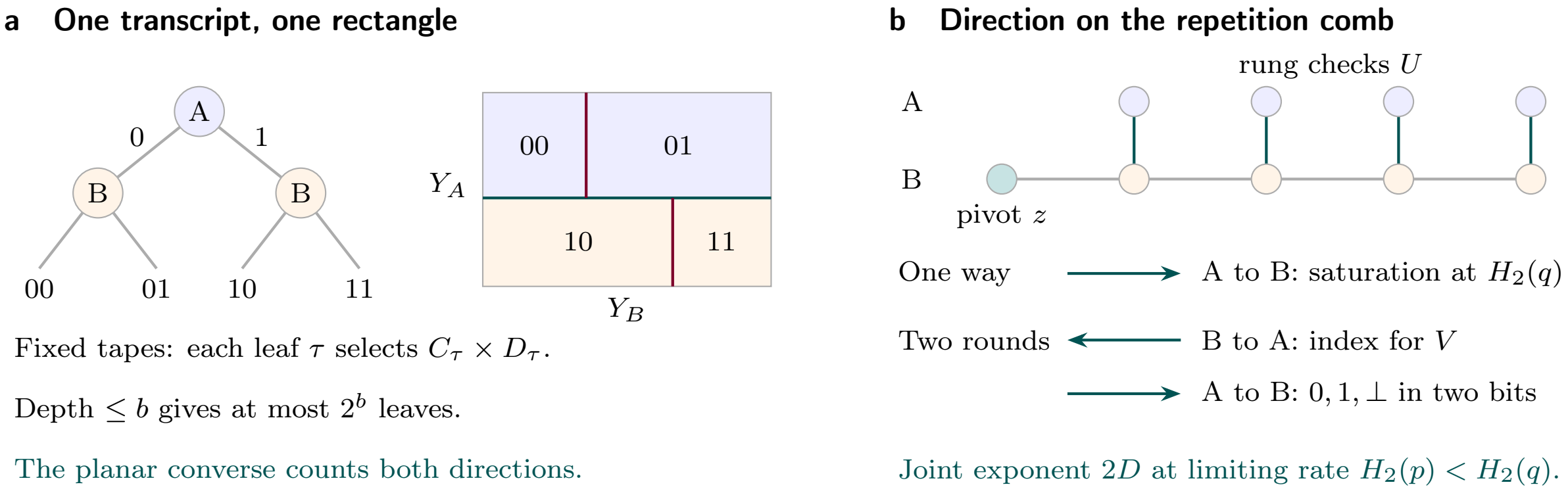
\begin{figure*}[!t]
\centering
\begin{tikzpicture}[x=1cm,y=1cm,font=\footnotesize,
 head/.style={anchor=west,font=\sffamily\bfseries\small,inner sep=0pt},
 note/.style={anchor=west,inner sep=0pt},
 turn/.style={circle,draw=gray!65,minimum size=5mm,inner sep=1pt},
 branch/.style={draw=gray!65,thick},
 msg/.style={-{Stealth[length=2mm]},thick,teal!65!black}]
\node[head] at (0,4.72) {a\quad One transcript, one rectangle};
\node[head] at (8.90,4.72) {b\quad Direction on the repetition comb};
\draw[branch] (1.97,3.82)--(.95,3.00) (1.97,3.82)--(2.99,3.00);
\node[turn,fill=blue!7] at (1.97,3.82) {A};
\node[above left,inner sep=1pt] at (1.46,3.43) {0};
\node[above right,inner sep=1pt] at (2.48,3.43) {1};
\foreach \x/\leftx/\rightx/\leftword/\rightword in {.95/.36/1.54/00/01,2.99/2.40/3.58/10/11}{
 \draw[branch] (\x,3.0)--(\leftx,2.24) (\x,3.0)--(\rightx,2.24);
 \node[turn,fill=orange!9] at (\x,3.0) {B};
 \node[anchor=north] at (\leftx,2.24) {$\leftword$};
 \node[anchor=north] at (\rightx,2.24) {$\rightword$};}
\begin{scope}[shift={(4.82,2.06)}]
 \fill[blue!7] (0,.89) rectangle (2.90,1.95);
 \fill[orange!9] (0,0) rectangle (2.90,.89);
 \draw[gray!65] (0,0) rectangle (2.90,1.95);
 \draw[thick,teal!65!black] (0,.89)--(2.90,.89);
 \draw[thick,purple!65!black] (1.04,.89)--(1.04,1.95) (1.91,0)--(1.91,.89);
 \foreach \x/\y/\word in {.52/1.42/00,1.97/1.42/01,.96/.45/10,2.40/.45/11}{\node at (\x,\y) {$\word$};}
 \node[anchor=east] at (-.04,1.02) {$Y_A$};
 \node[anchor=north] at (1.45,0) {$Y_B$};
\end{scope}
\node[note] at (.10,1.42) {Fixed tapes: each leaf $\tau$ selects $C_\tau\times D_\tau$.};
\node[note] at (.10,.84) {Depth $\le b$ gives at most $2^b$ leaves.};
\node[note,text=teal!65!black] at (.10,.20) {The planar converse counts both directions.};
\node[note] at (9.02,3.92) {A};
\node[note] at (9.02,3.14) {B};
\draw[thick,gray!65] (10.04,3.14)--(15.37,3.14);
\foreach \x in {11.37,12.70,14.03,15.36}{
 \draw[thick,teal!65!black] (\x,3.14)--(\x,3.92);
 \node[turn,fill=blue!7,minimum size=3mm] at (\x,3.92) {};
 \node[turn,fill=orange!9,minimum size=3mm] at (\x,3.14) {};}
\node[turn,fill=teal!22,minimum size=3mm] at (10.04,3.14) {};
\node[anchor=north] at (10.04,3.00) {pivot $z$};
\node[anchor=south] at (13.35,4.04) {rung checks $U$};
\node[note] at (8.99,2.19) {One way};
\draw[msg] (10.70,2.19)--(11.84,2.19);
\node[note] at (12.04,2.19) {A to B: saturation at $H_2(q)$};
\node[note] at (8.99,1.52) {Two rounds};
\draw[msg] (11.84,1.52)--(10.70,1.52);
\node[note] at (12.04,1.52) {B to A: index for $V$};
\draw[msg] (10.70,.98)--(11.84,.98);
\node[note] at (12.04,.98) {A to B: $0,1,\perp$ in two bits};
\node[note,text=teal!65!black] at (8.99,.20) {Joint exponent $2D$ at limiting rate $H_2(p)<H_2(q)$.};
\end{tikzpicture}
\caption{\textbf{Feedback on a planar cut and on an asymmetric comb.}
\textbf{a}, The depth-two example orders A's records vertically and B's horizontally. After A's horizontal cut, B may split the two branches at different positions. The four cells have the same labels as the tree leaves. For general inputs the sets need not be intervals. \textbf{b}, B forms $V$ from its path checks. For independent flips at $0<p<1/2$ and fixed $0<\alpha<1$, a forward message reaches the full exponent at $H_2(q)$ bits per rung, $q=2p(1-p)$. The reverse index and the decision reply achieve the same exponent at a limiting total rate of $H_2(p)$.}
\label{fig:feedback_comb}
\end{figure*}

A reply requires at least two transmitted bits in total. At fixed tapes~\cite{yao}, each transcript selects a rectangle (Fig.~\ref{fig:feedback_comb}a). The root is the product alphabet. An A bit cuts only the first factor of the current product, and a B bit cuts only the second. Induction gives disjoint leaf rectangles \(C_\tau\times D_\tau\) partitioning the product, including zero-probability inputs. Padding leaf prefixes to depth \(b\) gives at most \(2^b\) leaves. If B decides, its action refines each leaf to \(C_\tau\times D_{\tau,z}\); exchange the factors if A decides. There are at most \(2^b\) leaves per action, \(B=2^{b+1}\) accepted directed rectangles and \(3\,2^b\) rectangles including rejection. The coverage requirement applies after averaging over the tapes.

This factorization uses classical local response functions once the random tapes are fixed. A decoder with quantum messages or adaptive access to an additional entangled state need not have this structure. Dense coding can change the cost of carrying a given classical packet. A lower bound for general quantum decoding protocols would require a separate argument.

We use the bounded-differences inequality on product inputs. In particular, the Hamming distance to a set of product mass $s$ in $m$ coordinates has mean at most $\sqrt{m\ln(1/s)/2}$, by applying the lower-tail bound at distance zero. For the finite type counts we use $2^{mH_2(j/m)}/(m+1)\le\binom mj\le 2^{mH_2(j/m)}$, obtained by bounding the modal mass of a binomial law of parameter $j/m$.

\subsection{Spatial converses and the sublinear comb exponent}\label{si:intspace}
Fix the seed and any revealed exterior as in Section~\ref{app:bellrow}. For either correct sign, one of at most $2^b$ rectangles carries at least $2^{-b}$ of that sign's correct mass. Both projections have at least the rectangle's conditional mass. The opposite-sign estimate in Eq.~\eqref{eq:bell-floor} therefore applies unchanged. For alternating owners, the proof of Eq.~\eqref{eq:alt-floor} already allows every such tree. Along with the one-way strip and vote constructions, this proves Theorems~1--3 and Corollary~\hyperlink{corollary-1}{1} for interactive budgets.

\paragraph*{A sublinear budget on the comb.} Intersect each projection with its corresponding marginal type window. This again leaves a rectangle, and the change of measure in Section~\ref{app:combflag} gives $E_{\rm int}\le E_0+2J\rho\ln2$ with the same $J$. The one-bit flag attains $E_0$ for every sublinear budget eventually permitting one bit.

\paragraph*{Small-noise power for alternating owners.} Take full coverage and the noise family of Theorem~\hyperlink{theorem-2}{2}. Fix $n=4k+1$ and let $N$ be the number of data qubits. A specified pattern of $j$ pure $X$ faults on the middle row and identities elsewhere has mass $P(X)^j P(I)^{N-j}=\Theta_n(t^j)$. Complementary row patterns of weights $2k$ and $2k+1$ have identical syndromes in both bases and opposite labels. Their smaller mass lower-bounds joint risk. Minimum-weight correction succeeds through $2k$ errors in the bit component, and the probability of more is $O_n(t^{2k+1})$ by site independence. Thus the joint power is $2k+1$.

To see what a short transcript loses, write $a_i,b_i$ for the signs of A's and B's prefix parities in Section~\ref{app:altrow}, with $b_0=1$. For the candidate with $x_0=0$ the excess of zeros over ones is $1+\sum_{i=1}^{2k}a_i(b_{i-1}+b_i)$. Set $a_{2j-1}=a_{2j}=s_j$, $b_{2j-1}=v_j$ and $b_{2j}=(-1)^j$. Successive fixed signs cancel, leaving $1+2\sum_j s_jv_j$. The two complementary row patterns therefore have weights $k+2d(s,v)$ and $k+1+2d(s,-v)$, with $d$ the Hamming distance.

By finiteness and full support, almost every seed gives a decision on all these words. Fix such a seed. Under uniform independent $s,v$ the largest transcript leaf $C\times D$ has mass at least $2^{-b}$. On $D$ keep the more frequent receiver decision. Its set $D'$ has cube mass at least $2^{-b-1}$, and $C$ has mass at least $2^{-b}$. With $r_k=\lceil\sqrt{k(b+1)\ln2/2}+\sqrt{k}\rceil$, the $r_k$-neighbourhoods of $C,D',-D'$ each have mass greater than one half by Section~\ref{si:rect}. Intersecting the first with each of the others gives words in the same decision region with $d(s,v)\le2r_k$ and words there with $d(s,-v)\le2r_k$. Their opposite-label lifts each weigh at most $k+1+4r_k$, so one is decoded incorrectly. Its mass is bounded below by a size-dependent positive constant times $t^{k+1+4r_k}$ uniformly in the seed and protocol. Averaging at fixed $n=4k+1$ and then taking $b=o(n)$ gives power at most $n/4+o(n)$.

\subsection{Odd boundary modes under feedback}\label{si:intmodes}
Use the anchors, product reference law and odd-mode operator $\mathcal K$ of Section~\ref{app:modes}. On a fixed-seed leaf let $a_\tau(v,V)\in\{-1,0,1\}$ be B's signed decision. The action kernel for the hidden sign is
\[
 F=\sum_\tau [(-1)^{U_0}1_{C_\tau}]\,[(-1)^{V_0}a_\tau 1_{D_\tau}].
\]
Each summand is an outer product, so $\operatorname{rank}F\le2^b$. Disjointness of the leaves gives $|F|\le1$ and hence $\|F\|_{\rm HS}\le1$ under the product reference law. Let $\Pi_F$ project onto the range of $F$. By the variational principle, $\|\Pi_F\mathcal K\|_{\rm HS}^2\le S_b$. Thus
\[
\begin{aligned}
 c_G-2e_G&=\langle F,\mathcal K\rangle
 =\langle F,\Pi_F\mathcal K\rangle\\
 &\le\|F\|_{\rm HS}\|\Pi_F\mathcal K\|_{\rm HS}\le\sqrt{S_b}.
\end{aligned}
\]
Average over the seed before dividing by $c\ge\alpha$ to obtain Eq.~\eqref{eq:modes}. The one-bit construction and joint high-noise bound in Appendix~\ref{app:pf} apply under the same hypotheses.

\subsection{Reflecting one time interval}\label{si:feedback}
Use the independent rows $(U_t,W_t,V_t,Z_t)$ of Section~\ref{app:strow}, with hidden parity $\bigoplus_t Z_t$ up to the disclosed offset. Section~\ref{sc:row} supplies the same experiment for the destructive instrument at $p=p_0$. The local maps there reproduce each side's record before it speaks, so applying the original tree to the two simulated records preserves the full transcript law.

\textbf{An entropy budget for a single reflected interval.} Append the ternary decision to the transcript and write \(M\) for the result. Its conditional entropy is at most \(b\ln2+\ln3\) by the leaf count and nonnegativity of divergence to uniform. Independently per coordinate realize \((U,W)\) by a common disclosed fair bit with probability \(1-2p\) and two independent fair bits otherwise. Write \(S\) for the vector of flags and the disclosed bits (a question mark otherwise). Given \(H=(G,Z^T,S^T)\) all \(2T\) row vectors \(U_t,V_t\) are independent. A decision-refined rectangle preserves independence \textbf{between the two sides} conditional on \(M,H\); it can couple times on the same side. Hence
\[
\begin{aligned}
 \sum_t[I(M;U_t|H)+I(M;V_t|H)]&\le I(M;U^T,V^T|H)\\
 &\le b\ln2+\ln3.
\end{aligned}
\]
The first inequality subtracts conditional joint entropy from the sum of independent input entropies and uses subadditivity after conditioning. Moreover each summand equals \(I(M;U_t,V_t|H)\) by the two conditional independence statements.

Set \(F_t=(G,Z_{-t},S_{-t})\). Conditional on \(F_t,Z_t\), the two other-time side vectors are independent of each other and of the current pair. Integrating a leaf indicator over them gives a kernel \(a_M(U_t)b_M(V_t)\) independent of the current sign. Write \(X=(U_t,V_t)\). Given \(F_t,Z_t\), \(M-X-S_t\) is Markov. At one site undo the known sign. Unequal bits give a question mark; equal bits are disclosed with probability \(\lambda=(1-2p)/(1-p)\). Thus this channel is \((1-\lambda)\delta_?+\lambda K_0\), with \(K_0\) deterministic (write the common bit on equality, question mark otherwise). Reveal independent mixture flags as an upper bound on information. For independent input coordinates \(X_i\) and the random retained subset \(J\),
\[
\begin{aligned}
 I(M;S_t)&\le\mathbb E_J I(M;X_J)\\
 &\le\sum_i\Pr(i\in J)I(M;X_i|X_{<i})=\lambda I(M;X).
\end{aligned}
\]
The middle inequality uses independence before conditioning and monotonicity of conditioning in the subtracted entropy. All terms here are conditional on the fixed \(F_t,Z_t\). The Markov chain and the chain rule imply
\begin{equation}
 \sum_t I(M;U_t,V_t|G,Z^T,S_{-t})\le (1-p)(b\ln2+\ln3)/p. \label{eq:interactive4}
\end{equation}

\textbf{Reflection of one sign.} At fixed \(F_t\), write \(P_i\) for the sign-\(i\) row law. For a leaf of positive probability \(q_i\), let \(q_i=\int ab\,dP_i\), \(\bar a=\int a\,d\mu,\bar b=\int b\,d\mu,\ f=a/\bar a,h=b/\bar b\). Full support gives \(\bar a,\bar b,q_{1-i}>0\). Write \(L\) for the posterior pair law with density \(ab/q_i\) and \(r,s\) for its marginal densities relative to \(\mu\). By the product inequality in Section~\ref{app:bellrow} under the opposite sign, and Jensen under \(r\,d\mu\) restricted to \(r>0\),
\[
 K\ln\int f^{1/K}d\mu\ge\mathbb E_r\ln f-KD(r\mu\|\mu).
\]
Here \(f>0\) wherever \(r>0\); the same holds for \(h,s\). Adding these inequalities and the normalizations yields
\[
 \ln q_{1-i}\ge\ln q_i+D(L\|P_i)-K[D(r\mu\|\mu)+D(s\mu\|\mu)].
\]
Indeed \(\ln(\bar a\bar b)=\ln q_i-\ln\mathbb E_i(fh)\) and \(\mathbb E_L\ln(ab)=\ln q_i+D(L\|P_i)\). Averaging over leaves gives \(D(P_i^M\|P_{1-i}^M)\le K[I_i(M;U_t)+I_i(M;V_t)]-I_i(M;X)\le(2K-1)I_i(M;X)\). This includes both orientations, with \(K=\max(2,\lceil1/(2p)\rceil)\).

Reflect \(Z_t\) in the joint law of \(G,M,Z^T,S_{-t}\), leaving \(M\) fixed. The chain rule charges \(D_p=(1-2p)\ln[(1-p)/p]\) for the prior and the preceding directional divergences averaged with the true priors. The map to correct, wrong or rejected interchanges the first two masses under reflection. Taking the least-information time in \eqref{eq:interactive4} and grouping the probabilities gives
\begin{equation}
 \begin{split}
 &c(1-2R)\ln[(1-R)/R]\\
 &\quad\le D_p+\frac{(2K-1)(1-p)}{pT}(b\ln2+\ln3).
 \end{split} \label{eq:interactive5}
\end{equation}
Use the continuous convention at equal masses and the infinite limit at zero accepted error. For \(R\le e^{-\kappa n}\) and \(c\ge\alpha>0\), the left side is at least \(\alpha(\kappa n-o(1))\). This proves \(\Omega(nT)\) at every fixed admissible \(p,\alpha,\kappa>0\).

\subsection{Critical communication rate on the Bell square}\label{si:intrate}
Let $0<p<1/2$ be the bit-flip probability and $0<\rho<1$ the communication rate. With independent bit and phase components, put $N=n-1$ and $b=\lfloor\rho n\rfloor$. The revealed row of Section~\ref{app:bellrow} is a binary symmetric channel of crossover $p$, centered on \(a\) or \(\bar a\) conditionally on A's uniform input \(a\). For either sign, correct accepted decisions are disjoint directed rectangles, at most \(2^b\) at fixed seed. Reflect the receiver word for sign one. In each \(C\times D\) let \(w(a)=P_{\rm BSC(a,p)}(D)\). While there exists an unpaired pair at distance at least \(d=\lfloor2\delta'N\rfloor\), choose a maximum-weight word among those with such a partner. The partner is itself eligible, since the chosen word is still unpaired. Match the two and remove them. The survivor family has diameter below \(d\).

Apply the cube diameter bound from Section~\ref{app:rateone} to the survivors in each rectangle. For fixed $0<\delta'<\delta=H_2^{-1}(1-\rho)$ on the increasing branch, their total uniform mass, summed over the at most $2^b$ rectangles for one orientation, is at most $2^{b+NH_2(\delta')-N+o(N)}=o(1)$. This also bounds their total correct mass because each receiver weight $w(a)$ is at most one, even when sender projections overlap.

For a selected pair \(a,a'\), the opposite center \(\bar a'\) differs from \(a\) in \(H=N-d(a,a')\le(1-2\delta')N+1\) positions. At each position the BSC likelihood ratio is at least \(p/(1-p)\). Summing the pointwise inequality over \(D\) gives wrong mass at \(a'\) at least \((p/(1-p))^H w(a)2^{-N}\) under that orientation's opposite. Since \(w(a)\ge w(a')\), at least half the paired correct weight contributes. Disjointness of pairs within each rectangle and of the directed rectangles prevents counting an error twice. Summing both orientations (opposite prior at least \(p\)), then averaging seeds, gives \(e\ge(p/2)(p/(1-p))^{(1-2\delta')N+1}(c-e-o(1))\). Thus for all \(0<\alpha\le1\)
\begin{equation}
 E_{\rm int}(p,\rho;\alpha)\le(1-2\delta)\ln[(1-p)/p], \label{eq:interactive6}
\end{equation}
by taking the size limit then \(\delta'\uparrow\delta\). Its small-noise coefficient is at most \(1-2\delta<1\). For forward messages the sharper finite-noise factor \(1-2p\) multiplies the right-hand side of Eq.~\eqref{eq:interactive6}. The full-coverage estimate \((1-2\delta)J,\ J=-\ln(2\sqrt{p(1-p)})\), is likewise proved for one-way messages.

The attaining protocol in Section~\ref{app:rateone} uses exactly $n$ bits (one acceptance bit, a sample frame and $n-2$ masked contacts). Allowing feedback preserves its selective leading coefficient. Together with Eq.~\eqref{eq:interactive6} this proves that rate one is critical, at interior coverage and with the size limit taken before the low-noise limit.

\subsection{Direction and saturation on the comb}\label{si:intcomb}
Use the joint likelihood test of Section~\ref{app:combrate}. Put $L_p=\ln[(1-p)/p]$, $\ell=2L_p$, $s=p^2/[p^2+(1-p)^2]$ and $a=1-2s$. The rungs with $U_i=1$ carry no orientation information. Those with $U_i=0$ contribute $\ell(1-2V_i)$ each, so the joint log likelihood ratio is $\ell S$ with $S=\sum_{i:U_i=0}(1-2V_i)$. Under $P^w$ and $Q^w$ its means are $2Dw$ and $-2Dw$, respectively, since $a(1-q)=1-2p$. A can thus run the joint test as soon as it can reconstruct $V$.

\textbf{A reverse index.} B sends the orientation and the combinatorial rank of its nearer-to-zero word \(V\) or \(\bar V\) if its weight is at most \(k\), or a distinct escape symbol. Encode this in \(\lceil\log_2(1+2\sum_{j=0}^k\binom wj)\rceil\) bits for \(k<w/2\). A reconstructs \(V\) on success, computes the joint likelihood and returns \(0,1,\perp\) in two bits, returning rejection on escape. Take \(k=\lfloor(p+w^{-1/3})w\rfloor\) for sufficiently large \(w\), and accept when \(|S|/w\ge1-2p-w^{-1/3}\) with the corresponding sign. Both omission probabilities tend to zero by Section~\ref{si:rect}. On acceptance the posterior error is at most \(((1-p)/p)\exp[-\ell(1-2p-w^{-1/3})w]\). The total worst-case rate tends to \(H_2(p)\) and the exponent equals \(2D\). Figure~\ref{fig:feedback_comb}b summarizes the exchange. Every fixed rate strictly above the limiting rate fits an exact floor budget eventually.

Section~\ref{app:combrate} proves $E_\to(\rho)<2D$ for every $\rho<H_2(q)$. As $p<q<1/2$, the reverse index separates the two directions throughout $H_2(p)<\rho<H_2(q)$. The minimum interactive rate for saturation remains open.

\textbf{Coverage speed.} Full joint exponent and exponentially vanishing \emph{total rejection} are incompatible, even with unlimited communication. Suppose rejection is \(O(e^{-cw})\) and the accepted error has exponent \(2D\). Under \(P^w\) the probability of failing to output zero is exponentially small, with any exponent below \(\min(c,2D)\). Choose \(T=(1-\xi)P+\xi Q\) with \(0<D(T\|P)<\min(c,2D)/2\). Then \(D(T\|Q)<2D\) by convexity of relative entropy. Under \(T^w\), output zero has probability tending to one: restrict to the typical log-density window for \(T^w/P^w\) and change measure. On the typical window for \(T^w/Q^w\) the same event forces an error under \(Q^w\) of exponent at most \(D(T\|Q)\), a contradiction. Independent protocol coins cancel in both changes of measure. With fixed positive coding slack the \textbf{index escape alone} can be exponentially rare. At every exponent strictly below \(2D\) one may also use a fixed positive likelihood tolerance and obtain exponentially small total rejection. Taking both tolerances to zero recovers the limiting endpoint.

\textbf{A finite separation from every forward encoder.} Set \(w=10^{12},\alpha=9/10\). For \(p=1/20,1/10,1/5\) respectively take \(\rho=.38,.57,.81\) and \(b=\lfloor\rho w\rfloor\). Use \(k=(p+.005)w\) and reverse threshold \(|S|/w\ge1-2p-.0002\). The elementary entropy comparisons are
\[
\begin{gathered}
 H_2(p+.005)<\rho-.005,\qquad H_2(q-.001)>\rho+.065,\\
 H_2(.005)<.05 .
\end{gathered}
\]
The two data packets and escape fit within \(b\) by the type bounds, including rounding and reply. The total rejection is at most \(e^{-2w(.005)^2}+e^{-w(.0002)^2/2}<.1\) by Section~\ref{si:rect}. With \(d=(1-p)/p\), the reverse risk is at most \(d^{1-2w(1-2p-.0002)}\).

For the finite forward bound use the equal-type pairing of Section~\ref{app:combrate} with $\gamma=.005$, type window $\eta=.00001$ and likelihood tolerance $\tau=.0001$. For a pair $u,u'$ separated by $j\ge\gamma w$, the swapped log ratio is $(\ell/2)\sum_i(1_{u_i=0}+1_{u'_i=0})(1-2V_i)$. Given $u$ under $P$, its mean is $\ell a(w-|u|-j/4)$ and each independent summand has range at most $2\ell$. On a typical type it exceeds $\ell w[1-2p-a(\gamma/4-\eta)+\tau]$ with probability at most $e^{-w\tau^2/2}$. Reflection gives the same estimate under the other sign. The atypical fraction is \(\le2e^{-2w\eta^2}\); on every typical type the unpaired fraction is at most \((w+1)^2 2^{-.015w}\). The exceptional conditional fraction is \(\le e^{-w\tau^2/2}\). Their sum is below \(.1\). Since \(a(\gamma/4-\eta)-\tau>.0008\), any forward rule of risk at most \(1/4\) has correct mass at least \(.675\), and at least \(1/2\) remains for the injective comparison, summed over both orientations and averaged over coins. Consequently forward risk is at least \(\tfrac12 d^{-1-2w(1-2p-.0008)}\), also trivially so at risk above \(1/4\). This exceeds the certified reverse risk since \(d^{.0012w-2}>2\). Coverage may be thinned independently to exactly \(9/10\). The strict inequality follows by comparing rational powers at this block length.

Fig.~\ref{fig:comb}b compares the reverse protocol with a specified family of forward encoders at $w=200$. Its horizontal coordinate is $x=(b/w)/H_2(q)$, with both directions included in $b$. The finite exponent is $-\ln R/w$ in nats per rung. On index escape the reverse protocol lets the receiver decide from $V$. At $p=0.10$, both protocols rank their observable posterior costs and thin the last tie to the same coverage. At $90\%$, the first improvement over the finite forward family occurs at \ev{reverseBits} total bits ($x=\ev{revRate}$). At this budget the forward and reverse risks are $\ev{fwdRisk}$ and $\ev{revRisk}$, with exponents \ev{fwdExp} and \ev{revExp}, respectively. At 117 bits the reverse exponent is \ev{revNear}, compared with \ev{combJointFinite} for the joint decoder at the same length. At full coverage the forward encoder has the lower risk at 112 bits. None of the 137 integer budgets with $x<1$ exceeds the asymptotic one-way ceiling at $90\%$ coverage.

\section{Additional comparisons, statistical methods and reproducibility}\label{app:data}

\subsection{Which extra information reduces error?}\label{sc:hardware}

\paragraph*{Rotated memory at higher noise.} In a separate 50,000-block rotated-memory simulation in Stim~\cite{stim} decoded with PyMatching~\cite{matching} at $d=T=11$ and $p=0.005$, the contact packet used \ev{circBits} versus \ev{circRaw} bits. Strip and global matching gave full-coverage risks of $\ev{circF}\%$ and $\ev{circG}\%$. Among the 45,000 blocks each retained, strip matching made 377 errors ($\ev{circFs}\%$) and global matching made two ($\ev{circGs}\%$) (Fig.~\ref{fig:circ}). At $d=3$ two isolated faults with opposite labels yield the same hard packet and receiver record, each with a unique local optimum. At $d=5$ the decoder recovered all \ev{catalog} isolated-fault labels in the tested catalogue.

\figdata{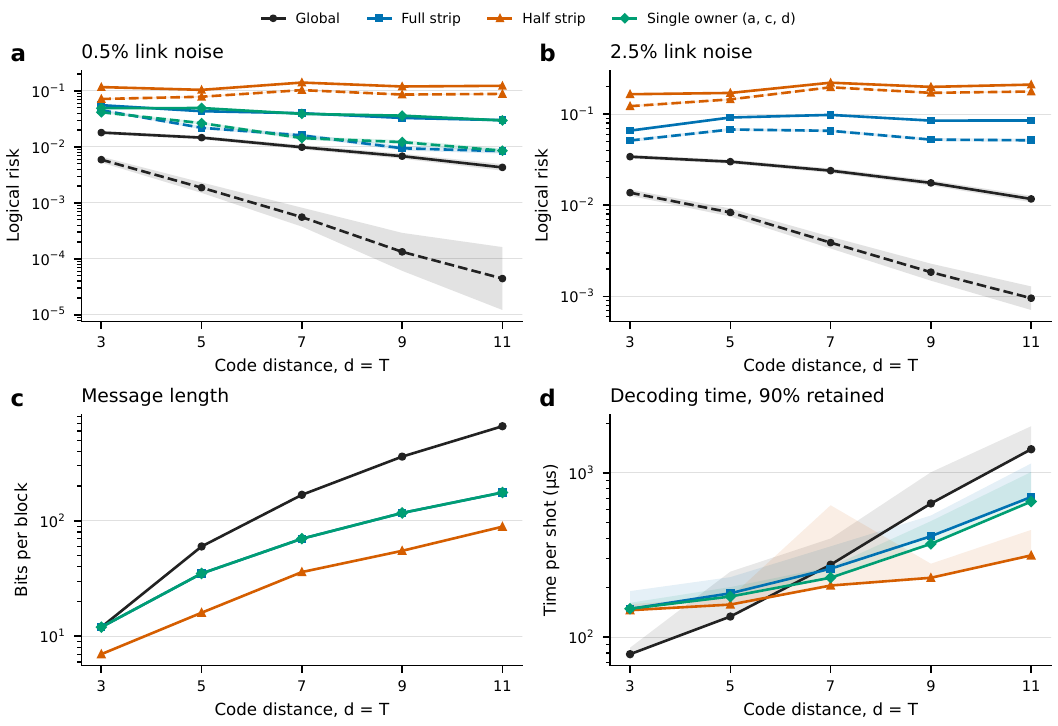}{fig:circ}{\textbf{Global matching and strip decoding on a rotated memory with noisy links.} \textbf{a,b}, At $0.5\%$ bulk noise we increase link noise from $0.5\%$ to $2.5\%$ at fixed message lengths. We tested single ownership only at the lower rate. Solid and dashed lines show full and $90\%$ coverage on the same blocks. Bands are pointwise 95\% Wilson intervals, descriptive after selection. \textbf{c}, The full strip and single owner use identical message lengths at every distance, so their curves coincide. \textbf{d}, Serial decoding time at $90\%$ coverage excludes transport. Shading extends from the median to the 95th percentile. Both \textbf{c} and \textbf{d} use $0.5\%$ link noise.}

\paragraph*{Message content on four devices.} We imposed virtual cuts on the records of three superconducting devices and one neutral-atom device. The modules decode different parts of an actual measured syndrome, with independent synthetic Bell masks on shared checks and single ownership on IBM. Every method sees the same physical shots within an acquisition, although it may retain different shots at the specified coverage. Table~\ref{tab:hardware} defines failure on each device. These comparisons test what a message conveys under a virtual partition. They do not measure physical transmission or the asymptotic costs of the Clifford memory.

\figdata{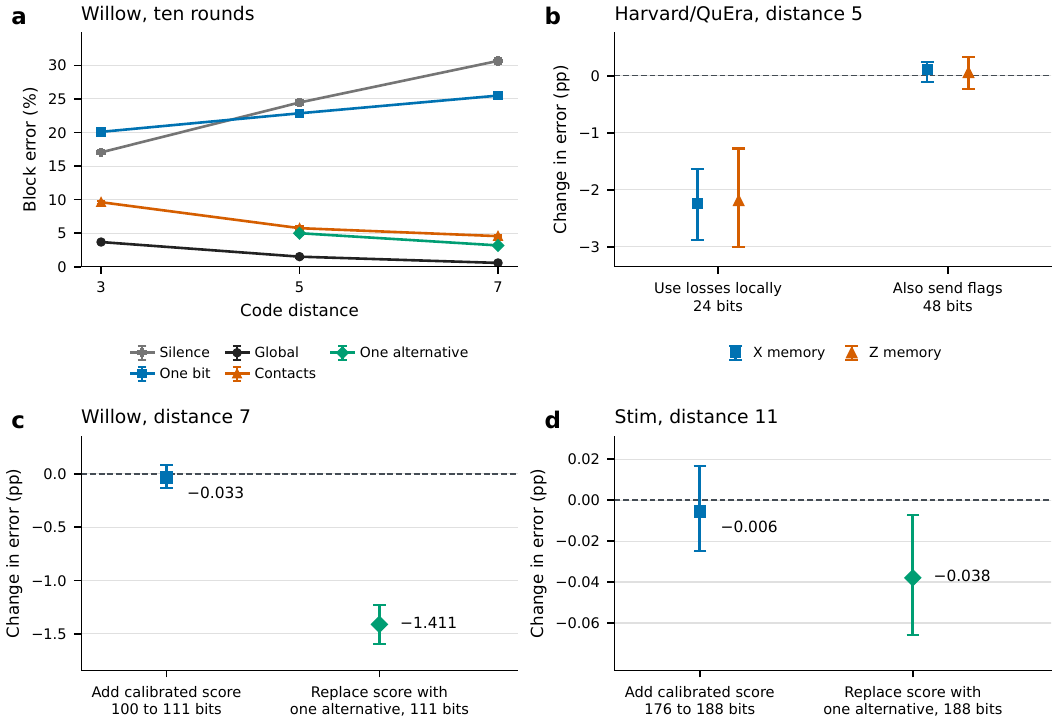}{fig:hw}{\textbf{Which extra information reduces error?} Each decoder retains $90\%$ of records. \textbf{a}, Willow $Z$ memory at ten rounds. At distance seven, adding one alternative closes $35\%$ of the gap between contacts and global matching. \textbf{b}, Harvard/QuEra at distance five. Using loss flags locally reduces error by about 2.2 percentage points in both bases. The intervals for sending another 24 flags include zero. \textbf{c,d}, A confidence score changes which records B retains. An alternative correction can also change its decision. At equal bit cost the alternative reduces retained error relative to the calibrated score by 1.41 percentage points on Willow and 0.038 in Stim. Each step compares successive rules on held-out data. Negative values indicate improvement. Bars show pointwise 95\% intervals in \textbf{a} and paired 95\% block-bootstrap intervals in \textbf{b--d}. Fig.~\ref{fig:soft} compares further choices of message and decoder.}

For the message-content comparison, \ev{willow} Willow records~\cite{willow,willowdata} let us change the message while holding the hardware, prior and receiver geometry fixed. In the distance-seven $Z$ memory after ten rounds, hard contacts discard the cost of an alternative correction. Sending one alternative adds \ev{wSevenExtra} bits (Fig.~\ref{fig:hard_sparse}b) for a \ev{indexBits}-bit contact index and a \ev{penaltyBits}-bit cost. The resulting \ev{wSevenBits}-bit message, against \ev{wSevenRaw} bits for Global, reduced full-coverage error from $\ev{wSevenHardF}\%$ to $\ev{wSevenSoftF}\%$ (\ev{wSevenGainF} percentage points). At $90\%$ coverage (Fig.~\ref{fig:hw}a), error fell from $\ev{wSevenHardS}\%$ to $\ev{wSevenSoftS}\%$, a gain of \ev{wSevenGainS} points (paired $95\%$ interval $[\ev{wSevenCIS}]$). The sparse alternative closes $34.6\%$ of the observed gap to Global and captures $\ev{gainShare}\%$ of the observed gain of the \ev{fullBits}-bit two-candidate message. At distance five, \ev{wFiveXBits} versus \ev{wFiveXRaw} bits ($\ev{wFiveXComp}\times$ compression) reduced retained error from $\ev{wFiveXHardS}\%$ to $\ev{wFiveXSoftS}\%$ in $X$ and from $\ev{wFiveZHardS}\%$ to $\ev{wFiveZSoftS}\%$ in $Z$.

In the original confidence control, a single quantized corner margin gave $\ev{confWill}\%$ retained risk on the distance-seven Willow record, with a paired difference interval spanning zero. It increased risk in the simulated memories. In the independent 200,000-block Stim control at $d=T=11$, $p=0.005$, the sparse packet used \ev{sFiveBits} versus \ev{sFiveRaw} bits ($\ev{sFiveComp}\times$ compression) and reduced retained risk from $\ev{sFiveHardS}\%$ to $\ev{sFiveSoftS}\%$, a paired gain of \ev{sFiveGainS} percentage points $[\ev{sFiveCIS}]$. Global retained risks were $\ev{sFiveGlobalS}\%$ in this control and $\ev{wSevenGlobalS}\%$ on Willow. In the Stim control the alternative closed $4.0\%$ of the gap to Global (Table~\ref{tab:softstim}).

Could confidence alone account for the gain? We fitted a score on the first $40\%$ of blocks in file order and compared messages on the remaining $60\%$. At 111 bits on Willow and 188 in Stim, replacing the calibrated score with one alternative reduced retained risk by 1.411 and 0.038 percentage points, respectively (Fig.~\ref{fig:hw}c,d). Among shots retained by both rules, changed decisions accounted for 168 of 381 net errors avoided on Willow and three of 41 in Stim. Changes in which shots were retained account for the rest (Appendix~\ref{app:data}).

The Harvard/QuEra records identify lost atoms at readout~\cite{bluvstein,bluvsteindata}. At distance five and $90\%$ coverage, using the loss flags locally on both sides reduced risk from $9.57\%$ to $7.33\%$ in $X$ and from $11.50\%$ to $9.31\%$ in $Z$, with the same 24-bit budget. Appending 24 loss flags to the same contacts and frame gave $7.44\%$ and $9.37\%$, respectively. Both paired intervals for this incremental change include zero (Fig.~\ref{fig:hw}b and Table~\ref{tab:atoms}). For the 48-bit packet, the ratios of equivalent per-round errors at distances three and five were $\ev{atomXLambda}$ $[\ev{atomXLambdaCI}]$ and $\ev{atomZLambda}$ $[\ev{atomZLambdaCI}]$. These ratios show finite-size suppression in both bases.

Kunlun measures a logical word, so a block fails if any component is wrong. After the original leakage filter, the bivariate bicycle data~\cite{kunlun} contain \ev{kun} shots on $[[18,4,4]]$ and $[[18,6,3]]$ codes. The long-range checks of the $[[18,6,3]]$ code extend beyond a planar neighbourhood. In its $Z$ experiment at $90\%$ retention, the seam-only packet missed information carried by interior checks. Adding two interior bits nearly halved the word error, from $\ev{kBefore}\%$ to $\ev{kAfter}\%$ (Fig.~\ref{fig:ibm}a,b).

IBM supplied \ev{chains} chain outcomes from \ev{ibm} physical shots~\cite{stein,ibmdata}. At $90\%$ coverage a one-bit vote, a one-bit agreement flag and silence gave pooled risks of $\ev{ivS}\%$, $\ev{ifS}\%$ and $\ev{izS}\%$, respectively. Of the two one-bit messages, only the vote improved on silence. The full record used \ev{iComp} times as many bits as the vote and gave $\ev{igS}\%$ risk (Fig.~\ref{fig:ibm}c,d).

\begin{table*}[!tp]\centering\small\setlength{\tabcolsep}{3pt}\caption{Samples for the message-content comparison. Figures~\ref{fig:timing} and~\ref{fig:readout} examine additional Willow durations. Willow, Kunlun and IBM use superconducting qubits. Harvard/QuEra uses neutral atoms. Several IBM chains can share a physical shot.}\label{tab:hardware}
\begin{tabular}{lrl}
\toprule
Platform & Physical shots & Unit of logical error\\ \midrule
Willow & \ev{willow} & Surface-code block\\
Kunlun & \ev{kun} & Logical word\\
IBM \texttt{ibm\_fez} & \ev{ibm} & Repetition chain\\
Harvard/QuEra & \ev{atoms} & Neutral-atom surface-code block\\ \midrule
Total & \ev{physical} & \\
\bottomrule
\end{tabular}\end{table*}

\subsection{Sampling and uncertainty}

\paragraph*{Paired comparisons.} The baseline comparisons use \ev{totalSim} distinct simulated blocks. These include \ev{shotsA} for the planar memory, \ev{shotsB} for flagged erasures and two circuit families. The rotated Stim memory contributed \ev{shotsD} blocks across five distances, two schedules, six local noise rates and three link multipliers (50,000 per setting). Table~\ref{tab:cirt} reports one of these 180 settings. The two independent controls in Table~\ref{tab:softstim} added 200,000 blocks each. Within a setting, decoders see the same blocks and may retain different subsets at equal coverage. In Tables~\ref{tab:plan} and~\ref{tab:cirt}, Full strip denotes boundary matching across the entire width and Global denotes matching with the full syndrome. The joint optimum minimizes risk over all decisions based on both records at that coverage. We report the separate \hyperref[sc:windowtest]{window tests} below. The repetition comb uses exact integer probabilities.

The unrotated circuit of Theorem~9 contributed \ev{certShots} blocks for the full strip comparison (Fig.~\ref{fig:cert}a,b), 1,650,000 for duration, 1,600,000 for local width, \ev{sweepBlocks} for intermediate durations and \ev{lateBlocks} for the two longest durations. The 5,000 blocks comparing scalar and vectorized implementations are separate from the risk sample. From $n=T=3$ to $11$, error at $W=L=n$ fell from $1.1695\%$ to $\ev{certDepRisk}\%$ with depolarizing links and from $1.4860\%$ to $\ev{certXiRisk}\%$ with control-$X$ faults (Table~\ref{tab:cert}).

The separate window studies in Sections~\ref{sc:pairedwindow}--\ref{sc:checkwindow} have their own samples. Replaying a block for timing adds no independent statistical observations.

\paragraph*{Risk intervals.} Full-coverage error bars in Figs.~\ref{fig:area}, \ref{fig:tikz_spacetime}c, \ref{fig:cert}a and~\ref{fig:circ} are pointwise binomial Wilson intervals. A fixed retention quota couples the accepted shots through their ranking, so Wilson intervals for that subset are descriptive. For erasures we apply Eq.~\eqref{eq:erasure-risk} to the Wilson limits on the frequency of crossings among all blocks. When the upper limit lies within the rejection allowance, both risk limits are zero.

\paragraph*{Width and duration in Figs.~\ref{fig:tikz_spacetime}c and~\ref{fig:cert}d--h.} We varied $n$ over $5,7,9,11,15,21,31$ and used the distinct durations in $\{1,3,\lceil\ln n\rceil,n\}$ at each distance. Four independent studies used the schedule of Theorem~9 with $0.10\%$ noise on each local channel, $1\%$ depolarizing Bell faults and full coverage. We implemented a fair hidden input by translating the final word by the central logical row according to the input bit and adjusting the frame label. Paired decoders shared the underlying records. Each module formed its detector contributions locally and supplied only the columns requested by the decoder. Message lengths include the frame bit and exclude byte padding.

The first study fixed the number of bits and varied local access. We compared equal width ($W=L$) and full local matching ($W=n$ for $L<n$) on 50,000 blocks per condition, with $L=2,\ldots,\min(n,9)$ and $L=n$. At $L=3$ wider matching lowered observed error in all 25 conditions. With nine bits ($T=L=3$, Fig.~\ref{fig:tikz_spacetime}c), each module using full local matching read 40 values at distance 5 and 1,808 at distance 31 (Section~\ref{sc:count}). Equal-width error rose from $1.710\%$ to $3.798\%$. At distance 31, equal width gave 1,899 errors and full local matching 433 ($0.866\%$) on the same 50,000 blocks. The simultaneous interval for the latter, $[0.697,1.061]\%$, crossed $1\%$.

In an independent repeat at distance 31 on 400,000 blocks, full local matching corrected 12,092 of the 14,859 equal-width errors and introduced 321, leaving 3,088. Observed error fell from $\ev{repFront}\%$ to $\ev{repFull}\%$, with interval $[0.713,0.834]\%$ for the latter.

The second study varied the local width (Fig.~\ref{fig:cert}d). At $(n,T)=(31,3)$ we used 400,000 blocks independent of both samples above. The two endpoint risks at $L=3$ were $3.716\%$ and $0.778\%$ for $W=3$ and $31$, respectively. Other settings used 50,000 blocks each. For each $L=2,\ldots,\min(n,9)$ we tested $W=L,\ldots,\min(n,9)$ and the distinct additional choices $W_0,W_+,n$ from Section~\ref{sc:tradeoff} (Tables~\ref{tab:widthgrid} and~\ref{tab:widthdetail}). At $L=3$, $W_+=n$ at distance five. With nine bits at distance 31 over three rounds, the simultaneous risk interval lies above $1\%$ for four columns and below it for five. Only two settings showed significantly higher risk for $W_+$ than for $W=n$, both at $L=2$, with $(n,T)=(21,21)$ and $(31,3)$.

\paragraph*{Intermediate durations.} The third study held $n=31$ fixed and used 100,000 independent blocks at each of $T=6,8,12,16,24$. Each block was shared across the 27 distinct settings given by $L=2,\ldots,9$ and $W\in\{L,W_0,W_+,n\}$, and a full-syndrome reference. Figure~\ref{fig:cert}h and Fig.~\ref{fig:duration} combine these samples with the second study at $T=1,3,4,31$ and the independent test at $T=96,128$. Timings come from the second study.

\paragraph*{Simultaneous inference.} In each of the first three studies we assigned a family-wise error budget of $0.005$ to two-sided exact McNemar tests on discordant pairs and $0.005$ to two-sided Clopper--Pearson risk intervals. We divided each budget equally over its family by Bonferroni. The first study included 165 distinct paired tests at $L<n$ and 398 risk intervals (380 in the sweep and 18 in the independent repeat). The second included 1,281 paired tests against the two endpoints and 924 intervals (899 width settings plus 25 global references). The intermediate durations form a separate family of 150 paired tests and 140 intervals, counting the five global references. Each reference uses full-syndrome matching with detector-model log-odds weights. Identical decoders count once per setting. The independent repeat in the first study contributes intervals only.

For each rule we report the smallest tested packet whose upper risk limit meets the target. A saving requires the lower limit for every equal-width packet of the same or shorter length to exceed the target. Testing all intervening widths allows risk to vary nonmonotonically. At $1\%$ this criterion identifies savings for $W=n$ in 12 conditions of the first study and for $W_+$ in 12 conditions of the second. At $0.1\%$ the second study resolves a saving only for $(31,3)$, with 25 bits for equal width and between 17 and 21 for $W_+$. The minimum over all protocols at these sizes remains open.

\paragraph*{Risk at a given budget.} Fig.~\ref{fig:cert}e compares equal width ($W=L$) with a wider local strip under the fixed rule $W_+=L+5$ at $n=T=31$. Both use the same 50,000 blocks at all eight report widths $L=2,\ldots,9$. Error fell at each step on both curves. At $L=6$ (161 bits), the simultaneous risk interval lies above $1\%$ with six local columns and below it with eleven (Table~\ref{tab:widthdetail}). All 16 counts are positive. This finite sweep does not locate the crossover to distance-limited suppression in Section~\ref{sc:signs}. We plot $-\ln\widehat R$ with limits $[-\ln r_+,-\ln r_-]$ for observed risk $\widehat R$ and interval $[r_-,r_+]$. Global matching had zero failures, with simultaneous upper risk limit below $0.0257\%$.

\paragraph*{Budget at a given risk.} Fig.~\ref{fig:cert}f compares $W=L$ and $W>L$ at each duration. Bars are relative to equal width within each pair. In each class we minimize bits, then reads, among tested widths with simultaneous upper risk limits at most $1\%$. At $n=31$ and three rounds, the two choices $(W,L)=(5,5)$ and $(5,3)$ use the same interior columns. The shorter report saves eight transmitted bits and eight seam readings per module. At 31 rounds, changing from $(7,7)$ to $(8,6)$ adds a local column. At the same 161 bits, the fixed rule in panel~\textbf{e} uses $(11,6)$ and 4,960 reads per module. The choice $(8,6)$ in panel~\textbf{f} uses 3,520 (Table~\ref{tab:widthdetail}). The upper limit for $(7,6)$ is $1.094\%$, above target despite observed error below $1\%$.

\paragraph*{Two predictions for longer storage.} At $n=31$ and $W=L+5$, the shortest qualifying packets used 29, 37, 53, 69, 126 and 161 bits at $T=6,8,12,16,24,31$. At six and 24 rounds a shorter packet (22 and 101 bits, respectively) remained unresolved. Comparison with equal width establishes savings at 12, 16 and 24 rounds. Both rules in Fig.~\ref{fig:duration}c predict the increase from five columns at 16 rounds to six at 24. Rounding $4.25T$ up to the smallest available packet $b_T(L)=(L-1)(T+1)+1$ at least that large gives all six qualifying budgets. So does choosing $L=3+\lceil\log_4 T\rceil$. At 96 rounds the two rules predict 486 bits ($L=6$) and 583 bits ($L=7$). At 128 rounds they predict 646 and 775 bits at the same respective widths.

\paragraph*{Independent test at 96 and 128 rounds.} The fourth study fixed these predictions before sampling four batches of 50,000 independent blocks per duration at $n=31$. Each block was decoded at every $L=2,\ldots,9$ with $W_+=L+5$ and by the weighted full-syndrome reference. We allocated a separate family-wise budget of $0.01$ by Bonferroni, dividing $0.006$ among the four risk intervals for $L=6,7$, $0.003$ among the other 14 intervals including the two references and $0.001$ between the two paired tests of $L=6$ against $L=7$. All intervals are two-sided Clopper--Pearson and both tests are two-sided exact McNemar.

At 96 rounds the first qualifying width was seven (\ev{lateABits} bits). At 128 rounds it was eight (\ev{lateBBits} bits). In each case every smaller tested width had a lower risk limit above $1\%$ (Fig.~\ref{fig:cert}g and Table~\ref{tab:widthdetail}). Only the logarithmic width rule succeeded at 96 rounds. Neither rule reached the target at 128 rounds. Increasing $L$ from six to seven corrected \ev{lateAFixed} failures and introduced \ev{lateAAdded} at 96 rounds, versus \ev{lateBFixed} and \ev{lateBAdded} at 128 rounds (both adjusted $P<10^{-300}$). The global reference had zero failures at each duration, with upper limits below $0.0046\%$.

\paragraph*{Cost per round.} Figure~\ref{fig:cert}h plots the shortest qualifying budget $b$ at each sampled duration and the shortest unresolved alternative when one exists. Over the five sampled durations from 16 to 128 rounds, $b/T$ for the qualifying packets starts at $69/16$ and ends at $904/128$. Dividing by $\ln(T+1)$ gives 1.52, 1.63, 1.50, 1.33 and 1.45. The open symbols at 24 rounds correspond to 101 bits. The exclusion below uses only resolved minima.

\paragraph*{What the finite grid excludes.} Suppose an affine budget $g(T)$, rounded up as above, reproduced the minimum tested $W_+$ packet at every resolved duration. Both early minima have $L=5$, so $g(8)>b_8(4)=28$ and $g(16)\le b_{16}(5)=69$. The slope is strictly below $41/8$. Thus $g(96)<479$ and $g(128)<643$, both below the respective $L=6$ packets of 486 and 646 bits. All tested widths through six fail at both durations. This implication uses the third study's 140 intervals and ten intervals from the fourth study. Their combined error probability is bounded by $0.005+2(0.006/4)+8(0.003/14)=17/1750<0.01$. The exclusion concerns exact agreement on this packet grid. Finite data at fixed distance cannot identify an asymptotic order or the optimum over protocols.

\figdata{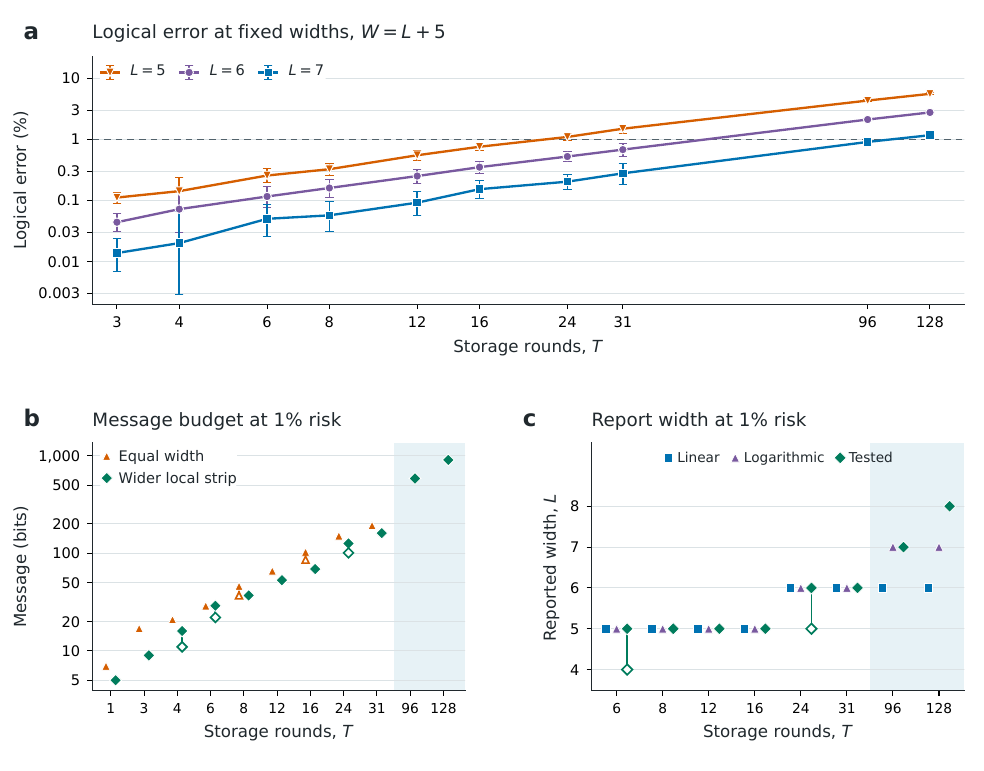}{fig:duration}{\textbf{The shortest qualifying report widens as storage time increases at distance 31.}
We retain all blocks at $0.10\%$ local noise and $1\%$ depolarization on Bell links. Equal width uses $W=L$. The wider local strip follows $W_+=L+5$.
\textbf{a}, Risk at $L=5,6,7$ on logarithmic axes with simultaneous Clopper--Pearson intervals within each study. The dashed line marks $1\%$.
\textbf{b}, Filled symbols mark the shortest tested packets with upper risk limit at most $1\%$. Open symbols mark the shortest unresolved alternatives.
\textbf{c}, For the wider local strip, the linear rule rounds $4.25T$ bits up to an available packet. The logarithmic rule sets $L=3+\lceil\log_4T\rceil$. Filled and open diamonds show the corresponding qualifying and unresolved widths from \textbf{b}. Both rules match the six qualifying widths from 6 to 31 rounds. Only the logarithmic rule predicts seven columns at 96 rounds. Neither predicts eight at 128. In \textbf{b,c}, durations are equally spaced and shading marks the independent test, which used only $W_+$ and a global reference (Appendix~\ref{app:data}).}

\paragraph*{Decoding time.} For Table~\ref{tab:widthdetail}, we decoded the halves serially, packed and unpacked the message and solved the seam problem. After three warm-up batches we timed 20 batches of 128 fresh shared blocks, randomizing method order within each batch. We report the median and 95th percentile of batch means. These single-host times exclude sampling, graph setup, detector formation and transport.

\paragraph*{Experimental records.} For the message-content comparison we split \ev{physical} shots in software. We use synthetic Bell masks on shared checks and single ownership on IBM. A failure is a wrong surface-code sign on Willow or Harvard/QuEra, any wrong logical component on Kunlun, and a wrong chain sign on IBM (Tables~\ref{tab:hardware} and~\ref{tab:atoms}).

\paragraph*{Alternative contacts.} The Willow packets (Fig.~\ref{fig:hw}a) use the same acquisitions, the decoder fixed in simulation and the published prior. Tables~\ref{tab:softwill} and~\ref{tab:softstim} use the labels of Fig.~\ref{fig:will}. \emph{Contacts} sends the preferred contacts and frame bit. The 1-bit, 2-bit and 4-bit scores add quantized confidence. \emph{One alternative} adds a contact index and cost, and \emph{Full alternative} sends the entire second vector. Brackets give the central $95\%$ of block-bootstrap replicates for risk at full ($R_{100}$) and $90\%$ coverage ($R_{90}$). We form gain intervals from paired differences within replicates. At $90\%$ coverage, one alternative gained \ev{wSevenGainS} percentage points on Willow ($95\%$ interval $[\ev{wSevenCIS}]$), closing $(2{,}048-1{,}426)/(2{,}048-252)$ of the gap to global matching (45,000 retained). The independent $0.5\%$ Stim control closed $(1{,}570-1{,}508)/(1{,}570-18)$ of the gap (180,000 retained).

\paragraph*{Confidence or a second correction at equal cost (Fig.~\ref{fig:hw}c,d).}\label{sc:equalbits}
We reanalysed the existing Willow $d=7$ ten-round $Z$ acquisition and the independent rotated Stim control at $d=T=11$ and $0.5\%$ noise. Both use synthetic Bell masks. The first $40\%$ of successive 1,000-shot blocks in file order trained the score, leaving 30 of 50 Willow blocks and 120 of 200 Stim blocks for evaluation. The comparisons above used all records. Here we compare messages only on the withheld blocks.

The common packet contains contacts and the frame bit. For the alternative, seven index bits on Willow or eight on Stim plus a four-bit penalty convey one possible change. For confidence, all 11 or 12 extra bits quantize A's margin uniformly over $[0,16]$ nats with midpoint reconstruction. Logistic regression predicts errors of the original decision from both margins. We clip B's margin at 32 nats. For each margin $x$ we use the basis $1,x/4,\exp(-x/2)$ and all products across sides, with unit quadratic regularization except on the intercept. The trained model is available to B. Only the per-shot message is charged.

Each rule retains its best $90\%$ with common label-independent tie priorities. We resample training and test blocks separately in 2,000 paired replicates, refitting the score and resetting the test quota each time. The following entries count errors in the evaluation sample. The score and the alternative each cost 111 bits on Willow and 188 in Stim, including the common packet.
\begin{center}\footnotesize\setlength{\tabcolsep}{2.35pt}
\begin{tabular}{@{}lrrrrrr@{}}
\toprule
&\multicolumn{3}{c}{Willow}&\multicolumn{3}{c}{Stim}\\
\cmidrule(lr){2-4}\cmidrule(lr){5-7}
Rule & Bits & \shortstack[r]{All\\30,000} & \shortstack[r]{Kept\\27,000} & Bits & \shortstack[r]{All\\120,000} & \shortstack[r]{Kept\\108,000}\\
\midrule
Contacts & 100 & 2,336 & 1,241 & 176 & 3,634 & 952\\
Calibrated score & 111 & 2,336 & 1,232 & 188 & 3,634 & 946\\
One alternative & 111 & 1,890 & 851 & 188 & 3,594 & 905\\
\bottomrule
\end{tabular}
\end{center}
The original four-bit score changed the ranking without changing any predictions. On Willow it admitted 546 errors and removed 372 relative to contacts. On Stim the counts were 1,086 and 207. Recalibrating those four bits reduced retained errors from 1,415 to 1,232 and from 1,831 to 947, respectively. Using all 11 or 12 extra bits the reductions relative to contacts were 0.033 and 0.006 percentage points, with paired $95\%$ intervals $[-0.085,0.133]$ and $[-0.017,0.025]$.

Replacing the calibrated score with the alternative at the same budget reduced retained risk from $4.563\%$ to $3.152\%$ on Willow and from $0.876\%$ to $0.838\%$ in Stim. Fig.~\ref{fig:hw}c,d plots changes in error (new minus previous). Expressed as reductions in percentage points, the gains were $1.411$ $[1.230,1.593]$ and $0.038$ $[0.007,0.066]$ (paired $95\%$). The two $97.5\%$ intervals, $[1.204,1.622]$ and $[0.004,0.072]$, also exclude zero after allowing for both comparisons.

On the 25,978 Willow shots retained in common, the alternative corrected 205 errors and introduced 37. The 1,022 substitutions removed 326 errors and admitted 113, so the net gain was $168+213=381$. In Stim, 106,705 common shots gave $6-3=3$ and 1,295 substitutions gave $148-110=38$. The substitution term includes decisions on incoming shots. With all shots retained, the net gains were $690-244=446$ on Willow and $279-239=40$ in Stim. The two records differ in noise, code distance and acquisition conditions, so these counts isolate which decisions changed without attributing the difference to a particular physical source.

\paragraph*{Local and transmitted loss information.} At distance five on Harvard/QuEra (Fig.~\ref{fig:hw}b), using losses locally at 24 bits reduced errors from 777 to 595 in $X$ and from 604 to 489 in $Z$. Sending another 24 bits gave 604 and 492 errors, respectively. Each rule retained 8,119 shots in $X$ and 5,251 in $Z$. Figure~\ref{fig:hw}b plots changes in risk (new minus previous). Table~\ref{tab:atoms} gives the local benefit as a positive reduction. Both paired intervals for the effect of sending flags include zero.

\paragraph*{Logical words on Kunlun.} We applied the published leakage filter before reconstructing check differences and logical labels. The labels $k4Z1$, $k4X1$, $k4Z2$, $k6Z1$ and $k6X1$ specify logical qubit count, basis and cycle count. In that order, the differences in belief-propagation failures (reconstructed minus published) are \ev{kunDiff}.

\paragraph*{Paired acquisition blocks.} For hardware intervals we resample acquisition blocks jointly across methods and rerank each method using label-independent tie priorities. On Willow, blocks follow the published row order. IBM chains from the same physical shot stay together. In the shortest IBM acquisition each preparation fills one circular block, so its counts are fixed across replicates. The pooled interval is therefore conditional on that acquisition. With the acquisition excluded, the one-bit vote still has lower observed chain risk than the one-bit agreement flag at both coverages.

\clearpage
\onecolumngrid
\makeatletter
\newenvironment{wideitem}{\par\medskip\noindent\begin{minipage}{\linewidth}\def\@captype{table}\centering\small\setlength{\tabcolsep}{3pt}}{\end{minipage}\par\medskip}
\makeatother

\subsection{Reconstruction, accuracy and delivery at distance 31}\label{sc:bench31}

% begin integration measurements
\subsubsection{How much does processing save after lossless compression?}\label{sc:lossless}

For the direct strip in Section~\ref{sc:samedecision}, B can reproduce A's matching from 2,880 interior detectors and 192 seam shares. We compared three lossless codes for these inputs with sending the result of matching. All used the same $n=T=31$ records, $W=L=7$, local noise $0.10\%$, depolarizing links at $1\%$ and full coverage. From each of the four 100,000-block series in Table~\ref{tab:pairedwindow}, we used the first 3,072 blocks to fit the code, the next 3,072 for exploration and the remaining 93,856 for confirmation.

\paragraph*{Encoding one block.}
The interior had a mean of 50.10 defects, while $50.002\%$ of A's seam shares were one. All three codes send the 192 shares literally. For $k$ defects with increasing zero-based indices $i_1,\ldots,i_k$, the first two codes send a 12-bit count, then either $k$ 12-bit positions or the rank $\sum_{j=1}^k\binom{i_j}{j}$ in $\lceil\log_2\binom{2880}{k}\rceil$ bits. The arithmetic code visits sites in lexicographic $(x,y,t)$ order. The context records the boundary class on each axis and the states of six preceding neighbours. Each is absent or zero, active with no earlier active neighbour, or active with one or more. A shared table of $27\cdot3^6$ 16-bit probabilities fixes the model. The receiver reconstructs the context from the decoded prefix. Lengths include termination.

\begin{center}\small
\begin{tabular}{@{}lrrrrr@{}}
\toprule
Payload in bits & Mean & Median & 95th & 99th & Range\\\midrule
Uncompressed inputs & 3,072 & 3,072 & 3,072 & 3,072 & 3,072\\
Coordinates & 805.21 & 804 & 1,008 & 1,092 & 372--1,380\\
Combinatorial rank & 563.53 & 564 & 659 & 696 & 329--817\\
Context arithmetic & 485.75 & 484 & 568 & 606 & 304--724\\
Contacts and frame & 193 & 193 & 193 & 193 & 193\\\bottomrule
\end{tabular}
\end{center}
For each of the 375,424 confirmation blocks, all three decoders recovered the inputs, the contact message and the same final decision. Processing at A saved $60.27\%$ of the mean payload relative to the shortest code tested. Sending the probability table once would add 0.84 bits per block. With a 32-bit sequence number and byte padding, mean lengths were 521.25 and 232 bits for the arithmetic and contact messages, a $55.49\%$ saving. Agreement tests the preservation of the decision, including its errors.

\paragraph*{A lower bound for exact reconstruction.}
Suppose A encodes just these inputs in one prefix message and B must recover them without error. Even at a fixed record of B, the $96\cdot31$ independent ancilla readout flips and 96 independent final data pivots give all $2^{3072}$ records of A positive probability. On each of 16 rows the first six horizontal edges give a triangular matrix with unit diagonal, and differencing the planes is invertible. Thus all records need distinct codewords for almost every input-independent common seed. The worst case costs at least 3,072 bits.

For the interior $D$, conditioning on the other faults leaves $90\cdot31$ ancilla flips and 90 final pivots with an injective image. The seam shares $S$ also carry $6\cdot31$ independent uniform Bell masks even given $D$, preserved by differencing up to the last ancilla plane. Kraft's inequality and binary entropy in bits give
\[
 \mathbb E[\ell]\ge H(D,S)\ge 186+2880\,h_2(0.001)>218.85\ \text{bits}.
\]
This bound allows nonlinear joint encoding of $D,S$. The observed factor of 2.52 compares particular encoders. A decision alone need not identify the inputs.

\subsubsection{Accuracy and delivery of the fixed message}\label{sc:fixedtest}

We now keep the 193-bit budget and change the decision rule. The matrix of Section~\ref{sc:fixedpacket} uses 15,072 detector values or shares per module. We measured frame errors and delivery times with destructive readout. Section~\ref{sc:keepqubit} treats the quantum output analytically.

\paragraph*{Finding a minimum locally.}
Let $d_{ij}$ be the interior distance between defects and $e_i$ the distance to an allowed free exit. Split the defects into groups with credits $p_i$ satisfying $p_i+p_j\le2d_{ij}$ across groups. Within a group allow a pair at price $2d_{ij}$ or a single at $\min(2e_i,p_i)$. The credit option is artificial. Cutting every pair between groups and paying its credits gives a lower bound on twice the physical minimum. If each group attains its bound with physical exits alone, the combined solution is optimal. Any cancellation that saved length would contradict the bound. Otherwise we merge groups or solve the full matching problem. The exact fallback served 60 of the 288,000 half records.

For groups of at most 14 defects, dynamic programming minimizes, in order, doubled cost, number of artificial exits, physical length less $\sum_{\{i,j\}}|x_i-x_j|$ over pairs, and the exit mask. The third criterion favours horizontal separation among physical minima. The reference rule omits that criterion. The representatives for free edges remain fixed. In the optimized implementation, a covering by unit pairs attains the lower bound of one doubled unit per defect with empty exit mask. An odd group cannot attain that bound physically and can skip the initial test with unit credits.

\paragraph*{Reconsidering a tie in B.}
When the two terminal parities tie in unweighted length, B may reconsider complete groups within columns 10--21 at depth at most four. Removing $m$ defects of total cost $c$ gives a budget $2c-m$. Each new pair at distance $d$ consumes $2d-2$ and each physical exit consumes $2d-1$. Only complete replacements with zero balance qualify. Their lengths sum to $c$, and cancellation would contradict local minimality. B accepts a replacement only if a completed closure improves the weighted cost. We search up to 63 defects, initial budget zero to six, 256 nodes and eight complete leaves. If the fast closure exceeds 48 defects or 1,024 expansions, we solve the initial closure exactly or discard an unfinished alternative. Every retained solution therefore satisfies Section~\ref{sc:fixedpacket}.

\paragraph*{Paired errors.}
Of the 72,000 development blocks, 12,000 also served in the window replay (Section~\ref{sc:linkbench}). The geometric tie rule corrected both reference errors in development. We fixed the rule before drawing 72,000 fresh confirmation blocks in 24 independent groups, excluding 72 warm-up blocks per group. On confirmation, local contributions differed on 2,992 blocks but both rules made identical decisions. Each missed the same two frames ($0.00278\%$) and weighted global matching missed none. The development gain did not recur. These counts leave the relative accuracy of the local and global decoders unresolved.

We allocated a family error probability of 0.01 equally to the two local risks, two directions of disagreement and an exact McNemar test. The two-sided $99.8\%$ Clopper--Pearson intervals were $[0.0000631,0.01559]\%$ for each risk and $[0,0.009594]\%$ for each directed probability. With no discordant decisions, the test gives $p=1$ by convention.

\paragraph*{Availability of the classical decision.}
Both implementations used the geometric tie rule. Each replayed the 144,000 blocks six times in 72 series of 12,000, releasing planes at $1\,\mu\mathrm{s}$ intervals and final readouts every $31\,\mu\mathrm{s}$. Two CPU processes per module computed duplicate results. A sent one 232-bit frame through a first-in, first-out emulated $1\,\mathrm{Gbit/s}$ link ($0.232\,\mu\mathrm{s}$). B could use the first completed decision for each block. Delay begins at final readout and includes accumulated queues. A series required at least 11,880 timely decisions, a 99th percentile and last-100 median at most $31\,\mu\mathrm{s}$, and mean service time below $31\,\mu\mathrm{s}$ per process.

\begin{center}\small
\begin{tabular}{@{}lrr@{}}
\toprule
Measure across 864,000 deliveries & Initial & Optimized\\\midrule
Series meeting all criteria & 71/72 & 72/72\\
Timely decisions & 861,057 & 861,043\\
Correct and timely decisions & 861,050 & 861,036\\
Median and 99th percentile ($\mu\mathrm{s}$) & 4.9 and 12.0 & 4.8 and 12.1\\
Worst series 99th percentile ($\mu\mathrm{s}$) & 92.968 & 20.001\\
Maximum ($\mu\mathrm{s}$) & 1,783.0 & 972.3\\\bottomrule
\end{tabular}
\end{center}
The optimized run used the shortcuts above and skipped elapsed waits on complete blocks. It met the per-series criterion with 2,957 late decisions overall. Requiring release in block order on the same traces would leave 69 of 72 series meeting the criteria, with a worst 99th percentile of $67.682\,\mu\mathrm{s}$. Replays add timing observations only. The window experiment in Section~\ref{sc:linkbench} uses a different message and execution schedule. The analytical risk bound covers completed decisions independently of delivery time.
% end integration measurements
\subsection{What changes when A fixes the earlier contacts?}\label{sc:windowtest}
Fixing earlier contacts leaves fewer bits that depend on readout. Whether the decision arrives sooner also depends on when the checks become available. We separate the cost in frame error from the time to deliver a decision, then ask what can be learned without a scoring label. The windows use a different rule from the constructions in Sections~\ref{sc:late} and~\ref{sc:clock}.

\subsubsection{Widening the local strip at fixed communication}\label{sc:pairedwindow}
In the unrotated circuit of Section~\ref{sc:geom} we fixed $n=T=31$, a fair hidden input, $0.10\%$ local noise, $1\%$ depolarization on both link types and full coverage. Each module matches over $W$ columns, using only the first $L-1$ seam shares per plane. In the single message of Section~\ref{sc:count}, A can revise every contact after readout. In the one-plane window, A first matches the 31 ancilla planes with the readout plane left open. It fixes the edges touching these 31 planes, carries their frame contribution forward and adds their residual endpoints modulo two to the readout plane. A then matches only that plane. B uses its full time record in both cases.

The prefix contains $31(L-1)$ contacts. The last $L-1$ contacts and one frame bit depend on readout. Each module inspects $32[15(W-1)+L-1]$ values. At $L=7$, the lengths stay fixed at 186 prefix bits and seven closing bits as $W$ varies. The projection in Fig.~\ref{fig:contracted} uses 15,104 queries per module and may defer all 193 bits. Its error certificate applies only to that decoder.

\begin{wideitem}
\caption{Widening the local strip with one open plane. All rows use the same 400,000 simulated blocks. Bits give total and readout-dependent payload. Queries are per module. Window and single give frame error counts. Changes count decisions that differ between them. Brackets give simultaneous 99\% intervals for window risk in percent. Bold marks the comparison at 193 bits.}\label{tab:pairedwindow}
\begin{tabular*}{\linewidth}{@{\extracolsep{\fill}}rrrrrrrr@{}}
\toprule
$W$ & $L$ & Bits & Queries & Window & Risk (\%) & Single & Changes\\
\midrule
6 & 6 & 161/6 & 2,560 & 8,871 & 2.21775 [2.1357--2.3019] & 8,529 & 398\\
7 & 6 & 161/6 & 3,040 & 3,781 & 0.94525 [0.8917--1.0010] & 3,608 & 189\\
8 & 6 & 161/6 & 3,520 & 3,036 & 0.75900 [0.7110--0.8091] & 2,920 & 130\\
9 & 6 & 161/6 & 4,000 & 2,902 & 0.72550 [0.6786--0.7745] & 2,818 & 94\\
\addlinespace[3pt]
7 & 7 & 193/7 & 3,072 & 3,282 & \textbf{0.82050} [0.7706--0.8725] & 3,107 & 189\\
8 & 7 & 193/7 & 3,552 & 1,534 & 0.38350 [0.3496--0.4196] & 1,427 & 113\\
9 & 7 & 193/7 & 4,032 & 1,259 & \textbf{0.31475} [0.2841--0.3476] & 1,185 & 78\\
\addlinespace[3pt]
8 & 8 & 225/8 & 3,584 & 1,668 & 0.41700 [0.3816--0.4546] & 1,573 & 103\\
9 & 8 & 225/8 & 4,064 & 766 & 0.19150 [0.1678--0.2174] & 707 & 63\\
\bottomrule
\end{tabular*}
\end{wideitem}

\paragraph{What the extra queries buy.}
At 193 bits, increasing $W$ from seven to nine corrected 2,170 errors and introduced 147. With 960 more queries per module, observed risk fell by $61.6\%$. At $W=9$ the window changed 78 decisions relative to the single message at the same widths, introducing 76 errors and correcting two. These comparisons separate the gain from processing more columns from the cost of fixing the earlier contacts.

\paragraph{Paired design.}
We used four new groups of 100,000 blocks and one final analysis. We divided the family error probability of $0.01$ equally among 27 two-sided Clopper--Pearson intervals for nine window risks, nine single-message risks and nine disagreement probabilities. The upper risk limit at $(9,7)$ divided by the lower limit at $(7,7)$ was $0.451$, below the prespecified ratio of $1/2$. This comparison allows dependence within pairs. The upper limits at $(8,6)$, $(9,7)$ and $(9,8)$ met the respective targets of $1\%$, $0.4\%$ and $0.3\%$. At $(7,6)$ the interval crossed $1\%$. The 50,000 blocks in Table~\ref{tab:widthdetail} form a separate sample.

\subsubsection{When does a smaller message lead to an earlier decision?}\label{sc:linkbench}
At $(W,L)=(9,7)$, the last plane has 120 interior detectors and six seam shares. Fixed edges can leave residual endpoints at 98 positions. With \emph{Contacts}, A adds those parities to the plane and matches it. With \emph{Adjusted plane}, A sends its earlier frame bit with the prefix and B matches the adjusted plane. With \emph{Raw plane and state}, A sends the frame bit and 98 parities with the prefix, followed by the raw plane. B performs both steps. Identical tie rules reproduce the same 193 bits. The single message reopens the whole block.

\begin{wideitem}
\caption{Communication and time from readout to decision on two CPU cores. Prefix and closing count payload bits. Transmitted bits include padding and a four-byte counter per packet. At 10~Mbit/s, Link gives serialization time and Median the range over four runs without an inherited queue. The lower panel gives ranges over six streams per method at 1~Gbit/s, with one block every $31\,\mu\mathrm{s}$. On time counts decisions within that period, pooled over the six replays.}\label{tab:linkbench}
\begin{tabular*}{\linewidth}{@{\extracolsep{\fill}}lrrrrr@{}}
\toprule
\textbf{10 Mbit/s} & Prefix & Closing & Transmitted & Link ($\mu$s) & Median ($\mu$s)\\
\midrule
Contacts & 186 & 7 & 264 & 26.4 & 49.7--53.6\\
Adjusted plane & 187 & 126 & 384 & 38.4 & 63.2--68.0\\
Raw plane and state & 285 & 126 & 480 & 48.0 & 72.2--76.2\\
Single message & 0 & 193 & 232 & 23.2 & 46.8--48.3\\
\bottomrule
\end{tabular*}
\par\smallskip
\begin{tabular*}{\linewidth}{@{\extracolsep{\fill}}lrrrr@{}}
\toprule
\textbf{1 Gbit/s} & Median ($\mu$s) & 99th percentile (ms) & On time (/72,000) & Recovery\\
\midrule
Contacts & 26.0--34.6 & 0.643--6.174 & 41,974 & 6/6\\
Adjusted plane & 26.9--433.2 & 0.569--8.043 & 36,566 & 5/6\\
Raw plane and state & 28.3--87.8 & 0.725--13.873 & 38,018 & 6/6\\
Single message & 26.1--29.9 & 0.479--11.197 & 44,441 & 6/6\\
\bottomrule
\end{tabular*}
\end{wideitem}

\begin{wideexplanation}
\resizebox{.95\linewidth}{!}{%
\begin{tikzpicture}[x=1cm,y=1cm,>=Stealth,font=\sffamily\small,ink/.style={teal!65!black},arr/.style={->,line width=.75pt,teal!65!black},head/.style={font=\sffamily\bfseries\small,anchor=west}]
\node[head] at (0,3.48) {a\quad Which information does each packet need?};
\fill[blue!7] (0,1.93) rectangle (7.6,2.84);
\fill[orange!9] (7.82,1.93) rectangle (10.8,2.84);
\draw[teal!65!black] (0,1.93) rectangle (7.6,2.84);
\draw[orange!65!black] (7.82,1.93) rectangle (10.8,2.84);
\node at (3.8,2.39) {31 rounds $\times$ 6 contacts $=186$ bits};
\node at (9.31,2.39) {Readout, 7 bits};
\draw[arr] (3.8,1.85)--(3.8,1.24);
\draw[arr] (9.31,1.85)--(9.31,1.24);
\node[align=center] at (3.8,.79) {24 payload bytes + 4 header bytes};
\node[align=center] at (9.31,.79) {1 + 4 bytes};
\node[draw=teal!65!black,fill=teal!12,align=center,rounded corners=2pt,minimum width=3.78cm,minimum height=1.24cm] at (13.83,1.82) {33 bytes on link\\264 bits};
\draw[arr] (10.9,2.39)--(11.8,2.39);
\draw[gray!65] (0,.18)--(15.9,.18);
\node[head] at (0,-.35) {b\quad When does the last check become available?};
\draw[->,thick] (.3,-1.85)--(15.87,-1.85);
\fill[blue!7] (.40,-1.79) rectangle (5.31,-1.08);
\node at (2.87,-1.44) {Earlier checks};
\draw[very thick,teal!65!black] (5.31,-2.18)--(5.31,-.83);
\node[anchor=north] at (5.31,-2.16) {Last check and readout};
\draw[thick,teal!65!black,fill=teal!22] (5.42,-1.79) rectangle (10.34,-1.08);
\draw[thick,orange!65!black,fill=orange!9] (10.34,-1.79) rectangle (12.28,-1.08);
\node at (7.88,-1.44) {Prefix};
\node at (11.31,-1.44) {Closing};
\draw[->,thick,purple!65!black] (12.44,-1.44)--(13.10,-1.44);
\node[anchor=west] at (13.12,-1.44) {B decides};
\node[anchor=north] at (11.95,-2.16) {Both packets sent after readout};
\end{tikzpicture}}
\caption{\textbf{Seven readout-dependent bits can leave a longer queue.} The closing packet carries six contacts and one frame bit. The earlier contacts depend on the final check, which was released at readout in the replay. Packet widths and the time axis are schematic. The link sends whole bytes for each payload.}\label{fig:schedule}
\end{wideexplanation}

\paragraph{Release schedule.}
Two processes on separate Intel Core i5-14400F cores exchanged packets through shared memory with a first-in, first-out link emulator. Checks arrived every microsecond, the last together with readout. The prefix needed that check, so both packets left A after readout. We timed detector formation, matching, packing, link delay, queuing and B's decision. This excludes physical acquisition and transport between devices.

\paragraph{Paired replays.}
We used blocks 3,072--6,143 (zero-based) from each group in Table~\ref{tab:pairedwindow}. After 72 warm-up blocks per group, we replayed 12,000 records with both core assignments. A lookup table reproduced the matcher on all 7,261 final patterns with at most two interior defects, including ties. It served 9,833 records. The rest used matching. On all three window routes B reconstructed the same 193-bit report and decision. The single message also agreed on these 12,000 decisions, whereas 78 changed in the full sample.

\paragraph{At 10 Mbit/s.}
Each period allows 310 bits. Of the three window formats, only Contacts fits. Without an inherited queue it saved $9.6$--$18.3\,\mu\mathrm{s}$ in median delay over Adjusted plane. All four pointwise 95\% intervals excluded zero (4,000 paired bootstrap replicates resampling 100 groups of 120 adjacent records). The single message was $2.0$--$6.8\,\mu\mathrm{s}$ faster than Contacts. In continuous operation every decision missed the deadline.

\paragraph{At 1 Gbit/s.}
Recovery required lossless delivery, mean service below $31\,\mu\mathrm{s}$ at each core and the link, and at least one of the last 1,200 decisions before the next release. Contacts recovered in all six streams, yet only $58.3\%$ of decisions arrived on time ($44.3$--$71.6\%$ across runs). Without an inherited queue the median difference between Adjusted plane and Contacts ranged from $-1.5$ to $+2.2\,\mu\mathrm{s}$.

\subsubsection{Checking the frame error without the stored bit}\label{sc:checkwindow}
The simulated errors in Table~\ref{tab:pairedwindow} use the hidden bit as a scoring label. Can we check the seven- and nine-column windows without that label? Two decisions on one block can agree even when both fail. We therefore choose a reference whose error depends on a disjoint set of circuit faults and show that it is better than chance.

\begin{wideexplanation}
\resizebox{.95\linewidth}{!}{%
\begin{tikzpicture}[x=1cm,y=1cm,>=Stealth,font=\sffamily\small,ink/.style={teal!65!black},arr/.style={->,line width=.75pt,teal!65!black},head/.style={font=\sffamily\bfseries\small,anchor=west}]
\node[head] at (0,3.52) {a\quad Two estimates of the same stored bit};
\foreach \i in {0,...,30}{\draw[gray!65,very thin] (.15+.26*\i,1.04) rectangle ++(.26,1.47);}
\fill[blue!12] (.15,1.04) rectangle (2.49,2.51);
\fill[orange!14] (2.75,1.04) rectangle (8.21,2.51);
\draw[blue!60!black,thick] (.15,1.04) rectangle (2.49,2.51);
\draw[orange!70!black,thick] (2.75,1.04) rectangle (8.21,2.51);
\draw[dashed,blue!60!black] (1.97,1.04)--(1.97,2.51);
\node[fill=blue!12] at (1.31,1.78) {Window};
\node at (5.48,1.78) {Reference strip};
\draw[very thick,teal!65!black] (.15,.93)--(.15,2.62) (2.75,.93)--(2.75,2.62);
\node at (.15,2.95) {$P_0$};
\node at (2.75,2.95) {$P_{10}$};
\node at (1.26,.54) {$W=7$ or $9$};
\node at (5.48,.54) {$21$ columns};
\draw[gray!65] (8.68,.19)--(8.68,3.8);
\node[head] at (8.95,3.52) {b\quad Compare after alignment};
\node[draw=blue!65!black,fill=blue!7,minimum width=2.54cm,minimum height=.75cm] at (10.52,2.57) {$F_W\oplus P_0$};
\node[draw=orange!65!black,fill=orange!9,minimum width=2.54cm,minimum height=.75cm] at (10.52,1.10) {$G\oplus P_{10}$};
\draw[arr] (11.82,2.57)-|(12.76,2.16);
\draw[arr] (11.82,1.10)-|(12.76,1.51);
\node[draw=teal!65!black,circle,inner sep=3pt] at (12.76,1.835) {$\oplus$};
\draw[arr] (13.08,1.835)--(13.74,1.835);
\node[draw=purple!65!black,fill=purple!6,minimum width=2.05cm,minimum height=.78cm] at (14.80,1.835) {$E_W\oplus E_G$};
\node at (12.54,.32) {The hidden bit cancels.};
\end{tikzpicture}}
\caption{\textbf{A comparison that does not need the true label.} The two decoders use different measured parities. Computing the XOR of their estimates requires only the combined alignment $P_0\xor P_{10}$. Spatial separation suggests a choice of strips. Propagation through the circuit below establishes the required independence.}\label{fig:calibration}
\end{wideexplanation}

\paragraph{Aligning the two strips.}
Let $\ell$ be the stored bit and $P_i$ the parity of the final measurements of $H_{i,y}$ over all rows $y$. The window on $[0,W]$ estimates the frame relative to $P_0$ by $F_W$, for $W=7,9$. On $[10,31]$ we use the single-message strip decoder of Section~\ref{sc:count}, of width 21, to estimate the frame relative to $P_{10}$ by $G$. Write their error indicators as $E_W=F_W\xor P_0\xor\ell$ and $E_G=G\xor P_{10}\xor\ell$. We observe
\[
 D_W=F_W\xor G\xor P_0\xor P_{10}=E_W\xor E_G .
\]
Summing all star detectors in columns 1 to 10 over time cancels ancilla measurements and interior data in pairs, leaving $P_0\xor P_{10}$. A sends its share of this parity in one bit. The reference costs $20\times32+1=641$ bits and 10,240 queries per module, besides the alignment parity. Checking one window thus costs $193+641+1=835$ bits per calibration block, or 1,028 for both together. Only 193 bits are sent per window in ordinary use.

\paragraph{Transferring a disagreement limit.}
Put $r_W=\Pr(E_W=1)$, $q=\Pr(E_G=1)$ and $d_W=\Pr(D_W=1)$. Independence gives $d_W=q+(1-2q)r_W$. If $q<1/2$ and $d_W\le u<1/2$, then $r_W<1/2$ and $d_W-r_W=q(1-2r_W)\ge0$. Thus $r_W\le u$. We establish independence and the sign of $1-2q$ separately.

\paragraph{Disjoint physical faults.}
Each split measurement enters the final decision only through the sum of its shares. With fixed tie rules, each error depends on the strip detectors and $P_i\xor\ell$. Both vanish on the ideal circuit for either input. A Pauli fault adds a fixed binary pattern to them, independent of the input.

To bound each support, mark all interior detectors of its strip, including unreported ports, and its readout parity. Propagate backwards through the Clifford circuit, replacing XOR by union. A $Z$ measurement marks the $X$ component, reset clears the marks and Hadamard exchanges them. At a CNOT, join the target's $X$ marks into the control and the control's $Z$ marks into the target. Combine the marks on all qubits at each fault location before propagating through the gate. Of 468,877 locations, the seven- and nine-column supports contain 87,594 and 114,560. Neither intersects the 275,426 locations of the reference. Independent faults across locations therefore make $E_G$ independent of the pair $(E_7,E_9)$.

\paragraph{Why the reference is better than chance.}
Translate the cut to $x=0$. By the parity identity above the left exit now measures the change of $P_{10}$. The possible exit offsets $(\Delta y,\Delta t)$ are $(0,0),(1,0),(0,-1)$, with at most one free representative in the correction. In units of $1/15{,}000$ the marked exit weights sum to at most $45+8+8=61$ off the seam and $60+8+8+80=156$ on it. The physical bounds are 53 and 148. Each crossing has one left exit. For paths visiting a port, multiply the physical left starts in Section~\ref{sc:finite} by $\gamma=61/53$, leaving free starts and continuations unchanged. For crossings without ports this factor only enlarges the bound. For width 21 with $T=31$ in the time filters, $(R_0,H,m_0,M)=(8,6,2,12)$, $s=1.22$ and $v=2.10$, the 79,920 integer inequalities give a coefficient below $0.076740$ including this factor. With 32 time anchors and 31 rows,
\[
 q\le32\bigl[0.076740\,s^{-21}+\gamma\cdot86\cdot31\,(sv)^{-21}\bigr]<0.038 .
\]

\paragraph{Independent calibration.}
In 200,000 fresh simulated blocks the nine- and seven-column windows disagreed with the reference 578 and 1,520 times, below the respective prespecified cutoffs of 727 and 1,885. Two one-sided 99.5\% Clopper--Pearson limits give $r_9\le0.3214\%$ and $r_7\le0.8115\%$ with at least 99\% simultaneous confidence. These limits apply to the underlying risks for independent, identically distributed blocks under this noise model. The observed fractions in Table~\ref{tab:pairedwindow} come from a separate sample.

\subsubsection{Which contacts affect the decision on Willow?}\label{sc:willowwindow}
We split distance-seven Willow records in software with independent synthetic Bell masks~\cite{willowdata}. Both comparisons use single-message full-strip decoding at full coverage as the reference.

We applied the same rule to each published graph without consulting logical outcomes. In B, a disconnected component with a free boundary and no logically labelled edge adds the same minimum cost to both logical parities. We omitted its contacts. In A, a minimum correction excludes the costlier of two edges with identical local syndrome and unequal positive costs. Otherwise toggling both would lower the cost at fixed syndrome. Among the remaining contacts we omitted only unmasked parities of excluded edges, which vanish. For a fixed correction in A, B's cost difference is unchanged. Decisions agree even on ties if both implementations use the same tie rule on retained data.

To see the cancellation, label the retained and omitted contacts $u$ and $v$. For fixed local data, let $j$ denote the logical choice at B. A disconnected component of the stated kind gives a term $H(v)$ in the minimized cost $F_j(u)+H(v)$. The sign of $F_1(u)-F_0(u)$ and any tie are unchanged. A masked share cannot be inferred from the absence of a correction edge. All such required shares are retained.

On the tested graphs this leaves three contacts per plane and a frame bit. In $X$ one additional unmasked contact at $t=1$ survives. Thus the packet contains $3(T+1)+1$ bits in $Z$ and one more in $X$. We checked the reduced and original decisions shot by shot for both bases at all 13 durations from 13 to 250 rounds. No decision changed (Fig.~\ref{fig:willowchoices}). These counts refer to the specified graphs and decoder.

\begin{wideexplanation}
\resizebox{.95\linewidth}{!}{%
\begin{tikzpicture}[x=1cm,y=1cm,>=Stealth,font=\sffamily\small,ink/.style={teal!65!black},arr/.style={->,line width=.75pt,teal!65!black},head/.style={font=\sffamily\bfseries\small,anchor=west}]
\node[head] at (.02,4.34) {a\quad Which contacts can A omit?};
\node[head] at (8.27,4.34) {b\quad Which contacts can A fix early?};
\draw[gray!65] (8,.08)--(8,4.62);
\foreach \ofs in {.22,8.44}{
\fill[blue!7] (\ofs,3.05) rectangle ++(7.22,.75);
\draw[blue!65!black] (\ofs,3.05) rectangle ++(7.22,.75);
\node at (\ofs+3.61,3.425) {Full strip at 250 rounds \quad 2,500 bits};
\draw[arr] (\ofs+3.61,3)--++(0,-.55);}
\foreach \y/\basis/\bits in {1.93/Z/754,1.04/X/755}{
\fill[teal!22] (.22,\y-.32) rectangle ++(2.18,.64);
\draw[teal!65!black] (.22,\y-.32) rectangle ++(2.18,.64);
\draw[dashed,gray!65] (2.43,\y-.32) rectangle ++(5.01,.64);
\node at (1.31,\y) {$\basis$: \bits};
\node[gray!80!black] at (4.94,\y) {Omitted};}
\foreach \y/\basis/\bits/\pre in {1.93/Z/34/2466,1.04/X/37/2463}{
\fill[teal!22] (8.44,\y-.32) rectangle ++(5.05,.64);
\draw[teal!65!black] (8.44,\y-.32) rectangle ++(5.05,.64);
\fill[orange!9] (13.49,\y-.32) rectangle ++(2.17,.64);
\draw[orange!65!black] (13.49,\y-.32) rectangle ++(2.17,.64);
\node at (10.96,\y) {$\basis$ early: $\pgfmathprintnumber[1000 sep={,}]{\pre}$};
\node at (14.57,\y) {Late: \bits};}
\node at (3.83,.22) {0 changes across 13 durations};
\node at (12.05,.22) {647 changes across 13 durations};
\end{tikzpicture}}
\caption{\textbf{Two separate changes to the Willow decoder.} Both start from the same full-strip packet. Selection removes contacts while retaining the single-message decision. The four-plane window keeps the total length fixed and sends part of the packet earlier. Lengths refer to 250 rounds, while the counts below them pool 1,300,000 shots across both bases and all 13 durations. Segments are schematic.}\label{fig:willowchoices}
\end{wideexplanation}

\paragraph{A separate test of early commitment.}
In the window experiment A keeps the original packet length. Because the two decoders share physical measurements, the independence argument of Section~\ref{sc:checkwindow} does not apply.

\twocolumngrid

Parallel windows divide decoding along time~\cite{window,skoric}. Fig.~\ref{fig:timing} concerns communication across a spatial cut. Section~\ref{sc:late} updates a provisional correction. Here A fixes early corrections and we measure how often that changes the decoded bit.

A fixes each correction edge in the ancilla solution touching a plane before the last $h$ planes, counting readout. It sends earlier contacts and carries the fixed edges' frame contribution and residual endpoints forward. After readout A rematches the last $h$ planes. We compare with the single-message full strip on every record. Disagreement bounds the absolute change in logical error for any common labels.
\figdata{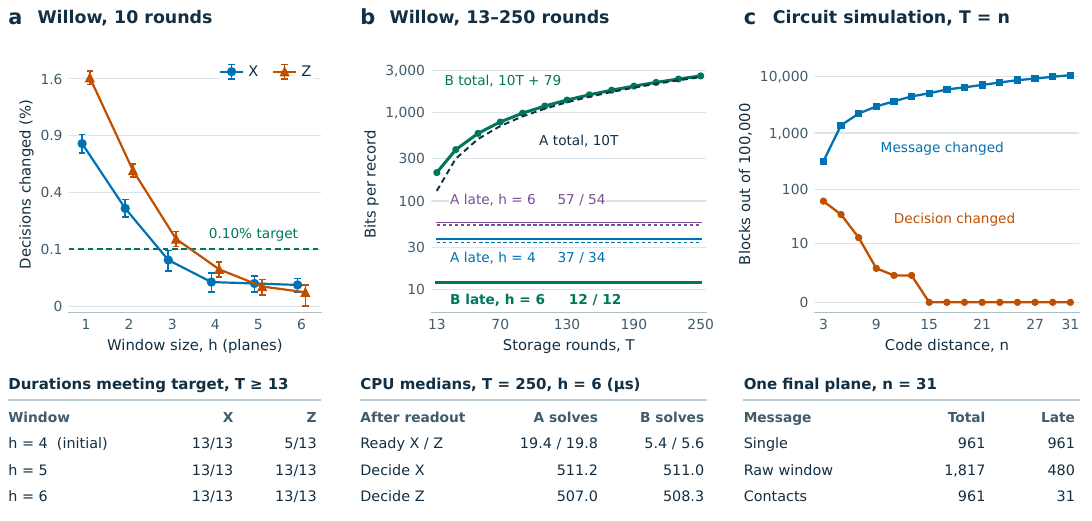}{fig:readout}{\textbf{Window length and the choice of which module decodes the final planes.}
\textbf{a}, Disagreement with single-message decoding on distance-seven Willow records split in software. The axis uses a square-root scale. Bars show pointwise 95\% paired block-bootstrap intervals at ten rounds. The table counts longer durations with simultaneous upper limit at most $0.10\%$.
\textbf{b}, Bits sent from A to B. Labels A and B identify who decodes the window. Pairs give $X/Z$. For six planes, moving the final matching to B reduces late bits but increases total bits. The table gives CPU time from readout to packet readiness or to B's decision, excluding transport.
\textbf{c}, In circuit simulation a one-plane window can change the message without changing the decision. Counts compare the window with a single message on 100,000 blocks per distance. Panel \textbf{b} uses a log scale and \textbf{c} plots $\log_{10}(1+\mathrm{count})$ with ticks in counts.}

\paragraph*{Choosing a window on Willow.}
We split one device's records in software using synthetic Bell masks~\cite{willowdata}. At ten rounds the single-message full strip made 3,882 errors on 50,000 $Z$ shots ($\ev{wSevenHardF}\%$), versus $\ev{wSevenGlobalF}\%$ for global matching at full coverage (Table~\ref{tab:softwill}). Before examining longer records, we simulated 100,000 blocks per basis from the published ten-round detector error models with their optimized priors. We selected the smallest $h=1,\ldots,4$ with upper disagreement limits at most $0.10\%$ in both bases. Two-sided Clopper--Pearson intervals at 99\% simultaneous coverage (Bonferroni, eight comparisons) selected $h=4$.

At $h=4$, the late packet contains 37 bits in $X$ and 34 in $Z$. The total is $10T$ bits (2,500 at 250 rounds, Fig.~\ref{fig:timing}a). We used 50,000 shots per basis at each of 13 durations. Pooling both bases at 13 rounds gave 33 disagreements, with 10,411 errors for the single message and 10,416 for the window. At 250 rounds the counts were 47, 49,612 and 49,617. All 13 $X$ series and five $Z$ series met the criterion. Eight were inconclusive (Fig.~\ref{fig:timing}c,d).

Exploratory windows $h=5,6$ on the same records deferred ten more bits per extra plane. Both met the criterion in all 26 series. Across 1,300,000 shots the three windows changed 647, 226 and 111 decisions, respectively. At 250 rounds the six-plane window changed two $X$ and seven $Z$ decisions.

We resampled 50 blocks of 1,000 adjacent shots in file order (200,000 paired replicates). Two-sided percentile intervals assume approximately independent blocks, with nominal 99\% joint coverage by Bonferroni over 26 preselected or 52 exploratory comparisons. At 130 rounds in $Z$ the four-plane upper limit was exactly $0.100\%$. Computing the bootstrap distribution by convolution gave $0.102\%$, moving this case from qualifying to inconclusive in that sensitivity analysis. Both exploratory windows also met the criterion with blocks of 500 or 2,000 shots.

\paragraph*{Does disagreement grow with storage time?}
We regressed the disagreement percentage on rounds separately for each basis and $h=4,5,6$, giving equal weight to each duration. These fits are exploratory. For each replicate we drew 50 blocks of 1,000 shots with replacement within each series, using the same draws for all three windows, and refitted the slopes. The intervals below use 200,000 replicates and a Bonferroni correction across six slopes (nominal joint coverage 99\%). They measure variation within the observed acquisitions.

At $h=4$, estimated slopes in percentage points per 100 rounds were $+0.0011$ in $X$ $[-0.0067,0.0088]$ and $+0.0031$ in $Z$ $[-0.0106,0.0165]$. Scaling the unrounded estimates and limits by $(250-13)/100$ gives fitted changes of $+0.0027$ $[-0.0159,0.0209]$ and $+0.0074$ $[-0.0251,0.0391]$ percentage points, respectively. The largest slope was $+0.0047$ $[-0.0030,0.0127]$ in $Z$ at $h=5$. All six slope intervals included zero, also with blocks of 500 or 2,000 shots.

\paragraph*{Which module decodes the last six planes?}
For the exploratory six-plane window, a fixed edge extends by at most one plane. We can therefore fold its residual endpoint into the first open plane. A can send the five adjusted ancilla planes and its frame contribution early, leaving nine local detector bits and three seam shares after readout. With identical weights and tie rules, B reconstructs the same window problem.

Moving the final matching to B preserved all 1,300,000 decisions of the six-plane window, including its 111 disagreements with single-message decoding. The late packet fell from 57 bits in $X$ or 54 in $Z$ to 12 in either basis. The total rose from $10T$ to $10T+79$ bits (Fig.~\ref{fig:readout}b). This saving relies on the small raw final plane at distance seven. In the unrotated circuit below its size grows quadratically with distance.

We timed both placements on 2,000 paired shots per basis and duration (40 per block) on one logical CPU of an Intel Core i5-14400F. We interleaved runs after warm-up and excluded early preparation. At 250 rounds the median time to prepare the last packet fell by more than a factor of three. Median time to the decision changed by less than $2\,\mu{\rm s}$ in either basis. These measurements exclude transport between devices.

\onecolumngrid
\paragraph*{A one-plane window in circuit simulation.}
We simulated 100,000 blocks at each odd distance $n=T$ from 3 to 31. The local error rate was $0.10\%$ and both Bell links were depolarizing at $1\%$. At $n=31$ (Fig.~\ref{fig:timing}b) the single message and the window each cost 961 bits overall. The window left 31 bits for readout. Sending the raw final plane for B to perform the same matching took 480 late bits. The window changed 10,575 packets in this sample, yet all decoded bits agreed. All 116 disagreements across 1,500,000 blocks occurred at distances 3 to 13 (Fig.~\ref{fig:readout}c). The raw control supplies the state of the cut in advance. Section~\ref{sc:late} explains why the asymptotic construction itself would require 2,033 late bits at this distance without overflow.

At distances 7 and 15 we also tested eight durations from 10 to 250 rounds with 100,000 blocks per setting. At $0.10\%$ local noise one plane met the disagreement criterion at every duration. At $0.30\%$ the smallest windows that met it throughout had four and three planes, respectively. We used two-sided Clopper--Pearson intervals with 99\% simultaneous coverage by Bonferroni over 544 proportions.

\subsection{Reproducing the calculations}\label{guide:software}
\noindent\begin{minipage}[t]{.51\linewidth}
Extract \texttt{Supplementary\_Software\_1.zip} and install the dependencies in \texttt{requirements.txt} as described in \texttt{README.txt}. Run the commands below beside \texttt{verify.py}. To start from seeds or device records, follow \texttt{REPLAYS.txt}.

\medskip\noindent\textbf{Check the saved analyses}\par
\noindent\verb|python -B verify.py|

\medskip\noindent\textbf{Draw all 15 numerical graphics}\par
\noindent\verb|python -B make_figures.py --archive|

\medskip\noindent The commands use bundled data and run offline after installation. For an explicit output directory, append \verb|--output figures| to the second command. All other diagrams, including the analytical curves in Fig.~\ref{fig:bandwidth}, are drawn directly in the \LaTeX{} source.
\end{minipage}\hfill
\begin{minipage}[t]{.455\linewidth}
\centering\small
\begin{tabular}[t]{@{}rl@{}}
\toprule
Fig. & Output file (without \texttt{.pdf})\\
\midrule
\ref{fig:tikz_spacetime}c & \texttt{constant\_message}\\
\ref{fig:cert} & \texttt{extended\_certified\_circuit}\\
\ref{fig:fixedpacket} & \texttt{interface\_193}\\
\ref{fig:interface} & \texttt{projection\_window}\\
\ref{fig:timing} & \texttt{timing\_windows}\\
\ref{fig:area} & \texttt{fig1\_area\_law\_2d\_scale}\\
\ref{fig:erase} & \texttt{fig2\_erasures\_3L2\_scale}\\
\ref{fig:comb} & \texttt{fig3\_comb\_exact\_dp}\\
\ref{fig:circ} & \texttt{fig4\_2p1d\_stim\_modular}\\
\ref{fig:hw} & \texttt{fig5\_hardware}\\
\ref{fig:duration} & \texttt{supp\_duration}\\
\ref{fig:readout} & \texttt{supp\_readout}\\
\ref{fig:soft} & \texttt{extended\_soft\_loss}\\
\ref{fig:will} & \texttt{fig5a\_willow\_virtual\_bipartition}\\
\ref{fig:ibm} & \texttt{fig5b\_kunlun\_ibm\_virtual\_bipartition}\\
\bottomrule
\end{tabular}
\end{minipage}\par\medskip

\paragraph{Reconstructing the finite comparisons.}
Run \verb|python -B verify.py --finite| to check the fixed message, the phase calculation, the rotated noise ranges and the seed fractions. This command also recomputes accuracy and timing from individual records. To reconstruct the 400,000 blocks for Fig.~\ref{fig:cert}c and repeat all three lossless encoders, run \verb|python -B interface/compression/compare.py|. The guide in the package gives the commands for regenerating the fixed-matrix decisions and for timing them on another machine.

For Fig.~\ref{fig:interface}, run \verb|python -B verify.py --interface|. The original projected bound uses \texttt{interface/projection/reproduce.py} and its independent check in \texttt{interface/projection/independent/verify.py}. The \texttt{interface/window}, \texttt{interface/link} and \texttt{interface/calibration} directories contain the paired simulations, timed replays and independent check, respectively.

Use \verb|python -B readout/contacts/check.py| to compare all selected decisions with the full strip, and \verb|python -B willow_trends.py| for the six fitted changes in disagreement. The optional \verb|python -B readout/contacts/replay.py --workers 4| rebuilds the selected decisions from the public Willow records. For the data downloads, see Section~5 of \texttt{REPLAYS.txt}.

\paragraph{Communication, final readout and matched controls.}
Run \verb|python -B verify.py --extensions| for Sections~\ref{sc:rawcost} and~\ref{sc:late} and Figs.~\ref{fig:hw}c,d, \ref{fig:timing} and~\ref{fig:readout}. For the two-message reconstruction, \verb|python -B bounds/two_messages.py| computes the region enumeration, tie example and weighted cycle bounds. Run \verb|python -B readout/forward.py| to compare 3,072 and 193 bits at fixed decision. The \texttt{matched} directory contains the derived Willow and Stim records. Run \verb|python -B matched/refit.py| to recompute both interval levels with 2,000 refits per dataset.

\paragraph{From saved counts to simulations.}
The default run uses saved path coefficients, duration counts and bootstrap intervals. Running \verb|python -B verify.py --full| rebuilds the path coefficients for Sections~\ref{sc:count} and~\ref{sc:finite}, repeats the five intermediate durations and refits the bootstrap samples. Both modes use the eight joint histograms for 96 and 128 rounds. To simulate those blocks and compare the histograms, run \verb|python -B long_duration/replay.py| in a fresh extraction. The transfer bounds, both zero-jump orientations and strip exits are checked by \texttt{check\_paths}.

\paragraph{Coefficients and finite examples.}
Run \verb|python -B verify.py --coefficients| to check the finite identities and numerical bounds in Sections~\ref{sc:physical}--\ref{sc:scaling}. The files \texttt{check\_W.py}, \texttt{check\_parity.py} and \texttt{check\_constant.py} give finite examples for the access bound (Section~\ref{sc:access}), the parity argument (Section~\ref{sc:signs}) and the leading coefficient (Section~\ref{sc:sharp}). The default and full runs use \texttt{verify\_q2\_rate1.py} to enclose the exponent bounds in Appendix~\ref{app:area}. The finite-noise and parallel-band examples in Appendices~\ref{app:area} and~\ref{app:st} are in \texttt{verify\_fixed\_noise\_bands.py}.

\paragraph{Numerical inputs by figure.}
For Fig.~\ref{fig:cert}a,b and Table~\ref{tab:cert}, \texttt{sim\_certified\_point.py} imports the model from \texttt{verify\_circuit\_area} with \texttt{modular\_qec} on the Python path. The rotated memory in Tables~\ref{tab:cirt} and~\ref{tab:softstim} uses the archived decoders.

For Figs.~\ref{fig:tikz_spacetime}c and~\ref{fig:cert}c--f,h and Tables~\ref{tab:widthgrid} and~\ref{tab:widthdetail}, the \texttt{memory} directory contains counts, seeds, timings and the analyses \texttt{analyse\_T.py} and \texttt{analyse\_W.py}. The columns \texttt{risk}, \texttt{cp\_lo} and \texttt{cp\_hi} in \texttt{width\_results.csv} give the estimates and limits before transformation in Fig.~\ref{fig:cert}e. Figure~\ref{fig:cert}h uses the same packet choices as Fig.~\ref{fig:duration}b. For Fig.~\ref{fig:hw}b, \texttt{compare\_quera\_flags.py} uses the archived neutral-atom records to estimate the gain from local information and the subsequent change from transmitting loss flags.

\begingroup
\makeatletter
\newenvironment{dataplate}[1]{\par\smallskip\noindent\begin{minipage}{\linewidth}\def\@captype{#1}\centering\small\setlength{\tabcolsep}{4pt}}{\end{minipage}\par\medskip}
\makeatother
\renewenvironment{evidencetable}{\begin{dataplate}{table}}{\end{dataplate}}
\renewcommand{\figdata}[3]{\begin{dataplate}{figure}\includegraphics[width=.90\linewidth,height=.58\textheight,keepaspectratio]{figures/#1}\caption{#3}\label{#2}\end{dataplate}}
\figdata{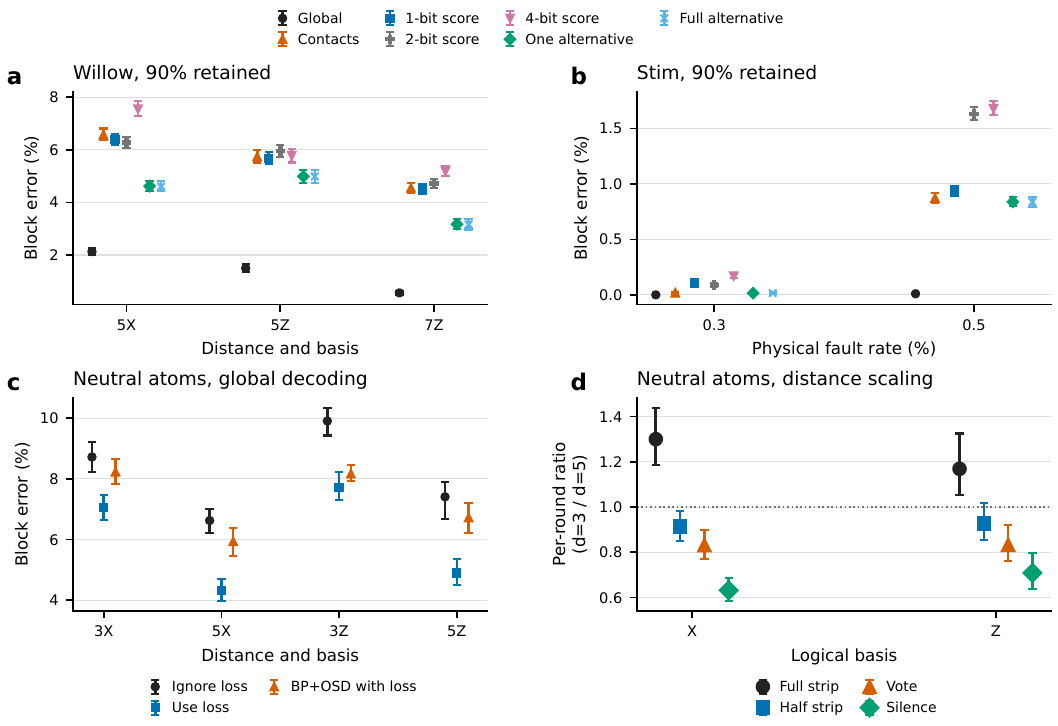}{fig:soft}{\textbf{Alternative corrections on Willow and local loss records on Harvard/QuEra.} \textbf{a,b}, A confidence score changes which shots can be retained. An alternative can also change the logical decision. At distance seven on Willow, one alternative recovered $\ev{gainShare}\%$ of the improvement over contacts obtained with the \ev{fullBits}-bit full alternative at $90\%$ coverage. In the independent Stim control ($d=T=11$, $0.5\%$ noise), one alternative used \ev{sFiveBits} bits compared with \ev{sFiveRaw} raw bits. Relative to contacts alone, it reduced error by \ev{sFiveGainS} percentage points $[\ev{sFiveCIS}]$. \textbf{c,d}, Both neutral-atom comparisons retain $90\%$ of shots. \textbf{c}, Global matching with and without loss records and a second decoder using those records. \textbf{d}, A ratio above one indicates lower equivalent per-round error at distance five. For the full strip, both modules use local flags and A sends the interface flags. The other flagged strip, vote and zero-bit rules use B's flags alone. Whiskers show pointwise 95\% bootstrap intervals.}

\figdata{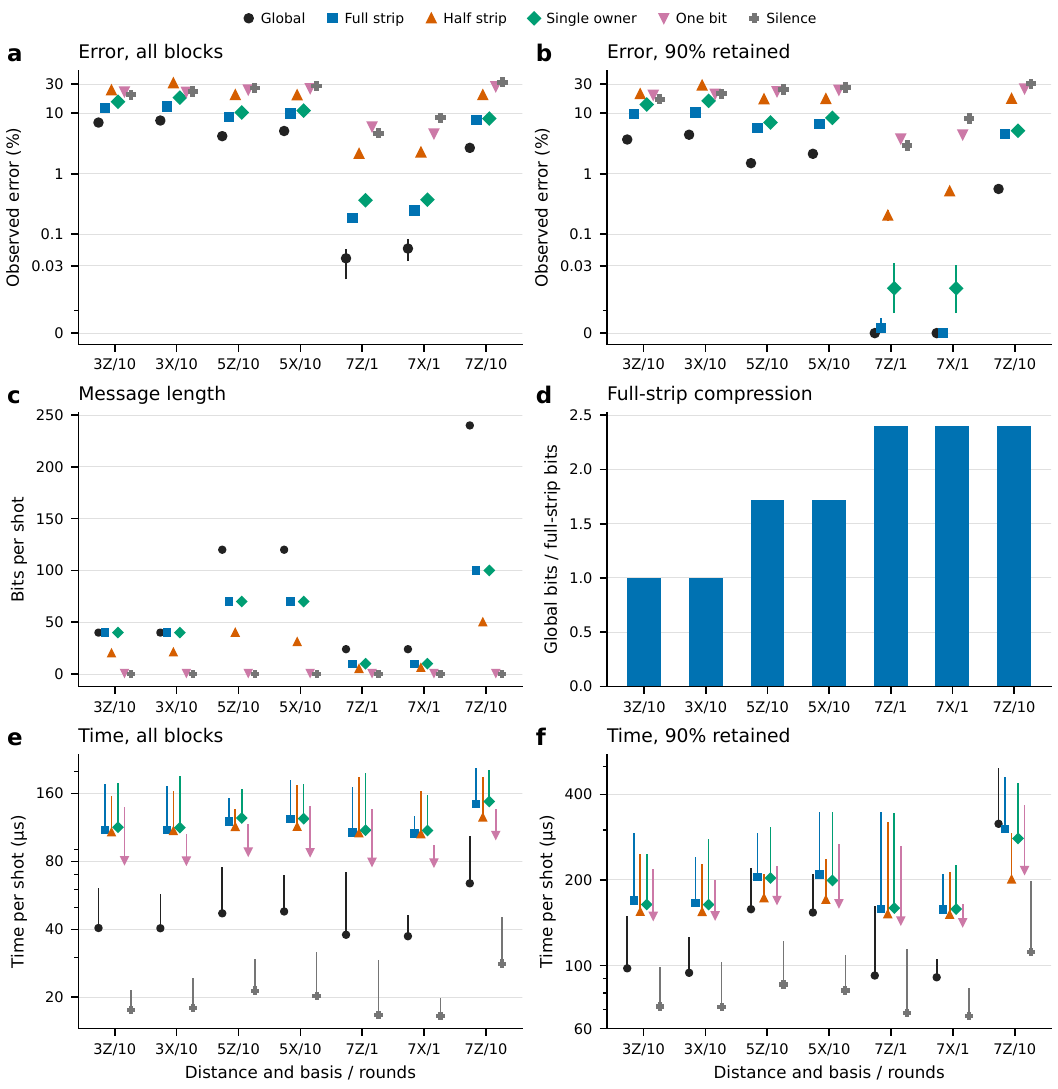}{fig:will}{\textbf{The full strip compresses Willow records more at larger distances.} Labels give distance, basis and rounds (50,000 shots each). We split one device's records in software. The half-strip and single-owner controls follow Fig.~\ref{fig:circ}. \emph{One bit} sends a local vote. With \emph{Silence}, B relies on its own record. \textbf{a,b}, Block errors with paired 95\% acquisition-block bootstrap intervals. The scale is linear below $0.03\%$ and logarithmic above. \textbf{c,d}, Original packet lengths and compression relative to the global record. \textbf{e,f}, Serial times for those packets (median to 95th percentile). Section~\ref{sc:willowwindow} describes contact selection at distance seven. In the ten-round $Z$ memory at distance seven, one alternative (\ev{wSevenBits} bits) reduced full-coverage error from $\ev{wSevenHardF}\%$ to $\ev{wSevenSoftF}\%$ (Table~\ref{tab:softwill}).}

\figdata{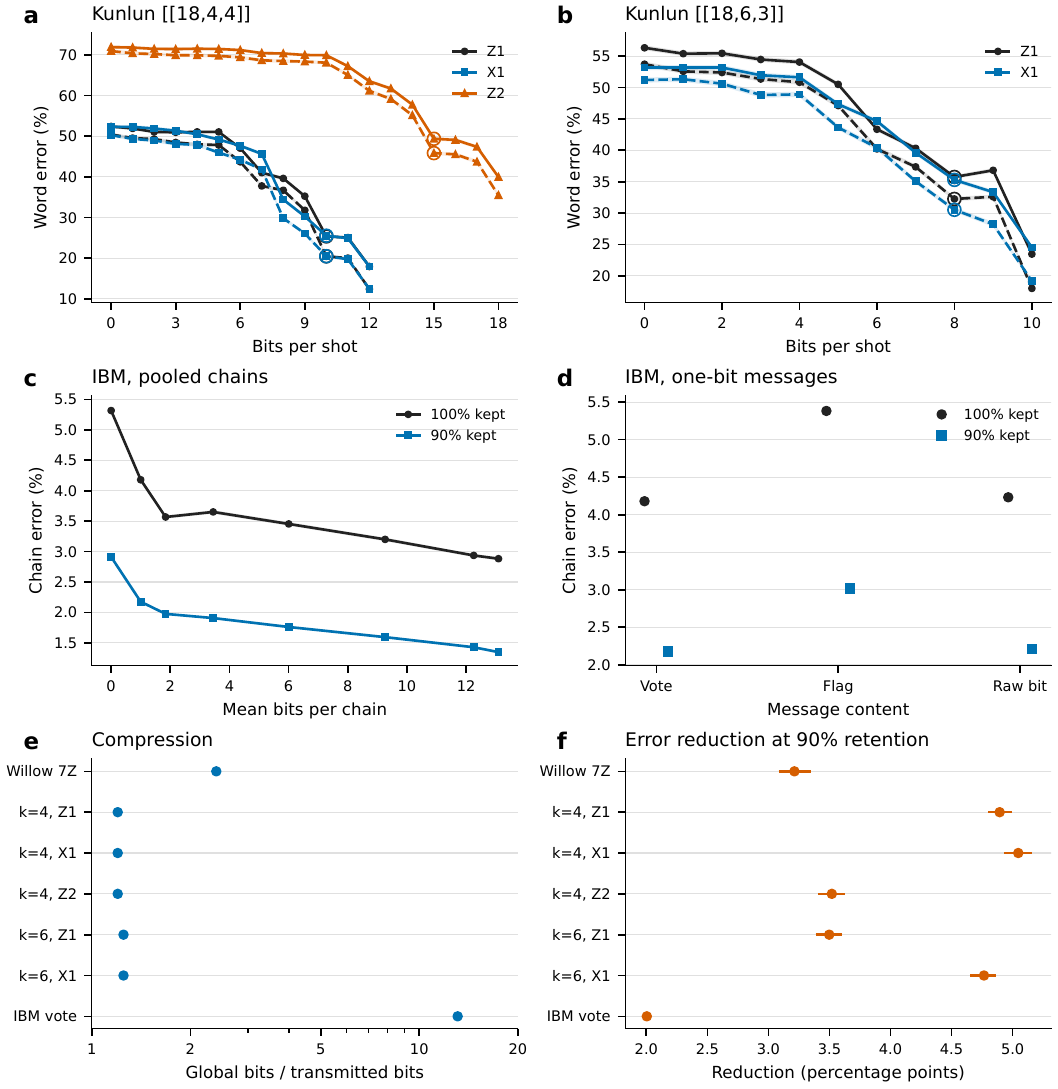}{fig:ibm}{\textbf{Interior checks on Kunlun and the choice of a single bit on IBM.} \textbf{a,b}, Rings mark the complete Kunlun seam. Solid and dashed lines give full and $90\%$ coverage. Two interior bits beyond the eight seam bits reduce $Z1$ word error in the $[[18,6,3]]$ code from $\ev{kBeforeBrief}\%$ to $\ev{kAfterBrief}\%$ at $90\%$ coverage. \textbf{c,d}, We pooled IBM chains across snapshots. At $90\%$ coverage, sending a one-bit vote instead of remaining silent reduces error from $\ev{izSBrief}\%$ to $\ev{ivSBrief}\%$. A flag gives $\ev{ifSBrief}\%$ and global matching $\ev{igS}\%$. \textbf{e,f}, Compression and the reduction in error from full to $90\%$ coverage. Kunlun uses the complete seam marked in \textbf{a,b}. For $k=4$ logical qubits this costs 10 bits in Z1 and X1 and 15 in Z2. For $k=6$ it costs 8 bits in both bases. Bands and whiskers give paired 95\% acquisition-block bootstrap intervals.}

\begin{dataplate}{table}
\caption{Neutral-atom records with the aligned cut. In each of the first two panels, the first triplet gives bits and block risks (percent) at distance three and the second at distance five. The final column gives the ratio of equivalent per-round errors at $90\%$ coverage with its $95\%$ interval. The flagged full strip combines local loss records with flags sent across the seam. B flags use only the receiver's loss records. At distance five, $\ev{atomXLoss}$--$\ev{atomZLoss}\%$ of shots contained a loss. In the bottom panel, the first two rows isolate the effect of using losses locally. The last two rows isolate the effect of transmitting the flags. All three use the same acquisitions at $90\%$ coverage.}\label{tab:atoms}
\textbf{$X$ memory}\par\smallskip\ev{atomTableX}\par\bigskip
\textbf{$Z$ memory}\par\smallskip\ev{atomTableZ}\par\bigskip
\textbf{Distance-five strip decoding at $90\%$ coverage}\par\smallskip
\begin{tabular}{lrrr}\toprule
Loss information & Bits sent & $X$ errors / retained & $Z$ errors / retained\\ \midrule
None & 24 & $777/8{,}119$ & $604/5{,}251$\\
Local at both modules & 24 & $595/8{,}119$ & $489/5{,}251$\\
Local plus transmitted flags & 48 & $604/8{,}119$ & $492/5{,}251$\\
\bottomrule\end{tabular}\par\smallskip
\begin{minipage}{0.93\linewidth}\footnotesize
At 24 bits, using local loss records reduced risk by 2.24 percentage points in $X$ (95\% paired interval $[1.63,2.88]$) and 2.19 in $Z$ ($[1.28,3.00]$). With the local treatment held fixed, appending the 24 flags changed risk by $+0.11$ points in $X$ ($[-0.11,0.23]$) and $+0.06$ in $Z$ ($[-0.24,0.33]$). Positive changes indicate higher risk.
\end{minipage}

\end{dataplate}

\begingroup\small
\ev{tablePlan}
\ev{tableCircuit}
\ev{tableHardware}

\endgroup

\begin{evidencetable}\small
\caption{Willow boundary controls at ten rounds. Entries give point risks and paired-block marginal 95\% intervals in percent. A bit count includes the entire sender packet.}\label{tab:softwill}

\textbf{Distance seven, $Z$}\par\smallskip\ev{softSevenTable}\par\medskip

\textbf{Distance five, $X$}\par\smallskip\ev{softFiveXTable}\par\medskip

\textbf{Distance five, $Z$}\par\smallskip\ev{softFiveZTable}
\end{evidencetable}
\begin{evidencetable}\small
\caption{Independent Stim controls at $d=T=11$. The two fault rates use distinct simulated histories. The methods share histories within each rate. Brackets give marginal 95\% block-bootstrap intervals for the risks, in percent.}\label{tab:softstim}

\textbf{$p=0.003$}\par\smallskip\ev{softStimLowTable}\par\bigskip

\textbf{$p=0.005$}\par\smallskip\ev{softStimHighTable}
\end{evidencetable}
\begin{evidencetable}\small
\caption{Full-coverage failures at $n=T$ with local noise $0.10\%$ and link noise $1\%$. The $XI$ link applies $X$ to the control and $I$ to the target. Within each link the three decoders share all shots. Full strip uses $W=L=n$. Unit and DEM denote global matching with unit and detector-model log-odds weights. The last column compares the strip packet with the raw $Z$ record of A. Figure~\ref{fig:cert} shows the Wilson intervals, including upper limits for zero failures.}\label{tab:cert}
\ev{certTable}
\end{evidencetable}

\begin{evidencetable}\small\setlength{\tabcolsep}{2.8pt}
\caption{Full-coverage failures at $L=3$ and communication at a $1\%$ risk target. Equal width uses $W=L$ and full local matching uses $W=n$. The first study used 50,000 blocks per row, excluding its separate repeat. The second used 50,000 per row except 400,000 at $(31,3)$. The two width columns specify $W_0$ and $W_+$ at $L=3$. The last columns give the smallest tested budgets with simultaneous upper limits below $1\%$ in the second study, varying $L$ separately for $W=L$ and $W_+$. Bold marks a resolved saving.}\label{tab:widthgrid}
\ev{durationTable}
\end{evidencetable}

\begin{evidencetable}\small\setlength{\tabcolsep}{2.8pt}
\caption{Local readings and transmitted bits at distance 31. Reads include interior detectors and seam shares per module. At 31 rounds and 161 bits, Fig.~\ref{fig:cert}e compares $W=6$ with $W_+=11$. Figure~\ref{fig:cert}f selects $W=8$ to minimize reads at that budget subject to the risk target. Section~\ref{sc:tradeoff} defines $W_0,W_+$. Top, decoders share 400,000 blocks at three rounds and 50,000 at 31 rounds. Times are medians and 95th percentiles of batch means per block. Bottom, the wider strip ($W=L+5$) uses 200,000 blocks per duration (Fig.~\ref{fig:cert}g). Bold marks the shortest qualifying packet among $L=2,\ldots,9$ at $1\%$ risk. Brackets give simultaneous binomial intervals within each study.}\label{tab:widthdetail}
\ev{accessTable}
\par\medskip
\ev{lateTable}
\end{evidencetable}

\endgroup
\clearpage
\twocolumngrid
\bibliography{references}
\end{document}